%% file: main.tex
\pdfoutput=1
\documentclass[11pt]{article}
\input{preamble}
\hypersetup{pdftitle={Asymptotically Optimal Epistemic Groupwise Maximin Share Allocations},pdfauthor={Saar Cohen, Nicholas Teh, Paul W. Goldberg, Michael J. Wooldridge}}

\title{\bfseries Asymptotically Optimal\\ Epistemic Groupwise Maximin Share Allocations}
\author{Saar Cohen\textsuperscript{$\ast$}}
\author{Nicholas Teh\textsuperscript{$\ast$}}
\author{Paul W.\ Goldberg}
\author{Michael J.\ Wooldridge}
\affil{Department of Computer Science, University of Oxford\\ \texttt{\{saar.cohen, nicholas.teh, paul.goldberg, michael.wooldridge\}@cs.ox.ac.uk}}
\date{}

\begin{document}
\maketitle
\begin{NoHyper}
\renewcommand{\thefootnote}{$\ast$}\footnotetext{Equal contribution.}
\end{NoHyper}

\begin{abstract}
\noindent We study the fair allocation of indivisible items when each agent knows her own bundle but not those of the others. Epistemic groupwise maximin share fairness (EGMMS) requires that for every agent, the remaining items can be distributed among the others such that she receives at least her maximin share within every group that she belongs to. While the number of these groups grows exponentially with the number of agents, we show that a large population makes it possible to satisfy everyone almost completely: for $n$ agents with additive utilities, there is always an allocation of the goods or chores in which every agent loses at most an $O(1/\log n)$-fraction. This is asymptotically \textbf{optimal} and improves upon the best known guarantees, even when agents only compare themselves with the entire population. In the worst case, exponentially many comparisons are thus essentially no harder to satisfy than a single one. If the utilities are chosen from a fixed scale, then there is no loss at all in sufficiently large populations. All of these allocations can be computed in polynomial time. Our key idea is to combine the preferences of two agents into a single partition in which each part is acceptable for many agents. If exact fairness is required, however, then the comparisons with groups can make a difference: in some instances, all agents can be satisfied with respect to the entire population and each single agent, but not with respect to every group.
\end{abstract}

\input{sections/introduction}
\input{sections/preliminaries}
\input{sections/many_agents}
\input{sections/main_ideas}
\input{sections/fixed_scale}
\input{sections/goods}
\input{sections/chores}
\input{sections/algorithm}
\input{sections/comparisons}
\input{sections/conclusion}

\bibliographystyle{plainnat}
\bibliography{references}

\clearpage
\appendix
\input{sections/app_overview}
\input{sections/app_reference}
\input{sections/app_exchange}
\input{sections/app_chores}
\input{sections/app_algorithm}
\input{sections/app_similar_values}
\input{sections/app_few_items}

\end{document}

%% file: preamble.tex
\usepackage[margin=1in]{geometry}
\usepackage[T1]{fontenc}
\usepackage[utf8]{inputenc}
\usepackage[american]{babel}
\usepackage{lmodern}
\usepackage{microtype}
\usepackage{authblk}

\usepackage{amsmath,amssymb,amsthm,mathtools}
\usepackage[shortlabels]{enumitem}
\usepackage{booktabs,array}
\usepackage{xcolor}
\usepackage{tikz}
\usetikzlibrary{arrows.meta,decorations.pathreplacing}
\usepackage[authoryear,square]{natbib}
\usepackage[colorlinks=true,linkcolor=blue!55!black,citecolor=blue!55!black,urlcolor=blue!55!black]{hyperref}
\usepackage[capitalize,nameinlink,noabbrev]{cleveref}

\defcitealias{FeigeGrinberg2026lower}{FG}

\newtheorem{theorem}{Theorem}[section]
\newtheorem{lemma}[theorem]{Lemma}
\newtheorem{proposition}[theorem]{Proposition}
\theoremstyle{definition}
\newtheorem{definition}[theorem]{Definition}
\newtheorem{example}[theorem]{Example}

\newcommand{\MMS}{\mathrm{MMS}}
\newcommand{\cP}{\mathcal P}
\newcommand{\cB}{\mathcal B}
\newcommand{\cI}{\mathcal I}
\newcommand{\cR}{\mathcal R}
\newcommand{\cS}{\mathcal S}
\newcommand{\cQ}{\mathcal Q}
\newcommand{\cZ}{\mathcal Z}
\newcommand{\Z}{\mathbb Z}
\newcommand{\R}{\mathbb R}
\newcommand{\eps}{\varepsilon}
\setlist{topsep=3pt,itemsep=2pt,parsep=0pt}
\allowdisplaybreaks

%% file: sections/introduction.tex
\section{Introduction}\label{sec:intro}

A food bank packs the donations of the week into parcels, one for each of the several hundred households that it serves. The list of donations has been announced in advance, and every household picks up its parcel and unpacks it at home. Each household therefore knows which items were available, but not which of them have ended up in the parcels of the others. Some families urgently need baby food, others cannot eat nuts, and all of them wonder whether they have received their fair share. How should the food bank pack the parcels so that every household can believe that it has been treated fairly?

The allocation of indivisible items among agents with possibly differing preferences is a fundamental problem in society, with applications ranging from the distribution of donated goods \citep{AleksandrovEtAl2015} to the assignment of course seats, shifts, and household chores. In order to reason about fairness, we must define what each agent is entitled to. A natural first idea is that each of the $n$ agents should receive at least a $\frac1n$-fraction of her utility for all items. However, this is too much to ask for when the items are indivisible. Indeed, if a stroller is the only donation that the households are interested in, then no matter how the parcels are packed, all but one of them receive nothing of value. One of the most widely studied alternatives is due to \citet{Budish2011}. The \emph{maximin share (MMS)} of an agent is the highest utility that she can guarantee for herself if she divides all items into $n$ parts and receives the worst one, and an allocation is called MMS if every agent receives a bundle with at least this utility.

\begin{figure}[t]
\centering
\begin{tikzpicture}[x=1cm,y=0.3cm,>=Stealth]
\newcommand{\largegood}[2]{\filldraw[fill=blue!18] (#1,#2) rectangle +(0.95,4) node[midway] {\small $4$};}
\newcommand{\smallgood}[2]{\filldraw[fill=orange!28] (#1,#2) rectangle +(0.95,1) node[midway] {\scriptsize $1$};}
\begin{scope}
\foreach \x in {0,1.3,2.6}{\largegood{\x}{0}\smallgood{\x}{4}\smallgood{\x}{5}\node[anchor=south] at (\x+0.475,6) {\small $6$};}
\draw (-0.2,0)--(3.75,0);
\node[anchor=north,align=center] at (1.775,-0.45) {\small all goods, divided\\[-1pt]\small into three parts};
\end{scope}
\begin{scope}[xshift=5.4cm]
\draw[black!60,densely dashed,rounded corners=4pt] (-0.25,-2.1) rectangle (2.65,10.2);
\foreach \y in {0,...,5}{\smallgood{0}{\y}}
\largegood{1.45}{0}\largegood{1.45}{4}
\largegood{2.9}{0}
\node[anchor=south] at (0.475,6) {\small $6$};
\node[anchor=south] at (1.925,8) {\small $8$};
\node[anchor=south] at (3.375,4) {\small $4$};
\draw (-0.2,0)--(4.05,0);
\node[anchor=north] at (0.475,-0.35) {\small agent $1$};
\node[anchor=north] at (1.925,-0.35) {\small agent $2$};
\node[anchor=north] at (3.375,-0.35) {\small agent $3$};
\end{scope}
\draw[->,thick] (9.85,4)--(10.85,4);
\begin{scope}[xshift=11.65cm]
\foreach \x in {0,1.3}{\largegood{\x}{0}\smallgood{\x}{4}\smallgood{\x}{5}\smallgood{\x}{6}\node[anchor=south] at (\x+0.475,7) {\small $7$};}
\draw (-0.2,0)--(2.45,0);
\node[anchor=north,align=center] at (1.125,-0.45) {\small goods of agents $1$ and $2$,\\[-1pt]\small divided into two parts};
\end{scope}
\end{tikzpicture}
\caption{An example with nine goods and three agents, where the numbers are the utilities of agent~$1$. Left: the goods can be divided into three parts of utility~$6$, so her maximin share is~$6$. Middle: an allocation in which she receives this utility. Right: the goods of agents~$1$ and~$2$ can be divided into two parts of utility~$7$.}
\label{fig:group-example}
\end{figure}
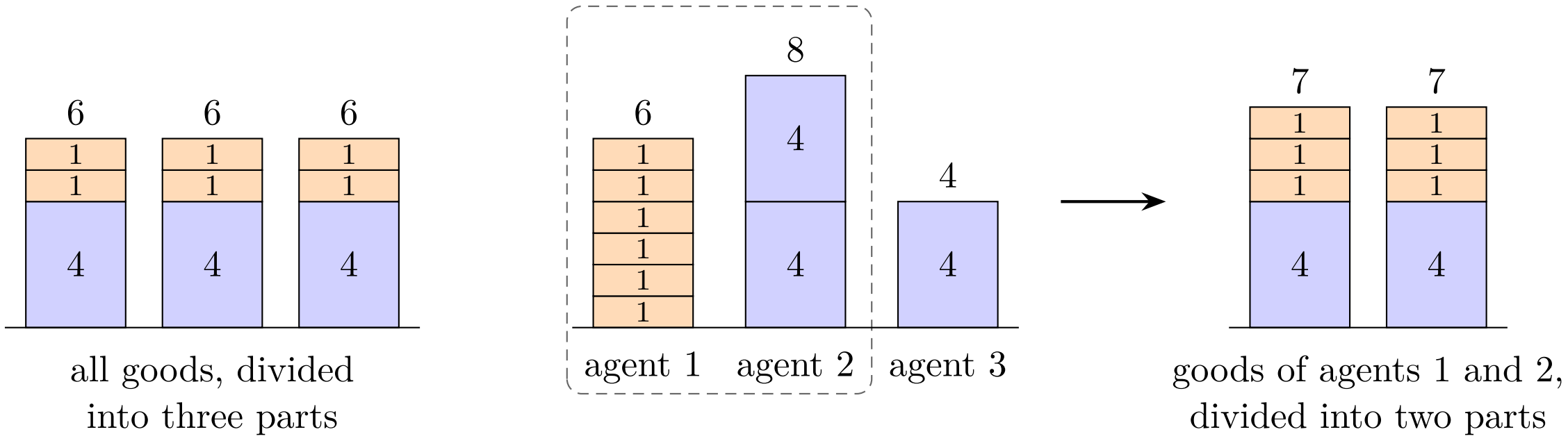

The maximin share only refers to the population as a whole. In practice, however, people also compare themselves with smaller groups, such as their neighbors or friends. Even if an allocation is MMS, an agent may notice that the items that she and a few others have received could have been divided more evenly within this group. \Cref{fig:group-example} shows an example: agent~$1$ receives her maximin share of~$6$, but if she and agent~$2$ divided their goods evenly, then she would receive a utility of~$7$. In order to rule this out, \citet{BarmanEtAl2018} proposed \emph{groupwise maximin share fairness}, which requires that the maximin share condition is satisfied within every group of agents. If we only consider groups of two agents, then we obtain the \emph{pairwise maximin share} condition of \citet{CaragiannisEtAl2019}.

Both conditions refer to the actual bundles of the other agents. In the example of the food bank, however, a household does not know the parcels of the others. Hence, it can only be sure that it has been treated unfairly if this is the case no matter how the remaining items have been distributed. In \cref{fig:group-example}, for instance, agent~$1$ can object to her bundle without having seen any other bundle: one of the other two agents must have received at least two large goods, and if agent~$1$ and this agent divided their goods evenly, then agent~$1$ would receive a utility of at least~$7$. Based on the \emph{epistemic} approach to fairness by \citet{AzizEtAl2018}, \citet{FeldmanEtAl2026} therefore introduced \emph{epistemic groupwise maximin share fairness (EGMMS)}, which requires that for every agent, there exists a distribution of the remaining items among the other agents such that the maximin share condition is satisfied within every group that she belongs to. In other words, no agent can conclude from her own bundle that this condition must be violated within some group. Different agents may imagine different distributions, but each of them has to use the same distribution for all groups. EGMMS strengthens MMS, and it also strengthens \emph{epistemic pairwise maximin share fairness (EPMMS)}, where agents only compare themselves with one other agent at a time.

EGMMS cannot always be satisfied, because there are instances in which not even an MMS allocation exists \citep{KurokawaEtAl2018}. However, \citet{FeigeGrinberg2026} and \citet{LinEtAl2026} recently and independently showed that a large number of agents helps: the fraction of the maximin share that can be guaranteed to every agent converges to~$1$ as the number of agents grows, regardless of the number of items and their utilities. Intuitively, the more agents there are, the easier it is to find an agent who is satisfied with a given bundle. Many applications indeed involve a large number of agents: a food bank may serve hundreds of households, and a university may have to assign course seats to thousands of students.

For EGMMS, it is not clear whether the same intuition applies, for two reasons. First, a larger population also leads to more demands, because the number of groups that an agent may compare herself with grows exponentially. With $300$ households, there are already about $10^{90}$ such groups for each of them. Second, an agent can no longer judge a bundle by its utility alone. In \cref{fig:group-example}, agent~$1$ is satisfied with one large and two small goods, but not with six small goods, although both bundles have utility~$6$. To the best of our knowledge, the only previous guarantees for EGMMS concern agents with at most two different utilities for the items \citep{FeldmanEtAl2026,CohenEtAl2026}. This raises the following question: does a large population also make it possible to satisfy every agent with respect to \emph{every} group, and if so, how small can the remaining loss be?

\subsection{Our Results}\label{sec:results}

In this paper, we answer the first part of this question in the affirmative, and the second part up to a constant factor. In particular, we show that asymptotically, EGMMS can be achieved to the same extent as MMS. We consider both goods, for which the utilities are nonnegative, and chores, for which the utilities are nonpositive. As is common in fair division, we assume that the utilities are additive. The model is described formally in \cref{sec:prelim}.

As exact fairness cannot be guaranteed, some agents may have to accept a small loss. For goods and $\eps\ge0$, we say that an agent is satisfied \emph{up to a loss of $\eps$} if her utility is at least a $(1-\eps)$-fraction of her maximin share within every group for a suitable distribution of the remaining items, and an allocation is \emph{$(1-\eps)$-EGMMS} if this holds for every agent. For chores, we use the same definitions with $1+\eps$ in place of $1-\eps$. Our main result determines how the necessary loss depends on the number of agents.

\begin{theorem}\label{thm:arbitrary}
There is a constant $C$ such that for all sufficiently large $n$, every instance with $n$ agents and any number of goods has a $(1-C/\log n)$-EGMMS allocation, and every instance with $n$ agents and any number of chores has a $(1+C/\log n)$-EGMMS allocation.
\end{theorem}

\citet{FeigeGrinberg2026lower} showed that a loss of $\Omega(1/\log n)$ cannot be avoided for some instances, even if we only aim for MMS. Hence, \cref{thm:arbitrary} is \textbf{optimal} up to the constant~$C$, and the optimal worst-case loss is $\Theta(1/\log n)$ for both MMS and EGMMS, and for both goods and chores. Once the population is large, the exponentially many additional demands of the agents thus increase the necessary loss by at most a constant factor. \Cref{thm:arbitrary} also improves upon the best known guarantees for MMS alone: the results of \citet{FeigeGrinberg2026} and \citet{LinEtAl2026} imply a loss of $O(\log\log n/\sqrt{\log n})$ for goods and of $O((\log\log n/\log n)^{1/12})$ for chores. For EPMMS, the best known guarantee for arbitrary $n$ was a $0.904$-fraction \citep{CohenEtAl2026}.

In many situations, there is no loss at all. Suppose that the utilities are integers, e.g., because the agents express their preferences by assigning points to the items, and let $\MMS_i$ denote the maximin share of agent~$i$, which is negative or zero in the case of chores. If $|\MMS_i|$ is smaller than $\frac1C\log n$, then a loss of $C/\log n$ amounts to less than one point, so one would expect that agent~$i$ does not lose anything. This is indeed the case.

\begin{theorem}\label{thm:integers}
There is a constant $c>0$ such that for every instance with $n$ agents, integer utilities, and either goods or chores, if $|\MMS_i|\le c\log n$ holds for every agent $i$, then an EGMMS allocation exists. This bound is tight up to the constant: there is a constant $C$ such that for every $n\ge14$, there are instances with $n$ agents for both goods and chores in which the utilities are integers, $|\MMS_i|\le C\log n$ for every agent~$i$, and no MMS allocation exists, even though there are only two different utility functions.
\end{theorem}

The second part of \cref{thm:integers} is due to \citet{FeigeGrinberg2026lower}. Together, the two parts show that if the maximin shares are at most $B$ in absolute value, then a population of size $2^{\Theta(B)}$ is sufficient to satisfy all agents exactly, and in general also necessary. We will see that the first part even holds for individual agents: in every sufficiently large population, all agents with integer utilities and $|\MMS_i|\le c\log n$ can be satisfied exactly, while the loss of all other agents is as small as in \cref{thm:arbitrary}.

The maximin shares usually grow with the number of items, so \cref{thm:integers} does not apply if there are many more items than agents. If the utilities are chosen from a fixed scale, however, e.g., if every agent rates each item on a scale from $0$ to~$10$, then a large population is sufficient regardless of the number of items. This is our third main result.

\begin{theorem}\label{thm:scale}
For every positive integer $B$, there is a number $n_0(B)\le2^{O(B^6)}$ such that for all $n\ge n_0(B)$, every instance with $n$ agents in which all utilities are integers between $-B$ and $B$ has an EGMMS allocation. This holds for any number of items, and even if some items have positive utility for some agents and negative utility for others.
\end{theorem}

For MMS, \citet[Theorem~3.1]{FeigeGrinberg2026} had shown existence for positive integer utilities if $n$ is sufficiently large in terms of the maximum utility and the maximum number of items in a part of the agents' MMS partitions. By contrast, \cref{thm:integers} does not restrict the utilities of individual goods, which may be much larger than the maximin shares, and \cref{thm:scale} does not restrict the number of items. Moreover, \cref{thm:scale} includes mixed items, for which no positive fraction of the maximin share can be guaranteed in general \citep{KulkarniEtAl2021}.

In \cref{sec:many}, we begin by identifying two reasons why a large population is helpful. We say that an agent \emph{accepts} a bundle if the bundle satisfies her in the sense of EGMMS. First, suppose that the items are divided into $n$ parts that do not differ too much in value. Then every agent accepts a considerable fraction of these parts, even if her preferences have not been considered in the division (\cref{lem:many}). More precisely, if we allow a loss of $\eps$, then this fraction is at least $2^{-O(1/\eps)}$. For $\eps=C/\log n$ with a large constant~$C$, every agent can therefore still choose among many parts, which explains why the logarithm appears in our results. Second, all but $O(\log^2(mn))$ agents can be satisfied at the same time without any loss, where $m$ is the number of items (\cref{prop:behind}). For MMS and goods, the latter has been observed by \citet{FeigeGrinberg2026redundancy}. In \cref{sec:ideas}, we explain how to satisfy the last agents as well. We start with a partition that combines the preferences of two agents in such a way that each of its parts is acceptable for many agents, and exchange most of these parts for bundles that suit the other agents. When only a few agents are left, the first observation allows each of them to choose one of the remaining parts, and the parts that are not chosen are given to agents whom we have reserved in advance.

The proof of \cref{thm:scale} in \cref{sec:scale} contains all steps of this approach in a simple form. In \cref{sec:goods,sec:chores}, we refine the approach in order to prove \cref{thm:arbitrary,thm:integers}, where the more technical parts are deferred to the appendix (see page~\pageref{app:overview} for an overview). The proofs combine tools from discrepancy theory (see \citet{ManurangsiSuksompong2022} for a different application in fair division) and linear programming with a statement on increasing sequences that may be of independent interest (\cref{lem:aligned}). In \cref{sec:algorithm}, we show that all of these allocations can be computed in polynomial time (\cref{thm:algorithm}). Our algorithms also provide a distribution of the remaining items for each agent, so that every agent can be shown why she is treated fairly. For \cref{thm:integers}, the agents do not even have to reveal their utilities, but only which of two given bundles they prefer, as in the model of \citet{BuEtAl2024}.

\begin{table}[!t]
\centering
\renewcommand{\arraystretch}{1.3}
\small
\begin{tabular}{@{}>{\raggedright\arraybackslash}p{6.5cm}>{\raggedright\arraybackslash}p{4.5cm}>{\raggedright\arraybackslash}p{4.5cm}@{}}
\toprule
&MMS&EGMMS\\
\midrule
\multicolumn{3}{@{}l}{\emph{Smallest loss that can be guaranteed}}\\
arbitrary utilities&$\Theta(1/\log n)$, \textbf{optimal}\newline (Thm.~\ref{thm:arbitrary}, \citepalias{FeigeGrinberg2026lower})&$\Theta(1/\log n)$, \textbf{optimal}\newline (Thm.~\ref{thm:arbitrary}, \citepalias{FeigeGrinberg2026lower})\\
fewer than $3n$ goods whose utilities differ by a factor of at most $\frac32$ for each agent&$0$ (Thm.~\ref{thm:nearly-equal})&$\Theta(1/\log n)$ (Thms.~\ref{thm:arbitrary}, \ref{thm:loss-groups})\\
\midrule
\multicolumn{3}{@{}l}{\emph{Existence for integer utilities}}\\
$|\MMS_i|\le B$ for every agent~$i$&if $B\le c\log n$ (Thm.~\ref{thm:integers}),\newline not if $B\ge C\log n$ \citepalias{FeigeGrinberg2026lower}&if $B\le c\log n$ (Thm.~\ref{thm:integers}),\newline not if $B\ge C\log n$ \citepalias{FeigeGrinberg2026lower}\\
utilities in $\{-B,\dots,B\}$, any number of\newline goods, chores, or mixed items&if $n\ge2^{CB^6}$ (Thm.~\ref{thm:scale})&if $n\ge2^{CB^6}$ (Thm.~\ref{thm:scale})\\
\midrule
\multicolumn{3}{@{}l}{\emph{Existence for $2n+q$ goods whose utilities differ by a factor of at most $\frac32$ for each agent, where $0<q<n$}}\\
two types of agents, the larger of size~$p$&always (Thm.~\ref{thm:nearly-equal})&up to $q=p+1$ (Thm.~\ref{thm:nearly-equal})\\
any number of types&always (Thm.~\ref{thm:nearly-equal})&up to $q=\Theta(\sqrt n)$ (Thm.~\ref{thm:nearly-equal})\\
\midrule
\multicolumn{3}{@{}l}{\emph{Existence for few items}}\\
$n+k$ items&up to $k=(1+o(1))\log_\varphi n$\newline (Thm.~\ref{thm:few-groups})&up to $k=(1+o(1))\log_\varphi n$\newline (Thm.~\ref{thm:few-groups})\\
\bottomrule
\end{tabular}
\caption{Overview of our results for $n$ agents. Here, ``if'' means that existence is guaranteed for all instances of the respective kind, ``not if'' means that there are instances for which no such allocation exists, and ``up to'' means that existence is guaranteed up to the given value, but not beyond it. Hence, all bounds with ``not if'' or ``up to'' are optimal, at least up to constant factors. The letters $c$ and $C$ denote a small and a large constant, respectively, $\varphi\approx1.618$ is the golden ratio, and agents of the same type have the same utility function. The results that involve $\log n$ hold for all sufficiently large~$n$. Unless stated otherwise, the results apply to goods as well as to chores. The allocations for arbitrary utilities, integer utilities, and few items can be computed in polynomial time (Thms.~\ref{thm:algorithm}, \ref{thm:few-groups}). As EGMMS implies EPMMS, all guarantees for EGMMS also apply to EPMMS. The abbreviation \citepalias{FeigeGrinberg2026lower} refers to \citet{FeigeGrinberg2026lower}.}
\label{tab:summary}
\end{table}

Finally, in \cref{sec:comparisons}, we ask whether it makes a difference if the agents compare themselves with everyone, with each other agent separately, or with every group. On the one hand, we show that groups of intermediate size can be decisive. We present an instance with only six agents and $17$ goods in which all agents can be satisfied with respect to the entire population and each single agent, but not with respect to the groups in between: some allocation satisfies both MMS and EPMMS, but no allocation satisfies EGMMS (\cref{ex:six}). More generally, suppose that there are at least $n$ but fewer than $3n$ goods, and that the utilities of each agent for the goods differ by a factor of at most~$\frac32$. Then an MMS allocation always exists, whereas the existence of an EGMMS allocation depends on the number of agents with the same preferences. We determine this dependence exactly for two types of agents (\cref{thm:nearly-equal}). In such instances, groups of intermediate size alone can cause a loss of $\Omega(1/\log n)$, i.e., the largest possible loss up to a constant factor (\cref{thm:loss-groups}).

On the other hand, the comparisons with groups make almost no difference if there are only slightly more items than agents. Both MMS and EGMMS allocations are guaranteed to exist for up to $n+(1-o(1))\log_\varphi n$ items, but not for $n+(1+o(1))\log_\varphi n$ items, where $\varphi\approx1.618$ is the golden ratio (\cref{thm:few-groups}). Previously, it was known that the threshold for MMS is $n+\Theta(\log n)$ \citep{Feige2026few,EzraGarbuz2026}. A summary of our results can be found in \cref{tab:summary}.

\subsection{Related Work}\label{sec:related}

The fair allocation of indivisible items has received substantial attention in economics and computer science; we refer to the survey by \citet{AmanatidisEtAl2023} for a detailed overview.

Following the work of \citet{Budish2011}, \citet{KurokawaEtAl2018} showed that MMS allocations do not always exist, and that a constant fraction of the maximin share can be guaranteed to every agent. This constant has been improved in a series of papers \citep[e.g.,][]{GhodsiEtAl2018,GargTaki2021,AkramiGarg2024,HeidariEtAl2026}, and analogous results have been obtained for chores \citep[e.g.,][]{AzizEtAl2017,HuangLu2021}. For an arbitrary number of agents, the best known factors are $\frac79$ for goods \citep{HuangZhou2026} and $\frac{13}{11}$ for chores \citep{HuangSegalHalevi2023}. Exact MMS allocations exist if the utilities are sufficiently restricted, e.g., if each agent has only two different utilities for the items \citep{Feige2022,EbadianEtAl2022,Zhang2026}, or if there are only two types of items \citep{ChenEtAl2026}. By contrast, \cref{thm:integers,thm:scale} allow for many different utilities, and use that the population is large. If the utilities are drawn at random, then MMS allocations and other fair allocations exist with high probability under mild assumptions as the number of agents or items grows \citep[e.g.,][]{DickersonEtAl2014,KurokawaEtAl2016,ManurangsiSuksompong2021}. Our guarantees hold for every instance, without any assumption on how the utilities arise.

The influence of a large number of agents on worst-case guarantees for MMS has only been understood recently. The papers that are most closely related to ours are those by \citet{FeigeGrinberg2026} and \citet{LinEtAl2026}, who showed that the loss vanishes as $n$ grows. In both papers, most bundles in the partition of one agent are exchanged for bundles of other agents, the few agents who are left without a bundle choose among the remaining ones, and the rest is given to a large set of agents who almost agree with the first agent. We follow the same general plan, and for goods, we also use a linear program and a rounding procedure of \citet{LinEtAl2026}, where the latter is based on work of \citet{FeigeGrinberg2026redundancy}. However, two difficulties require new ideas. First, the previous arguments are tailored to MMS, where an agent accepts every bundle of sufficient utility. For EGMMS, this is not true, so we need to find out which bundles are acceptable for which agents. Second, if we insist on the optimal loss, then there need not be a large set of agents who agree with each other. We therefore combine the partitions of \emph{two} agents in such a way that each of the resulting bundles is acceptable for many agents, who may be different for different bundles. To the best of our knowledge, this step has no counterpart in previous work, and it is the key to the optimal loss for both EGMMS and MMS.

On the negative side, \citet{EzraGarbuz2026} proved that a loss of $\Omega(1/(\log n)^2)$ is unavoidable for MMS, and \citet{FeigeGrinberg2026lower} improved this bound to $\Omega(1/\log n)$. \citet{GuptaSeetharaman2026} showed that it is $\Delta_2^P$-complete to decide whether an MMS allocation exists. Other papers investigate for how many items an MMS allocation is guaranteed to exist \citep{BouveretLemaitre2016,FeigeEtAl2021,Hummel2023,Feige2026few,EzraGarbuz2026}, and how the guarantees change if only some of the agents have to be satisfied \citep{HosseiniSearns2021,EzraGarbuz2026almost,FeigeGrinberg2026redundancy}, if additional copies of the items are available \citep{Farhat2026}, or if the agents may misreport their utilities \citep{BabaioffFrosh2026}. If the same item can have positive utility for some agents and negative utility for others \citep{AzizEtAl2019}, then no positive fraction of the maximin share can be guaranteed in general \citep{KulkarniEtAl2021}, but MMS allocations exist in many cases if there are at most five more items than agents \citep{Hsu2024}.

Pairwise and groupwise maximin share fairness were proposed by \citet{CaragiannisEtAl2019} and \citet{BarmanEtAl2018}, respectively. The latter authors showed that a constant fraction can be guaranteed for every group at the same time, and this fraction has been improved since then \citep[e.g.,][]{AmanatidisEtAl2020,ChaudhuryEtAl2021}, most recently to $\varphi-1\approx0.618$ \citep{AmanatidisEtAl2026}. \citet{Golz2026}, \citet{BeiEtAl2026}, and \citet{Aziz2026} recently showed that even the pairwise condition cannot always be satisfied.

Epistemic notions of fairness were introduced by \citet{AzizEtAl2018} in the context of envy-freeness. \citet{CaragiannisEtAl2023} applied the same idea to envy-freeness up to any good and showed that the resulting notion can always be satisfied, which \citet{AkramiRathi2025} extended to monotone utilities. \citet{GargSharma2025} studied the relations between various fairness notions and their epistemic, pairwise, and groupwise variants. \citet{FeldmanEtAl2026} introduced EPMMS and EGMMS. They showed that EPMMS allocations exist for three agents, as well as for any number of agents with only two different utility functions, and that $\frac45$-EPMMS allocations always exist. Moreover, they showed that EGMMS allocations exist if all utilities have one of two values. \citet{CohenEtAl2026} proved the existence of EPMMS allocations for four agents, for at most $n+6$ goods, and for any fixed number of additional goods if $n$ is sufficiently large. They also improved the general guarantee for EPMMS to $0.904$, and showed that an EGMMS allocation exists if each agent has at most two different utilities for the items. Further results on EPMMS were obtained by \citet{FeldmanNissan2026}, \citet{FeldmanFiatNissan2026}, and \citet{Wang2026}.

%% file: sections/preliminaries.tex
\section{Preliminaries}\label{sec:prelim}

Let $N=\{1,\dots,n\}$ be the set of agents, where $n\ge2$, and let $M$ be the set of $m$ indivisible items. Each agent $i\in N$ has an additive utility function $u_i$, i.e., $u_i(S)=\sum_{g\in S}u_i(g)$ for every $S\subseteq M$. We mainly consider instances with \emph{goods}, where $u_i(g)\ge0$ for all $i\in N$ and $g\in M$, and instances with \emph{chores}, where $u_i(g)\le0$ for all $i\in N$ and $g\in M$. In \cref{thm:scale}, we also allow \emph{mixed items}, for which some agents may have positive and others negative utility. A \emph{bundle} is a subset of $M$, and an \emph{allocation} is an ordered partition $(A_1,\dots,A_n)$ of $M$ such that bundle $A_i$ is allocated to agent~$i$. Parts of a partition may be empty. All logarithms are natural unless a different base is specified.

For a set $S\subseteq M$ and a positive integer $k$, the \emph{$k$-part maximin share} of agent $i$ for $S$ is $\MMS_i^k(S)=\max_{(S_1,\dots,S_k)}\min_{1\le j\le k}u_i(S_j)$, where the maximum is taken over all partitions of $S$ into $k$ parts. We write $\MMS_i=\MMS_i^n(M)$ and refer to this value as the \emph{maximin share (MMS)} of agent~$i$.

\subsection{Acceptable Bundles}

We now formalize the idea that an agent only knows her own bundle, and may imagine that the other items are divided among the other agents in any way that she likes.

\begin{definition}\label{def:acceptable}
A bundle $A$ is \emph{acceptable} for agent $i$ if there exists a partition $(C_j)_{j\in N\setminus\{i\}}$ of $M\setminus A$, called a \emph{redistribution}, such that
\begin{equation}\label{eq:group}
u_i(A)\ge\MMS_i^{|G|+1}\Bigl(A\cup\bigcup_{j\in G}C_j\Bigr)\quad\text{for every }G\subseteq N\setminus\{i\}.
\end{equation}
An allocation $(A_1,\dots,A_n)$ satisfies \emph{epistemic groupwise maximin share fairness (EGMMS)} if $A_i$ is acceptable for every agent $i\in N$.
\end{definition}

Thus, the agent uses a \emph{single} redistribution for the comparisons with all groups. If \eqref{eq:group} is only required for the group $G=N\setminus\{i\}$, then the choice of the redistribution does not matter and we obtain \emph{MMS fairness}. If it is only required for all groups consisting of one agent, then we obtain \emph{epistemic pairwise maximin share fairness (EPMMS)}. Hence, every EGMMS allocation is both MMS and EPMMS. For goods and $\eps\in[0,1)$, we say that a bundle $A$ satisfies agent $i$ \emph{up to a loss of $\eps$} if there exists a redistribution for which \eqref{eq:group} holds with $(1-\eps)\MMS_i^{|G|+1}(\cdot)$ on the right-hand side, and an allocation is \emph{$(1-\eps)$-EGMMS} if this is the case for every agent. For chores, where all of these numbers are negative or zero, we use the same definition with $1+\eps$ in place of~$1-\eps$. The approximate versions of MMS and EPMMS are defined analogously.

Whether a bundle is acceptable does not only depend on its utility, as the following example shows.

\begin{example}\label{ex:value}
Consider again the goods in \cref{fig:group-example}, and suppose that all three agents have the same utility function. There are three large goods of utility~$4$ and six small goods of utility~$1$. The MMS of each agent is $6$, since the goods can be divided into three bundles with one large and two small goods each. The bundle consisting of all small goods has utility exactly $6$. However, if the large goods are redistributed among the other two agents, then one of them receives at least two large goods. Together with the six small goods, two large goods can be divided into two parts of utility~$7$. Hence, the bundle of small goods is not acceptable, not even with respect to pairs of agents.
\end{example}

We will often work with an additive version of acceptability. For $\delta>0$, a bundle $A$ is \emph{$\delta$-acceptable} for agent~$i$ if there is a redistribution $(C_j)_{j\in N\setminus\{i\}}$ such that $\MMS_i^{|G|+1}(A\cup\bigcup_{j\in G}C_j)<u_i(A)+\delta$ for every $G\subseteq N\setminus\{i\}$. In other words, no group containing agent $i$ can divide its items in such a way that every part is better for her than $A$ by at least~$\delta$. If the utilities of agent $i$ are integers, then $1$-acceptability is equivalent to acceptability. Moreover, since there are finitely many redistributions, a bundle is acceptable if and only if it is $\delta$-acceptable for every $\delta>0$.

The next lemma describes what happens to an acceptable bundle if some of its items are exchanged.

\begin{lemma}\label{lem:exchange-items}
Let $A$ be a $\delta$-acceptable bundle for agent $i$, let $\varphi$ be a bijection from $A$ to a bundle $A'$, and let $x=\sum_{g\in A}\max\{u_i(g)-u_i(\varphi(g)),0\}$. Then $A'$ is $(\delta+x)$-acceptable for agent~$i$. In the case of goods, every bundle containing $A'$ is $(\delta+x)$-acceptable as well, and $A\setminus L$ is $(\delta+u_i(L))$-acceptable for every $L\subseteq A$.
\end{lemma}

\begin{proof}
Starting from an item in $A\setminus A'$, we apply $\varphi$ repeatedly until we leave~$A$. This pairs the items in $A\setminus A'$ with those in $A'\setminus A$, and the loss of utility in a pair is at most the sum of the losses along the way. Hence, we may assume that $A'$ arises from $A$ by exchanging some items for items outside~$A$, and that $x$ is the sum of the losses in these exchanges. For goods, we additionally allow that some goods are added to $A$ or removed from $A$, where the utility of the removed goods is included in~$x$.

Let $(C_j)_{j\in N\setminus\{i\}}$ be a redistribution for $A$. In every exchange, the old item takes the place of the new item in the redistribution. Added goods are taken from the sets that contain them, and removed goods are added to an arbitrary set. For a group $G$, let $S$ and $S'$ be the unions of the items of agent $i$ and the group before and after these changes. If an exchange, an addition, or a removal involves a set $C_j$ with $j\in G$, then it does not affect the union. Therefore, $S'$ is obtained from $S$ by some of the exchanges, additions, and removals. Let $y$ be the total gain of agent $i$ in all exchanges with a better item and in all additions. Given any partition of $S'$ into $|G|+1$ parts, we can undo the changes, and every part loses at most $y$. It follows that $\MMS_i^{|G|+1}(S')\le\MMS_i^{|G|+1}(S)+y<u_i(A)+\delta+y=u_i(A')+\delta+x$.
\end{proof}

In particular, an acceptable bundle remains acceptable if items are exchanged for items that are at least as good, and, in the case of goods, if goods are added. A natural source of acceptable bundles are \emph{leximin} partitions, i.e., partitions of $M$ into $n$ parts that maximize the smallest utility of a part and, subject to that, the second smallest utility, and so on. The following lemma is the reason why all groupwise comparisons can be satisfied if the agents have the same utility function \citep[cf.][]{BarmanEtAl2018}.

\begin{lemma}\label{lem:leximin}
Let $(P_1,\dots,P_n)$ be a leximin partition with respect to $u_i$. Then every part $P_j$ is acceptable for agent $i$, with the other parts as a redistribution.
\end{lemma}

\begin{proof}
Suppose for contradiction that the items of a group of parts containing $P_j$ can be divided into equally many new parts with utility greater than $u_i(P_j)$ each. If we replace the old parts by the new ones, then the number of parts with utility at most $t$ does not increase for any $t\le u_i(P_j)$, and it decreases for $t=u_i(P_j)$. This contradicts the choice of the partition.
\end{proof}

There are two further situations in which it is easy to see that a bundle is acceptable. First, consider an instance with goods and an agent $i$ for whom fewer than $n$ goods have positive utility, i.e., $\MMS_i=0$. This agent accepts every bundle~$A$. Indeed, in the redistribution, the goods with positive utility outside $A$ can be placed in different sets. If the goods in $A$ and in $k-1$ of these sets are divided into $k$ parts, then some part contains no good with positive utility from outside $A$, and is therefore worth at most $u_i(A)$.

Second, in \cref{ex:value}, a bundle whose utility is exactly the MMS was not acceptable, but for goods, this cannot happen if the utility is at least twice the MMS. More generally, the following lemma applies to any partition in which no part becomes too valuable when we ignore one of its goods. It also shows that we need not distinguish between very valuable goods.

\begin{lemma}\label{lem:valuable}
Consider goods, let $i\in N$ and $t>0$, and let $(P_1,\dots,P_n)$ be a partition of $M$ such that $u_i(P_j\setminus\{g\})\le t$ for every part $P_j$ with at least two goods of positive utility and every $g\in P_j$ with $u_i(g)>0$.
\begin{enumerate}[(i)]
\item Every bundle $A$ with $u_i(A)\ge2t$ is acceptable for agent $i$.
\item Let $\kappa\ge2t$, and let $\hat u_i$ be the additive utility function with $\hat u_i(g)=\min\{u_i(g),\kappa\}$ for all $g\in M$. If $A$ is $\delta$-acceptable with respect to $\hat u_i$, where $\hat u_i(A)\ge 2t$ or $\hat u_i(A)+\delta\le\kappa$, then $A$ is $\delta$-acceptable with respect to $u_i$.
\end{enumerate}
\end{lemma}

\begin{proof}
For (i), we may ignore goods of utility $0$, since it does not matter which set of the redistribution contains them. By assumption, every part with at least two goods has utility at most $2t$. We remove the goods in $A$ from the parts $P_1,\dots,P_n$. If $A$ contains an entire part, then we discard the resulting empty set. Otherwise, $A$ only intersects parts with at least two goods, and it leaves at least one good in each of them. Hence, $A$ contains goods of utility at most $t$ from each part, and intersects at least two parts. The remaining goods of two such parts have utility at most $t$ each, and we merge them. In both cases, we obtain a redistribution into $n-1$ sets such that each set consists of a single good or has utility at most $2t\le u_i(A)$. Consider a group of $k-1$ of these sets, and suppose that $r$ of them consist of a single good with utility greater than $u_i(A)$. If the goods in $A$ and these $k-1$ sets are divided into $k$ parts, then at least $k-r$ parts contain none of the $r$ goods. The total utility of these parts is at most $(k-r)u_i(A)$, so one of them has utility at most $u_i(A)$.

For (ii), if $\hat u_i(A)\ge2t$, then $u_i(A)\ge2t$, and we apply (i). Otherwise, $\hat u_i(A)<2t\le\kappa$, so $A$ contains no good with $u_i(g)>\kappa$, and $u_i(A)=\hat u_i(A)$. If the goods of a group can be divided into parts with $u_i(P)\ge u_i(A)+\delta$ each, then these parts also satisfy $\hat u_i(P)\ge\hat u_i(A)+\delta$, since a part containing a good with $u_i(g)>\kappa$ has $\hat u_i(P)\ge\kappa\ge\hat u_i(A)+\delta$. Hence, every redistribution that is suitable for $\hat u_i$ is also suitable for $u_i$.
\end{proof}

\subsection{Common Ranking and Requests}\label{sec:ranking}

As usual in this area, we may assume that all agents rank the items in the same order \citep{BouveretLemaitre2016,FeldmanEtAl2026}. Let $g_1,\dots,g_m$ be the items in $M$. In the \emph{sorted instance}, each agent $i$ has utility for $g_p$ equal to the $p$th largest of the $m$ numbers $u_i(g)$ with $g\in M$.

\begin{lemma}\label{lem:ranking}
For every allocation $(A_1,\dots,A_n)$ in the sorted instance, there is an allocation $(A'_1,\dots,A'_n)$ in the original instance such that for each agent $i$ and each $\delta>0$, if $A_i$ is $\delta$-acceptable for agent $i$ in the sorted instance, then $A'_i$ is $\delta$-acceptable for her in the original instance.
\end{lemma}

\begin{proof}
For $p=1,\dots,m$, let the owner of $g_p$ in the sorted instance choose her most preferred remaining item in the original instance. For each agent $i$, let $\pi_i$ map $g_p$ to her $p$th most preferred item in the original instance. If agent $i$ owns $g_p$, then at most $p-1$ items have been chosen before, so she receives an item that is at least as good for her as $\pi_i(g_p)$. The bundle $\pi_i(A_i)$ is $\delta$-acceptable for agent $i$ in the original instance, since $\pi_i$ preserves her utilities. Hence, the claim follows from \cref{lem:exchange-items} with $x=0$.
\end{proof}

From now on, we assume that $u_i(g_1)\ge\dots\ge u_i(g_m)$ for every agent $i$, and call $p$ the \emph{position} of $g_p$. We often identify the items with their positions, so that bundles are subsets of $[m]$, where $[b]=\{1,\dots,b\}$ for every positive integer~$b$. A \emph{request} with \emph{deadline} $b$ asks for one of the items $g_1,\dots,g_b$, i.e., for an item that is at least as good as $g_b$ for everyone. We say that requests are \emph{served} if they are assigned different items by their deadlines. The following observation is a special case of Hall's theorem; it suffices to assign the items to the requests in the order of the deadlines.

\begin{lemma}\label{lem:hall}
A collection of requests can be served if and only if for every $b\in\{1,\dots,m\}$, at most $b$ of the requests have deadline at most $b$.
\end{lemma}

%% file: sections/many_agents.tex
\section{Why Many Agents Help}\label{sec:many}

We begin with two simple observations on large populations, which hold for both goods and chores. First, for \emph{any} partition of the items into $n$ parts whose values do not differ too much, each agent accepts a significant number of these parts. Second, almost all agents can be satisfied simultaneously without any loss. The main difficulty therefore lies in a small number of agents who have to be satisfied at the end, and the first observation will help us to find bundles for them.

\subsection{Every Agent Accepts Many Parts}\label{sec:many-parts}

Suppose that the items have been divided into $n$ parts that do not differ too much in value, without any regard for a given agent~$i$. We show that many of these parts are nevertheless acceptable for her, so that a few agents who have not received a bundle can be served from a pool of bundles that were originally designed for other agents. For MMS, a statement of this kind follows by averaging and has been used by \citet{FeigeGrinberg2026}, but as we have seen in \cref{ex:value}, averaging does not suffice for EGMMS.

If an agent rejects a part $A$ of a partition, then the items of some group of parts containing $A$ can be divided more evenly, so that every new part is better than~$A$. This is only possible if some other parts of the group are considerably better than $A$, and since each such improvement uses up some of this advantage, a single good part cannot be responsible for the rejection of many others. The following lemma makes this precise.

\begin{lemma}\label{lem:count}
Let $(W_1,\dots,W_n)$ be a partition of $M$, let $i\in N$, $t\in\R$, and $\delta>0$. Among the parts $W_j$ with $t\le u_i(W_j)<t+\frac\delta2$, all but at most $\frac2\delta\sum_{j=1}^n\max\{u_i(W_j)-(t+\delta),0\}$ are $\delta$-acceptable for agent~$i$.
\end{lemma}

\begin{proof}
Let $\mathcal A$ be the set of all parts $W_j$ with $t\le u_i(W_j)<t+\frac\delta2$ that are not $\delta$-acceptable. For every bundle $P$, define the reward as $\min\{u_i(P),t+\delta\}$, plus $\frac\delta2$ if $P\in\mathcal A$, and consider a partition $\cP$ of $M$ into $n$ parts that maximizes the total reward. We claim that $\cP$ contains no part in $\mathcal A$. Suppose for contradiction that $A\in\cP$ belongs to $\mathcal A$. As $A$ is not $\delta$-acceptable, the other parts of $\cP$ do not form a suitable redistribution. Hence, there is a group of parts of $\cP$ including $A$ whose items can be divided into equally many new parts that have utility at least $u_i(A)+\delta\ge t+\delta$ each. The reward of each new part is at least $t+\delta$. On the other hand, the reward of each old part is at most $t+\delta$, and the reward of $A$ is $u_i(A)+\frac\delta2<t+\delta$. Replacing the old parts by the new ones thus increases the total reward, a contradiction.

It follows that the total reward of $\cP$ is at most $\sum_{P\in\cP}u_i(P)=u_i(M)$. The total reward of $(W_1,\dots,W_n)$ is equal to $u_i(M)-\sum_{j=1}^n\max\{u_i(W_j)-(t+\delta),0\}+\frac\delta2|\mathcal A|$, and cannot be larger. This yields the desired bound on $|\mathcal A|$.
\end{proof}

\Cref{lem:count} does not require any assumption on the partition or on the agent. It is most useful if there are many parts with utility around $t$, but only a few parts that are much better. If the utilities of the parts are bounded, then we can always find a suitable value of~$t$.

\begin{lemma}\label{lem:many}
Let $(W_1,\dots,W_n)$ be a partition of $M$, let $i\in N$ and $\delta>0$, and let $a<b\le c$ be real numbers such that at least $n/\rho$ parts have utility at least $a$ for agent $i$, where $\rho\ge1$, and no part has utility greater than~$c$. Then the number of parts that are $\delta$-acceptable or have utility at least $b$ for agent $i$ is at least
\[
\frac{n}{\rho\,2^{\ell+1}}\left(1+\frac{c-b}\delta\right)^{-1},\quad\text{where }\ell=\left\lceil\frac{2(b-a)}\delta\right\rceil.
\]
\end{lemma}

\begin{proof}
Let $n_0$ be the number of parts that are $\delta$-acceptable or have utility at least $b$. For $j\ge0$, let $t_j=a+j\frac\delta2$, and let $T_j$ be the number of parts with utility at least $t_j$. Then $T_j-T_{j+1}$ parts have utility in $[t_j,t_{j+1})$. Moreover, for each part with utility $u>t_{j+2}=t_j+\delta$, the number of indices $k\ge j+2$ with $u\ge t_k$ is at least $\frac2\delta(u-t_{j+2})$. Hence, \cref{lem:count} implies that $T_j-T_{j+1}\le n_0+\sum_{k\ge j+2}T_k$. For $U_j=\sum_{k\ge j}T_k$, it follows that $U_j=T_j+U_{j+1}\le n_0+2U_{j+1}$, and therefore $U_0\le2^\ell(n_0+U_\ell)$. For every $k\ge\ell$, we have $t_k\ge b$ and thus $T_k\le n_0$. As no part has utility greater than~$c$, at most $1+\frac2\delta(c-b)$ of these numbers are positive. Thus, $U_\ell\le n_0(1+\frac2\delta(c-b))$, and we obtain $\frac n\rho\le T_0\le U_0\le2^{\ell+1}n_0(1+\frac{c-b}\delta)$, as desired.
\end{proof}

For example, suppose that the utilities of agent $i$ for the goods are integers, that no good is worth more than $2\MMS_i$ to her, and that each part of the partition contains a bounded number of goods. By \cref{lem:valuable}, applied to a leximin partition with $t=\MMS_i$, every bundle with utility at least $2\MMS_i$ is acceptable. Setting $\delta=1$, $a=0$, and $b=2\MMS_i$ in \cref{lem:many}, we find that a fraction of at least $2^{-O(\MMS_i)}$ of all parts is acceptable for agent~$i$. This explains why a population that is exponentially large in the maximin shares plays a special role in our results.

\subsection{Almost All Agents Can Be Satisfied Exactly}\label{sec:almost-all}

Suppose that there is a common ranking, and that every agent has a partition of the items into $n$ acceptable parts, e.g., a leximin partition. If each agent selects one of her parts uniformly at random, then for each $b$, the expected number of selected items among the $b$ best items is exactly~$b$, where an item is counted once for each agent who selects it. If we were able to select the parts in such a way that these numbers never exceed their expectation, then all requests could be served, and we would be done. Building on work of \citet{FeigeGrinberg2026redundancy}, \citet{LinEtAl2026} presented an elegant procedure that achieves this for almost all agents. We state it in the following form.

\begin{lemma}\label{lem:rounding}
For each agent $i\in N$, let $\mathcal S_i$ be a finite set of bundles, and let $x_i(S)\ge0$ for $S\in\mathcal S_i$ be numbers with $\sum_{S\in\mathcal S_i}x_i(S)=1$. If at most $f_0$ of these numbers are positive in total, then all but at most $O(\log^2(mf_0))$ agents can select a bundle $S_i\in\mathcal S_i$ such that for every $b\in\{1,\dots,m\}$, the sum of the numbers $|S_i\cap[b]|$ over all of these agents is at most $\sum_{i\in N}\sum_{S\in\mathcal S_i}x_i(S)\,|S\cap[b]|$.
\end{lemma}

\begin{proof}
We change the numbers $x_i(S)$ in several rounds until each of them is $0$ or $1$. We always maintain that $\sum_Sx_i(S)\le1$ for each agent $i$, and that no \emph{load} $\sum_{i,S}x_i(S)\,|S\cap[b]|$ with $b\in\{1,\dots,m\}$ increases.

In each round, we keep all numbers that are equal to $0$ or $1$. Suppose that there are $f>0$ other numbers, and let $\beta=\frac8f(1+\lceil\log_2(mf)\rceil)$. If $\beta\ge\frac12$, then we replace all of them by $0$ and stop. Otherwise, we subtract $\beta$ from each of them, where negative numbers are replaced by~$0$. For each $b$, let $a_b$ be the sum of $|S\cap[b]|$ over the pairs $(i,S)$ for which the result is still positive. Due to the subtraction, the load for $b$ has decreased by at least $\beta a_b$. We use this slack to ignore most of the constraints. Let the first \emph{marked} index be the smallest $b$ with $a_b>0$, and for each marked index $b'$, let the next one be the smallest $b$ with $(1-\beta)a_b>a_{b'}$. As $1\le a_b\le mf$ for all marked indices, there are at most $1+\frac1\beta\log(mf)\le1+\frac f8$ of them. We now replace the numbers that are still positive by a vertex of the set of all nonnegative vectors for which the sum for each agent is at most~$1$, the load for each marked index is at most as large as directly after the subtraction, and the sum of all entries is the same as directly after the subtraction.

No load has increased in this round. This is clear for all $b$ that are marked or smaller than the first marked index. For every other $b$, let $b'$ be the last marked index before~$b$. Compared to the situation after the subtraction, the items up to $b'$ do not contribute more than before, and the items in $\{b'+1,\dots,b\}$ contribute at most $a_b-a_{b'}\le\beta a_b$ more, which is at most the amount by which the load has decreased due to the subtraction.

Moreover, the number of entries strictly between $0$ and $1$ decreases by a factor of at least~$2$. Let $f'$ be the new number. By the choice of a vertex, $f'$ is at most the number of tight constraints that involve such entries. If the constraint of an agent is tight and involves such an entry, then it involves at least two of them. Hence, $f'\le\frac{f'}2+1+\frac f8+1$. Since $\beta<\frac12$ implies $f\ge32$, it follows that $f'\le\frac f2$.

Therefore, the procedure stops after $O(\log f_0)$ rounds. In each round, the sum of all entries decreases by at most $16(1+\lceil\log_2(mf)\rceil)$. At the end, all entries are $0$ or $1$ and their sum is $n-O(\log^2(mf_0))$, so all but $O(\log^2(mf_0))$ agents have selected a bundle.
\end{proof}

\citet{FeigeGrinberg2026redundancy} used a procedure of this kind to show that if we are willing to ignore a small number of agents, then all other agents can receive their maximin share of the goods. The following proposition extends this observation to EGMMS and to chores.

\begin{proposition}\label{prop:behind}
For every instance with $n\ge2$ agents and $m\ge2$ goods or chores, there is an allocation in which all but at most $O(\log^2(mn))$ agents receive a bundle that is acceptable for them.
\end{proposition}

\begin{proof}
By \cref{lem:ranking}, we may assume that there is a common ranking. Let $\mathcal S_i$ be the set of all parts of a leximin partition of agent~$i$, which are acceptable for her by \cref{lem:leximin}, and let $x_i(S)=\frac1n$ for each $S\in\mathcal S_i$. Then $\sum_{i,S}x_i(S)\,|S\cap[b]|=b$ for every $b\in\{1,\dots,m\}$. We apply \cref{lem:rounding} with $f_0=n^2$. If each agent who has selected a bundle requests its items by their positions, then all requests can be served by \cref{lem:hall}, and by \cref{lem:exchange-items}, the resulting bundles are acceptable. We allocate the remaining items to an agent who has not selected a bundle, where we may assume that there is at least one such agent.
\end{proof}

In this allocation, the remaining agents may not receive any goods at all, or they may receive a large number of chores. By \cref{lem:many}, each of them would accept many of the bundles that have been designed for the other agents, but these bundles are taken. We therefore have to free some bundles for the remaining agents while serving the others at least as well as before. The next section describes how this can be done.

%% file: sections/main_ideas.tex
\section{Main Ideas}\label{sec:ideas}

We now explain the main ideas of the proofs of \cref{thm:arbitrary,thm:integers,thm:scale} informally, starting with a simple special case and adding one difficulty after another. The approach in the first four paragraphs is carried out in detail in \cref{sec:scale}, and the last paragraph describes the additional ideas that are needed for the optimal loss in \cref{sec:goods,sec:chores}.

\paragraph{Two utility functions.}
Suppose first that there are only two different utility functions, each of which is shared by half of the agents. Let $\cP$ and $\cP'$ be leximin partitions with respect to the first and the second function, respectively. By \cref{lem:leximin}, the agents of the first type accept every part in $\cP$, but there are only $n/2$ of them. We would therefore like to exchange half of the parts in $\cP$ for parts in $\cP'$, which we give to the agents of the second type. To this end, we look for small collections of parts in $\cP$ and $\cP'$ that consist of the same number of parts and contain equally many items of each kind. If $n$ is large, then a classical lemma of Steinitz \citep[see][]{GrinbergSevastyanov1980} allows us to divide almost all parts into such collections. We exchange one collection after another, until only a few agents of the second type are left without a bundle. By \cref{lem:many}, each of these agents accepts many parts in $\cP$, so they can choose among the parts of $\cP$ that have not been exchanged. The agents of the first type are satisfied with the rest. This is also the general plan of \citet{FeigeGrinberg2026} and \citet{LinEtAl2026} for MMS, where the last agents find suitable parts by averaging.

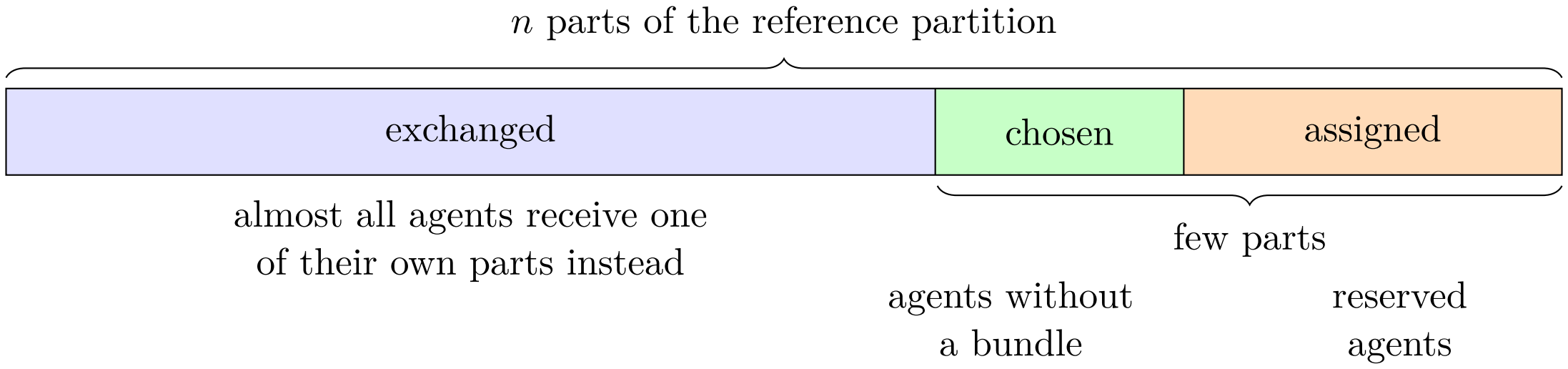
\begin{figure}[t]
\centering
\begin{tikzpicture}[x=1cm,y=1cm]
\fill[blue!12] (0,0) rectangle (8.6,0.8);
\fill[green!22] (8.6,0) rectangle (10.9,0.8);
\fill[orange!28] (10.9,0) rectangle (14.4,0.8);
\draw (0,0) rectangle (14.4,0.8);
\draw (8.6,0)--(8.6,0.8);
\draw (10.9,0)--(10.9,0.8);
\node at (4.3,0.4) {\small exchanged};
\node at (9.75,0.4) {\small chosen};
\node at (12.65,0.4) {\small assigned};
\draw[decorate,decoration={brace,amplitude=5pt}] (0,0.9)--(14.4,0.9) node[midway,above=6pt] {\small $n$ parts of the reference partition};
\draw[decorate,decoration={brace,amplitude=5pt,mirror}] (8.62,-0.1)--(14.4,-0.1) node[midway,below=6pt] {\small few parts};
\node[anchor=north,align=center] at (4.3,-0.1) {\small almost all agents receive one\\[-1pt]\small of their own parts instead};
\node[anchor=north,align=center] at (9.3,-0.85) {\small agents without\\[-1pt]\small a bundle};
\node[anchor=north,align=center] at (12.9,-0.85) {\small reserved\\[-1pt]\small agents};
\end{tikzpicture}
\caption{The three kinds of agents. Almost all parts of the reference partition are exchanged. The remaining parts are given to agents who are left without a bundle and to agents who have been reserved for this purpose.}
\label{fig:three-kinds}
\end{figure}

\paragraph{Many utility functions.}
If all agents have different utility functions, then we still take a \emph{reference partition}, exchange most of its parts for parts that are acceptable for the recipients, let the few agents without a bundle choose among the remaining parts, and distribute the rest among agents whom we have reserved in advance; see \cref{fig:three-kinds}. The difficulty is to find agents who accept the rest. If the reference partition is the leximin partition of some agent, then it may contain parts that no other agent accepts. In the two papers mentioned above, the utilities are rounded, and the rest is given to a large set of agents who agree with this agent after rounding. However, if we only round the utilities as much as the optimal loss permits, then it may happen that no two agents agree.

We do not need agents who accept \emph{all} parts, however. It is enough that each individual part is accepted by many agents, who may be different for different parts. Moreover, an agent accepts a bundle if its items are at least as good as those in one of the parts of her own leximin partition. More precisely, she divides the common ranking into \emph{levels} of items with the same utility. For each item in this part, she requests an item that is not ranked behind the last position of the same level, and she accepts every bundle that serves all of these requests. If she has only a few levels, and if we round the last position of each level to one of a moderate number of values, then the number of different rounded parts is small. By the pigeonhole principle, almost every agent has a leximin partition in which each part, after rounding, is shared by many other agents.

\begin{figure}[t]
\centering
\begin{tikzpicture}[x=0.62cm,y=0.40cm,>=Stealth]
\begin{scope}
\draw[->] (0,0)--(11.2,0) node[anchor=north east,inner xsep=0pt,yshift=-4pt] {\small position $b$};
\draw[->] (0,0)--(0,11.2) node[anchor=south west,inner xsep=0pt] {\small requests with deadline at most $b$};
\draw[black!45,dashed] (0,0)--(10.7,10.7);
\draw[blue!70!black,thick] (0,0)--(2,0)--(2,2)--(5,2)--(5,5)--(9,5)--(9,9)--(10.6,9);
\foreach \x in {2,5,9} \fill[blue!70!black] (\x,\x) circle (2pt);
\node[blue!70!black] at (7.3,3.9) {\small one agent};
\end{scope}
\begin{scope}[xshift=8.6cm]
\draw[->] (0,0)--(11.2,0) node[anchor=north east,inner xsep=0pt,yshift=-4pt] {\small position $b$};
\draw[->] (0,0)--(0,11.2) node[anchor=south west,inner xsep=0pt] {\small requests with deadline at most $b$};
\draw[black!45,dashed] (0,0)--(10.7,10.7);
\draw[red!75!black,very thick] (0,0)--(2,0)--(2,1)--(3.4,1)--(3.4,2.7)--(5,2.7)--(5,4.2)--(6.8,4.2)--(6.8,5.9)--(9,5.9)--(9,9)--(10.6,9);
\fill[red!75!black] (9,9) circle (2.4pt);
\foreach \x in {2,5} \draw[blue!70!black] (\x,-0.25)--(\x,0.25);
\foreach \x in {3.4,6.8} \draw[green!45!black] (\x,-0.25)--(\x,0.25);
\draw[black] (9,-0.25)--(9,0.25);
\node[red!75!black] at (8.0,3.6) {\small half of each};
\end{scope}
\end{tikzpicture}
\caption{All requests can be served if the solid line never exceeds the dashed line. On the left, the requests come from the leximin partition of one agent, and the lines meet at the last position of every level. On the right, half of the parts come from a second agent, and the ends of the levels of both agents are marked on the horizontal axis. The lines only meet at the position where levels of both agents end, so that all other requests can also be served slightly earlier.}
\label{fig:two-agents}
\end{figure}
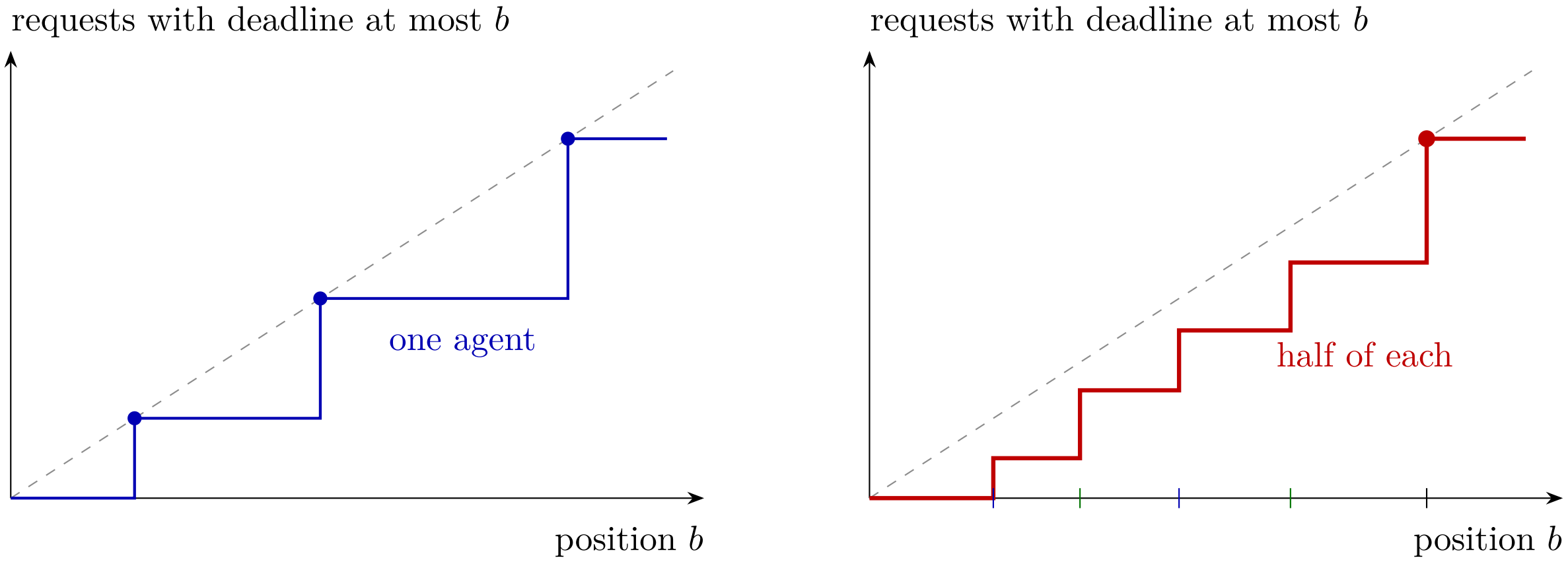

\paragraph{Creating slack.}
The rounding must be favorable for the recipients, i.e., requests have to be served \emph{earlier} than before. A leximin partition leaves no room for this: at the last position of each level, all items up to this position have already been requested. The key idea is to combine the partitions of \emph{two} agents, by taking some of the parts from each of them. For example, suppose that we take half of the parts from each agent. At a position where a level of only one of these agents ends, only half of the previous items have to be requested urgently, and the other requests can wait. Hence, there is slack everywhere, except where a level of the first agent and a level of the second agent end at (almost) the same position; see \cref{fig:two-agents}. Since the number of agents is exponentially large in the number of levels, there are two agents for which this exception causes no problem.

\paragraph{Giving priority.}
Only a few parts of the reference partition are left at the end, and we give priority to them. If the utilities are chosen from a fixed scale, then we can divide the common ranking into a small number of blocks such that in each block, most agents are indifferent between all items. The requests of the few remaining parts can then be served at the beginning of each block, because most of the other agents do not mind waiting. Hence, we only have to be careful about levels that end at the beginning of a block, which makes the number of items in a part irrelevant. This is why \cref{thm:scale} holds for any number of items.

\paragraph{Arbitrary utilities.}
If the utilities are arbitrary, then an agent may distinguish between all items, and exchanging similar items may cause a loss. We scale the utilities of each agent such that her maximin share is about $\log n$. In order to prove \cref{thm:arbitrary}, we have to make sure that the total loss of each agent is bounded by a constant. At the same time, all quantities that we have to keep track of may only have $n^{O(1)}$ possibilities. This requires several additional ideas.

First, we account for the precision that is necessary for different items. Instead of levels, we use \emph{grades}, each of which consists of items with similar utility. If the items of a grade are worth about $\frac1k\log n$, then a part contains at most about $k$ of them. For such an item, we can only afford a loss of $O(\frac1k)$. In return, there are fewer grades of this kind if $k$ is large. We therefore give each item a weight of $\frac1k$, and use a description of the parts whose length depends on these weights.

Second, the slack in \cref{fig:two-agents} is not sufficient anymore, since requests now have to be served in time everywhere and not only at the ends of the levels. We let the second agent contribute only a small fraction of the parts of the reference partition, so that we can avoid all of her parts that contain items close to the end of a grade. We create additional slack by deferring some requests to slightly later positions, in such a way that each part is affected only by a constant amount. In order to find two agents whose grades fit together, we prove that among sufficiently many increasing sequences of integers, there are always two such that every common element has the same index in both sequences (\cref{lem:aligned}).

Third, the other agents are not willing to wait anymore. When we exchange a part of the reference partition for a part of another agent, we have to make sure that the requests of everyone can still be served. We view this as a linear program, in which the reference parts are exchanged in small pieces that we call \emph{packets}. If the exchange got stuck at some point, then linear programming duality would yield prices for all items that make every further exchange unprofitable. We show that these prices can be rounded such that they only have a few different orders of magnitude. This implies that they are bounded, so the few parts that cannot be exchanged have only little influence.

Finally, chores require a different treatment in the last step, because a chore that is expensive for one agent may be cheap for another one, who may then receive a large number of such chores. In this case, we allow each agent to postpone one request, and show that this is sufficient to balance all errors.

%% file: sections/fixed_scale.tex
\section{Utilities on a Fixed Scale}\label{sec:scale}

We now prove \cref{thm:scale}, i.e., we show that a large population admits an EGMMS allocation if all utilities are integers between $-B$ and~$B$. The proof is self-contained, and every step of our approach already occurs in it in a simple form. It is therefore also a good preparation for the proof of \cref{thm:arbitrary}, where agents may distinguish between arbitrarily many items.

As in \cref{sec:ranking}, we assume that there is a common ranking, and identify the items with their positions. Suppose that each agent $i\in N$ divides $[m]$ into consecutive nonempty intervals, which we call her \emph{levels}. In our application, a level consists of all items with the same utility. For $p\in[m]$, let $e_i(p)$ be the last position on the same level as~$p$. For $P,A\subseteq[m]$, we say that $A$ \emph{substitutes} $P$ \emph{for agent $i$} if there is a bijection $\varphi\colon P\to A$ such that $\varphi(p)\le e_i(p)$ for all $p\in P$, i.e., each item in $P$ is exchanged for an item on the same or a better level. We say that $A$ \emph{dominates} $P$ if there is a bijection $\varphi\colon P\to A$ such that $\varphi(p)\le p$ for all $p\in P$. Unlike substitution, dominance does not depend on the agent.

We consider partitions of $[m]$ into $n$ parts such that the items are evenly distributed. For $H\ge1$, a partition is \emph{$H$-regular} if the numbers $|P\cap I|$ and $\frac{|I|}n$ differ by at most $H$ for every part $P$ and every set $I$ of consecutive positions.

\begin{theorem}[Exchange theorem]\label{thm:exchange}
There is a constant $C_0$ such that the following holds for all positive integers $s\ge2$ and $L,H\le s$ with $s\log s\le\frac1{C_0}\log n$. Suppose that each agent $i\in N$ has at most $L$ levels, and an $H$-regular partition $\cP^i$ of $[m]$ into $n$ parts. Then there is a $20LH$-regular partition $(W_1,\dots,W_n)$ of $[m]$ such that for all sets $J_1,\dots,J_n\subseteq\{1,\dots,n\}$ with $|J_i|\ge2^{-s}n$ for each $i\in N$, there is an allocation $(A_1,\dots,A_n)$ with the following property: for each agent $i\in N$, the bundle $A_i$ substitutes a part in $\cP^i$ for agent $i$, or it dominates a set $W_j$ with $j\in J_i$.
\end{theorem}

Here, $(W_1,\dots,W_n)$ is the reference partition. If each part in $\cP^i$ is acceptable for agent $i$ and $J_i$ is the set of all $j$ such that agent $i$ accepts $W_j$, then \cref{lem:exchange-items} implies that all agents accept their bundles in the resulting allocation. Hence, it suffices that every agent accepts at least a small fraction of the reference parts, which we can deduce from \cref{lem:many}. We carry this out in the next subsection, and prove \cref{thm:exchange} in \cref{sec:exchange-proof}.

\subsection{From the Exchange Theorem to Fixed Scales}\label{sec:scale-proof}

If the utilities are integers between $-B$ and $B$, then each agent has at most $2B+1$ levels, but her levels and her maximin share can be arbitrarily large. In order to apply \cref{thm:exchange}, we need leximin partitions that are regular. The following two lemmas show that such partitions exist.

\begin{lemma}\label{lem:balanced}
Suppose that the utilities of agent $i$ are integers between $-B$ and $B$. For $P\subseteq M$ and $v\in\{-B,\dots,B\}$, let $c_v(P)$ be the number of items in $P$ with utility~$v$. Then agent $i$ has a leximin partition such that $\sum_{v=-B}^B|c_v(P)-c_v(P')|<12B^2$ for any two parts $P$ and $P'$.
\end{lemma}

\begin{proof}
Among all leximin partitions, we choose one that minimizes the sum of the numbers $c_v(P)^2$ over all parts $P$ and all~$v$. Let $P$ and $P'$ be two parts with $u_i(P)\ge u_i(P')$.

We first show that $u_i(P)\le u_i(P')+B$. Suppose that this is not the case. Then $P$ contains an item with positive utility, or $P'$ contains an item with negative utility. If we move this item to the other part, then the utilities of both parts are larger than $u_i(P')$ afterwards, so we have improved the leximin partition, a contradiction.

Consider all items that would have to be moved from $P$ to $P'$ or from $P'$ to $P$ in order to exchange the numbers $c_v(P)$ and $c_v(P')$ for all $v$, i.e., $|c_v(P)-c_v(P')|$ items with utility $v$, which are all moved in the same direction. Each move changes $u_i(P)$ by an integer between $-B$ and $B$, and all moves together change it by $u_i(P')-u_i(P)\in\{-B,\dots,0\}$. We can order the moves in such a way that after each move, the total change is between $-B$ and $B$: if the current change is positive, then the next move is one that does not increase $u_i(P)$, and otherwise, it is one that increases $u_i(P)$, as long as moves of the desired kind are available. Since there are only $2B+1$ possible values for the total change, any $2B+1$ consecutive moves contain a nonempty sequence of consecutive moves whose changes sum up to~$0$.

Suppose for contradiction that there are at least $12B^2\ge(2B+1)(2B+2)$ moves. Then we find $2B+2$ disjoint sequences of this kind, and two of them contain a move of an item with the same utility $v_0$. Suppose that we only perform the moves in the first one of these two sequences. This does not change the utility of $P$ and~$P'$, so the partition is still leximin. For each $v$, the numbers $c_v(P)$ and $c_v(P')$ are replaced by two numbers between them with the same sum, so $c_v(P)^2+c_v(P')^2$ does not increase. For $v=v_0$, it decreases, because at least one but not all of the items with this utility have been moved. This contradicts the choice of the partition.
\end{proof}

\begin{lemma}\label{lem:even}
Let $X$ be a set of consecutive positions, and let $c_1,\dots,c_n$ be nonnegative integers with sum~$|X|$. Then $X$ can be partitioned into sets $X_1,\dots,X_n$ with $|X_j|=c_j$ for all~$j$ such that for every $I\subseteq X$ consisting of consecutive positions, $|X_j\cap I|$ differs from $c_j\frac{|I|}{|X|}$ by less than~$2$.
\end{lemma}

\begin{proof}
Suppose that we assign each position in $X$ to each $j\in\{1,\dots,n\}$ with a fraction of $c_j/|X|$. For each $j$ and each $r\in\{1,\dots,|X|\}$, the total fraction of the first $r$ positions that is assigned to $j$ is then equal to $rc_j/|X|$. We can view this assignment as a flow in a network in which each position sends one unit to the indices $j$, and for each $j$, there is a path along which the units assigned to $j$ are collected from the first to the last position. The amount of flow on the $r$th edge of the path is $rc_j/|X|$. By the integrality theorem for network flows, there is an integral flow such that the amount on each edge is obtained by rounding the original amount up or down. Hence, we obtain sets $X_1,\dots,X_n$ such that the number of the first $r$ positions that belong to $X_j$ differs from $rc_j/|X|$ by less than~$1$, for all $j$ and~$r$. This implies the statement.
\end{proof}

\begin{proof}[Proof of \cref{thm:scale}]
By \cref{lem:ranking}, it suffices to consider instances with a common ranking. Let the levels of each agent be the sets of items with the same utility, so there are at most $L=2B+1$ levels. For each agent $i$, we start with the partition from \cref{lem:balanced} and rearrange the items on each level among the parts according to \cref{lem:even}. Let $\cP^i$ be the resulting leximin partition. Consider a part $P\in\cP^i$. The average number of items on a level in a part is the size of the level divided by~$n$. By \cref{lem:balanced}, if we add up the absolute differences between the number of items in $P$ on a level and this average over all levels, then we obtain at most $12B^2$. Hence, by \cref{lem:even}, $|P\cap I|$ differs from $\frac{|I|}n$ for every set $I$ of consecutive positions by at most $2L+12B^2\le H$, where $H=18B^2$.

We apply \cref{thm:exchange} with $s=10^4B^5$, which is possible if $n\ge n_0(B)$ for a suitable number $n_0(B)\le2^{O(B^6)}$. Let $(W_1,\dots,W_n)$ be the resulting partition of~$[m]$, and let $J_i$ be the set of all $j$ such that $W_j$ is acceptable for agent~$i$. We have to show that $|J_i|\ge2^{-s}n$ for each agent~$i$. The number of items in $W_j$ on a level of agent $i$ differs from the size of the level divided by $n$ by at most $20LH\le1080B^3$. It follows that $u_i(W_j)$ differs from $\frac1nu_i(M)$ by at most $\sum_{v=-B}^B|v|\cdot1080B^3\le2160B^5$. We apply \cref{lem:many} with $\delta=1$ and $\rho=1$. Let $a$ be the smallest utility of a set $W_j$, and let $b=c$ be the largest utility of such a set plus~$1$. Then no part has utility at least $b$, and $b-a\le4321B^5$. We conclude that at least $n/2^{2(b-a)+1}\ge2^{-s}n$ parts are acceptable for agent~$i$, as desired.

Consider the resulting allocation $(A_1,\dots,A_n)$. Each bundle $A_i$ is obtained from a part in $\cP^i$ or from a set $W_j$ with $j\in J_i$ by exchanging items for items with at least the same utility. The original bundle is acceptable for agent $i$, by \cref{lem:leximin} and by the definition of $J_i$, respectively. Hence, the same holds for~$A_i$ by \cref{lem:exchange-items}.
\end{proof}

The proof of \cref{thm:scale} does not distinguish between goods and chores, since it never uses that the utilities of an agent have the same sign. This is why the theorem also covers items that are goods for some agents and chores for others.

\subsection{Proof of the Exchange Theorem}\label{sec:exchange-proof}

We write $F$ for numbers that are at most $s^{Cs}$ for some constant~$C$. Different occurrences of $F$ may refer to different numbers, so that, for instance, a product of two such numbers is again denoted by~$F$. We also use two parameters $\gamma$ and $K$. The number $\gamma=s^{C_2s}$ is chosen large compared with all numbers denoted by~$F$, and $K=\gamma^{10}$. Since $s\log s\le\frac1{C_0}\log n$ and $C_0$ is sufficiently large, $n$ is large compared with any fixed power of~$K$. To avoid circular definitions, we never use $F$ for a number that depends on $\gamma$ or~$K$. The only exception is the number of profiles defined below, which depends on $\log K$. As this number is at most $s^{C(1+\log C_2)s}$ for a constant $C$ that does not depend on~$C_2$, we can still choose $\gamma$ large compared with it.

\paragraph{Blocks.}
We first divide the ranking into blocks such that most agents do not distinguish between the items in a block. We traverse the positions from left to right, and count how often a position is the last position of a level of some agent. We cut after a position as soon as this number, counted since the previous cut, is at least $n/2$. Let $\cZ$ be the set of the resulting \emph{blocks}. As there are at most $Ln$ ends of levels, we have $|\cZ|\le2L+1$. Moreover, for each block $Z\in\cZ$, fewer than $n/2$ levels (summed up over all agents) end at a position in $Z$ that is not the last one. Hence, at least half of the agents are indifferent between all items in~$Z$.

\begin{figure}[t]
\centering
\begin{tikzpicture}[x=1cm,y=1cm,>=Stealth]
\foreach \a/\b in {0/5.2,5.2/9.4,9.4/14.4}{
  \fill[orange!30] (\a,0) rectangle (\a+1.1,0.6);
  \draw (\a,0) rectangle (\b,0.6);
}
\foreach \a in {0,5.2,9.4} \draw[densely dotted] (\a+1.1,0)--(\a+1.1,0.6);
\node at (3.2,0.3) {\small block $Z_1$};
\node at (7.9,0.3) {\small block $Z_2$};
\node at (12.5,0.3) {\small block $Z_3$};
\draw[blue!70!black,thick] (0,-0.55)--(14.4,-0.55);
\foreach \x in {0,3.7,5.75,10.0,14.4} \draw[blue!70!black,thick] (\x,-0.68)--(\x,-0.42);
\node[blue!70!black,anchor=east] at (-0.1,-0.55) {\small levels};
\foreach \x in {5.75,10.0} \fill[blue!70!black] (\x,-0.55) circle (2.2pt);
\draw[->] (5.75,-1.25)--(5.75,-0.75);
\draw[->] (10.0,-1.25)--(10.0,-0.75);
\draw (5.75,-1.25)--(10.0,-1.25);
\node[anchor=north] at (7.9,-1.25) {\small early ends};
\draw[->] (3.7,-1.25)--(3.7,-0.75);
\node[anchor=north] at (3.7,-1.25) {\small no early end};
\end{tikzpicture}
\caption{The common ranking is divided into blocks. The early positions of each block are shaded, and the thick line shows the levels of one agent. The lengths are not to scale: there are at most $K$ early positions in each block, which is much smaller than $n$.}
\label{fig:blocks}
\end{figure}
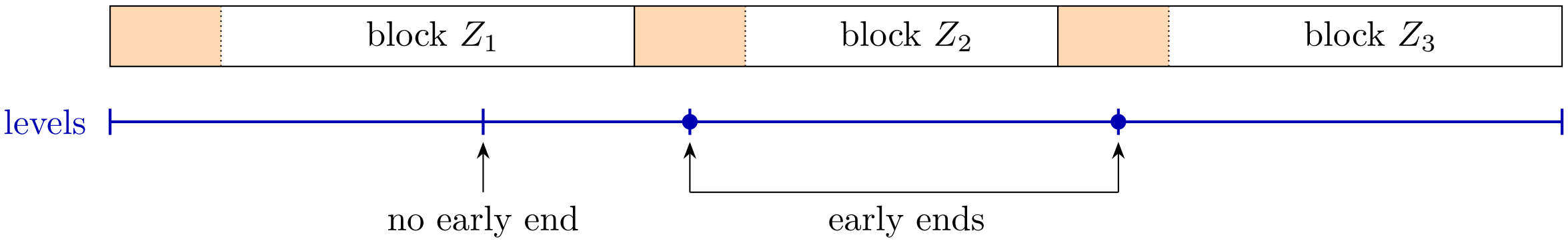

The \emph{local position} of an item in a block $Z$ is the number of positions in $Z$ up to this item. We call a position \emph{early} if its local position is at most~$K$. At the end of the proof, at most $2\gamma$ parts of the reference partition will be left. We will give priority to these parts and serve their requests at early positions, while the other agents have to wait, which most of them do not mind. Therefore, a level of the recipient of such a part causes no problem if it ends after the early positions of a block. We only have to be careful if it ends at an early position. For an agent $i$ and a block $Z$, let the \emph{early ends} of agent $i$ in $Z$ be the local positions $e<\min\{K,|Z|\}$ at which one of her levels ends. In total, each agent has at most $L$ early ends. See \cref{fig:blocks} for an illustration.

\paragraph{Two similar halves.}
We next divide the partition of each agent into two halves that contain similar items. The following lemma is based on an argument of \citet{BeckFiala1981}.

\begin{lemma}\label{lem:subset}
Let $x_1,\dots,x_k$ be real-valued functions on a finite set $\mathcal X$, and let $w_1,\dots,w_k>0$ be numbers such that $\sum_{r=1}^kw_r|x_r(Q)|\le1$ for all $Q\in\mathcal X$. For all numbers $\lambda(Q)\in[0,1]$ with $Q\in\mathcal X$, there is a set $\mathcal X'\subseteq\mathcal X$ such that for every $r\in\{1,\dots,k\}$, the sums $\sum_{Q\in\mathcal X'}x_r(Q)$ and $\sum_{Q\in\mathcal X}\lambda(Q)\,x_r(Q)$ differ by at most~$\frac1{w_r}$.
\end{lemma}

\begin{proof}
We change the numbers $\lambda(Q)$ within $[0,1]$ until each of them is $0$ or~$1$. An element $Q$ is \emph{open} as long as $0<\lambda(Q)<1$, and an index $r$ is \emph{active} as long as the sum of $|x_r(Q)|$ over all open $Q$ is greater than $\frac1{w_r}$. By adding up the numbers $w_r|x_r(Q)|$ over all active $r$ and open $Q$, we see that there are fewer active indices than open elements. We can therefore move the numbers $\lambda(Q)$ of the open elements along a line, without changing $\sum_Q\lambda(Q)x_r(Q)$ for any active index $r$, until another element is no longer open. We repeat this until no element is open, and let $\mathcal X'$ be the set of all $Q$ with $\lambda(Q)=1$. As long as an index $r$ is active, the corresponding sum does not change, and afterwards, it changes by at most $\frac1{w_r}$.
\end{proof}

If the parts of an agent have signs, then by the \emph{signed number} of certain items, we mean the number of these items that belong to parts with sign $+$, minus the number of these items that belong to parts with sign~$-$. We define the signed number of parts in the same way.

For each agent $i$, we apply \cref{lem:subset} with $\lambda(Q)=\frac12$ for all $Q\in\cP^i$ to the following functions: the constant~$1$; for each block $Z$, the number $|Q\cap Z|-\lfloor|Z|/n\rfloor$; and for each early end $e$ in a block $Z$, the number of items in $Q$ among the first $e$ positions of~$Z$. Since $\cP^i$ is $H$-regular and $e<K\le n$, each of these $O(s)$ functions has absolute value at most $H+1$. We give the same weight to all of them, assign the sign $+$ to the parts in the resulting set, and assign the sign $-$ to the other parts. Then all signed sums have absolute value $s^{O(1)}$. It follows that there are at most $F$ possibilities for the following list: the signed number of parts, the signed number of items in each block, and, for each block and each early end in this block, the signed number of items in the block up to the early end. Indeed, the signed number of items in a block $Z$ is equal to one of the signed sums plus $\lfloor|Z|/n\rfloor$ times the signed number of parts, and the blocks are the same for all agents. From now on, we fix these signs for each agent.

The \emph{block vector} of a part $Q\in\cP^i$ consists of the numbers $|Q\cap Z|$ for all $Z\in\cZ$. Since $\cP^i$ is $H$-regular, there are at most $F$ possible block vectors. For each agent~$i$, at most $K|\cZ|$ parts in $\cP^i$ contain an early position. Hence, at least $\frac n3$ parts have sign $+$ and contain no early position, and at least $n/F$ of these parts have the same block vector. We fix such a block vector for each agent, and call it her \emph{standard vector}.

\paragraph{Two compatible agents.}
By the pigeonhole principle, there is a set $\mathcal C$ of at least $n/F$ agents who agree on the standard vector, on the number of early ends in each block, and on the list above. We would like to combine the parts of one agent with sign $+$ and the parts of another agent with sign $-$ into a partition of all items. For this purpose, consider an agent in $\mathcal C$ whose early ends in a block $Z$ are $y_1<\dots<y_d$, and let $y_0=0$. For $l\in\{0,\dots,d\}$, let $S_l$ be the signed number of items among the first $y_l$ positions of~$Z$. By the choice of $\mathcal C$, the integers $d$ and $S_0=0,S_1,\dots,S_d$ are the same for all agents in $\mathcal C$, although they may depend on the block. We call two agents in $\mathcal C$ \emph{compatible} if for each block $Z\in\cZ$, their early ends $y_1<\dots<y_d$ and $y'_1<\dots<y'_d$ in this block satisfy $|S_l-S_{l'}|\le|y_l-y'_{l'}|$ for all $l,l'\in\{0,\dots,d\}$, where $y_0=y'_0=0$. This condition is satisfied if both agents have the same early ends, since $|S_l-S_{l'}|$ is at most the number of positions between $y_l$ and $y_{l'}$. If their early ends are different, then the condition is only restrictive for early ends that are close to each other but have different indices.

\begin{lemma}\label{lem:compatible}
There is a number $F$ such that every set of more than $F$ agents in $\mathcal C$ contains two compatible agents.
\end{lemma}

\begin{proof}
Let $H_0=s^{O(1)}$ be a positive integer such that all numbers $S_l$ above differ by at most $H_0$ from each other. We divide the early positions of each block into \emph{cells} of $H_0$ consecutive positions, where the last cell may be shorter. The \emph{content} of a cell for an agent in $\mathcal C$ is the list of all her early ends $y_l$ in this cell, together with their indices~$l$. We label each cell independently with a random content: we choose the number of early ends in the cell, the index of the first one, and their positions uniformly at random. Then each content with $r$ early ends is chosen with probability at least $s^{-C(r+1)}$ for some constant~$C$.

We say that an agent \emph{matches} the labels if every cell that contains one of her early ends, and every cell next to such a cell in the same block, is labeled with its content for this agent. There are at most $3L$ such cells, and they contain at most $L$ early ends. Hence, each agent matches the labels with probability at least $1/F$. If the given set contains more than $F$ agents, then for some choice of the labels, at least two of them match.

These two agents are compatible. To see this, consider $l,l'\in\{0,\dots,d\}$. If one of these indices is~$0$, or if $|y_l-y'_{l'}|\ge H_0$, then the condition is satisfied. Otherwise, $y'_{l'}$ belongs to the same cell as $y_l$ or to a cell next to it. As both agents match the labels, this cell has the same content for both of them, which implies $y_{l'}=y'_{l'}$. Therefore, $|S_l-S_{l'}|\le|y_l-y_{l'}|=|y_l-y'_{l'}|$.
\end{proof}

\paragraph{Profiles.}
We now describe which other agents can make use of a part that belongs to one of two compatible agents. Consider an agent $i\in\mathcal C$, and let $H_0$ be as in the proof of \cref{lem:compatible}. For each block $Z$, we divide the early positions in $Z$ into sets of consecutive positions as follows. Starting with the set of all early positions in $Z$, we repeatedly divide a set $I$ with $|I|\ge2$ in the middle if its distance from the local position $0$ or from one of the early ends of agent $i$ in $Z$ is less than $10(|I|+H_0)$. The resulting sets for all blocks are called \emph{bins}, and together they form the \emph{grid} of agent~$i$. Thus, every bin $I$ consists of a single position or has distance at least $10(|I|+H_0)$ from the local position $0$ and from every early end of agent $i$ in its block. After each round of divisions, all remaining sets have about the same length, and only $O(LH_0)$ of them are close enough to one of the relevant positions to be divided again. Since there are $O(\log K)$ rounds, the grid has at most $s^{O(1)}\log K$ bins.

Consider a part $Q\in\cP^{i'}$ of an agent $i'\in\mathcal C$. We call an item in $Q$ \emph{urgent} if its level ends at an early end in the block that contains the item. The \emph{profile} of $Q$ in a grid consists of the block vector of $Q$ and, for each bin, the number of urgent items in $Q$ whose level ends in this bin. As there are at most $L$ early ends, and at most $H+1$ urgent items for each of them, there are at most $F$ possible profiles in each grid. We say that agent $i'$ \emph{fits} a profile if one of her parts has this profile.

A profile in a grid is \emph{rare} if fewer than $2\gamma$ agents in $\mathcal C$ fit it. Hence, for each grid, there are at most $2\gamma F$ agents in $\mathcal C$ who fit a rare profile. Consider the graph on $\mathcal C$ in which $i$ and $i'$ are adjacent if $i'$ fits a rare profile in the grid of~$i$, or vice versa. This graph has average degree at most $4\gamma F$, so it contains an independent set of at least $|\mathcal C|/(4\gamma F+1)$ agents. By \cref{lem:compatible}, two of them are compatible, and we assume without loss of generality that these are agents $1$ and~$2$. As they are not adjacent, neither of them fits a rare profile in the grid of the other one.

\paragraph{The reference partition.}
We now combine the partitions of agents $1$ and~$2$. We take all parts in $\cP^1$ with sign $+$ and all parts in $\cP^2$ with sign~$-$, and call them \emph{reference parts}. As both agents agree on the signed numbers, there are exactly $n$ reference parts, and they contain exactly $|Z|$ items from each block $Z$ in total, if we count an item twice when it belongs to parts of both agents. For each item in a reference part of agent $1$, we create a request for an item in the same block. If the item is urgent, then the request has a deadline, namely, the \emph{first} position of the bin that contains the end of its level in the grid of agent~$2$. Similarly, for each item in a reference part of agent $2$, we create a request for an item in the same block, and use the grid of agent $1$ to define the deadline if the item is urgent. By the profile of a reference part, we always mean its profile in the grid of the other one of agents $1$ and~$2$, i.e., the grid that determines its deadlines.

\begin{lemma}\label{lem:reference}
All of these requests can be served.
\end{lemma}

\begin{proof}
Consider a block $Z$. There are $|Z|$ requests for items in $Z$, so by \cref{lem:hall}, we have to show that for each $b<|Z|$, at most $b$ of them have a deadline with local position at most~$b$. As all deadlines have local positions smaller than $K$, we may assume that $b<K$. Let $y_1<\dots<y_d$ and $y'_1<\dots<y'_d$ be the early ends of agents $1$ and $2$ in~$Z$, and let $y_0=y'_0=0$. Let $l$ be the largest index such that $l=0$ or the bin of $y_l$ in the grid of agent $2$ starts at a local position up to $b$, and define $l'$ in the same way for agent $2$ and~$y'_{l'}$. For agent $1$, exactly $\frac12(y_l+S_l)$ of the first $y_l$ items in $Z$ belong to parts with sign~$+$. Similarly, for agent $2$, exactly $\frac12(y'_{l'}-S_{l'})$ of the first $y'_{l'}$ items in $Z$ belong to parts with sign~$-$. Hence, the number of requests with a deadline up to $b$ is equal to $\frac12(y_l+y'_{l'}+S_l-S_{l'})$. If $y_l\le b$ and $y'_{l'}\le b$, then $S_l-S_{l'}\le|y_l-y'_{l'}|\le2b-y_l-y'_{l'}$ because the two agents are compatible, so the number of requests is at most~$b$.

Suppose that $y_l>b$. Then the bin $I$ of $y_l$ also contains $b$, so $|I|\ge2$, and by the construction of the bins, the distance between $I$ and $y'_{l'}$ is at least $10(|I|+H_0)$. If $y'_{l'}>b$ holds as well, then for the same reason, the bin $I'$ of $y'_{l'}$ in the grid of agent~$1$ contains $b$ and has distance at least $10(|I'|+H_0)$ from $y_l$. But both $y_l$ and $y'_{l'}$ are larger than $b$ by less than $\max\{|I|,|I'|\}$, a contradiction. Hence, $y'_{l'}\le b-10(|I|+H_0)$. Since $y_l<b+|I|$ and $S_l-S_{l'}\le H_0$, it follows that the number of requests is less than~$b$. The case $y'_{l'}>b$ is analogous.
\end{proof}

Hence, each position in $[m]$ can be assigned to exactly one request. We assign the positions in each block as follows. First, we serve the requests with a deadline in the order of their deadlines. We then go through the reference parts repeatedly, and in each round, we assign the next position to one request of each reference part that still has an open request in this block. We number the reference parts from $1$ to $n$, and let $W_j$ be the set of positions assigned to the requests of the $j$th reference part.

\begin{lemma}\label{lem:regular}
The partition $(W_1,\dots,W_n)$ is $20LH$-regular.
\end{lemma}

\begin{proof}
Consider a block $Z$. The number of requests of each reference part in $Z$ is between $\frac{|Z|}n-H$ and $\frac{|Z|}n+H$, and at most $\frac Kn+H\le H+1$ of them have a deadline. Hence, at least $r=\lfloor\frac{|Z|}n\rfloor-2H-1$ requests of each part have no deadline. (If this number is negative, then we set $r=0$.) In total, at most $K\le n$ requests in $Z$ have a deadline, and the first $r$ rounds consist of $n$ requests each. It follows that among the first $x$ positions of $Z$, each part receives at least $\min\{\lfloor\frac{x-K}n\rfloor,r\}\ge\frac xn-2H-3$ items and at most $\frac xn+1+(H+1)+(3H+2)$ items, where the last two terms account for the requests with a deadline and for the requests after the first $r$ rounds. Hence, these numbers differ from $\frac xn$ by at most $8H$. Since the difference is at most $H$ for the entire block, it is at most $9H$ for every interval at the end of the block and at most $16H$ for every other interval in the block. If $I$ is not contained in a block, then it consists of at most $|\cZ|\le2L+1$ entire blocks, an interval at the end of a block, and an interval at the beginning of a block. Hence, the total difference is at most $(2L+1)H+9H+8H\le20LH$.
\end{proof}

\paragraph{Priority for a few parts.}
In the end, only a few reference parts will not be exchanged. To explain how their requests are served and who accepts the resulting bundles, let $J$ be a set of at most $2\gamma$ reference parts, which we call the \emph{kept parts}. They will be specified later.

We first divide each block $Z$ into smaller intervals. We choose a number $T_Z$ of the form $16^r\sqrt K$ with $r\in\{0,\dots,2L\}$ such that no request in $Z$ has a deadline whose local position is larger than $T_Z$ but at most $16T_Z$. This is possible because the requests in $Z$ have at most $2L$ different deadlines, one for each early end of agents $1$ and~$2$ in $Z$. As $L\le s$ and $\gamma$ is sufficiently large, we have $16T_Z\le K$. We cut $Z$ after each deadline whose local position is at most~$T_Z$, and call the last one of the resulting intervals the \emph{main interval} of $Z$. Hence, the main interval contains all positions of $Z$ with a local position larger than~$T_Z$. Let $\cI$ be the set of all intervals for all blocks. We have $|\cI|\le|\cZ|+2L=O(s)$.

Each request of a kept part belongs to the interval that contains the position assigned to it in the reference partition. When the kept parts are served, a request may receive any position in its interval, with the following restriction for main intervals. For each kept part and each block $Z$, we order the requests in the main interval of $Z$ in such a way that the requests with a deadline come first. The $t$th of these requests must receive one of the first $\max\{T_Z,4|J|t\}$ positions of the main interval, unless the main interval is shorter than that. The next lemma shows that this is sufficient.

\begin{lemma}\label{lem:kept}
Suppose that the requests of a kept part $j$ are served by a set $A$ of positions, subject to the restrictions above.
\begin{enumerate}[(i)]
\item If $i\in\mathcal C$ fits the profile of the reference part $j$, then $A$ substitutes a part in $\cP^i$ for agent~$i$.
\item If the block vector of $j$ is the standard vector of the agents in $\mathcal C$, then the conclusion of (i) holds for every $i\in\mathcal C$.
\item If $W_{j'}$ contains no early position, but exactly as many positions in each block as $W_j$, then $A$ dominates $W_{j'}$.
\end{enumerate}
\end{lemma}

\begin{proof}
We use the following observation. Let $X$ be a part in $\cP^i$ for some $i\in\mathcal C$ or one of the sets $W_{j'}$, let $x$ be the local position of the $r$th item of $X$ in a block $Z$, and let $t\le r+H+1$. Then $T_Z+\max\{T_Z,4|J|t\}\le\max\{x,2T_Z\}$. This is clear if $4|J|t\le T_Z$. Otherwise, $t$ is larger than $T_Z/(4|J|)\ge\sqrt K/(8\gamma)\ge\gamma^3$. Since $X$ is a part of a $20LH$-regular partition, we have $r\le\frac xn+20LH$, and therefore $\frac xn\ge t-H-1-20LH\ge\frac t2$. Since $n\ge16|J|$, it follows that $x\ge8|J|t\ge T_Z+4|J|t$, as desired.

For (iii), consider a block $Z$. The main interval of $Z$ starts after at most $T_Z$ positions. Hence, the $t$th item of $A$ in $Z$ has a local position of at most $T_Z+\max\{T_Z,4|J|t\}$. By our observation, this is at most $\max\{x,2T_Z\}$, where $x$ is the local position of the $t$th item of $W_{j'}$ in $Z$. As $x>K\ge2T_Z$, we have $\max\{x,2T_Z\}=x$. Since $A$ and $W_{j'}$ contain equally many items in each block, $A$ dominates $W_{j'}$. For (ii), agent $i$ has a part $Q\in\cP^i$ whose block vector is the standard vector and that contains no early position. The same argument shows that $A$ dominates $Q$, and therefore substitutes $Q$ for agent~$i$.

For (i), let $Q\in\cP^i$ be a part with the same profile as~$j$, and consider a block~$Z$. For each bin in $Z$, the urgent items of $Q$ whose level ends in this bin are matched with the requests of $j$ whose deadline is the first position of this bin. Let $p$ be the local position of the deadline. If $p\le T_Z$, then the request receives a position up to the deadline, since we have cut $Z$ after the deadline. Otherwise, $p>16T_Z$. The requests with a deadline come first, and there are at most $H+1\le\gamma$ of them. Since $4|J|\gamma\le8\gamma^2\le T_Z$, the request receives one of the first $T_Z$ positions of the main interval, i.e., a position with local position at most $2T_Z<p$. In both cases, the item in $Q$ is exchanged for an item up to the end of its level.

The other items of $Q$ in $Z$ are matched with the other requests of $j$ in $Z$, in the order of their positions and in the order of the requests, respectively. Let $q$ be such an item, say the $r$th item of $Q$ in $Z$, and let $x$ be its local position. The level of $q$ does not end before the local position $\min\{K,|Z|\}$, as $q$ is not urgent. The corresponding request belongs to an interval other than the main interval, or it is the $t$th request in the main interval for some $t\le r+H+1$. By our observation, it receives a position with local position at most $\max\{x,2T_Z\}\le\max\{x,K\}$ in both cases. This position is at most $e_i(q)$. We conclude that $A$ substitutes $Q$ for agent~$i$.
\end{proof}

\paragraph{Exchanging the other parts.}
We next exchange most of the reference parts for parts of the other agents. We will choose a set $\cR\subseteq\mathcal C$ of $\gamma$ \emph{reserved agents} below, and call the agents in $N\setminus\cR$ \emph{ordinary agents}. Let $i$ be an ordinary agent, and let $p\in P\in\cP^i$ with $p\in I\in\cI$. If the level of $p$ ends in $I$, but not at the last position of $I$, then we call $p$ \emph{impatient}, and define its deadline $b_i(p)$ as the number of positions in $I$ up to $e_i(p)$. Otherwise, $p$ is \emph{patient}. Hence, if agent $i$ receives an item in $I$ for each $p\in P\cap I$ and $I\in\cI$, where she receives one of the first $b_i(p)$ positions of $I$ if $p$ is impatient, then her bundle substitutes~$P$. Since each interval is contained in a block, fewer than $n/2$ levels (summed up over all agents) end in an interval $I$ before its last position.

We select a part for almost every ordinary agent. Consider all vectors $x\ge0$ with an entry $x_i(P)$ for each ordinary agent $i$ and each $P\in\cP^i$ that satisfy
\begin{align}
\sum_{P\in\cP^i}x_i(P)&=1&&\text{for each ordinary agent }i,\label{eq:lp-one}\\
\sum_{i\notin\cR}\sum_{P\in\cP^i}x_i(P)\,|P\cap I|&=\frac{n-\gamma}n\,|I|&&\text{for each $I\in\cI$},\label{eq:lp-count}\\
\sum_{i\notin\cR}\sum_{P\in\cP^i}x_i(P)\sum_{p\in P\cap I\text{ impatient}}\frac1{b_i(p)}&\le\frac12&&\text{for each $I\in\cI$}.\label{eq:lp-charge}
\end{align}
These conditions are satisfied if every entry is equal to $1/n$. For \eqref{eq:lp-one} and \eqref{eq:lp-count}, this holds because $\cP^i$ is a partition of $[m]$ into $n$ parts. For \eqref{eq:lp-charge}, consider an agent $i$ and one of her levels that ends in $I$ after $b<|I|$ positions. At most $b$ items in $I$ belong to this level, each of them contributes $\frac1n\cdot\frac1b$, and there are fewer than $n/2$ such pairs of an agent and a level.

Let $x$ be a vertex of this polytope. Besides \eqref{eq:lp-one}, there are only $O(s)$ constraints, so $O(s)$ agents have an entry strictly between $0$ and $1$. Let $\cS$ be the set of the other ordinary agents, each of whom selects a single part, and let $P_i$ be the part selected by $i\in\cS$. The purpose of \eqref{eq:lp-charge} is that for each $I\in\cI$ and each $b<|I|$, at most $b/2$ impatient items in $I$ of the agents in $\cS$ have a deadline of at most $b$, since each of them contributes at least $1/b$ to the left-hand side.

The \emph{type} $\tau$ of a reference part $j$ specifies whether it belongs to agent $1$ or $2$, its profile, and the numbers $|W_j\cap I|$ for all $I\in\cI$. By \cref{lem:regular}, there are at most $F$ different types. Let $n_\tau$ be the number of reference parts of type~$\tau$. We choose $\lfloor(n-\gamma)n_\tau/n\rfloor$ reference parts of each type $\tau$, and let $E$ be the set of all chosen parts. The number of remaining reference parts of type $\tau$ is at least $\gamma n_\tau/n$ and at most $\gamma n_\tau/n+1$.

The parts of the agents in $\cS$ and the reference parts in $E$ are almost balanced. More precisely, the numbers $|\cS|$ and $|E|$ differ from $n-\gamma$ by at most $F$, and for each $I\in\cI$, the sums $\sum_{i\in\cS}(|P_i\cap I|-\lfloor\frac{|I|}n\rfloor)$ and $\sum_{j\in E}(|W_j\cap I|-\lfloor\frac{|I|}n\rfloor)$ differ from $(n-\gamma)(\frac{|I|}n-\lfloor\frac{|I|}n\rfloor)$ by at most~$F$. This follows from \eqref{eq:lp-count}, because only $O(s)$ ordinary agents do not belong to $\cS$, and from the definition of $E$, because we have rounded $(n-\gamma)n_\tau/n$ for at most $F$ types. The following consequence of the Steinitz lemma allows us to balance the two sides exactly by discarding only a few parts. Its proof is based on a technique of \citet{EisenbrandWeismantel2020}, which \citet{LinEtAl2026} have used for the same purpose.

\begin{lemma}\label{lem:balance}
Let $k\ge1$ and $w_1,\dots,w_k\in(0,1]$, and consider a finite list of vectors $v\in\Z^k$ with $\sum_{r=1}^kw_r|v_r|\le1$. If the vectors in the list sum up to $z\in\Z^k$, then we can discard at most $\sum_r|z_r|\cdot e^k\prod_r\frac3{w_r}$ of them such that the remaining vectors sum up to~$0$.
\end{lemma}

\begin{proof}
We add $\sum_r|z_r|$ unit vectors or their negatives to the list, so that the sum becomes~$0$. By the Steinitz lemma \citep{GrinbergSevastyanov1980}, applied to the norm $\sum_rw_r|v_r|$ on $\R^k$, we can order all vectors in such a way that the norm of each partial sum is at most $k$. The number of integral vectors with this property is at most
\[
\sum_{v\in\Z^k}e^{k-\sum_rw_r|v_r|}=e^k\prod_{r=1}^k\Bigl(1+\frac2{e^{w_r}-1}\Bigr)\le e^k\prod_{r=1}^k\frac3{w_r}=:\Lambda.
\]
Hence, as long as the list is not empty, there are at most $\Lambda$ consecutive vectors that sum up to $0$. We remove them from the list, which does not affect the other partial sums, and repeat this until the list is empty. Finally, we discard all vectors that have been removed together with one of the additional vectors.
\end{proof}

Each agent $i\in\cS$ contributes the vector with entries $1$ and $|P_i\cap I|-\lfloor\frac{|I|}n\rfloor$ for all $I\in\cI$, and each reference part $j\in E$ contributes the vector with entries $-1$ and $-|W_j\cap I|+\lfloor\frac{|I|}n\rfloor$. These vectors have $O(s)$ entries, which are bounded by $s^{O(1)}$ in absolute value. With weights of the form $s^{-O(1)}$, \cref{lem:balance} implies that we can discard at most $F$ vectors such that the remaining ones sum up to~$0$. Let $\cS'\subseteq\cS$ and $E'\subseteq E$ be the sets of the agents and reference parts whose vectors have not been discarded. Then $|\cS'|=|E'|$, and $\sum_{i\in\cS'}|P_i\cap I|=\sum_{j\in E'}|W_j\cap I|$ for each $I\in\cI$.

Let $J$ be the set of all reference parts that do not belong to $E'$, i.e., those that have not been exchanged, and let $U$ be the set of the ordinary agents who do not belong to~$\cS'$. We have $|U|\le F$ and $|J|=n-|\cS'|=\gamma+|U|\le2\gamma$. By the choice of $\cS'$ and $E'$, the items in the parts $P_i$ with $i\in\cS'$ and the requests of the kept parts in $J$ together belong to each interval $I\in\cI$ exactly $|I|$ times.

In each interval $I\in\cI$, each agent $i\in\cS'$ requests an item among the first $b_i(p)$ positions of $I$ for each impatient item $p\in P_i\cap I$, and an arbitrary item in $I$ for each patient item in $P_i\cap I$. The requests of the kept parts are subject to the restrictions above. We claim that all of these requests can be served. By \cref{lem:hall}, we have to show for each $b<|I|$ that at most $b$ requests ask for one of the first $b$ positions of $I$. We have seen that at most $b/2$ of these requests belong to agents in $\cS'$. The kept parts have such requests only if $I$ is a main interval and $b\ge T_Z$. In this case, the restriction for main intervals implies that each of the $|J|$ kept parts has at most $\frac b{4|J|}$ of them, which yields at most $b/4$ requests in total. This proves the claim.

Each agent $i\in\cS'$ receives the items that serve her requests. By construction, they substitute the part $P_i$. For each $j\in J$, let $W'_j$ be the set of items that serve the requests of the kept part~$j$.

\paragraph{Completing the allocation.}
It remains to assign the sets $W'_j$ with $j\in J$ to the $\gamma+|U|$ agents who have not received a bundle, i.e., the reserved agents and the agents in~$U$.

We first specify the set $\cR$. Note that the reference partition, the intervals, and the types do not depend on this choice. The profiles of the reference parts are not rare, so at least $2\gamma$ agents in $\mathcal C$ fit each of them. For each profile, let $\nu$ be the number of reference parts with this profile whose block vector is not the standard vector. We reserve $\lceil\gamma\nu/n\rceil+F$ agents in $\mathcal C$ who fit this profile, where the number $F$ is sufficiently large and different agents are chosen for different profiles. The block vector of at least $n/F$ reference parts is the standard vector, because agent $1$ has at least $n/F$ such parts with sign~$+$. Hence, we reserve at most $\gamma(1-\frac1F)+F$ agents in total. If $\gamma$ is sufficiently large, then this is at most $\gamma$, and the choice is possible. We add arbitrary agents in $\mathcal C$ until $|\cR|=\gamma$.

Consider the agents in $U$. For each $i\in U$, let $J'_i$ be the set of all $j\in J_i$ such that $W_j$ contains no early position. We have $|J'_i|\ge2^{-s}n-K|\cZ|\ge\frac12\cdot2^{-s}n$. As $J$ contains at least $\gamma n_\tau/n$ reference parts of each type $\tau$, at least $\gamma|J'_i|/n\ge\frac\gamma2\cdot2^{-s}$ reference parts in $J$ have the same type as some reference part in $J'_i$. If $\gamma$ is sufficiently large, then this number is greater than $|U|$. Therefore, the agents in $U$ can choose different indices $j(i)\in J$ one after another, such that $j(i)$ has the same type as some $j\in J'_i$. Agent $i$ receives $A_i=W'_{j(i)}$. By \cref{lem:kept}(iii), $A_i$ dominates $W_j$.

There are $\gamma$ kept parts left for the $\gamma$ reserved agents. For each profile, the number of kept parts with this profile whose block vector is not the standard vector is at most $\gamma\nu/n+F$, since only $F$ of the kept parts belong to~$E$. We assign them to agents who have been reserved for this profile, and give the remaining kept parts to the other reserved agents in an arbitrary way. By \cref{lem:kept}(i) and~(ii), each reserved agent $i$ receives a bundle that substitutes a part in $\cP^i$. This completes the proof of \cref{thm:exchange}.\qed

%% file: sections/goods.tex
\section{The Optimal Loss for Goods}\label{sec:goods}

In this section, we prove \cref{thm:arbitrary} for goods. The proof follows the same steps as the proof of \cref{thm:exchange}: we combine the partitions of two agents into a reference partition, exchange most of its parts for parts of the other agents, and assign the remaining parts to the last agents. However, if the utilities are arbitrary, then an agent may distinguish between all goods, so she does not have a small number of levels. We therefore group goods of similar utility and allow a small loss whenever two of them are exchanged. The challenge is to organize the exchanges in such a way that the total loss of each agent is bounded by a \emph{constant} when her utilities are scaled such that her maximin share is about $\log n$.

Let $c>0$ be a sufficiently small constant. Throughout the proof, $n$ is sufficiently large, and $s$ is the power of two with $\frac c2\log n<s\le c\log n$. We write $F$ for numbers that are at most $(1/c)^{Cs}$ for some constant $C$ that does not depend on~$c$. As in \cref{sec:exchange-proof}, different occurrences of $F$ may refer to different numbers. In particular, $s^{O(1)}$ and $e^{O(s)}$ are numbers of this kind. Since $(1/c)^{Cs}\le n^{Cc\log(1/c)}$, we can choose $c$ so small that all numbers denoted by $F$ in our proof are at most $n^{0.01}$. Moreover, let $\gamma=\lfloor n^{0.95}\rfloor$ and $K=\lfloor n^{0.82}\rfloor$. As before, $\gamma$ is the number of agents who will be reserved, and the first $K$ positions of certain lists of goods will play a special role. When we write that a bundle is $O(1)$-acceptable, we mean that it is $C$-acceptable for a constant $C$ that does not depend on~$c$.

\subsection{Normalization}\label{sec:normalize}

We first bring the instance into a convenient form. We say that agent $i$ \emph{approves} a bundle $A$ if $A$ is $O(1)$-acceptable for her or $u_i(A)\ge2s$. The following observation will be used several times. If we would like to divide a sequence of goods with utility at most $\alpha$ each into bundles with prescribed total utilities $z_1,\dots,z_k\ge0$, where $z_1+\dots+z_k$ is the utility of all of these goods, then we can achieve this up to an error of $\alpha$:
\begin{equation}\label{eq:cut}
\begin{minipage}{0.8\textwidth}
the sequence can be cut into $k$ consecutive pieces whose utilities differ from $z_1,\dots,z_k$ by at most $\alpha$.
\end{minipage}
\end{equation}
Indeed, it suffices to cut after the longest initial segments with utility at most $z_1$, $z_1+z_2$, and so on, where the last piece contains all remaining goods.

\begin{lemma}\label{lem:normalize}
In order to prove \cref{thm:arbitrary} for goods, it suffices to show that for sufficiently large $n$, there is an allocation in which every agent approves her bundle whenever the instance satisfies the following conditions: there is a common ranking of $m\le32sn$ goods, no good has utility greater than $4s$ for any agent, and every agent has a partition of the goods into $n$ parts with utility between $s-1$ and~$5s$.
\end{lemma}

\begin{proof}
By \cref{lem:ranking}, we may start with a common ranking. If $m<n$, then every bundle is acceptable for every agent, as we have seen in \cref{sec:prelim}. Otherwise, for each agent with a maximin share of $0$, we change her utilities to $1$ for the first $n$ goods and to $0$ for the other goods. This is possible because she accepts every bundle with respect to her original utilities.

Suppose that agent $i$ assigns the goods to $n$ parts one after another, in the order of the ranking, and always chooses a part that currently has the smallest utility. We scale her utilities such that the smallest utility of a part is equal to $s$ in the end. (This is the classical greedy algorithm of \citet{Graham1969} for scheduling. A leximin partition would serve the same purpose, but this partition is easier to compute.) Consider a part with at least two goods of positive utility. When the last of these goods was added, the part had the smallest utility, which was at most~$s$. As this good is the least valuable one in the part, the part is worth at most $s$ without any one of its goods. Hence, \cref{lem:valuable} applies with $t=s$ and $\kappa=4s$: if the utilities are replaced by $\min\{u_i(g),4s\}$ and agent $i$ approves a bundle afterwards, then the bundle is acceptable or $O(1)$-acceptable with respect to $u_i$. An $O(1)$-acceptable bundle $A$ satisfies $u_i(A)\ge\MMS_i-O(1)\ge s-O(1)$, so an additive loss of $O(1)$ corresponds to a loss of $O(1/s)=O(1/\log n)$ as defined in \cref{sec:prelim}.

After this change, the parts above are worth between $s$ and $4s$, and all goods together are worth at most $4sn$. If $m>32sn$, then we keep the first $16sn$ goods, distribute the other goods cyclically among $16sn$ sets, i.e., the $r$th of these goods is added to the set with index $r$ modulo $16sn$, and merge each set into a single good, similarly to \citet{LinEtAl2026}. Each of the distributed goods is worth at most $4sn/(16sn)=\frac14$. The last set is the least valuable one and therefore also worth at most $\frac14$. Without its first good, every other set is worth at most as much as the last set. Hence, each merged good is worth at most $\frac12$. By \eqref{eq:cut}, applied to the merged goods, agent $i$ still has a partition into parts that are worth between $s-1$ and $5s$. Moreover, if a bundle is $\delta$-acceptable after merging, then it is $(\delta+\frac12)$-acceptable before merging, with the same redistribution. Indeed, whenever a group can divide its goods, we can use \eqref{eq:cut} to reassign the merged goods as a whole such that each part loses at most~$\frac12$. Finally, we apply \cref{lem:ranking} again to restore the common ranking.
\end{proof}

From now on, we assume that the conditions in \cref{lem:normalize} are satisfied, and look for an allocation in which every agent approves her bundle. Note that the maximin shares are at least $s-1$, so that a constant amount of utility is only a small fraction of them.

\subsection{Tokens for Small Goods}\label{sec:tokens}

We call a good \emph{large} for agent $i$ if its utility is at least $s^{-2}$, and \emph{small} otherwise. By the common ranking, the large goods of agent $i$ are the goods in $[b_i]$ for some number~$b_i$. Small goods can be divided almost arbitrarily, so their identity is not important. We therefore replace them by indivisible \emph{tokens}: if the small goods have utility $t_i$ in total, then agent $i$ imagines that instead of the small goods, there are $l_i=\lceil(1+\frac2s)\,t_i\rceil$ tokens with utility $1$ each. The slight increase ensures that in the end, small goods can be handed out generously. We fix a leximin partition of the large goods and the tokens for each agent. Its smallest utility is at least $s-2$, as we can see by rounding down the total utility of the small goods in each part of the partition in \cref{lem:normalize}, and at most $6s$, by averaging. Moreover, its largest utility is at most $10s$, since otherwise, we could move a large good or a token to a part with the smallest utility and improve the partition. Hence, each part contains at most $10s$ tokens and at most $10s^3$ large goods.

The next lemma shows that tokens can be replaced by any small goods of sufficient value.

\begin{lemma}\label{lem:tokens}
Let $P$ be the set of large goods in a part of this leximin partition, and let $\omega$ be the number of tokens in the same part. If $X$ is a set of small goods with $u_i(X)\ge\omega-r$ for some $r\ge0$, then $P\cup X$ is $(r+2)$-acceptable for agent~$i$.
\end{lemma}

\begin{proof}
Let $e=u_i(X)-\omega\ge-r$. We define a redistribution as follows. Each of the other $n-1$ parts keeps its large goods, and its tokens are replaced by some of the remaining small goods. We fill the parts one after another, and assign small goods to a part as long as their total utility does not exceed the number of its tokens. If some small goods are left at the end, then the small goods that each part has received are worth at least a fraction of $1-\frac1s$ of the number of its tokens, so the goods that are left are worth at most $t_i-u_i(X)-(1-\frac1s)(l_i-\omega)\le t_i-(1-\frac1s)\,l_i-e\le-e$. We add them to an arbitrary part.

Consider a group that contains agent $i$. The small goods of the group are worth at most $\max\{e,0\}$ more than the number of its original tokens. Suppose that the group can divide its goods into parts that are worth at least $u_i(P\cup X)+r+2$ each. We replace the small goods by the original tokens. By \eqref{eq:cut}, this is possible such that each part loses at most $\max\{e,0\}+1$. Hence, each part of the group is still worth at least $u_i(P)+\omega+e+r+2-\max\{e,0\}-1\ge u_i(P)+\omega+1$, which contradicts the choice of the leximin partition by \cref{lem:leximin}.
\end{proof}

By replacing the tokens of each part by an appropriate share of the small goods, we obtain a partition of the actual goods. More precisely, we use \eqref{eq:cut} to replace $\omega$ tokens by small goods whose total utility differs from $\omega t_i/l_i$ by at most $s^{-2}$, where the small goods are assigned arbitrarily if $l_i=0$. Let $\cP^i$ be the resulting partition of~$M$. As $\omega\le\min\{l_i,10s\}$, we have $\omega t_i/l_i\ge\omega-21$, so all parts of $\cP^i$ are $O(1)$-acceptable for agent~$i$ by \cref{lem:tokens}. We also divide the small goods of each part into \emph{segments}: consecutive small goods are added to a segment as long as its utility is at most~$1$. Since any two consecutive segments are worth more than $1$ together, there are $O(s)$ segments in each part.

\subsection{When Goods Are Scarce}\label{sec:scarce}

As in \cref{sec:almost-all}, almost all agents could now choose one of their parts, but we have to take care of the others. If all agents were willing to give up a small fraction of their goods, then we would be done, since these goods could be given to the few agents without a bundle. We now show that this is possible unless the agents agree on which goods are important. \citet{LinEtAl2026} have proved a statement of this kind for MMS by means of a linear program and its dual, which yields prices for the goods. We adapt their argument to our setting, where small goods are represented by tokens and each agent can only afford a loss of $O(1)$ in total.

Let $\cB_i$ be the family that consists of all parts of $\cP^i$, of all sets that are obtained from a part of $\cP^i$ by removing one segment, and of all sets of consecutive goods with utility at least $2s$ for agent~$i$. By \cref{lem:exchange-items}, she approves every bundle in~$\cB_i$.

\begin{lemma}\label{lem:scarce}
Either there is an allocation in which every agent approves her bundle, or there are integers $h\ge1$ and $l\le s^{O(1)}$, prices $p_1\ge\dots\ge p_m\ge0$ for the goods with $p_1+\dots+p_m=n$, and numbers $\xi_1,\dots,\xi_n\le1$ with the following properties, where $p(S)$ is the total price of a set $S$.
\begin{enumerate}[(i)]
\item We have $p(S)\ge\xi_i$ for every agent $i$ and every $S\in\cB_i$, and $\sum_{i\in N}(1-\xi_i)\le s^{O(1)}$.
\item At least $n/s^{O(1)}$ agents $i$ satisfy $b_i=h$, $l_i=l$, and $\xi_i\ge\frac12$.
\item We have $\sum_{i\in N}\left(\max\{h-b_i,0\}+u_i(M\setminus[h])\right)\le s^{O(1)}n$.
\end{enumerate}
\end{lemma}

\begin{proof}
Consider the smallest number $\theta$ for which there are numbers $x_i(S)\ge0$ for $i\in N$ and $S\in\cB_i$ such that
\begin{equation}\label{eq:theta}
\sum_{S\in\cB_i}x_i(S)=1\quad\text{for each }i\in N,\quad\text{and}\quad\sum_{i\in N}\sum_{S\in\cB_i}x_i(S)\,|S\cap[b]|\le\theta b\quad\text{for each }b\in[m].
\end{equation}
We have $\theta\le1$, since each agent can choose each part of $\cP^i$ with weight~$\frac1n$. An optimal vertex of this linear program has at most $n+m$ positive entries. Hence, by \cref{lem:rounding}, there is a number $R=O(\log^2n)$ such that all but at most $R$ agents can choose a bundle $S_i\in\cB_i$, where the chosen bundles contain at most $\theta b$ of the first $b$ goods in total, for each $b\in[m]$.

First, suppose that $n(1-\theta)\ge7R$. Then each of the remaining agents requests one good with deadline $\lceil\frac n7j\rceil$ for each positive integer~$j$ with $\frac n7j\le m$. Hence, she requests $\lfloor\frac7nb\rfloor$ of the first $b$ goods for each $b\in[m]$. As $\theta b+R\cdot\frac7nb\le b$, all requests can be served by \cref{lem:hall}. Each of the remaining agents receives goods with a total utility of at least
\[
\sum_{b=1}^m\left\lfloor\tfrac7nb\right\rfloor\left(u_i(g_b)-u_i(g_{b+1})\right)\ge\tfrac7nu_i(M)-u_i(g_1)\ge7(s-1)-4s\ge2s,
\]
where $u_i(g_{m+1})=0$. The other agents approve their bundles by \cref{lem:exchange-items}, and goods that have not been requested can be allocated arbitrarily.

Next, suppose that $n(1-\theta)<7R$. By linear programming duality, there are nonnegative multipliers $\mu_1,\dots,\mu_m$ for the constraints in \eqref{eq:theta} with $\sum_bb\mu_b=1$ such that $\theta$ is the sum over all agents $i$ of the minimum of $\sum_b\mu_b|S\cap[b]|$ over $S\in\cB_i$. Let $p_j=n\sum_{b\ge j}\mu_b$ be the price of good $g_j$, and let $\xi_i$ be the smallest price of a set in~$\cB_i$. Then the prices are nonincreasing and sum up to~$n$, and $\sum_{i\in N}(1-\xi_i)=n(1-\theta)<7R=s^{O(1)}$. Moreover, $\xi_i\le1$ since $\cP^i$ consists of $n$ parts in~$\cB_i$. This shows~(i).

Intuitively, almost every agent can only just afford one of her parts at these prices. Since she can do without a segment of small goods, her small goods have to be cheap. To make this precise, let $P\in\cP^i$. If we remove a segment from $P$, then the resulting set still costs at least $\xi_i$, so each segment costs at most $p(P)-\xi_i$. By adding up these bounds for all segments of all parts, we find that the price of all small goods of agent $i$ is
\begin{equation}\label{eq:cheap}
p(M\setminus[b_i])\le O(s)\sum_{P\in\cP^i}(p(P)-\xi_i)=O(sn(1-\xi_i)).
\end{equation}
On the other hand, if goods are cheap, then they cannot be valuable for an agent $j$ with $\xi_j\ge\frac12$. Indeed, for every $b$, we can divide the goods in $S=M\setminus[b]$ into sets of consecutive goods worth between $2s$ and $6s$ for agent $j$, except for a last set worth less than~$2s$. Each of the other sets belongs to $\cB_j$ and costs at least $\frac12$. It follows that
\begin{equation}\label{eq:worthless}
u_j(S)\le12s\,p(S)+2s.
\end{equation}

Let us call an agent \emph{typical} if $1-\xi_i\le\frac2n\sum_{j\in N}(1-\xi_j)$. At least half of the agents are typical. If $i$ and $j$ are typical, then $p(M\setminus[b_i])\le s^{O(1)}$ by \eqref{eq:cheap}, so $u_j(M\setminus[b_i])\le s^{O(1)}$ by \eqref{eq:worthless}. In particular, $l_i\le s^{O(1)}$. Moreover, if $b_j>b_i$, then the goods in between are large for agent $j$, i.e., worth at least $s^{-2}$ each, so $b_j-b_i\le s^{O(1)}$. We conclude that at least $n/s^{O(1)}$ typical agents have the same pair $(b_i,l_i)$, which we choose as $(h,l)$. This proves (ii). We have $h\ge1$ because the small goods of a typical agent are worth at most $s^{O(1)}<u_i(M)$.

For (iii), let $j$ be one of the typical agents with $(b_j,l_j)=(h,l)$. By \eqref{eq:worthless} and \eqref{eq:cheap}, we have $\max\{h-b_i,0\}\le s^2u_j(M\setminus[b_i])\le s^{O(1)}(1+n(1-\xi_i))$ for every agent~$i$. The sum of these bounds is at most $s^{O(1)}n$ by~(i). Moreover, $p(M\setminus[h])\le s^{O(1)}$ and \eqref{eq:worthless} imply $u_i(M\setminus[h])\le s^{O(1)}$ for every agent $i$ with $\xi_i\ge\frac12$. By (i), there are at most $s^{O(1)}$ other agents, and $u_i(M\setminus[h])\le5sn$ holds for each of them.
\end{proof}

From now on, we assume that the second case of \cref{lem:scarce} applies, and call the agents in~(ii) \emph{candidates}. All candidates agree that the goods in $[h]$ are large, and that the other goods are small and can be replaced by $l$ tokens. Condition (iii) states that on average, the other agents have only slightly different opinions.

\subsection{Grades, Batches, and Packets}\label{sec:packets}

We now organize the large goods of the candidates. If a good is exchanged for a similar one, then this may cause a small loss. As a part may contain a large number of goods, we have to be careful that these losses do not add up. In particular, the more goods of a certain kind belong to a part, the more precise the exchanges need to be.

\paragraph{Grades.}
Consider a candidate $i$. The \emph{parameter} of a good in $[h]$ with utility at least $1$ is the power of two $k\in\{1,2,4,\dots,s\}$ such that its utility belongs to $[\frac sk,\frac{2s}k)$, where goods with utility at least $2s$ also have parameter~$1$. The goods with the same parameter and the same integer part of the utility form an \emph{ordinary grade}. The goods in $[h]$ with utility less than~$1$, if there are any, form the \emph{special grade}, and their parameter is defined as $s^4$. Hence, the utilities of two goods in the same grade differ by at most~$1$, and there are $O(\frac sk)$ ordinary grades with parameter~$k$. We define the \emph{weight} of a good with parameter $k$ as $\frac1k$. Since a part with utility $O(s)$ contains at most $O(s^3)$ large goods, and since a good with parameter $k\le s$ is worth at least $\frac sk$, the total weight of the large goods in such a part is $O(1)$.

\paragraph{Batches.}
A part may contain up to $O(s^3)$ goods of the special grade. We therefore divide this grade into \emph{cells} of consecutive goods. For utilities between $\frac1s$ and $1$, each cell corresponds to an interval of length~$\frac1s$, and for utilities between $s^{-2}$ and~$\frac1s$, each cell corresponds to an interval of the form $[v,2v)$ with $v=2^js^{-2}$. If $v$ is the lower end of the interval, then we collect the goods in the cell in \emph{batches} of $\lfloor\frac1v\rfloor$ goods, where the last batch may be smaller. Batches will never be split. In return, we are free to choose which goods form a batch, and we spread each batch evenly over its cell: the $r$th good of a batch with $b$ goods is taken from the $r$th of $b$ sections of the cell with equal length. As we will see in \cref{app:graded}, this is possible for all batches at the same time, and the utility of a batch with $b$ goods differs from $b$ times the average utility of a good in the cell by at most~$\frac1s$. We add $\frac1s$ to this product, and call the result the \emph{virtual value} of the batch. Hence, the virtual value is at least the utility of the batch, and at most $\frac2s$ larger. The virtual value of a batch is at most $3$, and if the batch contains $\lfloor\frac1v\rfloor$ goods, then it is at least~$\frac12$. By an \emph{atom}, we mean either a good from an ordinary grade or an entire batch. The value of an atom is the utility of the good or the virtual value of the batch, respectively.

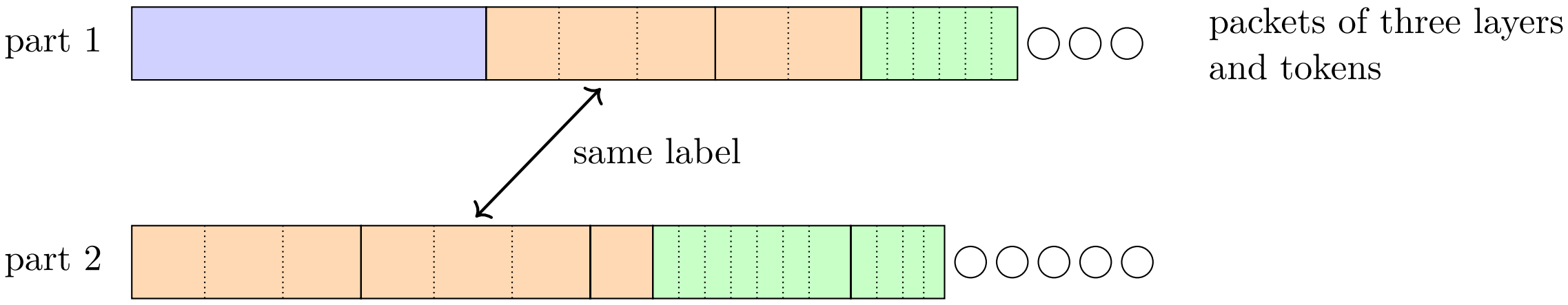
\begin{figure}[t]
\centering
\begin{tikzpicture}[x=1cm,y=1cm]
\begin{scope}
\node[anchor=east] at (-0.15,0.35) {\small part $1$};
\fill[blue!18] (0,0) rectangle (3.4,0.7);
\fill[orange!30] (3.4,0) rectangle (5.6,0.7);
\fill[orange!30] (5.6,0) rectangle (7.0,0.7);
\fill[green!22] (7.0,0) rectangle (8.5,0.7);
\draw (0,0) rectangle (3.4,0.7) (3.4,0) rectangle (5.6,0.7) (5.6,0) rectangle (7.0,0.7) (7.0,0) rectangle (8.5,0.7);
\foreach \x in {4.1,4.85,6.3} \draw[densely dotted] (\x,0)--(\x,0.7);
\foreach \x in {7.25,7.5,...,8.3} \draw[densely dotted] (\x,0)--(\x,0.7);
\foreach \x in {8.75,9.15,9.55} \draw (\x,0.35) circle (0.15);
\end{scope}
\begin{scope}[yshift=-2.1cm]
\node[anchor=east] at (-0.15,0.35) {\small part $2$};
\fill[orange!30] (0,0) rectangle (2.2,0.7);
\fill[orange!30] (2.2,0) rectangle (4.4,0.7);
\fill[orange!30] (4.4,0) rectangle (5.0,0.7);
\fill[green!22] (5.0,0) rectangle (6.9,0.7);
\fill[green!22] (6.9,0) rectangle (7.8,0.7);
\draw (0,0) rectangle (2.2,0.7) (2.2,0) rectangle (4.4,0.7) (4.4,0) rectangle (5.0,0.7) (5.0,0) rectangle (6.9,0.7) (6.9,0) rectangle (7.8,0.7);
\foreach \x in {0.7,1.45,2.9,3.65} \draw[densely dotted] (\x,0)--(\x,0.7);
\foreach \x in {5.25,5.5,...,6.7} \draw[densely dotted] (\x,0)--(\x,0.7);
\foreach \x in {7.15,7.4,7.6} \draw[densely dotted] (\x,0)--(\x,0.7);
\foreach \x in {8.05,8.45,8.85,9.25,9.65} \draw (\x,0.35) circle (0.15);
\end{scope}
\draw[<->,thick] (4.5,-0.08)--(3.3,-1.32);
\node[anchor=west] at (4.1,-0.68) {\small same label};
\node[anchor=west,align=left] at (10.2,0.35) {\small packets of three layers\\[-1pt]\small and tokens};
\end{tikzpicture}
\caption{Two parts of a candidate, divided into packets. Each color represents a layer, dotted lines separate atoms, and circles represent tokens. Packets with the same label can be interchanged.}
\label{fig:packets}
\end{figure}

\paragraph{Packets.}
The goods in the reference partition will be exchanged in small groups, because there would be too many different kinds of parts if each part had to be exchanged as a whole. On the other hand, if the goods were exchanged individually, then the remaining goods could not be recombined into acceptable bundles. We therefore form groups of moderate size as follows. For $k\in\{1,2,4,\dots,s\}$, \emph{layer} $k$ consists of all goods with parameter~$k$, and layer $s$ also contains all batches. For each part and each layer, we collect the atoms in \emph{packets}, where a packet is closed as soon as its value is at least $s/\sqrt k$. Thus, at most one packet in each layer remains unfinished. The \emph{rounded value} of a closed packet is obtained by rounding its value down to a multiple of $1/\sqrt k$, and the rounded value of an unfinished packet is obtained by rounding its value down to a multiple of~$k^{-1/4}$. The \emph{label} of a packet specifies its layer, its rounded value, and whether it is closed or unfinished. A \emph{template} describes a part up to the choice of the packets: it specifies the number of packets with each label and the number of tokens. Finally, the \emph{score} of a part is the sum of the rounded values of its packets and the number of its tokens. See \cref{fig:packets} for an illustration.

Consider a part whose atoms and tokens have a total value of~$z$. Rounding decreases the value of a closed packet by at most a fraction of $\frac1s$, and since there is at most one unfinished packet in each layer, these packets contribute at most $\sum_kk^{-1/4}=O(1)$ to the loss. Hence,
\begin{equation}\label{eq:score}
z-\tfrac zs-O(1)\ \le\ \text{score}\ \le\ z.
\end{equation}

Each candidate $i$ now chooses a partition of her large goods and her $l$ tokens into $n$ parts, where no batch is split, and divides each part into packets. Among all possibilities, she maximizes the smallest score and, subject to that, the second smallest score, and so on. Let $\cQ^i$ be the resulting partition. With this choice, packets with the same label can be permuted arbitrarily among the parts of~$\cQ^i$, because this does not change any score. The following lemma describes the properties of the resulting parts, and extends \cref{lem:tokens}.

\begin{lemma}\label{lem:packets}
Let $i$ be a candidate, and consider any partition that is obtained from $\cQ^i$ by permuting packets with the same label. Let $P$ be the set of large goods in one of its parts, and let $\omega$ be the number of tokens in the same part.
\begin{enumerate}[(i)]
\item The part contains $O(s)$ atoms and tokens, and the goods in $P$ have a total weight of~$O(1)$.
\item If $X$ is a set of small goods with $u_i(X)\ge\omega-O(1)$, then $P\cup X$ is $O(1)$-acceptable for agent~$i$.
\end{enumerate}
\end{lemma}

\begin{proof}
For (i), we first note that the goods and tokens have a total value of $O(sn)$ in the partition, because the virtual value of each full batch is at most five times its utility, and there are only $O(s)$ other batches. Hence, the smallest score is $O(s)$ by \eqref{eq:score}. If the value of some part were larger than a sufficiently large constant times~$s$, then we could move some of its atoms and tokens, which are worth at most $4s$ each, to a part with the smallest score such that the scores of both parts are larger than the smallest score afterwards. This contradicts the choice of~$\cQ^i$. Hence, every part has a value of~$O(s)$. Since all tokens and all but at most $O(s)$ atoms are worth at least~$\frac12$, and since each cell contains at most one other atom, the claim follows.

For (ii), we use the redistribution from the proof of \cref{lem:tokens}, where the other $n-1$ parts keep their large goods, and their tokens are replaced by small goods. Let $e=u_i(X)-\omega$, and let $v=O(s)$ be the score of our part. By~\eqref{eq:score}, and since the part contains $O(s)$ batches, we have $u_i(P\cup X)\ge v+e-O(1)$. Suppose that a group containing agent $i$ can divide its goods such that every part is worth at least $u_i(P\cup X)+C_1$, where $C_1$ is a large constant. As in the proof of \cref{lem:tokens}, we replace the small goods by the original tokens of the group, so that each part loses at most $\max\{e,0\}+1$. Moreover, we remove the goods of the special grade, and assign the original batches of the group to the parts instead. As the virtual values of these batches add up to at least the utility of the removed goods, \eqref{eq:cut} shows that we can choose this assignment such that each part loses at most~$3$. Finally, we divide the parts into packets. Since $e\ge-O(1)$, every part now has a value of at least $v+C_1-O(1)$, and by \eqref{eq:score}, its score is larger than $v$ if $C_1$ is sufficiently large. The other parts have not been changed. This contradicts the choice of $\cQ^i$ in the same way as in the proof of \cref{lem:leximin}.
\end{proof}

\subsection{The Reference Partition}\label{sec:reference-goods}

As in \cref{sec:exchange-proof}, we now combine the partitions $\cQ^i$ and $\cQ^{i'}$ of two candidates into one partition of~$[h]$. These two candidates are called the \emph{donors}. The second donor contributes only a small fraction of the parts, so that we can avoid all of her parts that contain goods close to the end of a grade. Close to such an end, only the goods of the first donor have to be arranged, and there is no conflict. Farther away from the ends, there is enough space to resolve all conflicts by deferring some requests to later positions in the same grade. The following lemma summarizes the result.

\begin{lemma}\label{lem:reference-goods}
There are a set $\mathcal C$ of candidates, a partition $(W_1,\dots,W_n)$ of $[h]$, nonnegative integers $\omega_1,\dots,\omega_n$ with $\omega_1+\dots+\omega_n=l$, and a partition $\cI$ of $[h]$ into $O(s)$ sets, called \emph{lists}, with the following properties.
\begin{enumerate}[(i)]
\item Each set $W_j$, called a \emph{reference part}, belongs to one of the two donors, and so does each list. The positions in $W_j$ belong to lists of the same donor. Each list $I$ has a parameter $k_I\in\{1,2,4,\dots,s\}\cup\{s^4\}$. For each $k$, there are $O(1+\frac sk)$ lists with parameter~$k$, and if $k\le s$, then all goods up to the last position of such a list are worth at least $\frac sk$ to its donor.
\item Each reference part is divided into packets, where each packet has a label that specifies a donor and a layer~$k$. All positions of the packet belong to lists of this donor with parameter~$k$, or possibly $s^4$ in the case $k=s$. There are $O(s/k^{1/8})$ different labels for each layer~$k$. If each packet in layer $k$ and each position in a list with parameter $k$ has weight~$\frac1k$, then the total weight of each reference part is~$O(1)$, and it contains $O(s^3)$ positions.
\item Suppose that packets with the same label are permuted arbitrarily among the reference parts, where the numbers $\omega_j$ do not change. Each resulting part has one of at most $F$ \emph{profiles}, and at least $2\gamma$ candidates in $\mathcal C$ \emph{fit} this profile. The profile determines $\omega_j$ and the number of positions of the part in each list.
\item Let $W$ be a part as in (iii) with $\omega$ tokens, and let $i\in\mathcal C$ be a candidate who fits its profile. If $A$ is obtained from $W$ by exchanging positions for earlier positions, except that at most one position is exchanged for a later position in the same list, then agent $i$ approves the bundle $A\cup X$ for every set $X$ of small goods with $u_i(X)\ge\omega-O(1)$.
\item At least $n/F$ reference parts have the same profile and are \emph{flexible}, which means that the conclusion of (iv) holds for \emph{every} candidate $i\in\mathcal C$ if $W$ is one of these parts and each of its positions is exchanged for a position that is not later than the $\lfloor n^{0.99}\rfloor$th position of its list.
\end{enumerate}
\end{lemma}

The proof is given in \cref{app:reference}. It is technically the most involved part of the paper, and we explain its main steps at the beginning of that appendix. Compared to the reference partition in \cref{sec:exchange-proof}, the lists take the role of the intervals, except that each list belongs to only one of the donors and need not consist of consecutive positions. Profiles have the same meaning as before: a candidate who fits the profile of a reference part is satisfied with this part instead of one of her own parts. Recall that the profile of a part consists of the approximate positions of its goods. Since a part may contain a large number of goods, it is not clear why the number of profiles is only exponential in $s$. The weights make this possible: only a few of the grades with a given parameter $k$ contain a good of the part, and for most of these grades, a rough description is sufficient. The flexible parts are analogous to those with the standard vector: they are acceptable for all candidates as long as their requests are served sufficiently early. In contrast to \cref{sec:exchange-proof}, the parts are divided into packets, and one good of each part may be served later than planned.

\subsection{Exchanging Pieces of Bundles}\label{sec:exchange-goods}

We will choose a set $\cR\subseteq\mathcal C$ of $\gamma$ \emph{reserved agents}, and call the other $n_0=n-\gamma$ agents \emph{ordinary}. As in \cref{sec:exchange-proof}, we would like to exchange most of the reference parts for parts of the ordinary agents. There, we could make at least half of the agents wait in each interval, because they are indifferent between its items. Now, each agent may be able to distinguish between all goods, so we have to serve her requests in time. The necessary slack instead comes from the fact that each of the remaining reference parts tolerates the deferral of one good by \cref{lem:reference-goods}(iv).

For an ordinary agent $i$, we only consider parts $P\in\cP^i$ that are \emph{usable}, which means that
\begin{itemize}
\item all goods in $P\cap[h]$ are large for agent~$i$, and $u_i(P\setminus[h])\le1$;
\item the price of $P$ is at most~$2$;
\item for each list $I$, the part $P$ contains neither one of the first $K$ nor one of the last $2k_I$ positions of~$I$.
\end{itemize}
If agent $i$ receives a usable part without the goods outside $[h]$, then she still approves her bundle by \cref{lem:exchange-items}. For each reference part $W_j$, we consider its template and each of its packets separately, and call them \emph{pieces}. We describe each piece $r$ by an integral vector $a_r$ that has one coordinate for the number of parts, one for each label, and one for each list. The vector of a template has entry $1$ for the number of parts, and for each label, minus the number of packets with this label. The vector of a packet has entry $1$ for its label, and for each list, the number of its positions in this list. All other entries are~$0$. Hence, the vectors of all pieces of $W_j$ add up to a vector with entry $1$ for the number of parts, $0$ for each label, and $|W_j\cap I|$ for each list~$I$. Similarly, for a part $P$ of an ordinary agent, let $a_P$ be the vector with entry $1$ for the number of parts, $0$ for each label, and $|P\cap I|$ for each list~$I$.

Suppose that a fraction $x_r\in[0,1]$ of each piece $r$ is removed, and that ordinary agent $i$ receives each usable part $P\in\cP^i$ with a weight $y_i(P)\in[0,\frac1{n_0}]$. We require that the removed pieces match the new parts exactly, i.e.,
\begin{equation}\label{eq:move-balance}
\sum_rx_ra_r=\sum_{i\notin\cR}\ \sum_{P\in\cP^i\text{ usable}}y_i(P)\,a_P.
\end{equation}
In particular, the remaining templates and packets can be recombined into complete parts. Moreover, for each list $I$ and each $b$ with $K\le b<|I|$, let $I_b$ be the set of the first $b$ positions of $I$. We require that
\begin{equation}\label{eq:move-safety}
\Bigl(1-\frac{c_0}{k_I}\Bigr)\sum_r(1-x_r)\,|r\cap I_b|+\sum_{i\notin\cR}\ \sum_{P\in\cP^i\text{ usable}}y_i(P)\,|P\cap I_b|\le b,
\end{equation}
where $|r\cap I_b|$ is the number of positions of the piece $r$ in $I_b$ (which is $0$ for a template), and $c_0>0$ is a sufficiently small constant. This condition will allow us to serve all requests: after rounding, there are not too many requests for the first $b$ positions of $I$, where the factor $1-c_0/k_I$ accounts for the deferral of one good in each remaining reference part. We do not need this condition for $b<K$, because usable parts do not contain any of the first $K$ positions of a list.

The following lemma states that almost all reference parts can be exchanged in this fractional sense.

\begin{lemma}\label{lem:move}
There are numbers $x_r$ and $y_i(P)$ that satisfy these conditions such that the sum of $x_r$ over all templates is at least $n-KF$.
\end{lemma}

We prove \cref{lem:move} in \cref{app:exchange} by means of linear programming duality. If we could not exchange almost all reference parts, then there would be prices for the positions, labels, and lists that make every further exchange unprofitable. Recall that all pieces together contain each position exactly once, and that this is also true for the parts of each ordinary agent, including those that are not usable. Hence, if every part were usable, then at any prices, the total value of the pieces would be equal to the average value of the new parts, and the exchange of all parts would be optimal. By \cref{lem:scarce}, the parts that are not usable contain only $K s^{O(1)}$ positions on average. We therefore have to show that they cannot be worth too much. This is not clear a priori, because prices can be large. However, we can round the prices of the positions in such a way that only a few different numbers occur, and that the prices become a vertex of a polyhedron in dimension~$O(s)$. By Cramer's rule, the prices are then bounded by determinants, which are at most $F$ due to the weights of the packets.

\subsection{Completing the Allocation}\label{sec:complete-goods}

We finally describe how \cref{thm:arbitrary} for goods follows from \cref{lem:reference-goods,lem:move}. The details can be found in \cref{app:complete}.

We first \emph{set aside} a fraction of about $\gamma/n$ of the reference parts with each profile. These parts will not be exchanged, and they provide the slack for the following steps. For the other parts, we round the numbers in \cref{lem:move} to $0$ and $1$, by choosing a vertex of a suitable polytope and by restoring the balance with \cref{lem:balance}. Almost all ordinary agents then receive a usable part. The set $U$ of ordinary agents without a part satisfies $|U|\le n^{0.84}$, and exactly $\gamma+|U|$ templates remain. We match the remaining packets to these templates according to their labels, and obtain $\gamma+|U|$ parts for the agents in $\cR\cup U$.

These parts are assigned in the same way as in \cref{sec:exchange-proof}. By \cref{lem:many}, each agent $i\in U$ approves at least $n/F$ of the original reference parts, together with an appropriate share of the small goods. As the parts that have been set aside are representative, she can choose one of them that has the same profile as a part that she approves, and we serve its requests within the first $n^{0.97}$ positions of each list. The reserved agents have been selected such that enough of them fit each profile. They receive the other parts, where the flexible parts absorb any differences.

It remains to serve the requests. By \eqref{eq:move-safety}, this is possible if we defer one good in each of the remaining reference parts. The parts that have been set aside yield additional slack of order $\frac\gamma n\cdot\frac b{k_I}$ for the first $b$ positions of each list, which is much larger than all rounding errors. Finally, the goods outside $[h]$ are divided among the agents in $\cR\cup U$ in proportion to the number of their tokens. Since we have increased the number of tokens by a factor of $1+\frac2s$ in \cref{sec:tokens}, each reserved agent with $\omega$ tokens receives small goods of utility at least $\omega-O(1)$. Hence, she approves her bundle by \cref{lem:reference-goods}(iv) or~(v).

%% file: sections/chores.tex
\section{Chores and Integer Utilities}\label{sec:chores}

In this section, we first describe how the proof of \cref{thm:arbitrary} has to be changed for chores. We then show that the loss vanishes for agents with integer utilities and small maximin shares, which proves \cref{thm:integers}.

\subsection{Differences between Goods and Chores}\label{sec:chores-changes}

The complete proof for chores can be found in \cref{app:chores}, and we only discuss the differences here. Let us call $-u_i(g)$ the \emph{cost} of chore $g$ for agent~$i$. After scaling, a bundle that costs at most $\frac s2$ is always acceptable. This statement replaces \cref{lem:valuable}. Chores that cost less than $s^{-2}$ for an agent are called \emph{dummies}. As each agent has a leximin partition with only $O(s)$ dummies in each part, their total cost in each part is negligible, so we do not need tokens for them. Moreover, there is no analogue of \cref{lem:scarce} and no need for it: every agent can be a candidate, and the reference partition is constructed in the same way as for goods.

However, the exchange with the ordinary agents becomes more difficult. In the case of goods, we have used prices in order to show that the ordinary agents agree with the donors on which goods are important. For chores, this is not true. A chore that is expensive for a donor may be cheap for an ordinary agent, and each of her parts may contain a large number of such chores. For example, suppose that each reference part contains one chore from a certain list, while each part of the ordinary agents contains several hundred of them or none at all. If we insisted on balancing the number of chores from this list, then we would have to discard a large number of parts in order to correct a small rounding error.

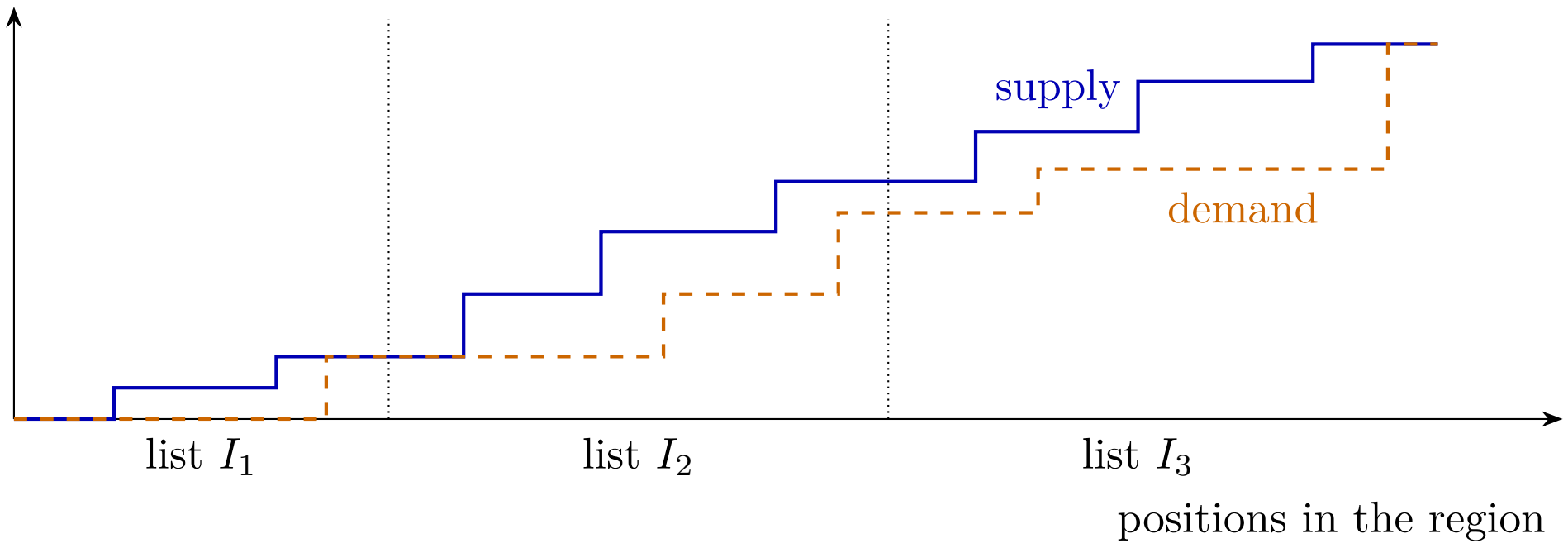
\begin{figure}[t]
\centering
\begin{tikzpicture}[x=1cm,y=1cm,>=Stealth]
\draw[->] (0,0)--(12.4,0) node[anchor=north east,yshift=-15pt] {\small positions in the region};
\draw[->] (0,0)--(0,3.3);
\foreach \x in {3,7} \draw[densely dotted] (\x,0)--(\x,3.2);
\node at (1.5,-0.3) {\small list $I_1$};
\node at (5,-0.3) {\small list $I_2$};
\node at (9,-0.3) {\small list $I_3$};
\draw[blue!70!black,thick] (0,0)--(0.8,0)--(0.8,0.25)--(2.1,0.25)--(2.1,0.5)--(3.6,0.5)--(3.6,1.0)--(4.7,1.0)--(4.7,1.5)--(6.1,1.5)--(6.1,1.9)--(7.7,1.9)--(7.7,2.3)--(9.0,2.3)--(9.0,2.7)--(10.4,2.7)--(10.4,3.0)--(11.4,3.0);
\draw[orange!80!black,thick,dashed] (0,0)--(2.5,0)--(2.5,0.5)--(5.2,0.5)--(5.2,1.0)--(6.6,1.0)--(6.6,1.65)--(8.2,1.65)--(8.2,2.0)--(11.0,2.0)--(11.0,3.0)--(11.4,3.0);
\node[blue!70!black,anchor=south east] at (9.0,2.35) {\small supply};
\node[orange!80!black,anchor=north west] at (9.1,1.95) {\small demand};
\end{tikzpicture}
\caption{Supply and demand in a region that consists of three lists. Within the region, only the total numbers have to be equal, but the demand must not exceed the supply at any point.}
\label{fig:supply}
\end{figure}

Fortunately, the ordinary agent does not mind which of these chores she receives in such a situation. We therefore combine consecutive lists into a \emph{region} if all of their chores belong to the same grade of the ordinary agents, and only balance the number of chores in each region. In return, we have to make sure that the requests within a region are served in the right order. Consider an initial segment of a region. The reference parts that have been removed leave a certain number of free positions in this segment, which we call the \emph{supply}. The \emph{demand} is the number of requests of ordinary agents with a deadline in this segment. The demand must not exceed the supply; see \cref{fig:supply}. This is difficult at the beginning of a region, where both numbers may be so small that there is no space for rounding errors.

To create some space, we allow each ordinary agent to postpone one of her requests to the end of a region, at a cost of at most~$1$. A bounded number of postponed requests is sufficient, and we use them in two places. First, in the proof of the analogue of \cref{lem:move}, we have to bound prices. Since a part may contain a large number of positions in a region, the determinants in Cramer's rule are not bounded by $F$ anymore. We show that it is nevertheless possible to reduce all prices to at most $F$ such that their proportions are almost preserved (\cref{lem:reduce}). The resulting error for each part is smaller than the largest price of one of its positions in a region, so it is paid for by the postponed request. Second, after rounding the fractional exchange, we have to discard some of the parts and pieces. We show that this can be done in the right proportions (\cref{lem:trim}), so that on average, at most one request of each remaining agent loses its position. This request can be postponed as well.

\subsection{Integer Utilities}\label{sec:integers}

If the utilities of an agent are integers, then a loss that amounts to less than $1$ is no loss at all. As we now show, this is the case in \cref{thm:arbitrary} as long as the maximin share is at most logarithmic in the number of agents. Combined with the lower bound of \citet{FeigeGrinberg2026lower}, this yields \cref{thm:integers}.

\begin{proof}[Proof of \cref{thm:integers}]
Let $\eps=C/\log n$ be the loss in \cref{thm:arbitrary}, and consider an allocation in which every agent is satisfied up to a loss of~$\eps$. Let $i$ be an agent whose utilities are integers, where $|\MMS_i|\le c\log n$, and let $A$ be her bundle. We may assume that $n$ is sufficiently large, since we can choose $c$ such that $c\log n<1$ otherwise, and that $\MMS_i\ne0$. Indeed, if $\MMS_i=0$, then all bundles are acceptable for agent~$i$: for goods, this has been shown in \cref{sec:prelim}, and for chores, it is clear because all chores have utility~$0$.

Consider a redistribution that shows that agent $i$ is satisfied up to a loss of~$\eps$, and let $\mu$ be the maximin share of an arbitrary group in \eqref{eq:group}. For goods, if $u_i(A)\ge2\MMS_i$, then $A$ is acceptable by \cref{lem:valuable}, applied to a leximin partition with $t=\MMS_i$. Otherwise, we have $\mu\le\frac1{1-\eps}u_i(A)\le4c\log n$, and therefore $\mu-u_i(A)\le\eps\mu\le4cC$. For chores, suppose that $u_i(A)<\mu$. Then $|\mu|<|u_i(A)|\le(1+\eps)|\MMS_i|\le2c\log n$, and therefore $\mu-u_i(A)=|u_i(A)|-|\mu|\le\eps|\mu|\le2cC$. In both cases, if $c<\frac1{4C}$, then the difference $\mu-u_i(A)$ is less than~$1$. As both numbers are integers, it follows that $u_i(A)\ge\mu$. Hence, $A$ is acceptable for agent~$i$. The second part of the theorem is due to \citet{FeigeGrinberg2026lower}.
\end{proof}

The proof does not require that \emph{all} agents have integer utilities. In every large population, all agents with integer utilities and small maximin shares can be satisfied exactly, while the loss of all other agents is $O(1/\log n)$.

%% file: sections/algorithm.tex
\section{Computing the Allocations}\label{sec:algorithm}

So far, we have only shown that fair allocations exist. In order to use them, we also have to compute them, and we would like to be able to explain to every agent why she is treated fairly. Neither of these tasks is easy given our proofs, which use objects such as leximin partitions that are hard to compute exactly. Moreover, even if an allocation is given, it is a computationally hard problem to decide whether it is fair; for MMS, this problem is coNP-complete \citep{GuptaSeetharaman2026}. We now show how to overcome both obstacles. For each agent, our algorithm also computes a redistribution, i.e., a distribution of the other items for which none of the groups that she belongs to could have divided its items more evenly.

\begin{theorem}\label{thm:algorithm}
The following holds for both goods and chores.
\begin{enumerate}[(a)]
\item There is a strongly polynomial-time algorithm that computes an allocation as in \cref{thm:arbitrary} and, for each agent, a redistribution that satisfies her up to a loss of $C/\log n$, provided that $n$ is sufficiently large.
\item There are a constant $c>0$ and a polynomial-time algorithm that computes an EGMMS allocation and a suitable redistribution for each agent whenever the utilities are integers and $|\MMS_i|\le c\log n$ for every agent~$i$. The algorithm does not need to know the utilities: it suffices if each agent can tell for any two bundles which of them she prefers, or that she is indifferent between them.
\item There is a polynomial-time algorithm that computes an EGMMS allocation and a suitable redistribution for each agent for every instance as in \cref{thm:scale}, where $n\ge n_0(B)$ for some number $n_0(B)\le2^{O(B^6)}$.
\end{enumerate}
\end{theorem}

Hence, the running time in part~(a) only depends on $n$ and~$m$, and not on the size of the utilities. Part~(b) shows that the agents do not even have to express their preferences in numbers, although \cref{thm:integers} relies on the assumption that the utilities are integers. This model was introduced by \citet{BuEtAl2024} for goods and studied by \citet{LinEtAl2026comparison} for chores, and \citet{LinEtAl2026} showed that for every constant $\eps>0$, $(1-\eps)$-MMS allocations of goods can be computed in this way if $n$ is sufficiently large. By contrast, the allocations in part~(b) satisfy each agent exactly, and with respect to every group. In parts~(b) and~(c), the running time is polynomial in $n$ and~$m$ as well.

We describe the main ideas behind \cref{thm:algorithm} here, and give the proof in \cref{app:algorithm}. As the loss is of order $1/\log n$, we can afford a running time that is exponential in the inverse of the loss. In particular, our algorithm can go through all possibilities whenever we have shown that there are at most $F\le n^{0.01}$ of them, and the linear programs and rounding steps in our proofs can be carried out efficiently as well. However, there are two steps that are not constructive. First, each agent starts with a partition that is leximin, i.e., as balanced as possible. For MMS, it would be sufficient to approximate the maximin share, for which \citet{Woeginger1997} presented an approximation scheme, but for EGMMS, we also have to make sure that no group of parts can be divided much more evenly. Second, we have used \cref{lem:count} to show that each of the last agents accepts many of the reference parts, but the proof of this lemma does not tell us which parts she accepts, let alone for which redistribution. For utilities on a fixed scale, both of these steps can be replaced by dynamic programs, because it suffices to consider parts with about the same number of items of each utility. We now explain how to proceed for arbitrary utilities.

\paragraph{Local improvements.}
We do not need a leximin partition for the first step. It is sufficient that no group of parts can be divided in such a way that every new part is better than the \emph{worst} part of the group by a certain constant. Therefore, we start with an arbitrary balanced partition, and repeatedly replace a group of parts that violates this condition. It is not obvious how such a group can be found, because there are exponentially many groups. In addition, the condition should still be satisfied if packets with the same label are permuted, so we have to look for groups that can be formed from the templates and packets in any combination.

\begin{figure}[t]
\centering
\begin{tikzpicture}[x=1cm,y=0.72cm,>=Stealth]
\begin{scope}
\foreach \i/\y in {0/1.1,3/2.1,5/2.9,6/3.5,7/4.0,8/4.6}{\filldraw[fill=blue!22] (0.58*\i,0) rectangle (0.58*\i+0.46,\y);}
\foreach \i/\y in {1/1.35,2/1.7,4/2.6}{\filldraw[fill=white] (0.58*\i,0) rectangle (0.58*\i+0.46,\y);}
\draw[densely dashed] (-0.25,1)--(5.35,1);
\draw[densely dashed] (-0.25,3)--(5.35,3);
\draw (-0.25,0)--(5.35,0);
\node[anchor=east] at (-0.3,1) {\small $t$};
\node[anchor=east] at (-0.3,3) {\small $t+O(1)$};
\end{scope}
\draw[->,thick] (5.85,2)--(6.95,2);
\begin{scope}[xshift=7.6cm]
\foreach \i/\y in {0/3.05,3/3.1,5/3.0,6/3.0,7/3.05,8/3.0}{\filldraw[fill=blue!22] (0.58*\i,0) rectangle (0.58*\i+0.46,\y);}
\foreach \i/\y in {1/1.35,2/1.7,4/2.6}{\filldraw[fill=white] (0.58*\i,0) rectangle (0.58*\i+0.46,\y);}
\draw[densely dashed] (-0.25,1)--(5.35,1);
\draw[densely dashed] (-0.25,3)--(5.35,3);
\draw (-0.25,0)--(5.35,0);
\end{scope}
\end{tikzpicture}
\caption{Improving a group. The heights of the bars represent the scores of the parts. The items of the group (shaded) can be divided into equally many parts above the upper line, so at least one part with a score of about $t$ disappears. All parts above the upper line can be included in the group. The difficulty is to select the other members of the group.}
\label{fig:groups}
\end{figure}
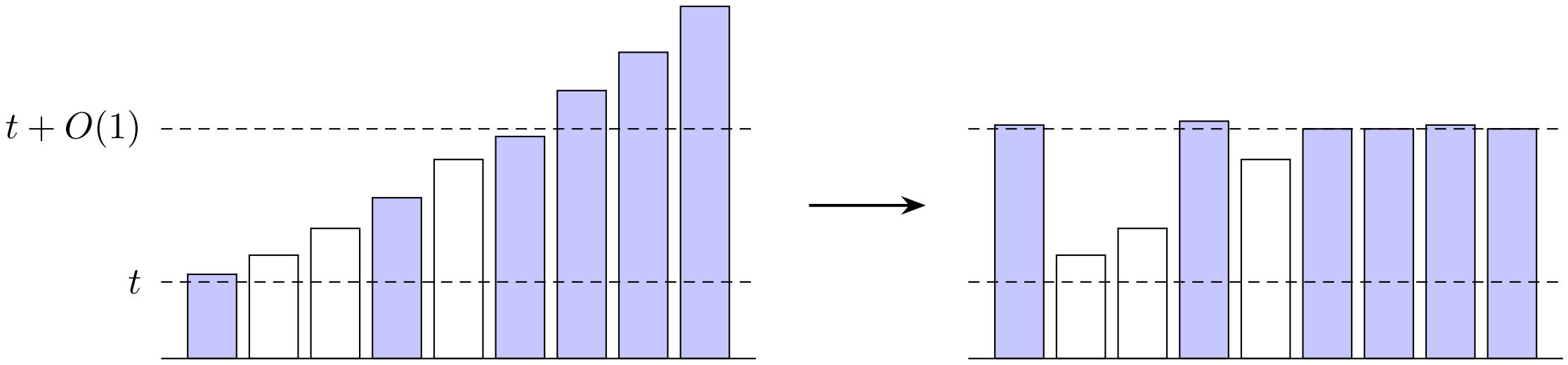

We make two observations. First, suppose that the worst part of the group has a score of about~$t$. If a part has a much higher score, then we can include it in the group without any disadvantage, because it is already good enough. Hence, we only have to select the members of the group with a score close to~$t$; see \cref{fig:groups} for an illustration. By considering the possible values of $t$ in increasing order, we obtain a partition with the desired property after a polynomial number of improvements. Second, we show that suitable templates and packets can be selected \emph{at the same time} as the new parts are formed. If the items were given, then dividing them as evenly as possible would be a classical scheduling problem on identical machines, for which \citet{JansenSingle2026} recently presented an approximation scheme whose running time is single-exponential in the inverse of the error. In our setting, the items have to be selected as well. For this purpose, we distribute the old pieces and the new parts among the leaves of a binary tree in such a way that they are approximately balanced at every node. If we build the selection from the leaves to the root, then it is sufficient to know a short summary at each node, which compares how many atoms of each grade have been selected and how many of them are needed, with the highest precision for the most valuable atoms. In total, there are only $n^{O(1)}$ possible summaries, so that all of them can be explored in polynomial time.

\paragraph{The last agents.}
For the second step, consider an agent and many parts that have about the same value for her. We mark half of these parts, and look for groups that contain a marked part and can be improved in the sense above. Whenever we find such a group, we replace its parts, and the marks of these parts disappear. The argument in the proof of \cref{lem:count} shows that this cannot happen to all marked parts unless there are many parts of a much higher value. Once there is no such group, the agent accepts each part that is still marked, and the current partition of the other items is a suitable redistribution.

\paragraph{Comparisons instead of utilities.}
Suppose that the utilities of an agent are positive integers and that her maximin share is~$B$. If she divides the items in a greedy manner, then each part is worth at most $2B$ to her, apart from parts that consist of a single valuable good. All other goods therefore have a utility in $\{1,\dots,2B\}$, and once we know the ranking of the goods, there are at most $2^{2B}$ possibilities for these utilities. If $B$ is at most a small constant times $\log n$, then we can go through all of them. For each possibility, we can check by dynamic programming whether it leads to the correct answer for \emph{every} comparison of two bundles. In this way, we find utilities that may be different from the true ones, but represent the preferences of the agent equally well.

%% file: sections/comparisons.tex
\section{Groups, Pairs, and Everyone}\label{sec:comparisons}

EGMMS implies both MMS, where an agent compares her bundle to the entire set of items, and EPMMS, where she compares it to the bundle of each other agent separately. Our results so far show that in a large population, the worst-case loss is of the same order for EGMMS and for MMS. In this section, we take a closer look at the differences between the three notions. We show that comparisons with groups of intermediate size can be the only reason why no EGMMS allocation exists (\cref{sec:groups}), and determine when this happens if all goods have similar values (\cref{sec:similar}). For few items, however, EGMMS and MMS allocations are guaranteed to exist up to asymptotically the same number of items (\cref{sec:pairs}).

\subsection{Groups of Intermediate Size}\label{sec:groups}

We start with a small example with six agents and $17$ goods. Three agents are of type~1 and three are of type~2, where agents of the same type have the same utility function. The utilities for the goods $x_0,\dots,x_4,y_0,\dots,y_4,z_0,\dots,z_4$ are shown in \cref{tab:example}. In addition, there are two \emph{premium goods} for which every agent has utility $358$.

\begin{table}[ht]
\centering
\setlength{\tabcolsep}{3.6pt}
\begin{tabular}{l@{\hspace{1.4em}}ccccc@{\hspace{1.4em}}ccccc@{\hspace{1.4em}}ccccc}
\toprule
&$x_0$&$x_1$&$x_2$&$x_3$&$x_4$&$y_0$&$y_1$&$y_2$&$y_3$&$y_4$&$z_0$&$z_1$&$z_2$&$z_3$&$z_4$\\
\midrule
Type 1&266&261&256&239&253&300&303&306&309&324&331&333&335&337&347\\
Type 2&266&261&256&239&253&300&302&304&306&316&331&334&337&340&355\\
\bottomrule
\end{tabular}
\caption{Six agents, three of each type, share these $15$ goods and two premium goods of utility $358$. There is an allocation that satisfies both MMS and EPMMS, but no EGMMS allocation.}
\label{tab:example}
\end{table}

\begin{example}\label{ex:six}
The MMS of each agent in this instance is $716$, i.e., the utility of the two premium goods. Indeed, since there are fewer than $18$ goods, some part of every partition contains at most two goods. On the other hand, any three goods have utility at least $239+253+256>716$. Hence, every allocation in which one agent receives the premium goods and every other agent receives three goods is MMS.

Moreover, one of these allocations satisfies EPMMS as well. We allocate $\{x_0,y_1,z_0\}$, $\{x_1,y_0,z_2\}$, and $\{x_4,y_4,z_1\}$ to the agents of type~1, and $\{x_2,y_2,z_3\}$, $\{x_3,y_3,z_4\}$, and the premium goods to the agents of type~2. \Cref{tab:redistributions} shows suitable redistributions for the agents who receive three goods. If the utility of a set in the redistribution exceeds the utility of the agent's own bundle by at most~$1$, then the goods in these two sets cannot be divided into two parts that are both better than her bundle. The only set in the table for which this does not apply is $\{x_2,z_0,z_1\}$. Together with $\{x_1,y_0,z_2\}$, we obtain goods with utilities $256$, $261$, $300$, $331$, $333$, and $335$ for an agent of type~1, and these cannot be divided into two parts with utility more than $896$ each. Indeed, each part would have to contain three goods, and the good with utility $335$ would need two partners with a total utility between $562$ and $584$, which do not exist. In comparisons with the premium goods, one of the two parts contains at most two goods, so it has utility at most~$716$ and is not better than her bundle. For the same reason, any redistribution into sets of three goods is suitable for the agent who receives the premium goods.
\end{example}

\begin{table}[ht]
\centering
\begin{tabular}{clcl}
\toprule
Type&Bundle&Utility&Redistribution (apart from the premium goods)\\
\midrule
1&$\{x_0,y_1,z_0\}$&900&$\{x_1,y_2,z_1\}_{900}$,\ $\{x_2,y_3,z_2\}_{900}$,\ $\{x_3,y_4,z_3\}_{900}$,\ $\{x_4,y_0,z_4\}_{900}$\\
1&$\{x_1,y_0,z_2\}$&896&$\{x_0,y_1,y_4\}_{893}$,\ $\{x_2,z_0,z_1\}_{920}$,\ $\{x_3,y_3,z_4\}_{895}$,\ $\{x_4,y_2,z_3\}_{896}$\\
1&$\{x_4,y_4,z_1\}$&910&$\{x_0,y_0,z_0\}_{897}$,\ $\{x_1,y_1,z_2\}_{899}$,\ $\{x_2,y_2,z_3\}_{899}$,\ $\{x_3,y_3,z_4\}_{895}$\\
2&$\{x_2,y_2,z_3\}$&900&$\{x_0,y_0,z_1\}_{900}$,\ $\{x_1,y_1,z_2\}_{900}$,\ $\{x_3,y_3,z_4\}_{900}$,\ $\{x_4,y_4,z_0\}_{900}$\\
2&$\{x_3,y_3,z_4\}$&900&$\{x_0,y_0,z_1\}_{900}$,\ $\{x_1,y_1,z_2\}_{900}$,\ $\{x_2,y_2,z_3\}_{900}$,\ $\{x_4,y_4,z_0\}_{900}$\\
\bottomrule
\end{tabular}
\caption{Redistributions for the EPMMS allocation in \cref{ex:six}. The subscripts are the utilities of the sets for the respective agent.}
\label{tab:redistributions}
\end{table}

An EGMMS allocation, on the other hand, does not exist. To obtain her MMS, every agent needs the premium goods or three goods, so exactly one agent receives the premium goods and every other agent receives three goods. Consider an agent who receives three goods, and an arbitrary redistribution of the other goods. Together with the four largest sets of the redistribution, she has at least $15$ goods, and every good from \cref{tab:example} that is missing is replaced by a more valuable premium good. As \cref{tab:redistributions} shows, she can divide the goods from \cref{tab:example} into five parts with utility $900$ each. Hence, she demands a utility of at least $900$. It turns out that these demands can only be satisfied if at least four of the five parts with three goods are given to agents of the same type, but there are only three agents of each type. We show this in a more general form.

Let $q\ge3$ be an integer, and let $(w_0,\dots,w_{q-1})=(0,1,\dots,q-2,U)$, where $U>\frac52(q-2)$. Moreover, let $H>3(U+q-3)$, and let $\Lambda$ be sufficiently large. We consider $3q$ goods $x_i,y_i,z_i$ for $i\in\{0,\dots,q-1\}$. For both types, the utility of $x_i$ is $\Lambda-H-2w_i-3w_{i+1}$, where $w_q=w_0$. The utilities of the other goods are
\[
\begin{aligned}
&y_i\colon\ \Lambda+3w_i,&&z_i\colon\ \Lambda+H+2w_i&&\text{for type 1, and}\\
&y_i\colon\ \Lambda+2w_i,&&z_i\colon\ \Lambda+H+3w_i&&\text{for type 2.}
\end{aligned}
\]
For $q=5$, $U=8$, $H=31$, and $\Lambda=300$, we obtain the utilities in \cref{tab:example}. An agent of type $1$ can divide these goods into the sets $\{x_i,y_{i+1},z_i\}$ and an agent of type $2$ can divide them into the sets $\{x_i,y_i,z_{i+1}\}$, where indices are taken modulo~$q$. All of these sets have utility exactly~$3\Lambda$. In other words, $x_i$ needs two goods to make up for its low utility, and the two types disagree on which one must have the higher index.

\begin{lemma}\label{lem:two-types}
Suppose that the goods $x_i,y_i,z_i$ with $i\in\{0,\dots,q-1\}$ are partitioned into $q$ sets of three goods each, and each set is assigned to a type for which its utility is at least $3\Lambda$. Then at least $q-1$ of the sets are assigned to the same type.
\end{lemma}

\begin{proof}
We first show that each set contains exactly one good of each kind. If a set contains more goods $x_i$ than goods $z_i$, then its utility is at most $3\Lambda-H-3+3U+3(q-2)<3\Lambda$, because each term $2w_i+3w_{i+1}$ is at least $3$, and the other two goods contribute at most $3U+3(q-2)$ by means of the numbers~$w_i$. Hence, each set contains at least as many goods $z_i$ as goods $x_i$. Since there are $q$ goods of both kinds, these numbers are equal for each set. As a set of three goods cannot contain two goods of both kinds, each set contains exactly one good $x_i$, one good $z_i$, and therefore also one good $y_i$.

The set $\{x_a,y_b,z_c\}$ has utility at least $3\Lambda$ if and only if $3w_b+2w_c\ge2w_a+3w_{a+1}$ in the case of type~1, and $2w_b+3w_c\ge2w_a+3w_{a+1}$ in the case of type~2. Consider first the good $x_{q-1}$, for which the right-hand side is equal to $2U$. Since $5(q-2)<2U$, its set must contain $y_{q-1}$ or $z_{q-1}$. For the good $x_{q-2}$, the right-hand side is equal to $3U+2(q-2)$. This is larger than $2U+3(q-2)$, so its set must contain $y_{q-1}$ if it is assigned to type~1, and $z_{q-1}$ if it is assigned to type~2. By symmetry, we may assume that the first case applies. Then the set of $x_{q-1}$ contains $z_{q-1}$.

We show for $a=q-2,q-3,\dots,0$ that the set of $x_a$ is $\{x_a,y_{a+1},z_a\}$ and that it is assigned to type~1. For $a=q-2$, the set contains $y_{q-1}$ and a good $z_c$ with $c\ne q-1$, and we need $2w_c\ge2(q-2)$, so $c=q-2$. For $a<q-2$, all goods $y_b$ with $b>a+1$ and all goods $z_c$ with $c>a$ belong to the sets considered before. Hence, $w_b\le a+1$ and $w_c\le a$. The right-hand side is equal to $5a+3$. For type 2, the left-hand side is at most $5a+2$, which is not sufficient. For type~1, it is at most $5a+3$, where equality only holds for $b=a+1$ and $c=a$. This proves the claim, and therefore $q-1$ sets are assigned to type~1.
\end{proof}

Hence, in every allocation in \cref{ex:six}, some agent is dissatisfied with respect to some group, although all agents can be satisfied with respect to everyone together and each individual.

\subsection{Goods of Similar Value}\label{sec:similar}

In \cref{ex:six}, the values of the goods differ by a factor of less than $\frac32$ for each agent. We now study such instances in general. This is a natural class of instances in which the number of items per agent, rather than the value of individual items, determines the maximin share. (For envy-freeness up to any good, a similar class has been considered by \citet{AmanatidisEtAl2021}.) We say that the goods are \emph{nearly equal} if $u_i(g)\le\frac32u_i(g')$ holds for every agent $i\in N$ and all $g,g'\in M$. By a \emph{type}, we mean a set of agents with the same utility function. The following theorem shows that MMS allocations always exist if there are fewer than $3n$ nearly equal goods, while the existence of EGMMS allocations depends on the number of types and their sizes.

\begin{theorem}\label{thm:nearly-equal}
Consider instances with $n$ agents and $m$ nearly equal goods, where $n\le m\le3n$. Let $t$ be the number of types, and let $p$ be the size of the largest type.
\begin{enumerate}[(a)]
\item If $m<3n$, then an MMS allocation always exists. If $m\le2n$, then an EGMMS allocation always exists.
\item If $m=2n+q$ with $1\le q\le\max\left\{\frac{\sqrt{8n}}3,\,p+1\right\}$, then an EGMMS allocation always exists.
\item If $m=2n+q$ with $q\le n$, where $q\ge p+2$ in the case $t=2$ and $q\ge p+2t-1$ in the case $t\ge3$, then an EGMMS allocation does not always exist. This holds for arbitrary sizes of the types.
\end{enumerate}
\end{theorem}

For two types, the theorem yields an exact answer: an EGMMS allocation is guaranteed to exist for up to $2n+p+1$ goods, but not for $2n+p+2$ goods. For a fixed number $t$ of types, the smallest number of goods without such a guarantee is $2n+\frac nt+O(t)$ in the worst case. Without any restriction on the types, we can divide the population evenly into about $\sqrt{n/2}$ types, and find that this number is $2n+\Theta(\sqrt n)$. In contrast, MMS is not affected by the number of types at all. In fact, if $q$ is at most one plus the total size of the three largest types, then there is even an allocation that satisfies both MMS and EPMMS.

The proof of \cref{thm:nearly-equal} can be found in \cref{app:nearly-equal}. We only explain here where the difference between MMS and EGMMS comes from. With $2n+q$ nearly equal goods, $n-q$ agents receive two goods each and the other $q$ agents receive three goods each. All agents agree on how to form pairs, namely, by combining the best good with the worst one, the second best good with the second worst one, and so on. However, they may have different opinions on how to form sets of three goods. For MMS, this is irrelevant, because the maximin shares are determined by the pairs. For EGMMS, an agent with three goods can compare herself with a group in which everyone has at least three goods, so the best way to form such sets becomes important. The guarantee in (b) is obtained in two different ways. If $q\le p+1$, then the triples can be chosen according to the preferences of the largest type, where the only other agent may choose first. If $q\le\frac{\sqrt{8n}}3$, then the number of triples of each agent is so small that some agent's triples are accepted by sufficiently many other agents. Part (c) is based on constructions as in \cref{lem:two-types}, where at least $p+1$ triples have to be given to agents of the same type.

In the counterexamples for \cref{thm:nearly-equal}, the utilities have to be large integers, so the loss is small. The next result determines the loss as a function of the number of goods. It shows that in contrast to the \emph{existence} of an exact allocation, the loss increases gradually.

\begin{theorem}\label{thm:loss-groups}
Let $t\ge2$ and $0<\eps\le\frac12$. Consider instances with $n$ agents of $t$ types and $2n+q$ goods with $q\le n$ such that for each agent, the utilities of any two goods differ by a factor of at most $1+\eps$. Let $D=q-\lceil\frac nt\rceil$. If $D\ge9t^2$, or if $t=2$ and $D\ge2$, then the smallest loss that can be guaranteed for EGMMS in the worst case is $\Theta(\eps\min\{\frac Dn,\frac1{\log n}\})$, where the constants only depend on~$t$.
\end{theorem}

For example, suppose that there are two types of equal size and $2n+q$ nearly equal goods with $q=\lceil\frac n2+\frac n{\log n}\rceil$. By \cref{thm:nearly-equal}, there is an MMS allocation, and as we will see in \cref{app:nearly-equal}, there is even an allocation that satisfies both MMS and EPMMS. Nevertheless, by \cref{thm:loss-groups}, the worst-case loss for EGMMS is $\Theta(1/\log n)$, i.e., groups of intermediate size alone can cause a loss that is as large as possible according to \cref{thm:arbitrary}. The proof of \cref{thm:loss-groups} is given in \cref{app:loss}.

\subsection{Few Items}\label{sec:pairs}

We finally consider instances in which the number of items is only slightly larger than the number of agents. If there are at most $n$ items, then every agent is satisfied if no one receives more than one item. \citet{Feige2026few} and \citet{EzraGarbuz2026} showed that $\Theta(\log n)$ additional items are possible for MMS. More precisely, MMS allocations always exist if there are at most $n+c\log n$ items, where $c$ is some positive constant, but not if there are $n+C\log n$ items, where $C$ is some larger constant. We determine the leading constant, and show that it is the same for EGMMS. Let $\varphi=\frac{1+\sqrt5}2\approx1.618$ be the golden ratio.

\begin{theorem}\label{thm:few-groups}
The following holds for goods as well as for chores.
\begin{enumerate}[(a)]
\item There is a constant $C$ such that for all $k\ge1$ and $n\ge(k+1)^C\varphi^k$, every instance with $n$ agents and at most $n+k$ items has an EGMMS allocation. Such an allocation and a suitable redistribution for each agent can be computed in polynomial time by an algorithm that only compares the utilities of bundles.
\item For all sufficiently large $n$, there is an instance with $n$ agents and $n+\log_\varphi n+O\bigl(\frac{\log n}{\log\log n}\bigr)$ items that does not have an MMS allocation.
\end{enumerate}
\end{theorem}

Hence, for both MMS and EGMMS, the smallest number of items for which an allocation may not exist is $n+(1+o(1))\log_\varphi n$. As we will see, it suffices to divide the $2k$ least valuable items among $k$ agents, who can be chosen freely from the entire population. Suppose that this is not possible. We show that each agent~$i$ then has two disjoint bundles $A_i$ and $B_i$ of these items such that for almost all pairs of agents $i$ and $j$, the bundle $A_j$ is \emph{not} contained in $A_i\cup B_i$. The question is therefore how large such a family of pairs can be. For example, we can arrange the $2k$ items in a row and choose disjoint pairs of consecutive items, which we call \emph{dominoes}. If $A_i$ consists of the first items and $B_i$ of the second items of the dominoes, then different arrangements of the dominoes yield different pairs, and for suitable families of arrangements, the condition above is satisfied. The number of arrangements is a Fibonacci number, which explains the golden ratio. \citet{KornerSimonyi1992} studied families of this kind and showed that this construction is essentially optimal. We use their construction for part~(b), and a probabilistic argument for part~(a).\footnote{A research note on the AFTD platform \citep{AFTD2026} considers goods with monotone utilities, and uses agents for whom the unions of certain bundles coincide. By contrast, our argument is based on the condition that one bundle is contained in the union of two others.} The proof is given in \cref{app:few}.

%% file: sections/conclusion.tex
\section{Conclusion}\label{sec:conclusion}

In this paper, we have studied epistemic groupwise maximin share fairness (EGMMS) in large populations. This fairness notion is demanding, because every agent compares herself with every group that she belongs to. We have determined the loss that is necessary in the worst case up to a constant factor for goods and chores. If the utilities are integers and the maximin shares are at most a small constant times the logarithm of the number of agents, or if the utilities are chosen from a fixed scale, then there is no loss at all. All of these allocations can be computed in polynomial time, together with an explanation for each agent why she is treated fairly. Interestingly, these guarantees are as strong as the best possible guarantees for MMS alone, even though each agent has exponentially many demands. Overall, our results indicate that a large population is helpful for fair division: while it introduces many additional comparisons, it also increases the chance that every bundle finds an agent who is satisfied with it.

Our work leaves several questions for future research. First, it would be interesting to determine the best possible constants in \cref{thm:arbitrary,thm:integers}. Second, for fixed scales, \cref{thm:integers} implies that the number $n_0(B)$ in \cref{thm:scale} has to grow at least exponentially with~$B$, while our upper bound is $2^{O(B^6)}$, and one can ask for the exact order of growth. Third, for $2n+q$ nearly equal goods and arbitrary types, \cref{thm:nearly-equal} determines the largest $q$ for which an EGMMS allocation is guaranteed to exist up to a constant factor, and it remains to find the leading constant. Finally, our lower bounds concern MMS and EGMMS, whereas it is open whether an EPMMS allocation exists for every instance \citep{FeldmanEtAl2026,CohenEtAl2026}. It would be natural to study this question for large populations.

%% file: sections/app_overview.tex
\section*{Overview of the Appendix}\label{app:overview}

\cref{app:reference,app:exchange-all,app:chores} contain the technical parts of the proof of our main result, \cref{app:algorithm} describes our algorithms, and \cref{app:nearly-equal,app:few} contain the proofs for \cref{sec:comparisons}. The last two appendices can be read independently of the others. They only require \cref{sec:prelim}, \cref{sec:comparisons}, and the statement of \cref{thm:integers}.

\begin{center}
\renewcommand{\arraystretch}{1.2}
\setlength{\tabcolsep}{5pt}
\begin{tabular}{@{}clll@{}}
\toprule
&Topic&Results&Page\\
\midrule
\ref{app:reference}&combining the partitions of two agents&\cref{lem:reference-goods}&\pageref{app:reference}\\
\ref{app:exchange-all}&exchanging bundles, completing the allocation&\cref{lem:move}, \cref{thm:arbitrary} for goods&\pageref{app:exchange-all}\\
\ref{app:chores}&chores&\cref{thm:arbitrary} for chores&\pageref{app:chores}\\
\ref{app:algorithm}&algorithms&\cref{thm:algorithm}&\pageref{app:algorithm}\\
\ref{app:nearly-equal}&goods of similar value&\cref{thm:nearly-equal,thm:loss-groups}&\pageref{app:nearly-equal}\\
\ref{app:few}&few items&\cref{thm:few-groups}&\pageref{app:few}\\
\bottomrule
\end{tabular}
\end{center}

%% file: sections/app_reference.tex
\section{\texorpdfstring{Proof of \cref{lem:reference-goods}}{Proof of Lemma \ref*{lem:reference-goods}}}\label{app:reference}

The main question in this proof is how the partitions of two candidates can be combined in such a way that each request is served at a position that is satisfactory not only for the donor of the part, but also for all other candidates who have a part that looks similar. The construction consists of the following steps.
\begin{itemize}
\item Each candidate divides her parts into \emph{major} and \emph{minor} parts, such that only a small fraction of the parts are minor and no minor part contains a position close to the end of a grade (\cref{app:minor}). The reference partition will consist of the major parts of the first donor and the minor parts of the second donor.
\item Each item in a part creates a request with a \emph{deadline} within the grade of the item. Some of the requests are deferred to later positions. This costs each part only a constant amount of utility, but it creates slack: in every initial segment of a grade that is not too short, there are more positions than deadlines (\cref{app:deadlines}).
\item We choose the two donors in such a way that whenever two of their grades end at nearby positions, these grades have the same index (\cref{app:aligned}). It is then possible to serve all requests of both donors, even if we move the ends of the grades slightly to the left. This enables us to describe the ends of the grades approximately (\cref{app:serving}).
\item We show that the approximate description of a part, i.e., its profile, only has $F$ possibilities, and that every candidate who fits the profile suffers a loss of at most $O(1)$ (\cref{app:profiles}).
\item Finally, we combine these results with the packets from \cref{sec:packets} (\cref{app:reference-proof}).
\end{itemize}

\subsection{Graded Partitions}\label{app:graded}

Since we will use the same construction for chores in \cref{app:chores}, we state explicitly which properties of the partitions $\cQ^i$ of the candidates are needed.
\begin{itemize}
\item The positions in $[h]$ are sorted from the best to the worst item, and we have $\log h=O(\frac sc)$.
\item Each candidate $i$ divides $[h]$ into consecutive \emph{grades} such that her utilities for two items in the same grade differ by at most~$1$. There are $O(\frac sk)$ \emph{ordinary} grades with parameter $k$ for each $k\in\{1,2,4,\dots,s\}$, and at most one \emph{special} grade, whose parameter is~$s^4$.
\item The special grade is divided into $O(s)$ cells of consecutive positions such that the utilities of two items in the same cell differ by at most~$\frac1s$. The items in the $j$th cell form batches of $a_j$ items each, where the last batch may be smaller, and we have $\sum_j\log(2+a_j)=O(s)$.
\item No batch is split among several parts of $\cQ^i$. If each item in a grade with parameter $k$ has weight $\frac1k$, then each part has weight $O(1)$. It contains $O(s)$ batches and $O(s^3)$ items in total. Moreover, each part has a nonnegative integer number of tokens, which is at most $s^2$, and the total number $l$ of tokens is the same for all candidates.
\end{itemize}

These conditions are satisfied for the partitions in \cref{sec:packets}. Indeed, $\log h\le\log(32sn)=O(\frac sc)$, and the bound on the numbers $a_j$ follows from $\sum_{r=1}^{s-1}\log(2+\frac sr)=O(s)$, since each of the $O(\log s)$ cells for utilities below $\frac1s$ contributes only $O(\log s)$. The remaining properties have been shown in \cref{lem:packets}(i). As mentioned in \cref{sec:packets}, we may choose which items of a cell form a batch. The following lemma shows that we can spread all batches evenly.

\begin{lemma}\label{lem:batches}
Suppose that a cell with $h'$ positions is divided into batches of prescribed sizes. We can assign the positions to the batches such that for each batch with $b$ items and each $r\in\{1,\dots,b\}$, the $r$th item of the batch has one of the local positions $\lfloor(r-1)\frac{h'}b\rfloor+1,\dots,\lceil r\frac{h'}b\rceil$ in the cell. The utility of the batch then differs from $b$ times the average utility of the items in the cell by at most~$\frac1s$.
\end{lemma}

\begin{proof}
We first assign the positions fractionally. The $r$th item of a batch with $b$ items receives a fraction of position $p$ that is equal to $\frac b{h'}$ times the length of the intersection of the intervals $((r-1)\frac{h'}b,r\frac{h'}b]$ and $(p-1,p]$. For each item, these fractions sum up to~$1$. For each position, each batch with $b$ items contributes $\frac b{h'}$, so the fractions sum up to $1$ as well. Hence, there is a bijection between the items and the positions that only uses pairs with a positive fraction, and it has the desired property.

For the second statement, both the utility of the $r$th item and the average utility in the interval $((r-1)\frac{h'}b,r\frac{h'}b]$ lie between the utilities at the two ends of this interval. As the utilities are nonincreasing along the cell, the sum of the differences between the two ends over all $r$ is at most the difference between the first and the last utility in the cell, which is at most~$\frac1s$.
\end{proof}

From now on, we assume that all batches are spread evenly in this way.

\subsection{Major and Minor Parts}\label{app:minor}

Let $L=s^{18}$ and $\rho=\frac1L$. Each candidate will choose about $\rho n$ of her parts as minor parts. The \emph{ends} of a candidate are the positions $0=x_0<x_1<\dots<x_q=h$ such that her grades are the sets $\{x_r+1,\dots,x_{r+1}\}$ for $r\in\{0,\dots,q-1\}$. We call this set the $r$th grade, and denote its parameter by $k_r$. Note that $q=O(s)$.

We divide the positions into \emph{blocks} of $L$ consecutive positions, where the first and the last block may be shorter, and let $\tau(x)=\lfloor\frac{x+u}L\rfloor$ be the index of the block of position~$x$. Here, the offset $u\in\{0,\dots,L-1\}$ is chosen as follows. Let $R=s^{14}$. If $u$ is chosen at random, then the probability that a given position has distance at most $2R$ from the boundary of a block is $O(R/L)=O(s^{-4})$. Hence, we can choose $u$ in such a way that for at least half of the candidates, all ends have a distance of more than $2R$ from the boundaries of the blocks. We only keep these candidates.

For each candidate, we exclude all parts that contain a position in the block of one of her ends $x_r$ or in one of the two neighboring blocks. These at most $O(sL)$ parts will be major. Let $\sigma_r$ be the number of positions in the $r$th grade that belong to excluded parts, multiplied by~$\rho$. Since each part has weight $O(1)$, we have $\sum_{r=0}^{q-1}\frac{\sigma_r}{k_r}\le\rho\cdot O(sL)=O(s)$.

\begin{lemma}\label{lem:minor}
Each candidate can choose her minor parts among the parts that have not been excluded in such a way that the following holds.
\begin{enumerate}[(i)]
\item The number of minor parts differs from $\rho n$ by $O(s)$, and the total number of tokens in minor parts differs from $\rho l$ by $s^{O(1)}$.
\item For $1\le b\le x_{r+1}-x_r$, let $U_r(b)$ be the number of the first $b$ positions of the $r$th grade that do not belong to excluded parts, and let $N_r(b)$ be the number of the first $b$ positions of the $r$th grade that belong to minor parts. Then $N_r(b)=\rho\,U_r(b)+O(k_r\log^3(2+\rho b))$, and for $b=x_{r+1}-x_r$, the error is only $O(k_r)$.
\end{enumerate}
\end{lemma}

\begin{proof}
We apply \cref{lem:subset} with $\lambda(Q)=\rho$ for each part $Q$ that has not been excluded. We consider the following functions of~$Q$, whose weights are multiplied by a sufficiently small constant: the constant~$1$, with weight~$1$; the number of tokens, with weight~$s^{-2}$; the number of positions in the $r$th grade, with weight~$\frac1{k_r}$; and, for each integer $a\ge0$ and each set of the form $\{x_r+2^aLj+1,\dots,x_r+2^aL(j+1)\}$ that is contained in the $r$th grade, the number of positions in this set, with weight $\frac1{k_r(a+1)^2}$. For each value of $a$, each position belongs to at most one of these sets. As each part has weight $O(1)$, the condition of the lemma is satisfied. The excluded parts contain $O(sL)\cdot s^2$ tokens, so the statements on the number of minor parts, on the tokens, and on entire grades follow. For the estimate of $N_r(b)$, let $j$ be the largest integer with $jL\le b$. The first $jL$ positions of the grade can be divided into sets as above such that each value of $a\le\log_2(1+\rho b)$ occurs at most once. The error for these positions is therefore at most $O(k_r)\sum_{a\le\log_2(1+\rho b)}(a+1)^2=O(k_r\log^3(2+\rho b))$. If we increase $j$ by~$1$, then $\rho jL$ increases by $1$, so the claim follows because $N_r$ and $U_r$ are nondecreasing. (If fewer than $L$ positions of the grade are left, then we use the statement for the entire grade.)
\end{proof}

For $r\in\{0,\dots,q\}$, let $M_r$ be the number of the first $x_r$ positions that belong to minor parts. As a fraction of about $\rho=\frac1L$ of the positions belongs to minor parts, $M_r$ is close to the index $\tau(x_r)$ of the block of~$x_r$. Let $G_r=M_r-\tau(x_r)$ be the difference. We have $G_0=0$, and by \cref{lem:minor}, $M_{r+1}-M_r=\rho(x_{r+1}-x_r)-\sigma_r+O(k_r)$, so
\begin{equation}\label{eq:excess}
|G_{r+1}-G_r|=O(k_r+\sigma_r)=O(w_r^9),\quad\text{where }w_r=1+\bigl\lceil k_r^{1/8}\bigr\rceil+\Bigl\lceil\frac{\sigma_r}{k_r}\Bigr\rceil.
\end{equation}
We also set $w_q=1$. Since there are $O(\frac sk)$ grades with parameter $k\le s$, and since the numbers $\frac{\sigma_r}{k_r}$ sum up to $O(s)$, the positive integers $w_0,\dots,w_q$ sum up to~$O(s)$. In particular, $|G_r|=O(s^9)$ for all~$r$.

We claim that at least a fraction of $e^{-O(s)}$ of the candidates agree on the parameters of all grades and on whether they are ordinary or special, on the integers $w_r$ and $G_r$ for all $r$, on the number of minor parts, and on the total number of tokens in minor parts. Indeed, there are $e^{O(s)}$ sequences of positive integers with sum~$O(s)$. If $w_0,\dots,w_q$ are given, then $k_r\le w_r^8$ and \eqref{eq:excess} leave at most $w_r^{O(1)}$ possibilities for $k_r$ and $G_{r+1}-G_r$, and the product of these numbers is $e^{O(s)}$ as well. The remaining two numbers have at most $s^{O(1)}$ possibilities by \cref{lem:minor}(i). Let $\mathcal C_1$ be a set of candidates who agree in this way.

\subsection{Deadlines}\label{app:deadlines}

We now consider a candidate in $\mathcal C_1$, one of her grades with parameter~$k$, and one of the two \emph{sides}, i.e., either all of her major parts or all of her minor parts. Each item in the grade that belongs to a part on this side creates a request. A request has a deadline, which is a positive integer~$b$ or~$\infty$. The deadline $b$ means that the request has to be served by one of the first $b$ positions of the grade, and the deadline $\infty$ means that it can be served by any position of the grade.

Suppose that we used the position of each item in the grade as its deadline. Then the requests on the two sides together would have exactly $b$ deadlines among the first $b$ positions of the grade, for each~$b$. If the minor parts are then replaced by the minor parts of another candidate, whose grades end at different positions, some of these deadlines could no longer be met. We therefore need some slack. To this end, we divide the grade into cells, and let a certain fraction of the requests in each cell wait for the next cells, where the fraction decreases with the number of cells that they have to wait.

If the grade is ordinary, then we divide its range of utilities into $k$ intervals of length $\frac1k$, and call the corresponding sets of consecutive positions \emph{cells}. Some cells may be empty. For uniform notation, we regard each item of an ordinary grade as a batch that consists of one item, and set $a_j=1$ for each cell~$j$. If the grade is special, then its cells and batches have been defined above. Hence, if an item is exchanged for an item at most $d$ cells later, then the loss of utility is at most $\frac{d+1}k$ in an ordinary grade, and at most $\frac{d+1}s$ in the special grade.

\begin{lemma}\label{lem:deferrals}
For each side, we can assign a power of two $d(B)\in\{1,2,4,\dots\}$ to each batch $B$ such that the following holds.
\begin{enumerate}[(i)]
\item Consider a grade with $T$ cells, and suppose that a cell contains $n'$ batches on this side. For each power of two $d<2T$, at least $\lfloor n'/d^2\rfloor$ of these batches satisfy $d(B)\ge d$.
\item For each part, the sum of $\frac{d(B)}k$ over the items in ordinary grades, where $k$ is the respective parameter, and of $\frac{d(B)}s$ over the batches in the special grade is~$O(1)$.
\end{enumerate}
\end{lemma}

\begin{proof}
We first consider ordinary grades. For each ratio $\delta\in\{1,\frac12,\frac14,\dots,\frac1s\}$, we consider all cells in ordinary grades with parameter $k\ge\frac1\delta$, let $d=\delta k$, and select $\lfloor n'/d^2\rfloor$ of the $n'$ batches in each of these cells. If all batches in a cell were selected with the same fraction, then this fraction would be at most~$\frac1{d^2}$. By the integrality theorem for network flows, we can select the batches in such a way that for each part, the number of selected batches is at most the sum of these fractions, rounded up. Let $d(B)$ be the largest $d$ for which $B$ has been selected. This number exists, since all batches are selected for $d=1$. Then (i) holds, and the sum in (ii) for the ordinary grades is at most
\[
\sum_{\text{items}}\ \sum_{d=1,2,4,\dots}\frac1{d^2}\cdot\frac dk+\sum_{\delta}\delta\le2\sum_{\text{items}}\frac1k+2=O(1).
\]
For the special grade, we proceed in the same way for each $d$ separately. As each part contains $O(s)$ batches and $T=O(s)$, the sum in (ii) for the special grade is at most $\sum_d\frac ds(\frac{O(s)}{d^2}+1)=O(1)$.
\end{proof}

We now define the deadlines. Let $\zeta=s^{-30}$ and $\alpha=\frac1{64}$. Let $T$ be the number of cells in the grade, let $h_j$ be the number of positions in the $j$th cell, and let $b_t=h_1+\dots+h_t$ be the end of the $t$th cell. We round $b_t$ down to a multiple of a power of two that depends on
\[
\lambda_t=\alpha\sum_{j=1}^t\frac{h_j}{a_j(1+t-j)^4}.
\]
More precisely, let $e_t=\lfloor\log_2\max\{1,\lambda_t,\frac\zeta8b_t\}\rfloor$ and $p_t=2^{e_t}\lfloor b_t/2^{e_t}\rfloor$. In the special grade, we replace $p_t$ by $\max\{p_1,\dots,p_t\}$ afterwards. We also set $b_0=\lambda_0=p_0=0$. In all cases, $(1-\frac\zeta8)b_t-\lambda_t\le p_t\le b_t$. Consider a batch $B$ with $a$ items in the $j$th cell. Its \emph{last} item receives the deadline $p_{j+d(B)}$ if $j+d(B)<T$, and $\infty$ otherwise. If $a\ge2$, then for $1\le r<a$, the $r$th item receives the deadline
\begin{equation}\label{eq:inner}
\left\lceil p_{j-1}+\tfrac{r+1}a(p_j-p_{j-1})\right\rceil.
\end{equation}
By \cref{lem:batches}, the $r$th item belongs to the $r$th of $a$ sections of the cell, so this deadline is about one section later than necessary. In total, each batch loses little utility because of its first $a-1$ items, and only the last item may have to wait for a later cell.

\begin{lemma}\label{lem:counts}
For each integer $b\ge1$, let $a(b)$ be the number of requests on the given side of the grade with a deadline of at most~$b$. Then the following holds.
\begin{enumerate}[(i)]
\item If $b\le R$, then $a(b)\le b$. For all $b$, we have $a(b)\le(1+2\zeta)b$.
\item On the minor side, $a(b)\le(1+2\zeta)\rho b+O(k\log^3(2+\rho b))$.
\item Every item whose deadline is at most $b$ is one of the first $2b$ items of the grade.
\end{enumerate}
\end{lemma}

\begin{proof}
Let $t<T$ be the largest index with $p_t\le b$, which may be~$0$. We first bound the number of requests from the first $t$ cells with a deadline of at most~$b$. Let $H_j$ be the number of items in the $j$th cell on the given side, and let $n_j\ge H_j/a_j$ be the number of batches of these items. For $j\le t$, let $r=1+t-j$, and let $d\in[r,2r)$ be a power of two. By \cref{lem:deferrals}(i), at least $\lfloor n_j/d^2\rfloor$ of these batches have $d(B)\ge d\ge r$, so the deadline of their last item is $\infty$ or $p_{t'}$ with $t<t'<T$. It is larger than $b$ by the choice of~$t$. If $n_j\ge d^2$, then $\lfloor n_j/d^2\rfloor\ge\frac{n_j}{8r^2}\ge\frac{\alpha n_j}{r^4}$. Otherwise, we have $\frac{\alpha n_j}{r^4}\le\frac{4\alpha}{r^2}$. In both cases, $\lfloor n_j/d^2\rfloor\ge\frac{\alpha H_j}{a_jr^4}-\frac{4\alpha}{r^2}$. Since $\sum_{r\ge1}\frac{4\alpha}{r^2}<\frac14$, the number of requests from the first $t$ cells with a deadline of at most $b$ is at most
\begin{equation}\label{eq:first-cells}
\sum_{j=1}^t\left(1-\frac\alpha{a_j(1+t-j)^4}\right)H_j+\frac14\le b_t-\lambda_t+\frac14.
\end{equation}

Any other request with a deadline of at most $b$ must belong to an item in the $(t+1)$st cell of the special grade that is not the last one in its batch, because the numbers $p_t$ are nondecreasing in the special grade. Let $v$ be the maximum of $\frac ra h_{t+1}$ over all of these items, where the item is the $r$th item in a batch with $a$ items, and let $v=0$ if there is no such item. For each of the batches, the number of such items is at most $\frac{va}{h_{t+1}}$, so there are at most $v$ of them in total. Moreover, by \cref{lem:batches}, all of them belong to the first $\lceil v\rceil$ positions of the cell.

We claim that $(1-\frac\zeta8)(b_t+v)\le b+\lambda_t$. If $v=0$, then this follows from $(1-\frac\zeta8)b_t-\lambda_t\le p_t\le b$. Otherwise, let $\frac rah_{t+1}=v$ be attained by an item as above. By \eqref{eq:inner}, the lower bounds on $p_t$ and~$p_{t+1}$ from above, and $\lambda_{t+1}\le\lambda_t+\alpha\frac{h_{t+1}}{a_{t+1}}$, we have
\[
b\ge p_t+\tfrac{r+1}a(p_{t+1}-p_t)\ge(1-\tfrac\zeta8)\left(b_t+\tfrac{r+1}ah_{t+1}\right)-\lambda_t-\alpha\frac{h_{t+1}}{a_{t+1}}.
\]
As $a\le a_{t+1}$ and $\alpha<1-\frac\zeta8$, this implies the claim. Since $\lambda_t\le\alpha b_t$, it follows that $b_t+v\le2b$, which proves~(iii). Furthermore, by \eqref{eq:first-cells} and the claim,
\[
a(b)\le b_t-\lambda_t+\tfrac14+v\le\left(1-\tfrac\zeta8\right)^{-1}(b+\lambda_t)-\lambda_t+\tfrac14\le(1+\tfrac\zeta4)b+\tfrac14.
\]
If $\zeta b\ge1$, then this is at most $(1+2\zeta)b$. Otherwise, it is less than $b+1$, so $a(b)\le b$. This is the case for $b\le R$, since $\zeta R<1$. Hence, (i) holds.

For (ii), we use \cref{lem:minor}(ii) for the first $t$ cells together and for each of these cells. The left-hand side of \eqref{eq:first-cells} is a combination of the corresponding numbers of items on the minor side, where the coefficients of the individual cells have a bounded sum. Therefore, it is at most $\rho(b_t-\lambda_t)+O(k\log^3(2+\rho b))$. By the same equation, the first $\lceil v\rceil$ positions of the $(t+1)$st cell contain at most $\rho\lceil v\rceil+O(k\log^3(2+\rho b))$ items on the minor side. As above, the inequality $(1-\frac\zeta8)(b_t+v)\le b+\lambda_t$ implies that the sum is at most $(1+2\zeta)\rho b+O(k\log^3(2+\rho b))$.
\end{proof}

So far, we have only created slack for initial segments of a grade that consist of several cells. To obtain slack within the first cells, we defer some more requests to the end of the grade. Let $C_3$ be an integer such that every part has weight at most~$C_3$. We sort the requests in the grade on the given side by their deadlines, and divide them into groups of $2C_3k$ consecutive requests, where the last group may be smaller. From each complete group of each grade, we select one request and change its deadline to~$\infty$. We can choose these requests in such a way that at most one of them belongs to each part. Indeed, if each group distributes a weight of $1$ equally among its requests, then each part receives a total weight of at most~$\frac12$, so the claim follows from Hall's theorem. After this change, the number of requests in the grade on the given side with a deadline of at most $b$ is at most
\begin{equation}\label{eq:extra}
a(b)-\left\lfloor\frac{a(b)}{2C_3k}\right\rfloor\le\left(1-\frac{c_1}k\right)a(b)+1,\quad\text{where }c_1=\frac1{2C_3}.
\end{equation}

Finally, we define the \emph{charge} of each request, which is an upper bound on the loss of utility that this request may cause later. The charge of an item in an ordinary grade with parameter $k$ is $\frac{1+d(B)}k$, where $B$ is the batch that consists of this item. In the special grade, the charge of the last item of a batch $B$ is $\frac{d(B)+5}s$, and the charge of every other item is~$s^{-4}$. If the deadline of a request has been changed to $\infty$ in the last step, then we increase its charge by~$1$. Since the weight of each part is $O(1)$, \cref{lem:deferrals}(ii) implies that the total charge of each part is~$O(1)$.

\subsection{Two Donors with Aligned Grades}\label{app:aligned}

We next choose the two donors. If the ends of two grades of different donors are close to each other, then it is important that their indices agree. We begin with a general statement on increasing sequences. We say that two increasing sequences $t_1<\dots<t_d$ and $t'_1<\dots<t'_d$ are \emph{aligned} if $t_a=t'_b$ implies $a=b$, i.e., every common element has the same index in both sequences.

\begin{lemma}\label{lem:aligned}
Among more than $128^d$ different increasing sequences of length $d$ in a totally ordered set, there are always two that are aligned.
\end{lemma}

Note that the bound does not depend on the size of the ordered set. If we choose an index for each element independently and uniformly at random, then the indices are correct for a given sequence with probability $d^{-d}$, and two sequences for which all indices are correct are aligned. This argument, which we have used in the proof of \cref{lem:compatible}, yields the lemma with $d^d$ instead of~$128^d$. In this form, the lemma is a special case of an inequality of \citet{Tuza1989} on set systems, which belongs to a line of work that started with \citet{Bollobas1965} and does not refer to an order. For the stronger bound, we take the order into account by means of a suitable positive semidefinite matrix.

\begin{proof}
Let $\mathcal T$ be a set of increasing sequences of length $d$ such that no two of them are aligned. For $I=\{i_1<\dots<i_k\}\subseteq[d]$, let $i_0=0$ and $i_{k+1}=d+1$, and define
\[
W(I)=\frac{128^k}{(d+1)^2}\prod_{j=0}^k(i_{j+1}-i_j)^2.
\]
We have $W(\emptyset)=1$ and $W([d])\le128^d$. For $T\subseteq[k]$, let $I_T=\{i_j:j\in T\}$. For two sets $I,J\subseteq[d]$ of the same size $k$, let $K(I,J)=\sum_T(-1)^{k-|T|}\,W(I_T)$, where the sum ranges over all $T\subseteq[k]$ with $I_T=J_T$. By inclusion--exclusion, the sum of $K(I_U,J_U)$ over all $U\subseteq[k]$ is equal to $W(I)$ if $I=J$, and to $0$ otherwise.

For a set $X$ of elements of a sequence $t\in\mathcal T$, let $I_X(t)$ be the set of their indices in~$t$. Consider two sequences $t,t'\in\mathcal T$ with set $V$ of common elements. If $t\ne t'$, then they are not aligned, so $I_V(t)\ne I_V(t')$. Hence, the sum of $K(I_X(t),I_X(t'))$ over all $X\subseteq V$ is equal to $W([d])$ if $t=t'$, and to $0$ otherwise. By adding up over all pairs of sequences, we find that $|\mathcal T|\,W([d])$ is equal to the sum of $K(I_X(t),I_X(t'))$ over all sets $X$ and all $t,t'\in\mathcal T$ containing~$X$. The set $X=\emptyset$ contributes $|\mathcal T|^2$ to this sum. We claim that for each $k\ge1$, the matrix $(K(I,J))_{|I|=|J|=k}$ is positive semidefinite. Then the contribution of every other set $X$ is nonnegative, and we obtain $|\mathcal T|\le W([d])\le128^d$, as desired.

To prove the claim, we fix $k$, and for $R\subseteq[k]$, we consider the matrix with entries
\[
M_R(I,J)=\begin{cases}\dfrac{W(I_{[k]\setminus R})}{\sqrt{W(I)W(J)}}&\text{if }I_{[k]\setminus R}=J_{[k]\setminus R},\\[2ex]0&\text{otherwise}.\end{cases}
\]
Since $K(I,J)=\sqrt{W(I)W(J)}\,\sum_{R\subseteq[k]}(-1)^{|R|}M_R(I,J)$, it suffices to show that $\sum_{R\subseteq[k]}(-1)^{|R|}M_R$ is positive semidefinite. We write $X\preceq Y$ if $Y-X$ is positive semidefinite, and use two properties of these matrices.

First, $0\preceq M_R\preceq8^{-|R|}M_\emptyset$, where $M_\emptyset$ is the identity matrix. To see this, we partition the index sets into classes according to $I_{[k]\setminus R}$. On each class, $M_R$ has the form $vv^\top$ with $v_I^2=W(I_{[k]\setminus R})/W(I)$, so its largest eigenvalue is the maximum of $\sum_Iv_I^2$ over all classes. If $R$ contains $q$ consecutive indices between two elements with distance $g$ that are fixed, then these indices contribute the factor
\[
128^{-q}\,g^2\sum_{g_0+\dots+g_q=g}\ \prod_{j=0}^qg_j^{-2}\le\left(\frac{16}{128}\right)^q=8^{-q}
\]
to this sum, where the numbers $g_j$ are positive integers. Indeed, for $q=1$, the larger one of $g_0$ and $g_1$ is at least $g/2$, so the sum is at most $2\cdot\frac4{g^2}\sum_{a\ge1}a^{-2}\le16g^{-2}$, and the general case follows by induction.

Second, if no element of $R$ is equal or adjacent to an element of $R'$, then $M_RM_{R'}=M_{R\cup R'}=M_{R'}M_R$. This holds because the elements with indices in $R$ and in $R'$ can be changed independently of each other, and $W(I_{[k]\setminus(R\cup R')})/W(I)$ is the product of the corresponding ratios for $R$ and~$R'$.

For $j\in\{0,\dots,k\}$, let $Z_j=\sum_{R\subseteq[j]}(-1)^{|R|}M_R$, and let $Z_{-1}=Z_0=M_\emptyset$. By distinguishing how many consecutive indices up to $j$ belong to $R$, we obtain $Z_j=Z_{j-1}+\sum_{r=1}^j(-1)^rM_{\{j-r+1,\dots,j\}}Z_{j-r-1}$. We show by induction that $Z_j\succeq\frac12Z_{j-1}\succeq0$ for $j\ge1$. By the second property, the two matrices in each product commute, so the product is positive semidefinite. By the first property and the induction hypothesis, $M_{\{j-r+1,\dots,j\}}Z_{j-r-1}\preceq8^{-r}Z_{j-r-1}\preceq8^{-r}2^rZ_{j-1}=4^{-r}Z_{j-1}$. Therefore, $Z_j\succeq\bigl(1-\sum_{r\text{ odd}}4^{-r}\bigr)Z_{j-1}=\frac{11}{15}Z_{j-1}\succeq\frac12Z_{j-1}$. In particular, $Z_k$ is positive semidefinite, which proves the claim.
\end{proof}

We apply this lemma to a classification of the candidates that describes the ends of their grades at different scales. Recall that all candidates in $\mathcal C_1$ have the same number $q$ of grades and agree on the integers $k_r$, $w_r$, and~$G_r$.

\begin{lemma}\label{lem:aligned-ends}
For every constant $C_2\ge1$, there is a number $n'\le e^{O(s)}$ such that every set of more than $n'$ candidates in $\mathcal C_1$ contains two different candidates with the following property in either order. Let $x_0,\dots,x_q$ be the ends of the first candidate, let $y_0,\dots,y_q$ be the ends of the second candidate, and define $M_r$ and $M'_r$ accordingly. For $r\in\{0,\dots,q\}$, let $r'$ be the largest index with $\tau(y_{r'})\le\tau(x_r)$.
\begin{enumerate}[(i)]
\item If $\tau(y_{r'})=\tau(x_r)$, then $M'_{r'}=M_r$.
\item Otherwise, let $W$ be the sum of the integers $w_j$ over all indices $j$ from $r$ to $r'$, in either direction. Then $\tau(x_r)-\tau(y_{r'})>C_2W^{48}$, $|G_r-G_{r'}|=O(W^9)$, and $k_{r'}\le W^8$, where the constant in the second bound does not depend on~$C_2$.
\end{enumerate}
\end{lemma}

In other words, if two ends belong to the same block, then both candidates have the same number of minor items before this block. If two ends belong to different blocks, then the number of blocks between them is large compared with the difference between their indices, where the grades are counted according to their parameters.

\begin{proof}
For a candidate, let $t_r=\tau(x_r)$ for $r\in\{0,\dots,q\}$. We examine these integers at different scales. For a set $A$ of consecutive indices, let $W(A)=\sum_{r\in A}w_r$ and $P(A)=\lceil C_2W(A)^{48}\rceil$. We divide the integers into \emph{boxes} of $100|A|^2P(A)$ consecutive integers. The offset of this division is chosen uniformly at random, independently for each set $A$, and it is the same for all candidates.

Each candidate defines a tree of index sets as follows. The root is the set $\{0,\dots,q\}$. Consider a set $A$ in the tree. If the integers $t_r$ with $r\in A$ occupy at least two boxes, then the children of $A$ are the sets of indices that belong to the same box. If all of them belong to the same box, then let $a$ be the \emph{median} of $A$, i.e., the smallest index in $A$ such that the integers $w_r$ with $r\in A$ and $r\le a$ sum up to at least $\frac12W(A)$. In this case, the children of $A$ are the sets of the smaller and of the larger indices in $A$, as long as they are nonempty. Since every set in the tree has at least two children or loses an index, the tree has $O(s)$ nodes. We say that the candidate is \emph{suitable} if for each set $A$ in the tree, all integers $t_r$ with $r\in A$ have distance more than $P(A)$ from the boundaries of the boxes. For each set, this happens with probability at least $\frac12$, even if the choices for the preceding sets are given. Hence, each candidate is suitable with probability at least $e^{-O(s)}$, and we can fix the offsets in such a way that at least a fraction of $e^{-O(s)}$ of the candidates in the given set are suitable.

We classify the suitable candidates according to the tree and, for each set $A$ in the tree for which only one box is occupied, the positions of $t_a$ and, if $a+1\in A$, of $t_{a+1}$ in the box, where $a$ is the median of~$A$. There are $e^{O(s)}$ possible trees. For each set $A$, there are at most $W(A)^{O(1)}$ possibilities for the two positions, since $|A|\le W(A)$. In order to bound the product of these numbers, we distribute $\log(1+W(A))$ equally among the $W(A)$ units of weight in~$A$. Whenever a unit belongs to several sets with a single box, the weight of these sets decreases by a factor of at least $2$ from one set to the next. Hence, each unit receives a total of~$O(1)$, and as there are $\sum_rw_r=O(s)$ units, the number of classes is~$e^{O(s)}$.

For each candidate, we go through the sets of the tree in a fixed order, and list the occupied boxes for each set from left to right. If we order the boxes by their set first, then this is an increasing sequence of length $O(s)$, and the length is the same for all candidates in the same class. By \cref{lem:aligned}, if the given set contains sufficiently many candidates, then two of them belong to the same class and have aligned or equal sequences. We show that they satisfy the conclusion of the lemma. Let $t_r=\tau(x_r)$ and $t'_r=\tau(y_r)$, and let $r$ and $r'$ be as in the statement. We start at the root and move down the tree as long as the current set $A$ contains $r$ and~$r'$.

\emph{Different boxes.} If $t_r$ and $t'_{r'}$ belong to different boxes, then their difference is larger than $P(A)\ge C_2W(A)^{48}\ge C_2W^{48}$, because both of them have distance more than $P(A)$ from the boundaries. The other two bounds in (ii) follow from \eqref{eq:excess} and from $k_{r'}\le w_{r'}^8$. Note that $r'<q$ in this case, since $\tau(y_q)=\tau(h)=\tau(x_r)$ otherwise.

\emph{Same box, several boxes occupied.} As the two sequences are aligned, the box has the same index among the occupied boxes for both candidates. Hence, $r$ and $r'$ belong to the same child of $A$, and we continue with this child.

\emph{Same box, only one box occupied.} Let $a$ be the median. If $r$ and $r'$ are both smaller or both larger than $a$, then we continue with the corresponding child. Otherwise, we use that $t_a=t'_a$ and, if $a+1\in A$, $t_{a+1}=t'_{a+1}$. If $r'<a\le r$, then $t'_a=t_a\le t_r$ contradicts the choice of~$r'$. Similarly, if $r'=a<r$, then $t'_{a+1}=t_{a+1}\le t_r$ is a contradiction. The remaining case is $r\le a\le r'$. Then $t_r\le t_a=t'_a\le t'_{r'}\le t_r$, so all of these integers are equal. Since no minor part contains an item in the block of an end, we have $M_r=M_a$ and $M'_{r'}=M'_a$. Moreover, $M_a=G_a+t_a=G_a+t'_a=M'_a$. This shows that $M_r=M'_{r'}$.

As the sets become smaller, we eventually arrive at the first case or at the end of the third case. In the first case, we have $t_r\ne t'_{r'}$ and (ii) holds. In the third case, we have $t_r=t'_{r'}$ and (i) holds.
\end{proof}

\subsection{Serving the Requests}\label{app:serving}

Let us consider two candidates as in \cref{lem:aligned-ends}, where $C_2$ is a sufficiently large constant. We call them the first and the second \emph{donor}, and denote their ends by $x_0,\dots,x_q$ and $y_0,\dots,y_q$, respectively. As both of them have the same number of minor parts and the same number of tokens in these parts, the major parts of the first donor and the minor parts of the second donor together consist of exactly $n$ parts with $l$ tokens. Moreover, for the last end $h$, we have $M_q=M'_q$, so these parts contain exactly $h$ items.

We now move the ends slightly to the left. In this way, if an end is far away from the ends of the other donor, then the assignment of the positions will also be suitable for other candidates whose corresponding end is at a slightly different position. For an end $x\in\{x_0,\dots,x_q\}$ of the first donor, let $\operatorname{dist}(x)$ be the smallest distance between $x$ and one of $y_0,\dots,y_q$, and let $x^*=x-\Delta(x)$, where $\Delta(x)=\lfloor\kappa\operatorname{dist}(x)+\theta\rfloor$ and $\kappa=s^{-34}$. Here, $\theta\in[0,1)$ is a number that we choose for this donor. The shifted ends $y^*=y-\Delta(y)$ of the second donor are defined in the same way with the roles of the donors exchanged. We can choose $\theta$ for each donor in such a way that
\begin{itemize}
\item $\Delta(x)=0$ for each end $x$ with $\operatorname{dist}(x)\le L$;
\item $\Delta(x_r)=\Delta(x_{r+1})$ for each grade with $x_{r+1}-x_r\le\frac4\zeta$.
\end{itemize}
Indeed, if $\theta$ is chosen uniformly at random, then each of these $O(s)$ conditions is violated with probability at most $\kappa L+\frac{4\kappa}\zeta=O(s^{-4})$. If a grade has more than $\frac4\zeta$ items, then the shifts of its two ends differ by at most $\kappa(x_{r+1}-x_r)+1\le\frac\zeta2(x_{r+1}-x_r)$. Hence, the \emph{shifted grade} $\{x_r^*+1,\dots,x_{r+1}^*\}$ has almost the same size as the original grade. Moreover, if an end $x$ of one donor is smaller than an end $y$ of the other donor, then $x^*<y^*$, since ends with distance at most $L$ do not move, and other ends move by at most a small fraction of their distance.

\begin{lemma}\label{lem:serve}
The positions in $[h]$ can be assigned to the requests of the major parts of the first donor and of the minor parts of the second donor such that each position is assigned to exactly one request, and the following holds. A request for an item in the $r$th grade of a donor receives a position in the $r$th shifted grade of this donor, and if its deadline is $b\ne\infty$, then it receives one of the first $b$ positions of this shifted grade.
\end{lemma}

\begin{proof}
For $0\le z\le h$, let $D(z)$ and $D'(z)$ be the numbers of requests of the first and of the second donor, respectively, that have to be served by position~$z$. By definition, $D(x_r^*)=x_r-M_r$ and $D'(y_r^*)=M'_r$ for each~$r$. We first show that there are always enough positions, i.e., $D(z)+D'(z)\le z$ for each $z\in\{0,\dots,h\}$. For $z=h$, both sides are equal. For $z<h$, let $r$ be the index with $x_r^*\le z<x_{r+1}^*$, and let $b=z-x_r^*$.

\emph{Case 1: $b\le R$.} Then $D(z)\le x_r-M_r+b$ by \cref{lem:counts}(i), so it suffices to show that $D'(z)\le M_r-\Delta(x_r)$. Let $r'$ be the largest index with $\tau(y_{r'})\le\tau(x_r)$. First, suppose that $\tau(y_{r'})=\tau(x_r)$. Then $\Delta(x_r)=\Delta(y_{r'})=0$, and $M'_{r'}=M_r$ by \cref{lem:aligned-ends}(i). As $x_r$ has distance more than $2R$ from the boundaries of its block, $z$ belongs to the same block, and the end $y_{r'+1}^*$ is larger than~$z$, if it exists. By \cref{lem:counts}(iii), if a request of the second donor for an item in the $r'$th grade has to be served by position $z$, then this item is one of the first $2(z-y_{r'})$ items of the grade, so it belongs to the block of $y_{r'}$ or to the next one. However, minor parts do not contain any items in these blocks. Hence, $D'(z)\le M'_{r'}=M_r$.

Next, suppose that $d=\tau(x_r)-\tau(y_{r'})$ is positive, and let $W$ be as in \cref{lem:aligned-ends}(ii). Since the ends $y_{r'}$ and $y_{r'+1}$ are not in the block of $x_r$, they have distance more than $4R$ from~$x_r$, and we have $y_{r'}^*\le z<y_{r'+1}^*$. Both $\Delta(x_r)$ and $\Delta(y_{r'})$ are at most $\kappa(x_r-y_{r'})+1\le\kappa L(d+1)+1$. This implies $\rho(z-y_{r'}^*)\le(1+\kappa)(d+1)+1$. By \cref{lem:counts}(ii) and \eqref{eq:extra}, and since $\zeta$ and $\kappa$ are small compared with $\frac1{k_{r'}}$, we obtain $D'(z)\le M'_{r'}+d-\frac{c_1}{2k_{r'}}\,d+O(k_{r'}\log^3(2+d))$. On the other hand, $M_r-M'_{r'}=d+G_r-G_{r'}\ge d-O(W^9)$, and $\Delta(x_r)\le\frac{c_1}{8k_{r'}}d+O(1)$. Hence, the inequality $D'(z)\le M_r-\Delta(x_r)$ follows if $\frac{c_1}{4k_{r'}}d$ is larger than $O(W^9+k_{r'}\log^3(2+d))$. This is the case, since $k_{r'}\le W^8$ and $d>C_2W^{48}$ imply $d/k_{r'}\ge\sqrt{C_2d}\,W^{16}$, and $C_2$ is sufficiently large.

\emph{Case 2: $b>R$.} Let $r'$ be the index with $y_{r'}^*\le z<y_{r'+1}^*$, and let $b'=z-y_{r'}^*$. We have $M_r=\rho x_r+O(s^9)$ and $M'_{r'}=\rho y_{r'}+O(s^9)$. By \cref{lem:counts} and \eqref{eq:extra},
\[
D(z)\le x_r-M_r+\Bigl(1-\frac{c_1}{2k_r}\Bigr)b+1\quad\text{and}\quad D'(z)\le M'_{r'}+\Bigl(1-\frac{c_1}{2k_{r'}}\Bigr)\rho b'+O(s^4\log^3(2+h)).
\]
Since $s^4\log^3(2+h)=O(s^7/c^3)\le s^9$ and $x_r^*+b=y_{r'}^*+b'=z$, the sum of these bounds is at most $z+\Delta(x_r)+\Delta(y_{r'})+\rho b-\frac{c_1}{2s^4}(b+\rho b')+O(s^9)$. Both shifts are at most $\kappa|x_r-y_{r'}|+1\le2\kappa(b+b')+2$. As $b>R=s^{14}$, $\rho=s^{-18}$, and $\kappa=s^{-34}$, all positive terms except for $z$ are smaller than the negative term. This completes the proof that there are always enough positions.

\emph{Choosing the positions.} We go through the positions from left to right and decide for each of them whether it is assigned to the first or to the second donor. Let $X(z)$ be the number of the first $z$ positions that are assigned to the first donor. We would like to have $D(z)\le X(z)\le z-D'(z)$ for all $z\in\{0,\dots,h\}$, as well as $X(x_r^*)=D(x_r^*)$ and $X(y_r^*)=y_r^*-D'(y_r^*)$ for all $r\in\{0,\dots,q\}$. The two equations mean that every shifted grade contains the correct number of positions for its donor. Hence, if we assign the positions of each donor in each shifted grade in the order of the deadlines, then the inequalities ensure that all deadlines are met.

Let $X^-(z)$ and $X^+(z)$ be the lower and upper bounds on $X(z)$ in these conditions, i.e., $X^-(z)=D(z)$ except for $X^-(y_r^*)=y_r^*-D'(y_r^*)$, and $X^+(z)=z-D'(z)$ except for $X^+(x_r^*)=D(x_r^*)$. We define
\begin{equation}\label{eq:largest-path}
X(z)=\min_{0\le z'\le h}\left(X^+(z')+\max\{z-z',0\}\right).
\end{equation}
As $z$ increases by~$1$, $X(z)$ increases by $0$ or~$1$, as required. Moreover, $X(z)\le X^+(z)$, and $X$ is the largest function with these two properties. It remains to show that $X(z)\ge X^-(z)$ for each~$z$, i.e.,
\begin{equation}\label{eq:no-conflict}
X^-(z)\le X^+(z')+\max\{z-z',0\}\quad\text{for all }z,z'\in\{0,\dots,h\}.
\end{equation}
First, if $X^-(z)=D(z)$ and $X^+(z')=z'-D'(z')$, then this follows from $D(z'')+D'(z'')\le z''$ for $z''=\max\{z,z'\}$, since $D$ and $D'$ are nondecreasing. Second, in each shifted grade, a donor has at most as many requests as there are positions, and at most $b$ of them have a deadline of at most $b$ if $b$ is smaller than the length of the shifted grade. Indeed, the latter statement follows from \cref{lem:counts}(i) and~\eqref{eq:extra}. For the former statement, we may assume that the grade contains more than $\frac4\zeta=4s^{30}$ items, since the shifts of both ends are the same otherwise. As the excluded parts contain only $O(sL)\cdot O(s^3)=O(s^{22})$ items, the fraction of the items in the grade that belong to minor parts is between $\frac\rho2$ and $\frac12$ by \cref{lem:minor}(ii), and the claim holds as the shifts of the two ends differ by at most a fraction of~$\frac\zeta2$. It follows that $D(z)-D(x_r^*)\le z-x_r^*$ whenever $z\ge x_r^*$, and that the same holds for $D'$ and~$y_r^*$. This proves \eqref{eq:no-conflict} if only one of the two bounds is one of the exceptions.

Finally, let $z=y_{r'}^*$ and $z'=x_r^*$ for some $r'$ and~$r$. Then \eqref{eq:no-conflict} is equivalent to $M_r-\Delta(x_r)-M'_{r'}\le\max\{x_r^*-y_{r'}^*,0\}$. If $x_r$ and $y_{r'}$ belong to the same block, then $M_r=M'_{r'}$ by \cref{lem:aligned-ends}, since the ends of a donor in the same block have the same number of minor items before them. If $x_r$ belongs to an earlier block than $y_{r'}$, then we apply \cref{lem:aligned-ends} with exchanged roles to~$y_{r'}$. Let $r''$ be the largest index such that $\tau(x_{r''})\le\tau(y_{r'})$. Since $r\le r''$, we have $M_r\le M_{r''}\le M'_{r'}$, where the last inequality follows from $M'_{r'}-M_{r''}=\tau(y_{r'})-\tau(x_{r''})+G_{r'}-G_{r''}$ in the second case of the lemma. If $x_r$ belongs to a later block than $y_{r'}$, then $x_r-y_{r'}>4R$, and $M_r-M'_{r'}\le\rho(x_r-y_{r'})+O(s^9)\le x_r-y_{r'}\le x_r^*-y_{r'}^*+\Delta(x_r)$. This proves \eqref{eq:no-conflict} in all cases.
\end{proof}

From now on, we fix the assignment that is given by the function $X$ in~\eqref{eq:largest-path}, i.e., the first donor receives her positions as early as possible. Note that within a shifted grade of a donor, the positions assigned to requests with the same deadline can be permuted arbitrarily. We also note that the number of different deadlines in a grade is small.

\begin{lemma}\label{lem:few-deadlines}
For each side of a grade with parameter $k$, there are at most $k$ different deadlines if the grade is ordinary, and $s^{O(1)}$ different deadlines if it is special.
\end{lemma}

\begin{proof}
In an ordinary grade, each deadline is $\infty$ or one of the numbers $p_1,\dots,p_{k-1}$. In the special grade, the deadlines in~\eqref{eq:inner} depend on the cell, on $r$, and on the size of the batch. There are at most two different sizes in each cell, and all of these numbers are at most~$s^{O(1)}$.
\end{proof}

\subsection{Profiles}\label{app:profiles}

We now describe the parts of a candidate approximately. As in \cref{sec:exchange-proof}, the precision of the description depends on another candidate, who will be the other donor. For a candidate with ends $y_0,\dots,y_q$, we divide the set $\{0,\dots,h\}$ as follows. Starting with the entire set, we repeatedly divide a set $I$ of consecutive integers with $|I|\ge2$ in the middle if its distance from one of the ends $y_0,\dots,y_q$ is less than $\frac1\kappa|I|$. We call the resulting sets \emph{bins}, and the collection of all bins is the \emph{grid} of the candidate. After each round of divisions, all remaining sets have about the same length, and only $O(\frac s\kappa)$ of them are close enough to an end to be divided again. Hence, there are $O(\frac s\kappa\log h)=s^{O(1)}$ bins.

Suppose that this candidate is one of the two donors, and let $x$ be an end of the other donor. If $x$ belongs to a bin $I$ with $|I|\ge2$, then $|I|\le\kappa\operatorname{dist}(x)$, and therefore $|I|\le\Delta(x)$. It follows that every integer in the same bin as $x$ is at least~$x^*$. This is the reason why we have shifted the ends of the grades: if a third candidate has an end in the same bin, then a shifted grade that starts at $x^*$ starts early enough for her as well.

Consider a set $Q$ of items of a candidate that belong to parts on the same side, such that each batch is either contained in $Q$ or disjoint from $Q$, and the total charge of $Q$ is~$O(1)$. We assume that a number of tokens is given together with~$Q$. The \emph{profile} of $Q$ in a given grid consists of the following information.
\begin{itemize}
\item The side and the number of tokens.
\item For each grade, the number of items in~$Q$. If this number is positive, then we say that $Q$ \emph{touches} the grade, and the profile also specifies the bins that contain the two ends of the grade.
\item For each ordinary grade touched by $Q$, the number of items in $Q$ with each deadline. For each deadline $p_t$ that occurs, the profile specifies its index $t$ and the integers $e_t$ and $p_t/2^{e_t}$.
\item If $Q$ touches the special grade, the number $a_t$ and the deadline $p_t$ for each cell $t$ of this grade, and for each batch $B$ in $Q$, the index of its cell, its size, the number $d(B)$, and the indices of those items in $B$ whose deadline has been changed to $\infty$ in the last step of \cref{app:deadlines}.
\end{itemize}

\begin{lemma}\label{lem:few-profiles}
In each grid, there are at most $F$ possible profiles.
\end{lemma}

\begin{proof}
We go through the information in a profile step by step. The \emph{contribution} of a piece of information is the logarithm of the number of its possibilities, given the information before. We show that the total contribution is $O(s(1+\log\frac1c))$, which implies that there are at most $F$ profiles. For the grades, we first note that since the weight of $Q$ is $O(1)$, it contains $O(k)$ items in ordinary grades with parameter~$k$, and touches at most $O(\min\{k,\frac sk\})$ of these grades. By adding this up over all powers of two $k\le s$, we find that $Q$ contains $O(s)$ items in ordinary grades and touches only $O(\sqrt s)$ of these grades. Hence, the contribution of the set of touched grades is $O(s)$, and the contribution of the bins that contain their ends and of the numbers of tokens and of items in the special grade is $O(\sqrt s\log s)$.

\emph{Indices.} Consider the ordinary grades with parameter~$k$, and suppose that $r\le k$ different deadlines $p_t$ occur in such a grade. We describe their indices by the differences between consecutive indices. These differences sum up to at most $k$, so by concavity, their contribution is $O(r\log(2+\frac kr))$. The total number of deadlines in all touched grades with parameter $k$ is~$O(k)$. Since there are $O(\frac sk)$ of these grades, their total contribution is $O(k\log(2+\frac sk))$, again by concavity. If we add this up over all powers of two $k\le s$, then we obtain $O(s)$. The numbers of items with each deadline contribute another $O(s)$, because there are $O(s)$ items.

\emph{Deadlines.} The first deadline $p_t$ in a grade contributes $O(\log\frac sc)$, since $e_t\le\log_2h=O(\frac sc)$ and since $2^{e_t}\ge\frac\zeta{16}b_t$ implies $p_t/2^{e_t}\le\frac{16}\zeta$. For the $O(\sqrt s)$ touched grades, this yields $O(\sqrt s\log\frac sc)=O(s)$ in total. Let $u<t$ be the indices of two consecutive deadlines in the same grade, and let $v=t-u$. Since $1+t-j\le(1+v)(1+u-j)$ for each $j\le u$, we have $\lambda_t\ge(1+v)^{-4}\lambda_u$, and therefore
\begin{equation}\label{eq:drop}
2^{e_u}\le2(1+v)^42^{e_t}\quad\text{and}\quad b_t-b_u\le v^4\max_{u<j\le t}a_j\cdot\frac{\lambda_t}\alpha,
\end{equation}
where the second inequality follows from the summands with $j>u$ in the definition of~$\lambda_t$. If $e_u$, $p_u$, and $e_t$ are known, then by \eqref{eq:drop} and $\lambda_t<2^{e_t+1}$, the integer $p_t/2^{e_t}$ is known up to an error that is polynomial in $v$ and $\max_{u<j\le t}a_j$. Hence, it contributes $O(\log(2+v)+\log(2+\max_{u<j\le t}a_j))$. For the ordinary grades, we have $a_j=1$, and we obtain $O(s)$ in total as in the previous paragraph. In the special grade, we have $v=1$, and we obtain $O(\sum_j\log(2+a_j))=O(s)$. (Here, we describe the integers $p_t$ before they are replaced by $\max\{p_1,\dots,p_t\}$.)

\emph{Exponents.} It remains to describe the differences $e_t-e_u$. By \eqref{eq:drop}, each decrease is at most $O(\log(2+v))$, so all decreases contribute $O(s)$ as before. The sum of all increases in a grade is at most $\log_2h$ plus the sum of all decreases, so it is~$O(\frac sc)$. For the ordinary grades with parameter~$k$, there are $O(k)$ increases with a sum of $O(\frac sk\cdot\frac sc)$, which contributes $O(k\log(2+\frac{s^2}{ck^2}))$. By adding this up over all powers of two $k\le s$, we obtain $O(s(1+\log\frac1c))$. For the special grade, there are $O(s)$ increases with a sum of $O(\frac sc)$, which contributes $O(s(1+\log\frac1c))$ as well.

\emph{Batches.} The numbers $a_j$ and the size of the smaller batch in each cell contribute $O(\sum_j\log(2+a_j))=O(s)$, and the cells of the $O(s)$ batches in~$Q$ contribute $O(s)$. Since the charge of $Q$ is $O(1)$, the numbers $d(B)$ for these batches sum up to $O(s)$, so their contribution is $O(s)$. For the same reason, only $O(1)$ items have been deferred in the last step of \cref{app:deadlines}, and each of them contributes $O(\log s)$.
\end{proof}

\begin{lemma}\label{lem:fit}
Let $Q$ be a set of items of one of the donors as above, where $Q$ belongs to major parts in the case of the first donor and to minor parts in the case of the second donor, and let $W$ be the set of positions that are assigned to the requests of $Q$ in \cref{lem:serve}. Let $A$ be obtained from $W$ by exchanging positions for earlier positions, except that at most one position may be exchanged for a later position in the same shifted grade. Suppose that a set $Q'$ of items of another candidate~$i$ has the same profile as $Q$ in the grid of the other donor. Then there is a bijection $\varphi\colon Q'\to A$ such that $\sum_{g\in Q'}\max\{u_i(g)-u_i(\varphi(g)),0\}=O(1)$.
\end{lemma}

\begin{proof}
We may assume that $A=W$, since earlier positions are at least as good, and since the exception increases the loss by at most~$1$ as we will see. In each ordinary grade, we match each item in $Q'$ with an item in $Q$ that has the same deadline. In the special grade, we match the batches in $Q'$ with those in $Q$ according to the description in the profile, and match the items of these batches in their order. We claim that the total loss of utility is at most the charge of $Q'$.

Consider a grade touched by $Q$ and $Q'$. Let $x^*$ be the beginning of the shifted grade of the donor, and let $x'$ be the beginning of the original grade of agent~$i$. The original beginning of the donor's grade belongs to the same bin as~$x'$, so we have $x^*\le x'$, as we have seen above, and the same holds for the ends of the two grades. In particular, all positions in the shifted grade are at least as good for agent $i$ as the last item of her own grade. Hence, the loss of an item is always at most~$1$. This is sufficient for the items whose deadline has been changed to $\infty$ in the last step of \cref{app:deadlines}, and for the exception.

Let $g\in Q'$ be another item, and suppose that it is the last item of a batch $B$ in cell~$j$. If its deadline is $p_t$ with $t=j+d(B)$, then the matched item of $Q$ receives a position up to $x^*+p_t\le x'+b_t$, where $b_t$ is defined with respect to agent~$i$. Hence, this position belongs to her $t$th cell or is better. If the deadline is~$\infty$, then $j+d(B)$ is at least the number of cells. In both cases, the item moves by at most $d(B)$ cells, so the loss is at most $\frac{d(B)+1}k$ in an ordinary grade with parameter~$k$ and at most $\frac{d(B)+1}s$ in the special grade.

In the special grade, it remains to consider the other items of $B$. Let $B$ have $a$ items, and let $v_r$ be the utility of agent $i$ for the last item in the $r$th of $a$ sections of her $j$th cell, i.e., for the item with local position $\lceil\frac rah'\rceil$ in the cell, where $h'$ is the size of the cell. Let $v_0$ be her utility for the first item in the cell. For $r<a$, the $r$th item of $B$ has utility at most $v_{r-1}$ by \cref{lem:batches}. By \eqref{eq:inner} and since $p_{j-1}\le b_{j-1}$ and $p_j\le b_j$, the matched item receives a position up to the end of the $(r+1)$st section, whose utility is at least~$v_{r+1}$. The sum of the losses over all $r<a$ is therefore at most $\sum_{r=1}^{a-1}(v_{r-1}-v_{r+1})\le2(v_0-v_a)\le\frac2s$. Together with the last item, the batch causes a loss of at most $\frac{d(B)+3}s$, which is at most its charge.
\end{proof}

\subsection{\texorpdfstring{Completing the Proof of \cref{lem:reference-goods}}{Completing the Proof of Lemma \ref*{lem:reference-goods}}}\label{app:reference-proof}

Recall from \cref{sec:packets} that each part of a candidate is divided into packets, where each packet has a label. We first refine these labels: the label of a packet also specifies whether the packet belongs to a major or a minor part, and the total charge of its items, rounded up to a power of two. The statements in \cref{sec:packets} remain valid, since fewer permutations of packets are possible.

We count the labels for a layer~$k$. If $k<s$, then each atom in this layer is worth at most $\frac{4s}k$, so the value of a closed packet is between $\frac s{\sqrt k}$ and $\frac s{\sqrt k}+\frac{4s}k$. Since it is rounded to a multiple of $\frac1{\sqrt k}$, there are $O(\frac s{\sqrt k})$ possible rounded values. The same holds for $k=s$, where each atom is worth at most~$3$. For an unfinished packet, there are $O(s/k^{1/4})$ possible rounded values. The charge of a nonempty packet is at least $\frac1k$, or at least $s^{-4}$ in the case $k=s$, and it is $O(1)$. Hence, there are $O(1+\log k)$ possible rounded charges. In total, there are $O(s/k^{1/8})$ labels for layer~$k$.

By a \emph{recombined part} of a candidate, we mean a part of any partition that is obtained from $\cQ^i$ by permuting packets with the same label. By the definition of the labels, a recombined part consists of packets on the same side, and its total charge is at most twice as large as the charge of an original part with the same template, i.e., still~$O(1)$. We say that a candidate \emph{fits} a profile in a given grid if one of her recombined parts has this profile.

\paragraph{Standard parts.}
Let $m_0=\lfloor n/s^3\rfloor$. For each candidate in $\mathcal C_1$, all but at most $\frac n2$ parts are major and contain none of the first $m_0$ positions of any of her grades. The \emph{vector} of such a part consists of the number of its items in each grade and the number of its tokens. There are at most $F$ possible vectors, because each part contains $O(s)$ items in the $O(s)$ ordinary grades, and at most $s^{O(1)}$ items in the special grade and tokens. For each candidate, we fix a vector that occurs most frequently, and call the corresponding parts \emph{standard}. Hence, each candidate has at least $n/F$ standard parts. As we have seen in the proof of \cref{lem:few-profiles}, a standard part only touches $O(\sqrt s)$ grades. We round the first position of each of these grades down to a multiple of $\frac{m_0}{10}$. Since $h\le32sn$, the results have at most $s^{O(\sqrt s)}\le e^{O(s)}$ possibilities. Therefore, there is a set $\mathcal C\subseteq\mathcal C_1$ of at least $n/F$ candidates who agree on the vector of their standard parts and on the rounded positions.

\paragraph{Choosing the donors.}
For each $i\in\mathcal C$, consider the profiles of all recombined parts of candidates in $\mathcal C$ in the grid of candidate~$i$. By \cref{lem:few-profiles}, there are at most $F$ of them. As in \cref{sec:exchange-proof}, we call a profile \emph{rare} if fewer than $2\gamma$ candidates in $\mathcal C$ fit it, so at most $2\gamma F$ candidates in $\mathcal C$ fit a rare profile in the grid of~$i$. Consider the graph on $\mathcal C$ in which two candidates are adjacent if one of them fits a rare profile in the grid of the other one. This graph has average degree at most $4\gamma F$, and therefore an independent set of at least $n/(\gamma F)$ candidates. By \cref{lem:aligned-ends}, two of them have aligned ends. We choose these candidates as the first and the second donor, and apply \cref{lem:serve}.

Let the reference parts be the sets of positions that are assigned to the major parts of the first donor and to the minor parts of the second donor in \cref{lem:serve}. As we have seen, there are exactly $n$ of them, and their numbers of tokens add up to~$l$. The packets of the original parts yield a division of the reference parts into packets, and we add the donor to each label. (This information is already contained in the side.) For each donor and each of her grades, the positions assigned to the requests for items in this grade form a list, unless there are no such requests. The parameter of the list is the parameter of the grade. We now verify the properties in \cref{lem:reference-goods}.

\paragraph{Properties (i) to (iv).}
For (i), each list is contained in a shifted grade of its donor. As $x^*\le x$ for each end $x$ of a grade, all positions up to the last position of the list are at least as good for the donor as the last item of the original grade, so they are worth at least $\frac sk$ if $k\le s$. The number of lists is bounded by the number of grades. For (ii), a part contains $O(\sqrt k)$ closed packets in layer~$k$, because its total value is $O(s)$, and at most one unfinished packet. Hence, the total weight of its packets is at most $\sum_k\frac1k(O(\sqrt k)+1)=O(1)$. We have already bounded the number of labels and the weight of the positions. For (iii), permuting packets with the same label among the reference parts leads to the positions that are assigned to recombined parts of the donors. The profiles of these parts in the grid of the other donor are not rare by the choice of the donors. Moreover, a profile determines the number of items in each grade, and thus the number of positions in each list.

For (iv), suppose that candidate $i\in\mathcal C$ fits the profile of~$W$. Then she has a recombined part with a set $Q'$ of large goods and $\omega$ tokens that has the same profile. By \cref{lem:packets}(ii), $Q'\cup X$ is $O(1)$-acceptable for her. A later position in the same list belongs to the same shifted grade. Hence, by \cref{lem:fit} and \cref{lem:exchange-items}, $A\cup X$ is $O(1)$-acceptable for her as well.

\paragraph{Property (v).}
We consider the reference parts that correspond to the standard parts of the first donor. There are at least $n/F$ of them, and at least $n/F$ of these parts have the same profile. The following observation shows that these parts can be served early. Consider a grade $\{x_r+1,\dots,x_{r+1}\}$ of the first donor that is touched by her standard parts, and let $I$ be the corresponding list. We claim that the first $\lfloor\frac{m_0}2\rfloor$ positions of $I$ are at most~$z$, where $z=x_r+\lfloor\frac45m_0\rfloor$. By the definition of the standard parts, the grade contains more than $m_0$ items, and as we have seen in the proof of \cref{lem:serve}, at least half of these items belong to major parts. Hence, the claim is clear if $x_{r+1}^*\le z$, and we may assume that $z<x_{r+1}^*$. We use the definition of $X$ in \eqref{eq:largest-path}. For each $z'\in\{0,\dots,h\}$, we show that
\begin{equation}\label{eq:reserve}
z'-X^+(z')\le M_r+\tfrac{m_0}{10}+\max\{z'-z,0\}.
\end{equation}
Recall that $\log h=O(\frac sc)$, and that $M_r$ and $M'_r$ differ from $\rho x_r$ and $\rho y_r$, respectively, by~$O(s^9)$. If $z'=x_{r'}^*$ for some $r'$, then the left-hand side of \eqref{eq:reserve} is $M_{r'}-\Delta(x_{r'})\le M_{r'}$. This is at most $M_r$ for $r'\le r$. For $r'>r$, it is at most $\rho x_{r'}-\Delta(x_{r'})+O(s^9)\le\rho x_r+\rho(z'-x_r)+O(s^9)$, which implies \eqref{eq:reserve} because of $z'>z$ and $\rho m_0=o(m_0)$. For all other $z'$, the left-hand side of \eqref{eq:reserve} is equal to $D'(z')$. By \cref{lem:counts}(ii) and~\eqref{eq:extra}, and since $\Delta(y_{r'})\le\kappa h+1$ for each $r'$, it is at most $\rho z'+\rho\kappa h+O(s^9)\le\rho z'+\frac{m_0}{20}$, and \eqref{eq:reserve} follows in the same way. By \eqref{eq:largest-path} and \eqref{eq:reserve}, $X(z)=\min_{0\le z'\le h}(\max\{z,z'\}-(z'-X^+(z')))\ge z-M_r-\frac{m_0}{10}$. As $X(x_r^*)=x_r-M_r$, it follows that at least $z-x_r-\frac{m_0}{10}\ge\lfloor\frac{m_0}2\rfloor$ positions in $\{x_r^*+1,\dots,z\}$ are assigned to the first donor, which proves the claim.

Now let $W$ be one of these reference parts, and suppose that each position in $W$ is exchanged for a position that is not later than the $\lfloor n^{0.99}\rfloor$th position of its list, where $n^{0.99}\le\lfloor\frac{m_0}2\rfloor$. Let $A$ be the resulting set, and let $i$ be any candidate in~$\mathcal C$. She has a standard part with a set $Q'$ of large goods that has the same number of items in each grade and the same number of tokens. Consider a grade that is touched by these parts, and let $x_r$ and $x'_r$ be its beginning for the first donor and for agent~$i$, respectively. By the choice of $\mathcal C$, we have $x_r<x'_r+\frac{m_0}{10}$. By the claim above, all positions in $A$ that replace positions of the corresponding list are at most $x_r+\frac45m_0<x'_r+m_0$. On the other hand, $Q'$ contains none of the first $m_0$ positions of the grade of agent~$i$. Hence, $A$ dominates~$Q'$, and by \cref{lem:packets}(ii) and \cref{lem:exchange-items}, she approves $A\cup X$. This completes the proof of \cref{lem:reference-goods}.\qed

%% file: sections/app_exchange.tex
\section{\texorpdfstring{Omitted Proofs in \cref{sec:goods}}{Omitted Proofs in Section \ref*{sec:goods}}}\label{app:exchange-all}

In this appendix, we prove \cref{lem:move}, and then complete the proof of \cref{thm:arbitrary} for goods.

\subsection{\texorpdfstring{Proof of \cref{lem:move}}{Proof of Lemma \ref*{lem:move}}}\label{app:exchange}

We first collect some properties of the vectors $a_r$ and $a_P$ from \cref{sec:exchange-goods}. We assign the weight $1$ to the coordinate for the number of parts, the weight $\frac1k$ to each label for layer~$k$, and the weight $\frac1{k_I}$ to each list~$I$. By the \emph{weighted norm} of a vector, we mean the sum of the absolute values of its entries, multiplied by these weights.

\begin{lemma}\label{lem:vectors}
\begin{enumerate}[(i)]
\item All vectors $a_r$ of pieces and all vectors $a_P$ of usable parts have weighted norm~$O(1)$. There are $O(s)$ coordinates, and the product of the inverses of their weights is~$e^{O(s)}$.
\item The sum of $1+|P\cap[h]|$ over all parts $P$ of the ordinary agents that are not usable is at most $n_0Ks^{O(1)}$.
\item We have $\sum_ra_r=\frac1{n_0}\sum_{i\notin\cR}\sum_{P\in\cP^i}a_P$, where the second sum contains all parts of the ordinary agents, including those that are not usable.
\end{enumerate}
\end{lemma}

\begin{proof}
For pieces, the first statement in (i) follows from \cref{lem:reference-goods}(ii). Consider a usable part $P$, and let $p\in P$ be a position in a list $I$ with parameter $k\le s$. As $p$ is not one of the last $2k$ positions of~$I$, the $2k$ consecutive positions from $p$ to $p+2k-1$ precede the last position of $I$, so by \cref{lem:reference-goods}(i), each of them is worth at least $\frac sk$ to the donor of the list. Hence, these goods together are worth at least $2s$ to her, i.e., they form a set in $\cB_i$ for the donor~$i$. As the donor is a candidate, their price is at least $\xi_i\ge\frac12$, and since the prices are nonincreasing, the price of $p$ is at least~$\frac1{4k}$. The price of $P$ is at most~$2$, so the sum of $\frac1{k_I}$ over all of these positions is at most~$8$. In addition, $P$ contains at most $10s^3$ positions in lists with parameter~$s^4$. This proves the first statement. There are $O(1+\frac sk)$ lists and $O(s/k^{1/8})$ labels with weight $\frac1k$ for each~$k$, which implies the second statement.

For (ii), let $i$ be an ordinary agent. At most $\max\{h-b_i,0\}$ of her parts contain a small good in $[h]$, at most $u_i(M\setminus[h])$ of them satisfy $u_i(P\setminus[h])>1$, and since $\sum_{P\in\cP^i}(p(P)-\xi_i)=n(1-\xi_i)$ and $p(P)\ge\xi_i$ for each part, at most $n(1-\xi_i)$ parts have a price of more than~$2$. By \cref{lem:scarce}, these numbers add up to at most $s^{O(1)}n$ over all agents. Moreover, only $O(s)(K+2s^4)$ parts of each agent violate the last condition. The claim follows because each part contains at most $10s^3$ large goods, and because the number of small goods in $[h]$ is at most $\max\{h-b_i,0\}$ for each agent~$i$.

Both sides of (iii) have entry $n$ for the number of parts, $0$ for each label, and $|I|$ for each list~$I$.
\end{proof}

\begin{proof}[Proof of \cref{lem:move}]
We consider the maximum of $\sum_rc_rx_r$ subject to the conditions in \cref{sec:exchange-goods}, where $c_r=1$ if $r$ is a template and $c_r=0$ if $r$ is a packet. Setting all numbers to $0$ is feasible. By linear programming duality, the maximum is equal to the minimum of
\begin{equation}\label{eq:dual}
\sum_r\max\left\{\beta(r)-\pi a_r+c_r,\ \tilde\beta(r)\right\}+\frac1{n_0}\sum_{i\notin\cR}\ \sum_{P\in\cP^i\text{ usable}}\max\left\{\pi a_P-\beta(P),\ 0\right\},
\end{equation}
where $\pi$ is a vector of prices for the coordinates, i.e., for the number of parts, the labels, and the lists, and where each position $p\in[h]$ has a price $\beta_p\ge0$ that is derived from the multipliers for~\eqref{eq:move-safety}. We write $\beta(S)$ for the sum of $\beta_p$ over all positions $p$ in a piece or a part~$S$, and $\tilde\beta(r)$ for the sum of $\frac{c_0}{k_I}\beta_p$ over all positions $p$ in $r$, where $I$ is the list of~$p$. Hence, $\beta(r)=\tilde\beta(r)=0$ if $r$ is a template. To derive \eqref{eq:dual}, note that the right-hand sides of \eqref{eq:move-safety} contribute $\sum_r\beta(r)$, because each position belongs to exactly one piece. We show that \eqref{eq:dual} is at least $n-KF$ for all $\pi$ and all $\beta_p\ge0$, in three steps.

\emph{Step 1: Rounding the prices.} We replace the prices of the positions by prices $\bar\beta_p$ that are easier to describe. Consider a packet $r$ in layer~$k$. Since each position in $r$ has weight at least $\frac1k$, or at least $s^{-4}$ in the case $k=s$, there are numbers $q_k\ge1$ and $\eps_k\in(0,\frac14]$ such that $r$ contains at most $q_k$ positions and $\tilde\beta(r)\ge\eps_k\beta(r)$, where $q_k$ and $\frac1{\eps_k}$ are bounded by a polynomial in~$k$. Let $N_k\ge16q_k/\eps_k$ be an integer with the same property. If $\pi a_r\le0$, then we set $\bar\beta_p=0$ for all $p\in r$. Otherwise, let $\mu$ be the power of two with $\mu\le\pi a_r<2\mu$, which we call the \emph{scale} of~$r$. We round $\beta_p$ for all $p\in r$ to a multiple of $\frac\mu{N_k}$ as follows. If $\beta(r)\ge\pi a_r+\frac{\eps_k}8\mu$, then we replace $\beta_p$ by $\min\{\beta_p,4\mu\}$ and round down. If $\beta(r)<\pi a_r+\frac{\eps_k}8\mu$, then all prices are smaller than $4\mu$, and we round up. We claim that in all cases,
\begin{equation}\label{eq:pay}
\max\left\{\beta(r)-\pi a_r,\ \tilde\beta(r)\right\}\ge\max\left\{\bar\beta(r)-\pi a_r,\ 0\right\}+\sum_{p\in r}\max\left\{\beta_p-\bar\beta_p,\ 0\right\}.
\end{equation}
This is clear if $\pi a_r\le0$. If we round down, then $\bar\beta(r)\ge\pi a_r$, because the total rounding error is at most $q_k\frac\mu{N_k}\le\frac{\eps_k}{16}\mu$, and because a single price of $4\mu$ is already larger than~$\pi a_r$. Hence, the right-hand side of \eqref{eq:pay} is equal to $\beta(r)-\pi a_r$. If we round up, then the last sum in \eqref{eq:pay} is $0$, and $\bar\beta(r)\le\beta(r)+\frac{\eps_k}{16}\mu$. If $\bar\beta(r)>\pi a_r$, then we have $\beta(r)\ge\frac\mu2$ and $\bar\beta(r)-\pi a_r\le\frac{3\eps_k}{16}\mu\le\eps_k\beta(r)\le\tilde\beta(r)$. This proves~\eqref{eq:pay}.

If the prices of some positions in a part $P$ decrease, then the corresponding summand in \eqref{eq:dual} increases by at most the total decrease. As each position belongs to at most one usable part of each ordinary agent, the second sum in \eqref{eq:dual}, including the factor $\frac1{n_0}$, increases by at most the sum of $\max\{\beta_p-\bar\beta_p,0\}$ over all positions~$p$. By \eqref{eq:pay}, the first sum decreases by at least the same amount if we also omit the numbers~$\tilde\beta(r)$. Therefore, \eqref{eq:dual} is at least
\begin{equation}\label{eq:rounded-dual}
\sum_r\max\left\{\bar\beta(r)-\pi a_r+c_r,\ 0\right\}+\frac1{n_0}\sum_{i\notin\cR}\ \sum_{P\in\cP^i\text{ usable}}\max\left\{\pi a_P-\bar\beta(P),\ 0\right\}.
\end{equation}

\emph{Step 2: Few scales.} Let us fix a layer~$k$, and suppose that $m'$ different scales occur for the packets in this layer. We claim that
\begin{equation}\label{eq:few-scales}
m'=O\left(\frac s{k^{1/8}}\log(2k)\right).
\end{equation}
We choose every third of these scales, and for each of them, a packet with this scale. If these packets are $r_1,r_2,\dots$ in the order of their scales, then $\pi a_{r_{j+1}}>4\pi a_{r_j}>0$ for each~$j$. Hence, different subsets of these packets have different sums of the numbers $\pi a_{r_j}$, and therefore also different sums of the vectors~$a_{r_j}$. By \cref{lem:reference-goods}, these sums are nonnegative integral vectors with only $d_k=O(s/k^{1/8})$ relevant coordinates, and their entries sum up to at most $m'k^{O(1)}$. It follows that
\[
2^{m'/3}\le\binom{d_k+m'k^{O(1)}}{d_k}\le\left(e\left(1+\frac{m'k^{O(1)}}{d_k}\right)\right)^{d_k},
\]
which implies $m'=O(d_k\log(2k))$, as desired.

\emph{Step 3: Bounding the prices.} We now regard the entries of $\pi$ and the scales of all layers as variables. By \eqref{eq:few-scales}, there are $O(s)$ variables in total. For each position~$p$, the price $\bar\beta_p$ is either $0$ or a fixed multiple $\frac j{N_k}\mu$ of one of the scales, where $0\le j\le4N_k$. With this interpretation, all differences in \eqref{eq:rounded-dual} are affine functions of the variables. Consider the polyhedron that consists of all assignments of values to the variables for which none of the variables and none of these differences changes its sign, compared to the values that we have started with. (If a number is $0$, then we fix it to be nonnegative.) On this polyhedron, \eqref{eq:rounded-dual} is a nonnegative affine function. As the signs of the variables are fixed, the polyhedron contains no line, so the minimum is attained at a vertex.

We claim that all variables have absolute value at most $F$ at this vertex. The vertex is the unique solution of a system of linear equations, each of which states that a variable is $0$, that $\bar\beta(r)-\pi a_r+c_r=0$ for a piece~$r$, or that $\pi a_P-\bar\beta(P)=0$ for a usable part~$P$. We assign weight $k^{-4}$ to each scale in layer~$k$. Since a packet in layer $k<s$ has $O(k)$ positions, a packet in layer $s$ has $O(s^3)$ positions, and all multiples above are at most~$4$, \cref{lem:vectors}(i) shows that the coefficients in each equation have weighted norm~$O(1)$. If we multiply the column of each variable by its weight, then each row of the matrix has Euclidean norm~$O(1)$, so by Hadamard's inequality, its determinant is~$e^{O(s)}$. The product of the inverses of all weights is $e^{O(s)}$ as well, by \cref{lem:vectors}(i) and since $\sum_k\frac s{k^{1/8}}\log(2k)\cdot4\log k=O(s)$. The right-hand sides are $0$ or~$\pm1$. Hence, all determinants in Cramer's rule are at most $e^{O(s)}$ in absolute value. On the other hand, the matrix becomes integral if we multiply the column of each scale in layer $k$ by~$N_k$. The product of these factors is $e^{O(s)}$ by \eqref{eq:few-scales}, so the determinant in the denominator is at least $e^{-O(s)}$ in absolute value. This proves the claim.

At this vertex, we have $|\pi a_P-\bar\beta(P)|\le F\,(1+|P\cap[h]|)$ for every part $P$ of an ordinary agent, so by \cref{lem:vectors}(ii), the parts that are not usable contribute at most $KF$ to $\frac1{n_0}\sum_{i\notin\cR}\sum_{P\in\cP^i}|\pi a_P-\bar\beta(P)|$. We include these parts in the second sum of \eqref{eq:rounded-dual}, and use that $\max\{z,0\}\ge z$ for all~$z$. It follows that \eqref{eq:rounded-dual} is at least
\[
\sum_r\left(\bar\beta(r)-\pi a_r+c_r\right)+\frac1{n_0}\sum_{i\notin\cR}\sum_{P\in\cP^i}\left(\pi a_P-\bar\beta(P)\right)-KF=\sum_rc_r-KF=n-KF.
\]
Here, the prices $\pi$ cancel by \cref{lem:vectors}(iii), and the prices $\bar\beta_p$ cancel because each position belongs to exactly one piece and to exactly one part of each ordinary agent. This completes the proof of \cref{lem:move}.
\end{proof}

\subsection{\texorpdfstring{Proof of \cref{thm:arbitrary} for Goods}{Proof of Theorem \ref*{thm:arbitrary} for Goods}}\label{app:complete}

We now turn the fractional exchange into an allocation. Let $\eta=\frac\gamma n$, so $\eta$ is about~$n^{-0.05}$. Recall that $K=\lfloor n^{0.82}\rfloor$, and that all numbers denoted by $F$ are at most~$n^{0.01}$.

\paragraph{Reserved agents.}
The \emph{type} of a reference part specifies its profile and whether it is flexible. For a recombined part that is different from the original reference parts, we define the type in the same way, where the part is regarded as not flexible. Hence, there are at most $F$ types, and all flexible parts have the same type~$\tau^*$. For each type~$\tau$, let $n_\tau$ be the number of (original) reference parts of this type, so $n_{\tau^*}\ge n/F$. We let $T=\lfloor n^{0.88}\rfloor$, and for each type $\tau$, we reserve $\lceil\eta n_\tau\rceil+\lceil n^{0.86}\rceil$ agents in $\mathcal C$ who fit the profile, where this number is reduced by $T$ in the case $\tau=\tau^*$. In total, we reserve at most $\gamma$ agents in this way, since $F(n^{0.86}+2)\le T$. As at least $2\gamma$ agents in $\mathcal C$ fit each profile, we can reserve different agents for different types. We add arbitrary agents in $\mathcal C$ until the set $\cR$ of reserved agents has size~$\gamma$.

\paragraph{Rounding.}
We take the solution from \cref{lem:move} and multiply all numbers $x_r$ and $y_i(P)$ by $1-\eta$. Then the numbers $y_i(P)$ of each ordinary agent sum up to at most $(1-\eta)\frac n{n_0}=1$. Moreover, since the left-hand side of \eqref{eq:move-safety} is $(1-\frac{c_0}{k_I})b$ if all numbers are~$0$, it is now at most $(1-\frac{c_0\eta}{k_I})b$. For each reference part~$W_j$, we introduce another number $q_j=\eta$, which represents the fraction of $W_j$ that is \emph{set aside}. We consider all vectors with entries $x_r,y_i(P),q_j\ge0$ such that
\begin{itemize}
\item for each ordinary agent $i$, the numbers $y_i(P)$ for the usable parts $P\in\cP^i$ sum up to at most~$1$;
\item for each reference part $W_j$ and each of its pieces~$r$, we have $x_r+q_j\le1$;
\item the following quantities are the same as for our solution: the sum of $x_r$ over all templates; the difference between the two sides of \eqref{eq:move-balance}, which is~$0$; the sum of $q_j$ over all reference parts of each type; and the left-hand side of \eqref{eq:move-safety} for each list $I$ with $|I|>K$ and each $b$ in a set~$B_I$. Here, $B_I$ consists of the number $|I|-1$ and of the numbers $b_1<b_2<\dots$ smaller than $|I|$ with $b_1=K$ and $b_{j+1}=\lfloor(1+\frac{c_0\eta}{4k_I})b_j\rfloor$.
\end{itemize}
In total, at most $F/\eta$ quantities are fixed. We choose a vertex of this polytope. The first two conditions define a polytope for each ordinary agent and for each reference part, and all vertices of these polytopes are integral. (For a reference part, every vector is a convex combination of the vector with $q_j=1$ and a vector with $q_j=0$ and $0\le x_r\le1$.) If the numbers of more than $F/\eta$ ordinary agents and reference parts were not integral, then we could move each of them along a line in its own polytope, and a suitable combination of these movements would leave all fixed quantities unchanged. This contradicts the choice of a vertex. Hence, all but at most $F/\eta$ ordinary agents and reference parts have integral numbers. We replace the numbers of these exceptions by~$0$. This changes each of the fixed quantities by at most $F/\eta$, since each reference part and each usable part contains only $s^{O(1)}$ positions.

After this change, the difference between the two sides of \eqref{eq:move-balance} is an integral vector whose entries add up to at most $F/\eta$ in absolute value. By \cref{lem:vectors}(i) and \cref{lem:balance}, we can restore the equation by changing at most $F/\eta$ of the numbers $x_r$ and $y_i(P)$ from $1$ to~$0$.

We thus obtain the following situation. Each piece $r$ with $x_r=1$ is removed, and each ordinary agent $i$ with $y_i(P)=1$ has selected the usable part~$P$. Let $U$ be the set of the other ordinary agents. The number of removed templates is at least $(1-\eta)(n-KF)-F/\eta$, and it is equal to the number of agents who have selected a part. Hence, $|U|\le KF+\frac F\eta\le n^{0.84}$, and exactly $\gamma+|U|$ templates remain. Let $Q$ be the set of the reference parts with $q_j=1$, which we keep intact. For each type~$\tau$, the number of reference parts in $Q$ of type $\tau$ differs from $\eta n_\tau$ by at most $F/\eta$, so $|Q|$ differs from $\gamma$ by at most $F/\eta$ as well. For every label, the number of remaining packets that do not belong to $Q$ is exactly the number that is needed by the remaining templates that do not belong to~$Q$. We assign the packets to these templates in an arbitrary way. Together with $Q$, we obtain $\gamma+|U|$ \emph{remaining parts}, of which at most $n^{0.85}$ do not belong to~$Q$.

\paragraph{Assigning the remaining parts.}
Let $D_0=\lfloor n^{0.97}\rfloor$. We first choose $T$ of the flexible parts in $Q$ and call them \emph{spare} parts. They will be given to the last agents. Next, we consider the agents in~$U$. We claim that for each $i\in U$, there are at least $n/F$ reference parts $W_j$ with the following two properties. First, $W_j$ does not contain any of the first $D_0$ positions of a list. Second, agent $i$ approves $W_j$, or $u_i(M\setminus[h])\ge12\gamma s^2$. To prove the claim, suppose that $u_i(M\setminus[h])<12\gamma s^2$. As each good is worth at most~$4s$, we can divide the goods in $M\setminus[h]$ into at most $12\gamma s+1$ sets with utility at most~$5s$. We add each of these sets to a different set~$W_j$. Every part of the resulting partition of $M$ has utility $s^{O(1)}$, and since $u_i(M)\ge n(s-1)$, at least $n/s^{O(1)}$ parts have utility at least $\frac s2$. Hence, by \cref{lem:many} with $\delta=1$, $a=\frac s2$, and $b=2s$, at least $n/F$ parts are $1$-acceptable for agent $i$ or have utility at least~$2s$. All but at most $12\gamma s+1$ of them are sets $W_j$ without additional goods. Moreover, at most $O(sD_0)$ reference parts contain one of the first $D_0$ positions of a list. This proves the claim.

By the claim and the choice of~$Q$, at least $\frac{\eta n}F-\frac F\eta-T>|U|$ parts in $Q$ that are not spare parts have the same type as a reference part with these two properties. Therefore, the agents in $U$ can choose different parts of this kind one after another. We will serve the requests of these parts within the first $D_0$ positions of each list. Since two parts with the same profile have the same number of positions in each list, the resulting bundle of agent $i$ then dominates a reference part $W_j$ with the two properties above.

There are $\gamma$ remaining parts for the $\gamma$ reserved agents. By the bounds above and the choice of the reserved agents, for each type $\tau$, the number of remaining parts of type $\tau$ that are not spare parts is at most the number of agents who have been reserved for this type. We assign these parts to the corresponding agents. The $T$ other reserved agents receive the spare parts.

\paragraph{Serving the requests.}
Each agent who has selected a usable part $P$ requests each position in $P\cap[h]$ itself, i.e., if it is the $b$th position in a list, then she requests one of the first $b$ positions of this list. The same holds for each remaining part, with two exceptions, where we may assume that $\frac1{c_0}$ is an integer. First, we divide the positions of the remaining parts in each list $I$ into groups of $\frac{k_I}{c_0}$ consecutive positions, where the last group may be smaller, and select one position from each complete group such that at most one of them belongs to each remaining part. This is possible by Hall's theorem, because the sum of $\frac{c_0}{k_I}$ over the positions of a remaining part is at most $1$ if $c_0$ is sufficiently small. The selected positions are \emph{deferred}, i.e., the request may be served by any position in the list. Second, for the spare parts and the parts chosen by agents in $U$, the deadline of each request is changed to the $D_0$th position of the list if it is later than that. There are at most $s^{O(1)}(T+|U|)\le n^{0.89}$ such changes.

We claim that all requests in each list $I$ can be served. By \eqref{eq:move-balance}, their number is exactly~$|I|$, so by \cref{lem:hall}, we have to show for each $b<|I|$ that at most $b$ of them have a deadline up to the $b$th position. If $b<K$, then only the remaining parts have such requests, and their number is at most~$b$. If $b\ge K$, then let $b'$ be the smallest number in $B_I$ with $b'\ge b$. The left-hand side of \eqref{eq:move-safety} is nondecreasing in $b$, and its value for $b'$ is at most $(1-\frac{c_0\eta}{k_I})b'+\frac F\eta$. As $b'\le(1+\frac{c_0\eta}{4k_I})b$, the value for $b$ is at most $(1-\frac{c_0\eta}{2k_I})b+\frac F\eta$. By the choice of the deferred positions, the number of requests with a deadline up to the $b$th position is at most this value plus~$1$, and if $b\ge D_0$, plus~$n^{0.89}$. This is at most $b$, since $\frac{c_0\eta}{2k_I}K\ge n^{0.76}>\frac F\eta+1$ and $\frac{c_0\eta}{2k_I}D_0\ge n^{0.91}>\frac F\eta+1+n^{0.89}$. Hence, all requests can be served.

\paragraph{Small goods.}
It remains to allocate the goods in $M\setminus[h]$. As in the proof of \cref{lem:scarce}, an agent can request a fraction $z\in[0,1]$ of these goods, i.e., for each positive integer $j$ with $\frac jz\le m-h$, she requests one of the first $\lceil\frac jz\rceil$ of these goods. If these requests are served, then she receives at least a fraction $z$ of the utility of these goods, up to a loss of at most the utility of a single good. Each agent in $\cR\cup U$ whose remaining part has $\omega$ tokens requests a fraction of $\frac1{2\gamma s}+(1-\frac1s)\frac\omega l$, where we omit the last term in the case $l=0$. These fractions sum up to at most~$1$, because there are at most $2\gamma$ such agents, and the remaining templates have at most $l$ tokens in total. Hence, all requests can be served. We allocate all goods that have not been requested arbitrarily.

We show that every agent approves her bundle. First, if an agent has selected a usable part $P$, then her bundle dominates $P\cap[h]$, and the claim follows from the definition of a usable part and \cref{lem:exchange-items}. Second, let $i\in U$. If $u_i(M\setminus[h])\ge12\gamma s^2$, then her fraction of these goods is worth at least $6s-4s=2s$. Otherwise, her bundle dominates a reference part $W_j$ that she approves, and the claim follows from \cref{lem:exchange-items}. Finally, let $i\in\cR$. For her, all goods in $M\setminus[h]$ are small, and as we have seen in \cref{sec:tokens}, $\omega t_i/l\ge\omega-O(1)$. Hence, she receives small goods with a total utility of at least $\omega-O(1)$. If she has received a spare part, then all of its requests have been served within the first $D_0\le n^{0.99}$ positions of their lists, and she approves her bundle by \cref{lem:reference-goods}(v). Otherwise, she fits the profile of the remaining part, and at most one position has been exchanged for a later one in the same list, so she approves her bundle by \cref{lem:reference-goods}(iv). This completes the proof of \cref{thm:arbitrary} for goods.\qed

%% file: sections/app_chores.tex
\section{\texorpdfstring{Proof of \cref{thm:arbitrary} for Chores}{Proof of Theorem \ref*{thm:arbitrary} for Chores}}\label{app:chores}

We use the parameters $c$, $s$, $\gamma$, $K$, and the numbers $F$ from \cref{sec:goods}. The \emph{cost} of a chore $g$ for agent $i$ is $v_i(g)=-u_i(g)\ge0$. Hence, a bundle $A$ is $\delta$-acceptable for agent $i$ if there is a redistribution for which no group containing her can divide its chores into parts with a cost of at most $v_i(A)-\delta$ each. The proof has the same structure as for goods, and we focus on the differences.

\subsection{Normalization and Partitions}\label{app:chores-normalize}

We say that agent $i$ \emph{approves} a bundle $A$ of chores if $A$ is $O(1)$-acceptable for her or $v_i(A)\le\frac s2$.

\begin{lemma}\label{lem:normalize-chores}
In order to prove \cref{thm:arbitrary} for chores, it suffices to show that for sufficiently large $n$, there is an allocation in which every agent approves her bundle whenever the instance satisfies the following conditions: there is a common ranking of $m\le32sn$ chores, no chore costs more than $4s$ for any agent, and every agent has a partition of the chores into $n$ parts with a cost of at most~$5s$.
\end{lemma}

\begin{proof}
By \cref{lem:ranking}, we may start with a common ranking. Suppose that agent $i$ assigns the chores to $n$ parts one after another, in the order of decreasing cost, and always chooses a part that currently has the smallest cost. If every part has positive cost in the end, then we scale her costs such that the smallest cost of a part is~$s$. Otherwise, fewer than $n$ chores have positive cost, and we scale her costs such that each of these chores costs at least~$4s$. Let $\hat v_i(g)=\min\{v_i(g),4s\}$. As in the proof of \cref{lem:normalize}, each of the parts costs at most $4s$ with respect to~$\hat v_i$.

Let $A$ be a bundle with $\hat v_i(A)\le\frac s2$. We claim that $A$ is acceptable with respect to~$v_i$. This is clear if $v_i(A)=0$. Otherwise, all parts above cost at least~$s$, so they still cost at least $\frac s2$ each if we remove the chores in~$A$. We merge two of the resulting sets and obtain a redistribution in which each set costs at least $\frac s2\ge v_i(A)$. Hence, the average cost in every group containing agent $i$ is at least $v_i(A)$, and $A$ is acceptable.

Next, let $A$ be a bundle that is $\delta$-acceptable with respect to $\hat v_i$ for some $\delta<s$. We claim that $A$ is $\delta$-acceptable with respect to $v_i$, with the same redistribution. Suppose for contradiction that some group containing agent $i$ can divide its chores into parts with $v_i(P)\le v_i(A)-\delta$ each. If $\hat v_i(A)=v_i(A)$, then $\hat v_i(P)\le\hat v_i(A)-\delta$ holds for all of these parts, a contradiction. Otherwise, $A$ contains a chore $g$ with $v_i(g)>4s$. Since there is a partition into parts with $\hat v_i(P)\le4s$, and since $A$ is $\delta$-acceptable with respect to $\hat v_i$, the other chores in $A$ cost less than~$\delta$. Thus, the part that contains $g$ costs at least $v_i(g)>v_i(A)-\delta$, a contradiction.

If a bundle $A$ is $O(1)$-acceptable with respect to $v_i$ and $v_i(A)>\frac s2$, then the maximin share of every group in \eqref{eq:group} has absolute value at least $v_i(A)-O(1)=(1-O(\frac1s))v_i(A)$. Hence, agent $i$ is satisfied up to a loss of $O(\frac1s)=O(1/\log n)$. Finally, if there are more than $32sn$ chores, then we merge chores as in the proof of \cref{lem:normalize}, starting with the $16sn$ most expensive ones. This step only uses the costs with respect to~$\hat v_i$, and it increases the constants by at most~$\frac12$.
\end{proof}

From now on, we assume that the conditions in \cref{lem:normalize-chores} are satisfied. Let $h=m$, so all chores are arranged on the positions in $[h]$, from the cheapest to the most expensive chore. There are no tokens, and every agent is a candidate.

A chore is a \emph{dummy} for agent $i$ if it costs less than $s^{-2}$. Let $\cP^i$ be a leximin partition of agent $i$ with respect to the costs that are obtained by replacing the costs of all dummies by~$0$, where the dummies are distributed evenly among the parts. Each part of $\cP^i$ costs at most $5s$ with respect to these costs, so it contains $O(s^3)$ chores, among them $O(s)$ dummies. The original cost of a part is larger by only $O(\frac1s)$. Hence, by \cref{lem:leximin}, all parts are $1$-acceptable for agent~$i$.

We also need a partition $\cQ^i$ that is divided into packets. The chores with a cost of at least $s^{-2}$ are divided into grades, cells, and batches in the same way as the large goods in \cref{sec:packets}, where the utility of a good is replaced by the cost of a chore. In addition, all dummies form an ordinary grade with parameter~$s$. The virtual value of a batch with $b$ chores is defined as $b$ times the average cost of a chore in the cell minus $\frac1s$, or as $0$ if this difference is negative. Hence, the cost of a batch is at least its virtual value and at most $\frac2s$ larger. As before, the atoms of each part are collected in packets, and values are rounded down. The dummies of each part form an additional packet in layer~$s$, and all of these packets have the same label. The \emph{score} of a part is now \emph{minus} the sum of the rounded values of its packets, without dummies. If the atoms of a part have a total value of $z$, then
\begin{equation}\label{eq:score-chores}
-z\ \le\ \text{score}\ \le\ -z+\tfrac zs+O(1).
\end{equation}
Agent $i$ chooses a partition $\cQ^i$ in which the smallest score is as large as possible and, subject to that, the second smallest score, and so on, where the dummies are again distributed evenly among the parts.

\begin{lemma}\label{lem:packets-chores}
Consider any partition that is obtained from $\cQ^i$ by permuting packets with the same label. Then each part contains $O(s)$ atoms and $O(s)$ dummies, has total weight~$O(1)$, and is $O(1)$-acceptable for agent~$i$.
\end{lemma}

\begin{proof}
We start with the partition $\cP^i$, ignore the dummies, and replace the chores in the special grade by the batches of~$\cQ^i$. As the virtual values of all batches add up to at most the cost of all of these chores, \eqref{eq:cut} implies that we can assign the batches in such a way that the value of each part increases by at most~$3$. The scores of the resulting parts are at least $-5s-3$. By the choice of $\cQ^i$, the same holds for all scores in~$\cQ^i$, and also after permuting packets with the same label. Hence, by \eqref{eq:score-chores}, each part has a value of~$O(s)$. Since full batches have a virtual value of at least $\frac13$, the first two statements follow as in \cref{lem:packets}.

Let $A$ be a part with score $v=-O(s)$. By \eqref{eq:score-chores} and since the part contains $O(s)$ batches and $O(s)$ dummies, we have $v_i(A)\le-v+O(1)$. We use the other parts as a redistribution. Suppose that a group containing agent $i$ can divide its chores into parts with a cost of at most $v_i(A)-C_1$ each, where $C_1$ is a large constant. We ignore the dummies, and replace the chores of the special grade by the original batches of the group. As above, this is possible such that the value of each part is at most $v_i(A)-C_1+3\le-v-C_1+O(1)$. By \eqref{eq:score-chores}, the score of each part is larger than $v$ if $C_1$ is sufficiently large, which contradicts the choice of~$\cQ^i$.
\end{proof}

The partitions $\cQ^i$ satisfy the conditions in \cref{app:graded}, where the first grade consists of the dummies, the second one is the special grade, and the parameters of the other grades are nonincreasing. Therefore, the construction in \cref{app:reference} can be applied without any change, and we obtain the statements of \cref{lem:reference-goods} for chores, with $\omega_j=0$ for all $j$ and $X=\emptyset$, except for the last property in~(i), which refers to the values of goods. For (iv) and (v), we use \cref{lem:packets-chores} instead of \cref{lem:packets}. We choose the set $\cR\subseteq\mathcal C$ of reserved agents in the same way as in \cref{app:complete}, and call the other agents ordinary.

\subsection{Groups and Regions}\label{app:regions}

The exchange with the ordinary agents requires a new idea. In the case of goods, we have used prices in order to show that a usable part $P$ of an ordinary agent cannot contain too many positions on lists with a small parameter. For chores, this may happen: a chore that is expensive for a donor may be cheap for an ordinary agent, who may have a large number of such chores in each of her parts. In this case, however, a large set of consecutive positions belongs to the same grade of the ordinary agent, so it does not matter to her which of these positions she receives. It is therefore not necessary to balance the numbers of items for each list separately. Instead, we combine consecutive lists into a \emph{region}. The disadvantage is that the requests in a region have to be served in a suitable order. In order to create enough slack for this, we allow each ordinary agent to postpone one of her requests to the end of a region.

\paragraph{Personal grades.}
Let $i$ be an ordinary agent. We divide the positions into consecutive \emph{personal grades}. For each integer $a\ge1$, the chores with a cost in $[a,a+1)$ form a personal grade, and for each integer $a\ge0$ with $2^{-a-1}\ge s^{-2}$, the chores with a cost in $[2^{-a-1},2^{-a})$ form a personal grade. The dummies form another personal grade. We omit empty grades. The parameter $j$ of a personal grade is the power of two such that the costs of its chores belong to $[\frac sj,\frac{2s}j)$, where all costs of at least $2s$ correspond to $j=1$, and the parameter of the dummies is $s^4$. Hence, there are $O(1+\frac sj)$ personal grades with parameter~$j$, and the parameters are nonincreasing from the first to the last grade. As each part $P\in\cP^i$ costs at most $5s$ and contains $O(s)$ dummies, the sum of $\frac1j$ over the chores in $P$ is~$O(1)$, where $j$ is the parameter of the personal grade of the respective chore.

We divide the ordinary agents into \emph{groups}. Two agents belong to the same group if their personal grades have the same sequence of parameters, and if the ends of their personal grades and the first and last positions of all lists occur in the same order, including ties. As there are $O(s)$ lists and $O(s)$ personal grades, there are at most $e^{O(s)}\le F$ groups. For each list, either all agents in a group have a personal grade with the same index that contains the list, or none of them has a personal grade that contains it.

\paragraph{Regions.}
Let us fix a group~$G$. The lists of each donor have a natural order, which we call the \emph{sequence} of this donor, since they belong to consecutive shifted grades. For each donor, we consider all lists that are contained in a personal grade of the agents in $G$ such that the parameter of the list is at most the parameter of the personal grade. For each personal grade, we combine each maximal set of consecutive lists of this kind into a \emph{region}. Every other list forms a region on its own. We say that a region is \emph{patient} if it is contained in a personal grade. In this case, an agent in $G$ can exchange any position in the region for any other position in the region at a cost of at most~$1$. By definition, every region that consists of more than one list is patient.

By the \emph{range} of a list or region, we mean the set of all positions from its first to its last position. The ranges of different lists of the same donor are disjoint. For each region~$Z$, let $k_Z$ be the largest parameter of a list in $Z$ or of a personal grade that intersects the range of~$Z$. We assign the weight $\frac1{k_Z}$ to the region. Let $I$ be a list that forms a region $Z$ on its own. If $Z$ is not patient and $k_Z>k_I^8$, then we call the list $I$ \emph{separated}. In this case, we have $k_I<\sqrt s$, so $I$ belongs to an ordinary grade of its donor, and by \cref{lem:few-deadlines}, the requests of the donor for positions in $I$ have at most $k_I$ different deadlines. Each pair of a separated list and one of these deadlines is called a \emph{class}, and we assign the weight $\frac1{k_Z}$ to each class. Recall that within each class, the assignment of the positions to the requests can be changed arbitrarily.

\begin{lemma}\label{lem:regions}
\begin{enumerate}[(i)]
\item The sum of $1+\log k_Z$ over all regions $Z$ and over all classes is $O(s)$, where $Z$ is the region of the class in the latter case.
\item For each $k\in\{1,2,4,\dots,s\}$, there are $O(s/k^{1/8})$ classes that belong to lists with parameter~$k$.
\item For each reference part and for each part in $\cP^i$ with $i\in G$, the sum of $\frac1{k_Z}$ over its positions is $O(1)$, where $Z$ is the region of the respective position.
\end{enumerate}
\end{lemma}

\begin{proof}
For (i), first consider the regions that are defined by a personal grade with parameter~$j$. As the parameters of the lists in the sequence of a donor are nonincreasing except for the first list, there are at most two such regions for each personal grade and each donor, and they satisfy $k_Z=j$. They contribute at most $\sum_jO(1+\frac sj)(1+\log j)=O(s)$, where $j$ ranges over the powers of two up to~$s^4$. Next, consider a list $I$ that is not contained in a personal grade. The largest parameter $j$ of a personal grade that intersects its range is the parameter of the first of these grades. We charge the list to the end of this grade, which lies within the range of~$I$. In this way, each donor charges at most one list to each personal grade. Since $k_Z\le\max\{j,k_I\}$, these lists contribute $O(s)$ as well. The remaining lists are contained in a personal grade whose parameter is smaller than~$k_I$. They satisfy $k_Z=k_I$, and contribute at most $\sum_I(1+\log k_I)=O(s)$. For the classes, we note that a separated list $I$ is charged to a personal grade with parameter $j=k_Z>k_I^8$, and has at most $k_I<j^{1/8}$ classes. Hence, the classes contribute at most $\sum_jO(1+\frac sj)j^{1/8}(1+\log j)=O(s)$.

For (ii), the separated lists with parameter $k$ are charged to personal grades with a parameter $j>k^8$, so there are at most $\sum_{j>k^8}O(1+\frac sj)=O(\frac s{k^8}+\log s)$ of them. Each of them has at most $k$ classes. As we may assume that $k<\sqrt s$, the claim follows. For (iii), the parameter of the list and the parameter of the personal grade of each position in $Z$ are at most~$k_Z$, so the claim follows from \cref{lem:reference-goods}(ii) and from the bound on the sum of $\frac1j$ above.
\end{proof}

\subsection{Fractional Exchange for Chores}\label{app:move-chores}

We consider a single group $G$ and describe the exchange between the reference parts and the parts of the agents in~$G$. As in \cref{sec:exchange-goods}, each reference part is divided into pieces. The vectors now have one coordinate for the number of parts, one for each label, one for each region, and one for each class. The vectors of templates are defined as before. The vector of a packet has entry $1$ for its label; for each region, it counts the positions of the packet in this region that do not belong to separated lists, and for each class, it counts the positions of the packet that belong to this class. In addition, each position $p$ in a separated list forms a piece on its own, whose vector has entry $-1$ for the class of $p$ and entry $1$ for the region of~$p$. We regard $p$ as a position of this piece rather than of its packet. The reason for this separation is that an agent may have a large number of chores in the range of a separated list, although the packets of the donor only contain a few of them.

For an agent $i\in G$, a part $P\in\cP^i$ is \emph{usable} if it contains none of the first $K$ positions of any list. We obtain a \emph{variant} of $P$ by choosing at most one position $p\in P$ in a patient region and postponing it to the last position of this region. We say that the \emph{deadline} of $p$ is this last position, and the deadline of every other position in $P$ is the position itself. The vector $a_P$ has entry $1$ for the number of parts, $|P\cap Z|$ for each region $Z$, and $0$ for all labels and classes, and it is the same for all variants of~$P$. By the same argument as for \cref{lem:vectors}, using \cref{lem:regions}, all of these vectors have weighted norm~$O(1)$, there are $O(s)$ coordinates, and the product of the inverses of their weights is~$e^{O(s)}$. Moreover, the vectors of all pieces add up to the average, over all agents in $G$, of the sum of the vectors of their $n$ parts.

Let $x_r\in[0,1]$ for each piece $r$, and let $y_i(P')\ge0$ for each agent $i\in G$ and each variant $P'$ of a usable part, where the numbers for all variants of the same part sum up to at most~$\frac1{|G|}$. For a set $B$ of positions, let $X(B)$ be the sum of $x_r$ over all pieces $r$, where each piece is counted once for each of its positions in $B$, and let $Y(B)$ be the sum of $y_i(P')$, where each variant is counted once for each of its deadlines in~$B$. Hence, $X(B)$ measures how many positions in $B$ are removed from the reference parts, and $Y(B)$ measures how many positions in $B$ are needed. For a list $I$ in a region $Z$, let $Z_I$ be the union of all lists in $Z$ that precede~$I$, and let $I_b$ be the set of the first $b$ positions of~$I$. We require that
\begin{align}
\sum_rx_ra_r&=\sum_{i\in G}\sum_{P'}y_i(P')\,a_{P'},\label{eq:chore-balance}\\
Y(Z_I)&\le X(Z_I)&&\text{for each list }I,\label{eq:chore-start}\\
Y(Z_I\cup I_b)-X(Z_I\cup I_b)&\le\frac{c_0}{k_I}\bigl(b-X(I_b)\bigr)&&\text{for each list $I$ and }K\le b<|I|.\label{eq:chore-inside}
\end{align}
In \eqref{eq:chore-inside}, $b-X(I_b)$ is the number of positions in $I_b$ that remain in the reference parts, and the right-hand side is the slack that is created by deferring one position of each remaining part to the end of its list. Note that this slack is only available within a list. The following lemma is the analogue of \cref{lem:move}.

\begin{lemma}\label{lem:move-chores}
For each group, there are numbers $x_r$ and $y_i(P')$ that satisfy these conditions such that the sum of $x_r$ over all templates is at least $n-KF$.
\end{lemma}

The proof is based on the same idea as the proof of \cref{lem:move}. However, the weighted norms of the vectors that describe the prices of the positions of a part $P$ are not bounded anymore. We therefore cannot use Cramer's rule for the final step. Instead, we use the following lemma, which shows that large prices can be reduced in such a way that their proportions almost remain the same. The proof is given in \cref{app:rescaling}.

\begin{lemma}\label{lem:reduce}
Let $\varphi_0,\dots,\varphi_N$ be linear forms in $O(s)$ variables, and suppose that the absolute values of any two nonzero subdeterminants of maximal order of their coefficient matrix differ by a factor of at most~$F$. Let $z_0,\dots,z_N$ be the values of the forms at some point, where $z_0=1$. Then there is another point such that the values $z'_0,\dots,z'_N$ at this point have the following properties.
\begin{enumerate}[(i)]
\item We have $z'_0=1$. For each $i$, the numbers $z_i$ and $z'_i$ have the same sign or are both~$0$, and $|z'_i|\le\min\{|z_i|,F\}$.
\item If $0<z_i\le z_j$, then $\frac{z'_i}{z_i}\ge(1-\frac{z_i}{4z_j})\frac{z'_j}{z_j}$.
\end{enumerate}
\end{lemma}

\begin{proof}[Proof of \cref{lem:move-chores}]
We use linear programming duality as in the proof of \cref{lem:move}. Let $\pi$ be a vector of prices for the coordinates. For each position $p$ in a list~$I$, let $\beta_p$ be the sum of the multipliers of all conditions \eqref{eq:chore-start} and \eqref{eq:chore-inside} for which $p$ belongs to the set on the left-hand side, and let $\hat\beta_I$ be the sum of the multipliers of those conditions that refer to later lists in the same region. Hence, $\beta_p\ge\hat\beta_I$ for each $p\in I$, and $\hat\beta_I=0$ if $I$ is the last list of its region. The dual objective is
\begin{equation}\label{eq:dual-chores}
\sum_r\max\left\{\beta(r)-\pi a_r+c_r,\ \tilde\beta(r)\right\}+\frac1{|G|}\sum_{i\in G}\ \sum_{P\in\cP^i\text{ usable}}\max\left\{\pi a_P-\beta(P)+\max_{p\in P\text{ patient}}\beta_p,\ 0\right\},
\end{equation}
where $\tilde\beta(r)$ is the sum of $\frac{c_0}{k_I}(\beta_p-\hat\beta_I)$ over all positions $p$ of $r$ with $p\in I$, and a position is \emph{patient} if it belongs to a patient region. The maximum in the second sum is $0$ if $P$ has no patient position. It occurs because each part has a variant for which one patient position is postponed to the end of its region, where the price is~$0$. We have to show that \eqref{eq:dual-chores} is at least $n-KF$.

\emph{Rounding the prices.} We proceed as in Step~1 of the proof of \cref{lem:move} for each packet $r$, where we replace $\beta_p$ by $\beta_p-\hat\beta_I$ for each position $p\in I$ of~$r$, and $\pi a_r$ by the difference $v_r$ between $\pi a_r$ and the sum of $\hat\beta_I$ over the positions of~$r$. Then we add the numbers $\hat\beta_I$ to the rounded prices again. If $p$ belongs to a separated list, i.e., it forms a piece $r$ on its own, then we simply set $\bar\beta_p=\max\{\pi a_r,0\}$. In this way, \eqref{eq:pay} remains valid for all pieces~$r$. If prices of positions in $P$ increase, then the corresponding summand in the second sum of \eqref{eq:dual-chores} does not increase, because $\beta(P)-\max_p\beta_p$ is nondecreasing in all prices. If they decrease, then the summand increases by at most the total decrease. As before, it follows that \eqref{eq:dual-chores} is at least
\begin{equation}\label{eq:rounded-chores}
\sum_r\max\left\{\bar\beta(r)-\pi a_r+c_r,\ 0\right\}+\frac1{|G|}\sum_{i\in G}\ \sum_{P\in\cP^i\text{ usable}}\max\left\{\pi a_P-\bar\beta(P)+\max_{p\in P\text{ patient}}\bar\beta_p,\ 0\right\}.
\end{equation}
For each packet $r$ in layer~$k$, the number $v_r$ is a linear function of the prices in $\pi$ for labels of this layer and for regions and classes that belong to lists with parameter $k$ (or possibly $s^4$ in the case $k=s$), and of the numbers $\hat\beta_I$ for these lists. By \cref{lem:reference-goods}(i),(ii) and \cref{lem:regions}(ii), these are $O(s/k^{1/8})$ variables. Hence, \eqref{eq:few-scales} holds for the number of scales in each layer as before.

\emph{Reducing the prices.} We regard the entries of $\pi$, the numbers $\hat\beta_I$, and the scales as variables. In addition, we introduce a variable for the constants, whose value is~$1$. We apply \cref{lem:reduce} to the following forms: all variables; the forms $\bar\beta(r)-\pi a_r+c_r$ for all pieces~$r$; the prices $\bar\beta_p$ of all positions; and for each usable part $P$, the form $V_P$, which is $\pi a_P$ minus the sum of $\bar\beta_p$ over all positions $p\in P$ that are not patient, and the forms $V_P-\bar\beta_p$ for all patient positions $p\in P$. To verify the assumption of the lemma, we assign the weight $k^{-8}$ to the numbers $\hat\beta_I$ of lists with parameter $k$ and to the scales in layer~$k$, where we use $k=s$ for lists with parameter~$s^4$. We claim that the weighted norm of each form is~$O(1)$. This is clear for the first three kinds of forms. For $V_P$, consider a position $p\in P$ that is not patient, and let $I$ and $Z$ be its list and its region. If $I$ is separated, then $\bar\beta_p$ is $0$ or the difference of the prices of a region and a class with weight $\frac1{k_Z}$ each. Otherwise, $k_Z\le k_I^8$ or $k_Z\le s^4$, so the weighted norm of $\bar\beta_p$ is at most $O(\frac1{k_Z})$ as well. By \cref{lem:regions}(iii), the sum of these norms over all $p\in P$ is~$O(1)$. As in the proof of \cref{lem:move}, it follows from Hadamard's inequality and from the integrality of the coefficients after multiplying them by the numbers $N_k$ that the absolute values of all nonzero subdeterminants are between $e^{-O(s)}$ and~$e^{O(s)}$.

Hence, \cref{lem:reduce} yields new values for all variables such that the values of all of these forms have absolute value at most~$F$. We denote the new values by a prime. The first sum in \eqref{eq:rounded-chores} does not increase, since the values of the corresponding forms keep their sign and do not increase in absolute value. For each usable part $P$, let $b_1,\dots,b_l$ be the prices $\bar\beta_p$ of its patient positions, let $b=\max\{b_1,\dots,b_l,0\}$, and let $S=b_1+\dots+b_l$. We claim that $\max\{V'_P-S',0\}\le\max\{V_P-S+b,0\}$. If $V_P\le b$, then $V_P\le0$ or $V_P-b_j\le0$ for some~$j$. This remains true for the new values, so the left-hand side is~$0$. Otherwise, by \cref{lem:reduce}(ii), $V'_P-S'\le\frac{V'_P}{V_P}(V_P-(1-\frac b{4V_P})S)$. If $S\le V_P+b\le2V_P$, then $\frac b{4V_P}S\le b$, and the claim follows from $V'_P\le V_P$. If $S>V_P+b$, then $(1-\frac b{4V_P})S\ge V_P+b-\frac b4-\frac{b^2}{4V_P}\ge V_P$, so the left-hand side is~$0$ again. This proves the claim. In other words, the postponed position pays for the errors that occur when we reduce the prices.

We conclude that \eqref{eq:rounded-chores} is at least
\[
\sum_r\max\left\{\bar\beta'(r)-\pi'a_r+c_r,\ 0\right\}+\frac1{|G|}\sum_{i\in G}\ \sum_{P\in\cP^i\text{ usable}}\max\left\{\pi'a_P-\bar\beta'(P),\ 0\right\},
\]
where all prices are at most~$F$. Each agent has at most $O(sK)$ parts that are not usable, and each of them contains $s^{O(1)}$ positions. Hence, the last part of the proof of \cref{lem:move} applies without any change and shows that this expression is at least $n-KF$.
\end{proof}

\subsection{Rounding and Repairing the Exchange}\label{app:repair}

We now round the solutions from \cref{lem:move-chores} for all groups simultaneously. As in \cref{app:complete}, let $\eta=\frac\gamma n$. We multiply all numbers in the solution for each group $G$ by~$\frac{|G|}n$. For each reference part~$W_j$, we again introduce a number $q_j=\eta$, which represents the fraction that is set aside.

\paragraph{Rounding.}
Each piece can be removed for the benefit of any group. We therefore use a separate number $x_r^G$ for each group~$G$. Since the groups contain $n-\gamma$ agents in total, the following conditions are satisfied for each reference part~$W_j$. First, for each template and each packet $r$ of $W_j$, the numbers $x_r^G$ for all groups sum up to at most $1-q_j$. Second, for each position in $W_j$, the numbers $x_r^G$ for all groups sum up to at most $1-q_j$, where $r$ is the piece of the position with respect to~$G$, i.e., its packet or the position itself. All vertices of the polytope defined by these conditions are integral. To see this, we make the following random choices. We set $W_j$ aside with probability~$q_j$. Otherwise, each template and each packet is removed for one of the groups or for none of them, with the given probabilities. Finally, for each position $p$, consider the event that $W_j$ is not set aside and that the packet of $p$ is not removed for a group for which $p$ belongs to the packet. The probability of this event is at least the sum of $x_r^G$ over the groups $G$ for which $r=\{p\}$ is a piece on its own, so in this event, we can choose at most one of these groups with suitable probabilities. Hence, every vector in the polytope is a convex combination of integral vectors.

We now proceed exactly as in \cref{app:complete}. The numbers $y_i(P')$ of each ordinary agent sum up to at most~$1$. We choose a vertex of the polytope for which the following quantities are fixed: the sum of $x_r^G$ over all templates and all groups; the difference between the two sides of \eqref{eq:chore-balance} for each group; the difference between the two sides of \eqref{eq:chore-start} for each group and each list; the sum of $q_j$ over all reference parts of each type; and for each group, each list $I$, and each $b\in B_I$, the number $Y(Z_I\cup I_b)-X(Z_I\cup I_b)+\frac{c_0}{k_I}X(I_b)$. As there are at most $F$ groups, at most $F/\eta$ quantities are fixed. We replace the numbers of all agents and reference parts that are not integral by~$0$, which changes each of these quantities by at most~$F/\eta$. We thus obtain a selected variant for all but a small number of the ordinary agents and, for each group, a set of pieces that are removed for this group.

\paragraph{The boundaries of the lists.}
It remains to restore the equations \eqref{eq:chore-balance} and the inequalities \eqref{eq:chore-start}. For goods, we have simply discarded some of the selected pieces and parts. Here, this is not sufficient, because there is no slack in \eqref{eq:chore-start}: at the end of a list, the number of remaining positions for the ordinary agents may be exactly as large as their demand, even if both of them are small. If we discard a piece that contributes positions to the first lists of a region, then we may violate the inequality, and as an agent may have a large number of requests, we cannot simply discard an agent for each such position. The following lemma allows us to discard pieces and parts in the right proportions.

\begin{lemma}\label{lem:trim}
Let $\mathcal A$ be a matrix with $O(s)$ columns such that the absolute values of any two nonzero subdeterminants of maximal order differ by a factor of at most~$F$. Let $w$ be a vector with positive entries such that $\mathcal Aw=0$, let $w_*$ be its largest entry, and let $b_i\ge0$ be numbers with $\sum_i\log(2+b_i)=O(s)$. Then there are numbers $h_i\in[0,1]$ such that the vector $w'$ with entries $w'_i=h_iw_i$ satisfies $\mathcal Aw'=0$ and the following conditions.
\begin{enumerate}[(i)]
\item For each $i$, we have $w_i-w'_i\le2n^{-0.30}w_*$, and $w'_i=0$ or $w'_i\ge n^{-0.62}w_*$.
\item For each $i$, we have $\sum_jb_jw_j\max\{h_i-h_j,0\}\le w'_i$.
\end{enumerate}
\end{lemma}

The proof is given in \cref{app:rescaling}. We use the lemma as follows. The index $i$ represents a selected variant or a removed piece, and $b_i$ is the number of positions of a piece. If $h_i>h_j$, then the variant $i$ is kept with a larger weight than the piece~$j$, so some positions that $i$ would like to receive may be missing. Condition~(ii) states that in total, at most one position of the variant $i$ is missing on average, so we can postpone this position.

\begin{lemma}\label{lem:repair}
By discarding at most $n^{0.73}$ of the removed pieces and selected variants, and by postponing at most two further positions of each selected variant to the ends of their patient regions, we can ensure that \eqref{eq:chore-balance} and \eqref{eq:chore-start} hold for each group.
\end{lemma}

\begin{proof}
We consider a single group~$G$ and all removed pieces and selected variants for this group, which we call \emph{operations}. The vector of an operation is $a_r$ for a piece $r$ and $-a_P$ for a variant of~$P$. For a list $I$ in a region $Z$ that is not the first list of $Z$, we call the left end of $I$ a \emph{boundary}. For a boundary, \eqref{eq:chore-start} states that the number of deadlines of the variants in $Z_I$ is at most the number of positions of the pieces in $Z_I$. We refer to these two numbers as the \emph{demand} and the \emph{supply} at the boundary, respectively. Note that every region with a boundary is patient.

We add at most $F/\eta$ \emph{artificial} operations such that all conditions are satisfied: positive or negative unit vectors for the coordinates, and for each region, pieces with vector $0$ that contribute a single position at the beginning of the region. Consider the cone of all nonnegative vectors $z$ with an entry for each operation such that the vectors of the operations, multiplied by these entries, sum up to~$0$, and such that at each boundary, the demand is at most the supply, where each operation is counted according to its entry. The vector with all entries equal to $1$ belongs to this cone. Hence, it is a sum of vectors that belong to extreme rays of the cone. Let $w$ be one of them, and restrict it to the operations with a positive entry. There are only $O(s)$ constraints besides the nonnegativity constraints, so $w$ has $O(s)$ positive entries.

Let $\mathcal A$ be the matrix that consists of the vectors of these operations, and let $b_i$ be the number of positions of the operation $i$ if it is a piece, and $b_i=0$ if it is a variant. We claim that $\sum_i\log(2+b_i)=O(s)$. Consider the packets in layer~$k$. Their vectors and their contributions to the supply at all boundaries are determined by $O(s/k^{1/8})$ numbers, namely, the numbers of the labels of this layer and the numbers of positions in each list with parameter $k$ (or $s^4$ if $k=s$) and in each class. As $w$ belongs to an extreme ray, it is determined up to a factor by its tight constraints. In other words, if a vector satisfies the balance equations, satisfies the inequalities that are tight for $w$ with equality, and has entry $0$ wherever $w$ does, then it is a multiple of~$w$. If more than $O(s/k^{1/8})$ of these packets had a positive entry, then a linear dependence between the corresponding numbers would yield such a vector, so $w$ would only have positive entries for these packets. This is impossible, since the entries for the labels do not cancel. Hence, at most $O(s/k^{1/8})$ packets in layer $k$ have a positive entry. Each of them contains at most $k^{O(1)}$ positions, and all other pieces contain at most one position. This proves the claim. The assumption on the subdeterminants of $\mathcal A$ is satisfied by the same argument as in the proof of \cref{lem:move}, since the vectors are integral and have weighted norm~$O(1)$.

We apply \cref{lem:trim} to $w$. The resulting vector $w'$ still satisfies the balance equations, but not necessarily the inequalities at the boundaries. For each region, we match the demand of the original vector $w$ with the supply: since the demand at each boundary is at most the supply, we can match all deadlines of the variants before the last list of the region with positions of pieces in the same list or in an earlier list of the region. Suppose that an amount $a$ of the demand of variant $i$ is matched with the supply of piece~$j$. We keep an amount of $a\min\{h_i,h_j\}$ of this demand, and postpone an amount of $a\max\{h_i-h_j,0\}$ to the end of the region. By \cref{lem:trim}(ii), the total amount postponed by variant $i$ is at most~$w'_i$. Hence, we can represent the variant $i$ by variants in which at most one further position is postponed and whose total weight is~$w'_i$. The inequalities at the boundaries are satisfied afterwards.

We do this for all vectors $w$ in the sum above. We then discard all vectors $w'$ in which an artificial operation has a positive entry. Next, as long as there is a boundary whose supply is positive but smaller than~$n^{0.06}$, we discard all vectors $w'$ that contribute to this supply. This happens at most once for each boundary. We claim that the total decrease of the entries due to all of these steps is at most $n^{0.72}$. The sum of the largest entries $w_*$ over all vectors $w$ is at most the number of operations, which is $s^{O(1)}n$. Hence, the first part of \cref{lem:trim}(i) shows that the decrease due to replacing $w$ by $w'$ is at most $F\,n^{0.70}$. By the second part, if an artificial operation or a piece that contributes to the supply at a certain boundary has a positive entry in $w'$, then this entry is at least $n^{-0.62}w_*$. Since the sum of these entries over all vectors is at most $F/\eta$ and $n^{0.06}$, respectively, the sum of $w_*$ over the vectors that are discarded is at most $F\,n^{0.62}(\frac1\eta+n^{0.06})\le Fn^{0.69}$. This proves the claim. Afterwards, there are no artificial operations, and the supply at each boundary is $0$ or at least~$n^{0.06}$.

The sum of the remaining vectors $w'$ assigns a weight of at most $1$ to each operation, where the weight of a variant may be divided among several variants that differ in the last postponed position. We round these weights to $0$ and $1$ by choosing a vertex of the polytope for which the balance equations, the demand and the supply at each boundary, and the total weight are fixed. All but $O(s)$ operations have an integral weight at this vertex. We discard the exceptions, and restore the balance equations by discarding at most $F$ further operations according to \cref{lem:balance}. Then the demand and the supply at each boundary have changed by at most~$F$. In particular, if the supply was~$0$, then it is still $0$, and so is the demand. At every other boundary with more demand than supply, we choose at most $F$ variants with a deadline before the boundary and postpone one of these deadlines to the end of the region for each of them. Since there are at least $n^{0.06}-F$ such deadlines and each variant has only $s^{O(1)}$ of them, we can choose different variants for all boundaries. This does not violate the inequality at another boundary. In total, each variant has postponed at most two further positions, and the number of discarded operations for all groups is at most $F\,n^{0.72}\le n^{0.73}$.
\end{proof}

\subsection{\texorpdfstring{Completing the Proof of \cref{thm:arbitrary} for Chores}{Completing the Proof of Theorem \ref*{thm:arbitrary} for Chores}}\label{app:complete-chores}

We apply \cref{lem:repair}. Let $U$ be the set of the ordinary agents who have not selected a variant in the end. By \cref{lem:move-chores} and since there are at most $F$ groups, we have $|U|\le KF+\frac F\eta+n^{0.73}\le n^{0.84}$, and exactly $\gamma+|U|$ templates remain.

We assign the remaining packets to the remaining templates as in \cref{app:complete}. For the positions in separated lists, we also have to restore the relation between packets and positions, because a position in a separated list may have been removed without its packet, or the other way around. By \eqref{eq:chore-balance}, the number of remaining positions in each class is equal to the number of positions of this class that the remaining packets need. As the positions in each class can be assigned arbitrarily to the requests of the same donor with the same deadline, we can match the packets with the positions. Hence, we obtain $\gamma+|U|$ remaining parts, which satisfy \cref{lem:reference-goods}(iv). The parts that have been set aside are still intact, and at most $n^{0.85}$ remaining parts do not belong to them.

We next assign these parts to the agents in $\cR\cup U$ as in \cref{app:complete}. For the agents $i\in U$, we only have to show that they approve at least $n/F$ of the reference parts $W_1,\dots,W_n$. Since the average cost is at most $5s$, at least half of these parts cost at most~$10s$. By \cref{lem:many} with $\delta=1$, $a=-10s$, $b=-\frac s2$, and utilities at most~$0$, at least $n/F$ parts are $1$-acceptable for agent $i$ or cost at most~$\frac s2$, as desired.

\paragraph{Serving the requests.}
We assign the requests to positions separately for the sequence of each donor. In contrast to \cref{app:complete}, a request for a position in a list may also be served by a position in an earlier list of the same sequence. Each agent who has selected a variant uses the deadlines of the variant. For the remaining parts, we define the deadlines as in \cref{app:complete}. In particular, each remaining part defers at most one position to the end of its list, and the deadlines of the spare parts and of the parts for the agents in $U$ are not later than the $D_0$th position of the respective list.

Consider a list $I$ and a number $b\le|I|$, and let $I^-$ be the union of all lists that precede $I$ in the sequence. By \cref{lem:hall}, we have to show that at most $|I^-|+b$ requests have a deadline in $I^-\cup I_b$. For $b=|I|$, the number of such requests of the remaining parts is at most the number of positions in $I^-\cup I$ that have not been removed. On the other hand, the number of such requests of the selected variants is at most the number of positions in $I^-\cup I$ that have been removed. Indeed, for each group, this follows from \eqref{eq:chore-balance} for all regions that end in $I^-\cup I$, and from \eqref{eq:chore-start} for the next list if $I$ is not the last list of its region. Hence, the claim holds for $b=|I|$. In particular, it holds for $I^-$ in place of $I^-\cup I$. If $b<\min\{K,|I|\}$, then no variant has a deadline in $I_b$, so the claim follows as well.

Suppose that $K\le b<|I|$. For each group, let $f(b)$ be the difference $Y(Z_I\cup I_b)-X(Z_I\cup I_b)+\frac{c_0}{k_I}X(I_b)$, where $X$ and $Y$ now refer to the removed pieces and the selected variants in the end. By the choice of the deferred positions, the number of requests with a deadline in $I^-\cup I_b$ is at most $|I^-|+b-\frac{c_0}{k_I}b+1+\sum_Gf(b)$, plus $n^{0.89}$ if $b\ge D_0$. For $b\in B_I$, \eqref{eq:chore-inside} implies that the sum of $f(b)$ over all groups was at most $(1-\eta)\frac{c_0}{k_I}b$ before the rounding. It has increased by at most $n^{0.74}$ due to the rounding and \cref{lem:repair}. For every other $b$, let $b'$ be the smallest number in $B_I$ with $b'\ge b$. Since $Y$ is nondecreasing and each position is removed at most once, the sum of $f(b)$ exceeds the sum of $f(b')$ by at most $b'-b\le\frac{c_0\eta}{4k_I}b$. In all cases, we obtain $\sum_Gf(b)\le(1-\frac\eta2)\frac{c_0}{k_I}b+n^{0.74}$. Hence, the number of requests above is at most $|I^-|+b$ because of $\frac{c_0\eta}{2k_I}K\ge n^{0.76}$ and $\frac{c_0\eta}{2k_I}D_0\ge n^{0.91}$, and all requests can be served.

\paragraph{Conclusion.}
If an agent has selected a variant of a part $P\in\cP^i$, then her bundle is obtained from $P$ by exchanging chores for earlier ones, except that at most three chores have been exchanged for later ones in the same patient region, at a cost of at most $1$ each. As $P$ is $1$-acceptable, she approves her bundle by \cref{lem:exchange-items}. The bundle of an agent in $U$ dominates a reference part that she approves, and the agents in $\cR$ approve their bundles by \cref{lem:reference-goods}(iv) and~(v). By \cref{lem:normalize-chores}, this completes the proof of \cref{thm:arbitrary}, except for the proofs of \cref{lem:reduce,lem:trim}.

\subsection{\texorpdfstring{Proofs of \cref{lem:reduce,lem:trim}}{Proofs of Lemmas \ref*{lem:reduce} and \ref*{lem:trim}}}\label{app:rescaling}

In both lemmas, we are given values that satisfy certain linear dependencies, and we would like to change these values in a controlled way. Suppose that there is a large gap between the values, i.e., each value is either much smaller or much larger than some number. As the coefficients of the dependencies are bounded, the smaller values have little influence on the larger ones. Hence, we can multiply all of the larger values by a common factor, and only have to correct them slightly. We apply this idea to all gaps at the same time. For this purpose, we consider the logarithms of the values. The function $\psi$ in the next lemma tells us how much of a gap can be removed, where the numbers $\ell(I)$ represent the lengths that are needed in order to make the influence of the smaller values negligible.

\begin{lemma}\label{lem:psi}
Let $\mathcal I$ be a finite collection of closed intervals in $[0,T_0]$, and let $\ell(I)\ge0$ for $I\in\mathcal I$ be numbers such that $\sum_I\ell(I)\le W_0$ holds for every subcollection of intervals whose interiors are pairwise disjoint. Then there is a continuous nondecreasing function $\psi\colon[0,T_0]\to[0,\infty)$ with $\psi(0)=0$ such that $t-\psi(t)$ is nondecreasing and at most $2W_0$, and such that for each $I=[t,t']\in\mathcal I$, we have $\psi(t)=\psi(t')$ or $(t'-t)-(\psi(t')-\psi(t))\ge\ell(I)$.
\end{lemma}

\begin{proof}
Let $r\colon[0,T_0]\to[0,1]$ be a function that is constant between any two consecutive endpoints of the intervals and minimizes $\int_0^{T_0}r$ subject to $\int_Ir\ge\min\{|I|,\ell(I)\}$ for each $I\in\mathcal I$. We define $\psi(t)=\int_0^t(1-r)$. If $r$ is positive between two consecutive endpoints, then by minimality, there is an interval $I\in\mathcal I$ that contains these endpoints and satisfies $\int_Ir\le\ell(I)$. We choose a minimal collection of such intervals that covers all ranges where $r$ is positive. No point belongs to the interior of three of them, because otherwise, one of them would be contained in the union of the other two. Therefore, we can divide the collection into two subcollections of intervals with pairwise disjoint interiors, and we obtain $T_0-\psi(T_0)=\int_0^{T_0}r\le2W_0$. The last property follows from the constraint for~$I$.
\end{proof}

If we removed all gaps completely, i.e., if we replaced each logarithm $t$ by $t-\psi(t)$, then two values with a very different size could become equal, and small errors could change their order. The next lemma avoids this by slowing down the removal whenever a long gap is almost removed.

\begin{lemma}\label{lem:rescale}
Let $\psi$ be a function as in \cref{lem:psi}, let $\Theta\subseteq[0,T_0]$ be a finite set, and let $\hat q\colon[0,T_0]\to(0,1]$ be a function with $|\log\hat q(t)-\log\hat q(t')|\le\frac1{64}|\psi(t)-\psi(t')|$ for all $t,t'$. Then there are functions $\alpha\colon[0,T_0]\to(0,1]$ and $g\colon[0,T_0]\to[0,\infty)$ with $g(0)=0$ and $\alpha\le\hat q$ such that the following holds for all $t<t'$ in $[0,T_0]$, where $u=\psi(t')-\psi(t)$.
\begin{enumerate}[(i)]
\item We have $|\log\alpha(t)-\log\alpha(t')|\le\frac u{32}$.
\item We have $0\le g(t')-g(t)\le u$ and $g(t')-g(t)\le u\,e^{u/32}\min\{\alpha(t),\alpha(t')\}$.
\item Let $t,t'\in\Theta$. If $u\ge1$, then $g(t')-g(t)\ge\frac12\max\{\alpha(t),\alpha(t')\}$. If $u<1$, then $\alpha(t)\le e^{4-2(t'-t)}\,\hat q(t)$ and $\alpha(t')\le e^{4-2(t'-t)}\,\hat q(t')$.
\item We have $t-g(t)\le O(W_0)+\int_0^{T_0}(1-\hat q)\,d\psi$.
\end{enumerate}
\end{lemma}

\begin{proof}
For $t\in[0,T_0]$, let $\nu(t)$ be the maximum of $0$ and of the numbers $2|I|-\frac1{64}d_I(t)$ for all intervals $I=[t_1,t_2]$ with $t_1,t_2\in\Theta$, $|I|\ge2$, and $\psi(t_2)-\psi(t_1)\le1$, where $d_I(t)$ is the distance between $\psi(t)$ and the interval $[\psi(t_1),\psi(t_2)]$. We define $\alpha(t)=e^{-\nu(t)}\hat q(t)$ and $g(t)=\int_0^t\alpha\,d\psi$. Then (i) is clear, and (ii) holds because $\alpha\le1$, and because $\alpha$ is at most $e^{u/32}\min\{\alpha(t),\alpha(t')\}$ between $t$ and $t'$ by~(i). If $u\ge1$, then we obtain the first part of (iii) by integrating over the part where $\psi$ differs from $\psi(t)$ or from $\psi(t')$ by at most~$1$, since $e^{-1/32}\ge\frac12$. If $u<1$ and $t'-t\ge2$, then the interval $[t,t']$ implies $\nu(t),\nu(t')\ge2(t'-t)$, and for $t'-t<2$, the second part of (iii) is trivial.

For (iv), we have $t-g(t)\le(t-\psi(t))+\int_0^{T_0}(1-\hat q)\,d\psi+\int_{\{\nu>0\}}d\psi$. The last integral is the length of the set of all $\psi(t)$ with $\nu(t)>0$. For each such $t$, there is an interval $I$ as above such that $\psi(t)$ has distance less than $128|I|$ from $[\psi(t_1),\psi(t_2)]$. These neighborhoods are intervals of length at most $257|I|$. We choose a minimal collection of them that covers the same set and divide it into two subcollections of pairwise disjoint intervals, as in the proof of \cref{lem:psi}. The corresponding intervals $I$ in each subcollection are disjoint as well. Since $t-\psi(t)$ increases by at least $|I|-1\ge\frac12|I|$ on $I$, their total length is at most~$4W_0$. Therefore, the last integral is $O(W_0)$.
\end{proof}

\begin{proof}[Proof of \cref{lem:reduce}]
We go through the forms in the order of increasing $|z_i|$, and choose a form if it is not a linear combination of the forms that have been chosen before. Let $J$ be the set of the indices of the chosen forms. For each $i$, we have $\varphi_i=\sum_{j\in J}a_{ij}\varphi_j$, where $a_{ij}\ne0$ is only possible if $|z_j|\le|z_i|$. Every subdeterminant of the matrix $(a_{ij})$ is, up to its sign, the quotient of two subdeterminants of maximal order of the original matrix, so it has absolute value at most~$F$.

If $z_i\ne0$, then let $t_i=\log|z_i|$, and let $T_0$ be the maximum of $0$ and all of these numbers. For all $i$ and $j\in J$ with $a_{ij}z_j\ne0$ and $t_i>\max\{t_j,0\}$, we consider the interval $I_{ij}=[\max\{t_j,0\},t_i]$, and define $\ell(I_{ij})=C_4+4\max\{\log|a_{ij}|,0\}+4N_{ij}$, where $N_{ij}\ge1$ is the number of indices $j'\in J$ with $z_{j'}\ne0$ and $t_j\le t_{j'}\le t_i$, and $C_4$ is a sufficiently large constant. We claim that the condition in \cref{lem:psi} is satisfied for some $W_0=O(\log F)$. Consider a collection of these intervals with pairwise disjoint interiors. Each index $j'$ is counted at most twice in the numbers $N_{ij}$, so their sum is $O(s)$, and the same holds for the number of intervals. For the logarithms, we divide the collection into two subcollections of pairwise disjoint intervals. In each of them, let $(i_1,j_1),(i_2,j_2),\dots$ be the pairs with $|a_{ij}|>1$ from left to right. If $b<b'$, then $t_{j_{b'}}>t_{i_b}$ and therefore $a_{i_bj_{b'}}=0$. Hence, the corresponding subdeterminant is triangular, and the product of the numbers $|a_{i_bj_b}|$ is at most~$F$. This proves the claim.

We apply \cref{lem:psi}, and \cref{lem:rescale} with $\hat q=1$ and the set $\Theta$ of all nonnegative numbers among $0$ and the numbers~$t_i$. We extend $g$ by $g(t)=0$ for $t<0$. Since the forms $\varphi_j$ with $j\in J$ are linearly independent, there is a point where their values are $z'_j=z_je^{-g(t_j)}$, or $z'_j=0$ if $z_j=0$. If $|z_i|\le1$, then $\varphi_i$ is a linear combination of chosen forms whose values have not changed, so $z'_i=z_i$. In particular, $z'_0=1$. For all other forms, we write $z'_i=z_ie^{-g(t_i)}(1+\delta_i)$. We claim that for every constant $\eps>0$, if $C_4$ is sufficiently large, then
\begin{equation}\label{eq:relative-error}
|\delta_i|\le\eps\min\{1-e^{-g(t_i)},\,\alpha(t_i)\}.
\end{equation}
For $j\in J$ with $a_{ij}z_j\ne0$, let $\Delta_j=g(t_i)-g(t_j)\ge0$ and $R_j=t_i-t_j-\Delta_j$. Since $z_i=\sum_ja_{ij}z_j$ and $z'_i=\sum_ja_{ij}z_je^{-g(t_j)}$, we have
\[
|\delta_i|\le\sum_{j\in J}|a_{ij}|\,e^{t_j-t_i}\left(e^{\Delta_j}-1\right)=\sum_{j\in J}|a_{ij}|\,e^{-R_j}\left(1-e^{-\Delta_j}\right).
\]
Consider an index $j$ with $\Delta_j>0$. Then $\psi$ is not constant on $I_{ij}$, so by \cref{lem:psi} and \cref{lem:rescale}(ii), $R_j\ge\ell(I_{ij})$. It follows that $|a_{ij}|e^{-R_j/2}\le e^{-C_4/2-2N_{ij}}$. If we sort these indices $j$ by decreasing $t_j$, then $N_{ij}$ is at least the rank of~$j$. Hence, the sum of $|a_{ij}|e^{-R_j/2}$ over these indices is at most $e^{-C_4/2}$. As $\Delta_j\le g(t_i)$, this implies the first bound in~\eqref{eq:relative-error}. For the second bound, it suffices to show that $e^{-R_j/2}(1-e^{-\Delta_j})=O(\alpha(t_i))$. Let $\nu=-\log\alpha(t_i)$, where we may assume that $\nu\ge2$, and let $u=\psi(t_i)-\psi(\max\{t_j,0\})$. As long as $\psi(t)\ge\psi(t_i)-16\nu$, we have $\alpha(t)\le e^{-\nu/2}\le\frac12$ by \cref{lem:rescale}(i), so $R_j\ge\int_{I_{ij}}(1-\alpha)\,d\psi\ge\frac12\min\{u,16\nu\}$. If $u\ge16\nu$, then $e^{-R_j/2}\le e^{-4\nu}\le\alpha(t_i)$. Otherwise, \cref{lem:rescale}(ii) implies $e^{-R_j/2}\Delta_j\le e^{-u/4}\cdot u\,e^{u/32}\alpha(t_i)=O(\alpha(t_i))$. This proves~\eqref{eq:relative-error}.

By \eqref{eq:relative-error}, the sign of $z_i$ does not change, and $|z'_i|\le|z_i|$ because of $(1-y)(1+\eps y)\le1$ for $y=1-e^{-g(t_i)}$. Moreover, $|z'_i|\le2e^{t_i-g(t_i)}\le F$ by \cref{lem:rescale}(iv). This proves~(i). For (ii), let $0<z_i\le z_j$. If $z_i\le1$, then the claim follows from $z'_i=z_i$ and $z'_j\le z_j$. Otherwise, the quotient of $z'_i/z_i$ and $z'_j/z_j$ is equal to $e^{g(t_j)-g(t_i)}\,\frac{1+\delta_i}{1+\delta_j}$. If $\psi(t_j)-\psi(t_i)\ge1$, then the exponent is at least $\frac12\max\{\alpha(t_i),\alpha(t_j)\}$ by \cref{lem:rescale}(iii), so the quotient is at least $1$ by \eqref{eq:relative-error} if $\eps$ is sufficiently small. If $\psi(t_j)-\psi(t_i)<1$, then $\alpha(t_i)$ and $\alpha(t_j)$ are at most $e^4(\frac{z_i}{z_j})^2\le e^4\frac{z_i}{z_j}$, so the quotient is at least $1-2\eps e^4\frac{z_i}{z_j}\ge1-\frac{z_i}{4z_j}$ if $\eps\le\frac1{8e^4}$.
\end{proof}

\begin{proof}[Proof of \cref{lem:trim}]
Let $t_i=\log\frac{w_*}{w_i}\ge0$ for each~$i$. We go through the columns of $\mathcal A$ in the order of increasing $t_i$, and choose a column if it is not a linear combination of the columns that have been chosen before. Let $J$ be the set of the indices that have \emph{not} been chosen. Every vector $y$ with $\mathcal Ay=0$ is determined by its entries $y_j$ with $j\in J$: for each chosen index $i$, we have $y_i=\sum_{j\in J}a_{ij}y_j$, where $a_{ij}\ne0$ is only possible if $t_j\ge t_i$. As before, all subdeterminants of the matrix $(a_{ij})$ have absolute value at most~$F$. For all chosen $i$ and all $j\in J$ with $a_{ij}\ne0$ and $t_i<t_j$, we consider the interval $I_{ij}=[t_i,t_j]$, and define $\ell(I_{ij})=C_4+4\max\{\log|a_{ij}|,0\}+4N_{ij}$ as before, where $N_{ij}$ is now the number of indices $j'\in J$ with $t_i\le t_{j'}\le t_j$. By the same argument as in the previous proof, we can apply \cref{lem:psi} with $W_0=O(\log F)$. Let
\begin{equation}\label{eq:slow}
\hat q(t)=\Bigl(1+C_5\sum_j(1+b_j)\,e^{-|\psi(t)-\psi(t_j)|/64}\Bigr)^{-1},
\end{equation}
where the sum ranges over all indices and $C_5$ is a sufficiently large constant. Then $\hat q$ satisfies the condition in \cref{lem:rescale}. Moreover, $1-\hat q(t)$ is at most the sum of $\min\{1,C_5(1+b_j)e^{-|\psi(t)-\psi(t_j)|/64}\}$ over all~$j$, so $\int_0^{T_0}(1-\hat q)\,d\psi=O(\sum_j\log(2+b_j))=O(s)$. We apply \cref{lem:rescale} with $\Theta=\{t_1,t_2,\dots\}$, and write $g_i=g(t_i)$ and $\alpha_i=\alpha(t_i)$. By \cref{lem:rescale}(iv), $t_i\le g_i+\log F$ for each~$i$.

Since there are $O(s)$ indices and $c$ is sufficiently small, we can choose a number $T$ between $0.60\log n$ and $0.61\log n$ that differs from each $g_i$ by at least~$4$. Let $E_i=e^{(g_i-T)/2}$. For $j\in J$, we define $h_j=\max\{1-E_j,0\}$, and for the other indices $i$, we define $h_i$ by $h_iw_i=\sum_{j\in J}a_{ij}h_jw_j$. Then $\mathcal Aw'=0$ holds by construction. We claim that for every constant $\eps>0$, if $C_4$ is sufficiently large, then
\begin{equation}\label{eq:factors}
h_i=0\ \text{ if }g_i>T,\quad\text{and}\quad|h_i-(1-E_i)|\le\eps\alpha_iE_i\ \text{ if }g_i<T.
\end{equation}
This is clear for $i\in J$. For all other $i$, if $a_{ij}\ne0$, then $t_j\ge t_i$ and $g_j\ge g_i$, so the first part follows. For the second part, we use $w_i=\sum_{j\in J}a_{ij}w_j$ and obtain
\[
|h_i-(1-E_i)|\le\sum_{j\in J}|a_{ij}|\frac{w_j}{w_i}\,|h_j-(1-E_i)|\le\sum_{j\in J}|a_{ij}|\,e^{-(t_j-t_i)}(E_j-E_i).
\]
Consider an index $j$ with $E_j>E_i$, and let $u=\psi(t_j)-\psi(t_i)$. By \cref{lem:rescale}(ii),
\begin{equation}\label{eq:difference}
E_j-E_i\le\tfrac12(g_j-g_i)\,e^{(g_j-g_i)/2}E_i\le\tfrac12u\,e^{17u/32}\alpha_iE_i.
\end{equation}
Moreover, $t_j-t_i$ is at least $u$ and at least $\ell(I_{ij})$, so $|a_{ij}|e^{-(t_j-t_i)}\le e^{-C_4/4-N_{ij}}e^{-3u/4}$. As $u\,e^{17u/32-3u/4}=O(1)$ and the sum of $e^{-N_{ij}}$ over all $j$ is $O(1)$, this proves~\eqref{eq:factors}.

If $g_i<T$, then $E_i\le e^{-2}$ and therefore $\frac12\le h_i\le1$. We can now verify~(i). If $g_i<T$, then $w_i-w'_i\le2E_iw_i=2e^{(g_i-T)/2-t_i}w_*\le2e^{-T/2}w_*$ since $g_i\le t_i$, and $w'_i\ge\frac12w_i\ge\frac1{2F}e^{-T}w_*\ge n^{-0.62}w_*$. If $g_i>T$, then $w'_i=0$ and $w_i\le e^{-T}w_*$.

For (ii), we may assume that $g_i<T$, so $w'_i\ge\frac12w_i$. We show that for each $j$ with $h_j<h_i$,
\begin{equation}\label{eq:missing}
\frac{w_j}{w_i}(h_i-h_j)=O\left(e^{-|\psi(t_i)-\psi(t_j)|/64}\right)\hat q(t_i).
\end{equation}
By \eqref{eq:slow}, the sum of $b_j\frac{w_j}{w_i}(h_i-h_j)$ over these indices is then $O(\frac1{C_5})\le\frac12$, which implies~(ii). Let $u=|\psi(t_i)-\psi(t_j)|$. First, suppose that $t_j\ge t_i$. By \eqref{eq:factors}, \eqref{eq:difference}, and \cref{lem:rescale}(i), $h_i-h_j\le(E_j-E_i)+\eps\alpha_iE_i+\eps e^{u/32}\alpha_i\cdot e^{u/2}E_i=O((1+u)e^{17u/32})\alpha_i$. Since $\frac{w_j}{w_i}=e^{-(t_j-t_i)}\le e^{-u}$ and $\alpha_i\le\hat q(t_i)$, this implies~\eqref{eq:missing}. Second, suppose that $t_j<t_i$ and $u\ge1$. Then $g_i-g_j\ge\frac12\max\{\alpha_i,\alpha_j\}$ by \cref{lem:rescale}(iii), so $E_i-E_j\ge\frac15\max\{\alpha_i,\alpha_j\}E_i$. By \eqref{eq:factors}, this contradicts $h_j<h_i$ if $\eps$ is sufficiently small. Third, suppose that $t_j<t_i$ and $u<1$. Then $E_j\le E_i\le1$, and by \cref{lem:rescale}(iii), $h_i-h_j\le\eps(\alpha_i+\alpha_j)=O(e^{-2(t_i-t_j)})\hat q(t_i)$. Since $\frac{w_j}{w_i}=e^{t_i-t_j}$, this implies~\eqref{eq:missing} as well.
\end{proof}

%% file: sections/app_algorithm.tex
\section{\texorpdfstring{Proof of \cref{thm:algorithm}}{Proof of Theorem \ref*{thm:algorithm}}}\label{app:algorithm}

In this appendix, we show how the allocations in our main results and the corresponding redistributions can be computed. We first consider \cref{thm:arbitrary}. We use the notation and the parameters from \cref{sec:goods,app:chores}. In particular, all numbers denoted by $F$ are at most $n^{0.01}$, so an algorithm can go through $F$ possibilities.

We begin with the main difficulty, which is to divide a group of parts more evenly if we may choose the group ourselves. For this purpose, we first round the utilities (\cref{app:trees}), and then describe an algorithm that selects a group and its new parts at the same time (\cref{app:selection}). This algorithm is used twice: to compute partitions that are approximately leximin (\cref{app:buckets}), and to find reference parts that the last agents accept (\cref{app:last-agents}). We then go through the remaining steps of our proofs (\cref{app:remaining-steps}). Afterwards, we explain why comparisons are sufficient if the utilities are integers and the maximin shares are small (\cref{app:only-comparisons}). Finally, we consider utilities on a fixed scale (\cref{app:fixed-scales}).

\subsection{Rounded Utilities and Packet Trees}\label{app:trees}

We fix an agent and consider the atoms and tokens from \cref{sec:packets,app:chores-normalize}. Recall that an atom is either an item of an ordinary grade or an entire batch, and that the small items are replaced by tokens in the case of goods and ignored for the moment in the case of chores. We round the utilities such that only a few different numbers occur. The \emph{rounded utility} of an atom in layer $k$ is its utility, or its virtual value in the case of a batch, rounded down to a multiple of~$\frac1k$. For chores, this is a negative number, where a batch with virtual value $0$ receives the rounded utility~$-\frac1s$. The rounded utility of a set is the sum of the rounded utilities of its elements, and its \emph{size} is the absolute value of this number. In layer~$k$, it is convenient to measure sizes in \emph{ticks}, where a tick is~$\frac1k$. Then the size of each atom is an integer between $1$ and $4s$. As in \cref{sec:packets}, a set of atoms and tokens of size $z$ has a total weight of $O(1+\frac zs)$. Hence, rounding changes the utility of a set of size $O(s)$ by only~$O(1)$.

\paragraph{Packets.}
We also need a refined version of packets. The rounded value of a packet should be computable in small steps, such that only a few intermediate results are possible. The following construction is based on a technique of \citet{Jansen2026} for scheduling problems, in which jobs are merged repeatedly. In layer~$k$, let $a_k=\lfloor\frac12\log_2k\rfloor$. For each part, we go through its atoms in this layer and close a packet as soon as its size is at least $2^{a_k}s$ ticks, i.e., about $s/\sqrt k$. These packets are of \emph{level}~$a_k$. Suppose that the remaining atoms have a size of $T<2^{a_k}s$ ticks. We write $\lfloor\frac Ts\rfloor$ as a sum of different powers of two. By \eqref{eq:cut}, we can cut the sequence of the remaining atoms into \emph{unfinished} packets such that there is one packet of level $a$ with a size of $2^as$ ticks for each of these powers $2^a$, and one further packet of level $0$ with a size of $T-s\lfloor\frac Ts\rfloor$ ticks, up to an error of at most $4s$ ticks for each packet.

Each packet of level $a\ge1$ is divided into two \emph{halves} of level $a-1$: we cut the sequence of its atoms at the position that is closest to the middle, where one of the halves may be empty. We continue until we have reached level~$0$. By induction, the size of each set of level $a$ in the resulting \emph{packet tree} differs from $2^as$ by at most $4s$ ticks. We assign an \emph{approximate utility} to each of these sets as follows. On level~$0$, it is the rounded utility. On level $a\ge1$, it is the sum of the approximate utilities of the two halves, rounded down to a multiple of $2^{\lfloor a/2\rfloor}$ ticks. Hence, the total error on level $a$ is at most $\sum_{b=1}^a2^{a-b}\,2^{b/2}\le3\cdot2^a$ ticks. The \emph{state} of a set in the tree specifies its level, its approximate utility, and whether it is empty. The approximate utilities on level $a$ belong to an interval of length $O(s)$ ticks, because $2^a\le\sqrt s$. Therefore, there are only $O(s2^{-a/2})$ states of level~$a$, and $O(s)$ states for each layer.

The \emph{label} of a nonempty packet specifies its layer, its level, whether it is closed or unfinished, and its rounded value, which is obtained by rounding down its approximate utility to a multiple of $2^{-a_k}$ if it is closed, and to a multiple of $2^{-\lfloor a_k/2\rfloor}$ otherwise. For each level, the rounded values belong to an interval of length $O(\frac sk)$. As there are $O(1+\log k)$ levels, we obtain $O(\frac sk2^{a_k}+(1+\log k)\frac sk2^{a_k/2})=O(s/\sqrt k)$ different labels for layer~$k$. As before, the \emph{score} of a part is the sum of the rounded values of its packets and the number of its tokens. If the rounded utility of a part is $v$, then
\begin{equation}\label{eq:score-trees}
v-O\left(1+\tfrac{|v|}s\right)\ \le\ \text{score}\ \le\ v.
\end{equation}
Indeed, the rounded value of a closed packet is $O(1/\sqrt k)$ smaller than its rounded utility, which is an $O(\frac1s)$-fraction of its size. For the $O(1+\log k)$ unfinished packets in layer~$k$, the difference is $O(k^{-1/4})$ each, and these bounds add up to $\sum_kO((1+\log k)k^{-1/4})=O(1)$. The estimate \eqref{eq:score-trees} only depends on the labels of the packets, so it remains valid if packets with the same label are exchanged between different parts. Moreover, a part of size $O(s)$ contains packets of total weight~$O(1)$, as in \cref{sec:packets}.

\subsection{Selecting a Group and Its New Parts}\label{app:selection}

Consider the following \emph{selection problem} for our agent. We are given a collection of \emph{pieces}. Each piece consists of some atoms and tokens and, as in \cref{sec:exchange-goods}, of an integral vector with one entry for the number of parts and one entry for each label. For example, a template has entry $1$ for the number of parts, and minus the number of its packets for each label, and it contains the tokens of the part. A packet has entry $1$ for its label, and contains its atoms. An entire part can also be a single piece, in which case it has entry $1$ for the number of parts and $0$ for each label. Some of the pieces are \emph{marked}, and some of the pieces are \emph{mandatory}. We would like to select some of the pieces, including all mandatory pieces and at least one marked piece, such that the entries for each label sum up to~$0$. Moreover, we would like to divide all atoms and tokens of the selected pieces into parts, where the number of parts is given by the sum of the corresponding entries. The goal is that each of these \emph{new} parts has a rounded utility of at least a given number~$\theta$.

Two pieces have the same \emph{type} if they have the same vector, agree on whether they are marked or mandatory, and contain the same number of tokens and of atoms with each rounded utility in each layer. We assume that the number of types is limited in the following sense.
\begin{itemize}
\item There are $O(s/\sqrt k)$ labels for each layer~$k$.
\item If we take one piece of each type, then at most $O(s)$ of them have a nonzero entry for the number of parts, they contain at most $s^{O(1)}$ tokens, and for each layer~$k$, they contain at most $sk^{O(1)}$ atoms in this layer, and the absolute values of their entries for the labels of this layer sum up to at most~$sk^{O(1)}$.
\end{itemize}

\begin{lemma}\label{lem:selection}
Under these assumptions, there is an algorithm whose running time is at most $F$ times a polynomial in $n$ and the number of pieces, and that either finds a solution of the selection problem in which each new part has a rounded utility of at least $\theta-O(1)$, or determines that there is no solution in which each new part has a rounded utility of at least $\theta$ and a size of at most~$40s$.
\end{lemma}

The rest of this subsection is devoted to the proof of \cref{lem:selection}. We call the atoms of the selected pieces the \emph{supply}, and the atoms that are contained in the new parts the \emph{demand}. The idea is to choose both of them independently, but to make sure that they are almost the same.

\paragraph{Grades and possible parts.}
For each layer $k$ and each integer $v$, the numbers $v,v+\frac1k,\dots,v+\frac{k-1}k$ form a grade with parameter~$k$, and the \emph{index} of an atom with rounded utility $v+\frac rk$ is the integer $r\in\{0,\dots,k-1\}$. The tokens form another grade with parameter~$s$, where every token has index~$0$. In total, there are $O(\frac sk)$ grades with parameter~$k$.

We claim that there are at most $F$ possibilities for a part of size at most~$40s$, where we do not distinguish between atoms with the same rounded utility in the same layer. Each of these parts has a total weight of~$O(1)$. Hence, if we assign the number $e^{-s/k}$ to each atom of weight $\frac1k$ and multiply the numbers of all atoms and tokens in the part, then the result is at least $e^{-O(s)}$. On the other hand, there are $O(s)$ different rounded utilities in each layer, so the sum of these products over all finite collections of atoms and tokens is at most
\[
\prod_{k\in\{1,2,4,\dots,s\}}\left(1-e^{-s/k}\right)^{-O(s)}\le\exp\Bigl(O(s)\sum_ke^{-s/k}\Bigr)=e^{O(s)},
\]
which proves the claim.

\paragraph{A binary tree.}
We take a complete binary tree with $2^D$ leaves, where $2^D$ is at least $n$ and at least the number of pieces. We number the pieces starting from $0$ such that pieces of the same type are consecutive, and assign piece $p$ to the leaf whose binary representation is obtained by reversing the $D$ binary digits of~$p$. Consequently, for each inner node of the tree and each type, the numbers of pieces of this type below the two children of the node differ by at most~$1$. In addition, each leaf receives at most one new part, which is one of the at most $F$ possible parts with a rounded utility of at least~$\theta$. The algorithm decides for each leaf whether the piece at this leaf is selected, where mandatory pieces have to be selected, and which new part is placed there, if any. By the \emph{supply} and the \emph{demand} of a node, we mean the atoms and tokens of the selected pieces and of the new parts at the leaves below this node.

We would like supply and demand to be approximately equal at each node. For this purpose, it is not necessary to know them exactly. For each grade, the algorithm knows the difference between the numbers of atoms in the supply and in the demand. Moreover, it has a \emph{summary} of the indices of these atoms, which is described next.

\paragraph{Summaries.}
Consider a grade with parameter~$k$, a node, and either the supply or the demand of this node. For each integer $r\ge-1$, let $N_r$ be the number of atoms in this grade with index greater than~$r$, and let $S_r$ be the sum of $x-r-\frac12$ over the indices $x$ of these atoms. An \emph{entry} of the summary consists of an interval $I$ of the form $\{2^bj,\dots,2^b(j+1)-1\}\subseteq\{0,\dots,k-1\}$, the number of atoms that are represented by the entry, and the sum of their indices, which belong to~$I$. Each atom is represented by at most one entry. For each entry with $|I|\ge2$, we require that
\begin{equation}\label{eq:entry}
\text{the entry represents at most }\ \frac{N_{\max I}}{100\,|I|\,\log_2(2k)}\ \text{ atoms.}
\end{equation}
Hence, we use long intervals only if there are many atoms with larger indices, so that the resulting error is relatively small. More precisely, if all atoms with index greater than $r$ are represented by entries, then we can estimate $N_r$ and $S_r$ by the numbers $\hat N_r$ and $\hat S_r$ that we obtain if we only consider the entries with $\min I>r$. The other atoms with index greater than $r$ are represented by entries with $\min I\le r<\max I$. There is at most one such interval of each length $2,4,\dots,k$, and by \eqref{eq:entry} and $N_{\max I}\le N_r$, the numbers of atoms represented by these entries, multiplied by the lengths of the intervals, sum up to at most $\frac1{100}N_r$. Thus,
\begin{equation}\label{eq:estimate}
\tfrac{99}{100}N_r\le\hat N_r\le N_r\quad\text{and}\quad S_r-\tfrac1{100}N_r\le\hat S_r\le S_r.
\end{equation}

At a leaf, each atom of the supply and of the demand is represented by an interval of length~$1$. At an inner node, we first combine the entries of the two children, where the numbers in entries with the same interval are added. This preserves \eqref{eq:entry}, because the numbers $N_{\max I}$ are added as well. We then \emph{merge} entries until no further merging is possible. More precisely, if the interval of some entry is a proper subset of an interval $I$, then we replace all entries with intervals in $I$ (including $I$ itself) by a single entry for $I$, provided that this entry satisfies \eqref{eq:entry} even if $N_{\max I}$ is replaced by the number of atoms that are represented by entries to the right of~$I$.

\paragraph{The algorithm.}
For each grade, the algorithm \emph{tests} each integer $r\in\{-1,0,\dots,k-1\}$ at some nodes, in increasing order. If $r$ is tested at a node, then it has to satisfy the condition
\begin{equation}\label{eq:test}
\hat S'_r-\hat S_r\le\tfrac1{20}\left(\hat N'_r+\hat N_r\right),
\end{equation}
where the numbers with a prime refer to the demand and the other numbers refer to the supply. At each node, we choose how many further integers are tested after the summaries of the children have been combined and merged. All integers have to be tested at the root at the latest. We only combine two children for which the same integers have been tested before, so every path from the root to a leaf contains exactly one node where $r$ is tested. After testing $r$ at a node, we discard all entries with $\max I\le r+1$. As they do not contain atoms with an index greater than $r+1$, they are not relevant for the following tests.

The \emph{state} of a node specifies the following: for each grade, the number of tested integers, the summaries of supply and demand, and the difference between supply and demand; for each label, the sum of the entries of the selected pieces; the difference between the number of parts according to the selected pieces and the number of new parts; and whether a marked piece has been selected. For a grade $g$ with parameter $k$, let $R_g$ be the number of atoms in this grade that are contained in one piece of each type, and let $P_g=C_1k(k^2+R_g)$, where $C_1$ is a large constant. We only consider states with the following properties.
\begin{itemize}
\item For each grade $g$, the difference between supply and demand is at most $C_1(k^2+R_g)$ in absolute value, and each of the two summaries represents at most $4P_g$ atoms.
\item For each label, the absolute value of the sum of the entries of the selected pieces is at most the sum of the absolute values of this entry over all types. The difference for the number of parts is at most $C_1s$ in absolute value.
\end{itemize}
From the leaves to the root, the algorithm computes all states that are possible for each node, by going through all pairs of states of the two children. If the root has a state in which all sums and differences are $0$, all integers have been tested for each grade, and a marked piece has been selected, then the algorithm traces this state back to the leaves and thus obtains a selection of pieces together with a collection of new parts.

\paragraph{The number of states.}
We show that each node has at most $F$ possible states. As in the proof of \cref{lem:few-profiles}, the \emph{contribution} of a piece of information is the logarithm of the number of its possibilities, and we show that the contributions sum up to $O(s)$. For the summaries, we count the entries for a grade $g$ with parameter $k$ after the last merging. Let $w\in\{2,4,\dots,k\}$, and let $I_1,I_2,\dots,I_q$ be the intervals of length $w$ that properly contain the interval of an entry, ordered from right to left. As no further merging is possible, the number of atoms that are represented by entries with intervals in $I_{j+1}$ is more than $\frac1{100w\log_2(2k)}$ times the corresponding number for $I_1\cup\dots\cup I_j$. Hence, the latter number increases by at least this fraction when we pass from $j$ to $j+1$. Since it is $O(P_g)$ in the end, we have $q=O(w\log^2P_g)$. On the other hand, $q\le\frac kw$. Every entry with an interval of length $\frac w2$ is contained in one of these intervals, so the total number of entries is at most
\[
1+2\sum_{w\in\{2,4,\dots,k\}}O\left(\min\left\{\tfrac kw,\,w\log^2P_g\right\}\right)=O(\sqrt k\log P_g).
\]
Each entry contributes $O(\log P_g)$. There are $O(\frac sk)$ grades with parameter~$k$, and by assumption, the numbers $P_g$ for these grades sum up to at most $sk^{O(1)}$. Since the function $\log^2$ is concave for large arguments, the total contribution of the summaries for all of these grades is $O(\frac sk\sqrt k\log^2(2k))$. The sum of these bounds over all powers of two $k\le s$ is~$O(s)$. In the same way, the numbers of tested integers and the differences between supply and demand contribute $O(\frac sk\log(2k))$ for each~$k$, and the sums of the entries for the $O(s/\sqrt k)$ labels contribute $O(\frac s{\sqrt k}\log(2k))$. This proves the claim. It follows that the running time is as stated in \cref{lem:selection}.

\paragraph{Every solution is found.}
Suppose that there is a solution in which each new part has a rounded utility of at least $\theta$ and a size of at most~$40s$. We show that the algorithm finds a suitable state of the root. We first choose which pieces of each type are selected. If $z$ of the $y$ pieces of this type below a node are selected, then the two children have $\lceil\frac y2\rceil$ and $\lfloor\frac y2\rfloor$ pieces of this type, and we select $\lceil\frac z2\rceil$ and $\lfloor\frac z2\rfloor$ of them, respectively. By induction, for each node of depth~$d$, the number of selected pieces of each type differs from $2^{-d}$ times the total number by at most~$1$.

Next, we add empty sets to the new parts until there are $2^D$ sets, and distribute these sets among the leaves by dividing them into two halves repeatedly. For this purpose, we apply \cref{lem:subset} with $\lambda=\frac12$ to the following functions, whose weights are multiplied by a sufficiently small constant: the number of sets and the number of new parts, with weight~$1$; and for each grade with parameter $k$ and each $r\in\{-1,\dots,k-1\}$, the number of atoms with index greater than~$r$, with weight~$\frac1{k^2}$. The assumption of the lemma is satisfied because each part has weight~$O(1)$. We move $O(1)$ sets such that both halves have exactly the same size. As each part contains $O(k)$ atoms of a grade with parameter~$k$, this does not change the order of the errors. By induction, for each node of depth~$d$, the number of new parts differs from $2^{-d}$ times the total number by~$O(1)$, and for each grade and each~$r$, the number of atoms with index greater than $r$ in the demand differs from $2^{-d}$ times the total number by~$O(k^2)$.

In a solution, the entire supply is equal to the entire demand. For a grade $g$, let $N^*_r$ be the total number of its atoms with index greater than~$r$. At each node of depth~$d$, the numbers $N_r$ and $N'_r$ for the supply and the demand differ from $2^{-d}N^*_r$ by $O(k^2+R_g)$. If $C_1$ is sufficiently large, then it follows that the differences between supply and demand, the sums of the entries for each label, and the differences for the number of parts satisfy the conditions above.

It remains to specify where the integers are tested. For each~$r$, let $d_r$ be the largest $d\le D$ with $2^{-d}N^*_r\ge P_g$, or $d_r=0$ if this is not true for any~$d$. Since $N^*_r$ is nonincreasing in~$r$, so is~$d_r$. Hence, we can test each $r$ at all nodes of depth~$d_r$. Let us verify~\eqref{eq:test}. Because of $S_r=\sum_{r'=r}^{k-1}N_{r'}-\frac12N_r$ and the analogous equation for the demand, $S'_r$ and $S_r$ differ by $O(k(k^2+R_g))$, which is at most $\frac1{500}P_g$ if $C_1$ is sufficiently large. If $2^{-d_r}N^*_r\ge P_g$, then $N_r\ge\frac12P_g$ at the nodes of depth~$d_r$, and \eqref{eq:estimate} implies $\hat S'_r-\hat S_r\le S'_r-S_r+\frac1{100}N_r\le\frac1{50}N_r\le\frac1{20}\hat N_r$. Otherwise, $r$ is tested at the root, where $S'_r=S_r$, so \eqref{eq:test} is satisfied as well. Finally, consider a node of depth $d$ after its tests, and let $r$ be the smallest integer that has not been tested, if there is one. By the definition of~$d_r$, we have $2^{-d}N^*_r<P_g$, so $N_r$ and $N'_r$ are at most~$2P_g$. All remaining entries satisfy $\max I>r$. If $\min I>r$, then they represent at most $2P_g$ atoms in total, and otherwise, they represent at most $\frac1{100}\cdot2P_g$ atoms in total by~\eqref{eq:entry}. Hence, each summary represents at most $4P_g$ atoms. We conclude that the algorithm finds a suitable state of the root.

\paragraph{From the tree to a fractional solution.}
Conversely, suppose that the algorithm has found a selection of pieces and a collection of new parts, where each new part has a rounded utility of at least~$\theta$. By the properties of the root, the number of new parts is correct, and the entries for each label sum up to~$0$. However, supply and demand need not be equal. We only know that they contain the same number of atoms in each grade.

Consider a grade with parameter~$k$, and let $N_r$, $S_r$, $N'_r$, and $S'_r$ now refer to the entire supply and demand. Each leaf is below exactly one node where $r$ is tested. By adding up the inequalities \eqref{eq:test} for these nodes and by \eqref{eq:estimate}, we obtain $S'_r-S_r\le\frac1{20}(N'_r+N_r)+\frac1{100}N'_r\le\frac12(N'_r+N_r)$. If $x$ and $x'$ range over the indices of the atoms in the supply and in the demand, respectively, then this means that for each integer $r\ge-1$,
\begin{equation}\label{eq:excess-indices}
\sum_{x'}\max\{x'-1-r,\,0\}=S'_r-\tfrac12N'_r\ \le\ S_r+\tfrac12N_r=\sum_x\max\{x-r,\,0\}.
\end{equation}
Suppose that we decrease all indices in the demand by~$1$. Then for each~$q$, the sum of the $q$ largest indices in the demand is at most the sum of the $q$ largest indices in the supply. Indeed, the latter is equal to the minimum of $qr+\sum_x\max\{x-r,0\}$ over all integers $r\ge-1$, because this minimum is attained if $r$ is the $q$th largest index, and by \eqref{eq:excess-indices}, the former is at most each of these numbers.

Let $\Pi$ be the convex hull of all vectors that arise if the indices in the supply are assigned to the atoms in the demand in an arbitrary way. We claim that $\Pi$ contains a vector $z$ such that $z_j\ge x'_j-1$ for each atom $j$ in the demand, where $x'_j$ is its index. Otherwise, by the separation theorem for convex sets, there are coefficients $\mu_j\ge0$ such that $\sum_j\mu_jz_j<\sum_j\mu_j(x'_j-1)$ for all $z\in\Pi$. We number the atoms such that $\mu_1\ge\mu_2\ge\cdots$, set the coefficient after the last one to~$0$, and let $z\in\Pi$ be the vector with $z_1\ge z_2\ge\cdots$ that contains the indices in the supply in decreasing order. Then
\[
\sum_j\mu_jz_j=\sum_j(\mu_j-\mu_{j+1})(z_1+\dots+z_j)\ge\sum_j(\mu_j-\mu_{j+1})\bigl((x'_1-1)+\dots+(x'_j-1)\bigr)=\sum_j\mu_j(x'_j-1),
\]
a contradiction. In other words, the atoms in the supply can be assigned \emph{fractionally} to the new parts, such that each atom in the demand is replaced by atoms of the same grade whose average index is smaller by at most~$1$. In a grade with parameter~$k$, this costs at most~$\frac1k$. As each new part has weight~$O(1)$, it has a rounded utility of at least $\theta-O(1)$ after this change.

\paragraph{From a fractional solution to a solution.}
We finally make the assignment integral. Consider the product of the polytopes $\Pi$ for all grades. For each new part, we require that its rounded utility is at least the bound that we have just obtained. We choose a vector in the product that is a vertex of the polytope defined by these constraints, and let $\Phi$ be the smallest face of the product that contains this vector. Then the dimension of $\Phi$ is at most the number of constraints. On the other hand, the faces of $\Pi$ have a simple structure. As a linear function is maximized over $\Pi$ by sorting, each face arises by dividing the atoms in the demand into blocks, and by assigning the largest indices in the supply to the first block, the next ones to the second block, and so on, where the order within each block is arbitrary. A block with $b$ atoms contributes $b-1$ to the dimension of the face, unless all of its indices in the supply are equal. Hence, the number of atoms in the demand whose value is not fixed on $\Phi$ is at most twice the dimension of $\Phi$, and therefore at most twice the number of constraints.

It follows that one of the new parts with a constraint contains at most two of these atoms. We drop its constraint, and only consider vectors in $\Phi$ from now on. As the utilities in each grade differ by less than~$1$, this part loses less than~$2$ in the following steps. We then choose a vertex again, and repeat this until all values are fixed. In this way, we obtain a solution in which each new part has a rounded utility of at least $\theta-O(1)$. The polytopes $\Pi$ can be described by doubly stochastic matrices, so all of these steps can be carried out by means of linear programs of polynomial size. This completes the proof of \cref{lem:selection}.\qed

\subsection{Approximately Leximin Partitions}\label{app:buckets}

We now compute a partition for our agent that can replace the leximin partitions in our proofs. Let $H$ be a large integer constant. For each integer~$t$, \emph{bucket} $t$ consists of all parts whose score belongs to $[tH,(t+1)H)$. We choose $H$ such that all losses of order $O(1)$ in \eqref{eq:score-trees} and in \cref{lem:selection} are at most $\frac H2$ for parts of size at most~$50s$. As before, $n$ and $s$ are sufficiently large compared with all constants.

\paragraph{The procedure.}
We start with a balanced partition: we go through all atoms and tokens in the order of decreasing size, and always add the next one to a part that currently has the smallest size. As the average size of a part is at most $6s$, all parts have a size of at most~$10s$ in the end. We divide each part into packets and compute its score. Then we consider the integers $t$ with $tH<3s$ in increasing order, starting with the smallest nonempty bucket. For each of them, we repeat the following \emph{test} until it is not successful. In particular, the test is not successful if bucket $t$ is empty.
\begin{itemize}
\item In the case of goods, suppose that some part has a size of more than~$12s$. We move atoms or tokens from this part to a part in bucket $t$ until the latter has a rounded utility of at least $(t+4)H$. The former part keeps a rounded utility of at least $12s-4H-4s\ge(t+4)H$. The test is successful, and these two parts are the new parts.
\item Otherwise, we apply \cref{lem:selection} with $\theta=(t+4)H$ to the following pieces. For the parts in the buckets $t,\dots,t+3$, each template and each packet is a piece, where the labels also specify the bucket, and the templates from bucket $t$ are marked. For the parts in higher buckets, each atom and each token is a mandatory piece on its own, and for each of these parts, there is an additional mandatory piece that has entry $1$ for the number of parts and contains no atoms. The test is successful if we obtain a solution. In this case, we replace the selected pieces by the new parts, and recombine the other templates and packets in the buckets $t,\dots,t+3$ according to their labels.
\end{itemize}
In both cases, we divide the new parts into packets. By the choice of $H$, their scores are at least $(t+3)H$. Hence, a successful test decreases the number of parts in bucket~$t$, and new parts only appear in buckets with an index of at least $t+3$. In total, there are $O(sn)$ tests.

The sizes of all parts are bounded by $41s$ throughout the procedure. For goods, this follows from \cref{lem:selection}. For chores, the reason is that the smallest score never decreases. We also claim that the second kind of test is always successful if the selection problem has a solution. For chores, each new part in a solution has a rounded utility of at least $\theta\ge-11s$, so the condition on the size in \cref{lem:selection} is satisfied. For goods, the average size of the new parts is at most $12s$. As long as there is a new part of size more than $16s$, we can move one of its atoms or tokens to a part of size at most~$12s$. The former part still has a rounded utility of at least $12s\ge\theta$ afterwards. Hence, there is also a solution in which each new part has a size of at most~$16s$.

\paragraph{Few types.}
In order to apply \cref{lem:selection}, we have to make sure that the number of types is limited. The following lemma allows us to do this for each bucket separately.

\begin{lemma}\label{lem:few-types}
Consider a collection of parts of size at most $50s$ that are divided into packets. In time $F$ times a polynomial in~$n$, we can recombine their atoms and tokens into equally many parts, which are divided into packets as well, such that each new part has the template of an original part, there are only $O(s)$ different templates, and there are at most $sk^{O(1)}$ different types of packets for each layer~$k$.
\end{lemma}

\begin{proof}
We describe each template by an integral vector whose entries are the number of parts, which is~$1$, the number of packets with each label, and the number of tokens. If we assign the weight $\frac1k$ to the labels for layer $k$ and the weight $\frac1s$ to the tokens, then the weighted sum of the entries is~$O(1)$. We use an argument of \citet{EisenbrandShmonin2006}. Suppose that there are at least $C_2s$ different templates, where $C_2$ is an integer constant, and consider $C_2s$ of them. The sum of the vectors of any subset of these templates is a nonnegative integral vector whose entries have a weighted sum of~$O(C_2s)$. As in the proof of \cref{lem:balance}, the number of such vectors is at most
\[
\sum_{v}\exp\Bigl(s-\frac{\sum_rw_rv_r}{O(C_2)}\Bigr)\le e^s\prod_r\frac{O(C_2)}{w_r}=C_2^{O(s)},
\]
where $w_r$ is the weight of the $r$th entry, since there are only $O(s/\sqrt k)$ labels for each layer~$k$, so there are $O(s)$ entries, and the product of the inverses of their weights is~$e^{O(s)}$. If $C_2$ is sufficiently large, then this is less than~$2^{C_2s}$. Hence, there are two different subsets with the same sum. We remove the common templates and obtain disjoint sets $\mathcal A$ and $\mathcal A'$ of templates with the same sum, both of which are nonempty. Now we replace one copy of each template in $\mathcal A$ by one copy of each template in $\mathcal A'$ as often as possible. This does not change the total number of parts, of tokens, and of packets with each label, and afterwards, one of the templates in $\mathcal A$ no longer occurs. We repeat this until fewer than $C_2s$ different templates are left. In each step, we can find the two sets by going through $2^{O(s)}\le F$ subsets.

For each layer $k$, we proceed similarly with the packets. Each packet tree can be described by a sequence of \emph{steps}. On level~$0$, each step adds one atom to a set of atoms. On level $a\ge1$, each step combines two halves of level $a-1$, one of which may be empty. The last step assigns a label to the state of the packet. Each step uses at most two atoms or states of nonempty sets, and produces a state or a label. We describe it by an integral vector that has one entry for each possible size of an atom and for each state, which counts how often the respective object is produced minus how often it is used, and one entry for each label. As there are $O(s)$ entries, whose absolute values sum up to at most $3$ for each step, we can repeat the argument above, and replace some of the steps by others until there are only $O(s)$ different ones. This does not change the sum of the vectors. Hence, in total, the steps still use the same atoms, produce the same labels, and produce each state as often as they use it.

It follows that we can build packets from these steps. We start with a step that produces a label, choose a step that produces the state that it uses, and continue in this way until all states have been produced. There is always a step that we can choose, and we have to stop because the level or the number of ticks decreases each time. We then take as many copies of the resulting packet tree as possible simultaneously, and repeat this procedure with the remaining steps until none are left. To bound the number of repetitions, note that a packet in layer $k$ contains at most $k^{O(1)}$ atoms, so a packet tree consists of at most $T_k=k^{O(1)}$ steps. Let us say that a step is \emph{scarce} if fewer than $T_k$ copies of it are left. After we have taken the copies of a packet tree, at least one of its steps is scarce. This step has either become scarce, which can happen only $O(s)$ times, or a copy of a scarce step has been used, which can happen only $O(sT_k)$ times. Hence, there are at most $sk^{O(1)}$ repetitions, and at most that many types of packets. As the new packets are composed of valid steps, all rounding errors are bounded as before. Finally, we assign the new packets to the templates according to their labels.
\end{proof}

At the beginning, we apply \cref{lem:few-types} separately to each of the first three buckets that we consider. Moreover, for each $t$, we apply it to the parts in bucket $t+3$ before every test for~$t$, even if bucket $t$ is empty. In this way, the buckets $t,\dots,t+3$ always satisfy the assumptions of \cref{lem:selection}. Indeed, after the last test for $t-1$, the buckets $t,\dots,t+2$ do not receive any new parts, so they only lose some of their templates and packets. The mandatory pieces have only $O(s)$ types for each layer.

\paragraph{No group can be improved.}
In the final partition, we combine all buckets with $tH\ge3s+4H$ into a single bucket. The following lemma is the counterpart of \cref{lem:leximin}.

\begin{lemma}\label{lem:buckets}
Suppose that packets with the same label are permuted arbitrarily within each bucket of the final partition, and consider a group of the resulting parts. Let $t$ be the smallest index of a bucket that contains a part of the group. If $tH<3s$, then the atoms and tokens of the group cannot be divided into equally many parts with a rounded utility of at least $(t+4)H$ each.
\end{lemma}

\begin{proof}
Consider the last test for~$t$, which was not successful. The parts in lower buckets have not changed since then, and the buckets $t,\dots,t+3$ have not received any new templates or packets. Hence, each part of the final partition in one of these four buckets consists of a template and of packets that belonged to the same bucket at the time of the test. This is still true after packets have been permuted within each bucket.

Suppose for contradiction that the group can be divided into parts with a rounded utility of at least $(t+4)H$. At the time of the test, we could have selected all templates and packets from the buckets $t,\dots,t+3$ except for those that form one of the final parts in these buckets outside the group. Together with the parts in higher buckets, the selected pieces consist of exactly the same atoms and tokens as the final parts in the group and the final parts outside the group whose bucket has an index of at least $t+4$. The former can be divided as desired by assumption, and the latter have a score of at least $(t+4)H$ anyway. Moreover, at least one of the selected templates belongs to bucket~$t$ and is therefore marked. Hence, the selection problem had a solution, and the test should have been successful, a contradiction.
\end{proof}

\paragraph{The number of labels.}
\Cref{lem:buckets} only allows us to permute packets within the same bucket. From now on, we therefore include the bucket in the label of a packet, unless its rounded value is at most $10H$ in absolute value. As there are $O(s)$ buckets, this could increase the number of labels considerably. We show that this is not the case: there are still only $O(s/\sqrt k)$ labels for each layer~$k$. The reason is that packets with a certain rounded value cannot occur in parts with very different scores, since these parts could be improved by an exchange.

We first consider the packets whose rounded value is at most $10H$ in absolute value. If such a packet belongs to layer~$k$, then $\frac sk=O(H)$, its level is bounded by a constant, and it is unfinished if $s$ is sufficiently large. Hence, there are only $O(1)$ packets of this kind in each part, and only $O(k^{1/4})$ labels for them in layer~$k$.

Next, fix a layer~$k$, and let $\mathcal Q_k$ be the set of all parts in the buckets $t$ with $tH<3s$ that contain a packet in layer $k$ whose rounded value is more than $10H$ in absolute value. We claim that the scores of any two parts $Q,Q'\in\mathcal Q_k$ differ by at most $\frac{4s}k+10H$. Suppose for contradiction that the score of $Q'$ is larger than the score of $Q$ by more than this number. In the case of goods, we take atoms of such a packet in $Q'$ until their size is at least~$5H$, and move them to~$Q$. In the case of chores, we take atoms of such a packet in $Q$ until their size is at least~$5H$, and move them to~$Q'$. Since each of these atoms has a size of at most $\frac{4s}k$, both parts have a rounded utility of at least the score of $Q$ plus $5H$ afterwards. This contradicts \cref{lem:buckets} for the group that consists of $Q$ and~$Q'$.

We also fix a level and whether the packets are closed, and consider all packets of this kind in $\mathcal Q_k$ whose rounded value is more than $10H$ in absolute value. For an integer~$y$, let $A_y$ and $B_y$ be the smallest and the largest score of a part in $\mathcal Q_k$ that contains such a packet with a rounded value in $[y,y+1)$, if there is one. For integers $y$ and $z\ge y+10H$ for which these numbers exist, we have $B_z\le A_y+(z-y)+10H$. Otherwise, we could exchange the packet in a part with score $A_y$ for the packet in a part with score~$B_z$. The rounded utilities of these parts would then be at least $A_y+(z-y)-1$ and $B_z-(z-y)-1$, respectively. As both of these numbers are at least $A_y+5H$, this would contradict \cref{lem:buckets} again.

Let $y_1<\dots<y_q$ be those integers in a residue class modulo $10H$ for which $A_y$ and $B_y$ exist. As the rounded values under consideration belong to an interval of length $O(\frac sk)$, we have $y_q-y_1=O(\frac sk)$ and $q=O(\frac sk)$. By adding up the bounds $B_{y_{j+1}}-A_{y_j}\le(y_{j+1}-y_j)+10H$ from above and by the bound on the differences of scores in~$\mathcal Q_k$, we obtain
\[
\sum_{j=1}^q(B_{y_j}-A_{y_j})=B_{y_1}-A_{y_q}+\sum_{j=1}^{q-1}(B_{y_{j+1}}-A_{y_j})\le\frac{4s}k+10H+(y_q-y_1)+10Hq=O\left(\frac sk\right).
\]
The packets with a rounded value in $[y_j,y_j+1)$ occur in at most $2+\frac1H(B_{y_j}-A_{y_j})$ of the buckets $t$ with $tH<3s$. Since there are only $10H=O(1)$ residue classes, it follows that these packets occur in $O(\frac sk)$ combinations of an integer $y$ and a bucket. Each combination leads to at most $2^{a_k}$ labels for closed packets and at most $2^{a_k/2}$ labels for unfinished packets. By the same calculation as in \cref{app:trees}, we obtain $O(s/\sqrt k)$ labels for the buckets $t$ with $tH<3s$. The other at most five buckets contribute $O(s/\sqrt k)$ labels as well.

\paragraph{Summary.}
The following lemma summarizes the properties of the resulting partition.

\begin{lemma}\label{lem:computed}
In time $F$ times a polynomial in $n$ and~$m$, we can compute a partition for our agent that is divided into packets with $O(s/\sqrt k)$ different labels for each layer~$k$, and that satisfies \cref{lem:packets} in the case of goods and \cref{lem:packets-chores} in the case of chores, with the following exception. The bundles in \cref{lem:packets}\textup{(ii)} need not be $O(1)$-acceptable, but the agent approves them, even if goods with a total utility of at most $1$ are removed. We can also compute suitable redistributions.
\end{lemma}

\begin{proof}
For chores, we distribute the dummies evenly among the parts, and regard them as an additional packet in each part as in \cref{app:chores-normalize}. The bounds on the numbers of items and on the weights follow from the bound on the sizes.

Consider a part of the final partition after packets with the same label have been permuted. We first assume that packets whose rounded value is at most $10H$ in absolute value have only been permuted within their buckets. Let $t$ be the bucket of our part. If $tH\ge3s$, then the utility of the part is at least $3s-O(1)$, even if its tokens are replaced by small goods as in \cref{lem:packets}(ii), so the agent approves the resulting bundle even if goods with a total utility of at most $1$ are removed. A suitable redistribution can be found in the proof of \cref{lem:valuable}, applied to the partition in the proof of \cref{lem:normalize}. If $tH<3s$, then we use the redistributions from the proofs of \cref{lem:packets,lem:packets-chores}. Suppose that a group containing the agent could divide its items into parts that are better than her bundle by at least a constant~$C_3$. As in these proofs, we could then divide the atoms and tokens of the group into equally many parts with a rounded utility of at least $(t+4)H$ if $C_3$ is sufficiently large. As the smallest bucket of a part in the group has an index of at most~$t$, this contradicts \cref{lem:buckets}. In general, each part contains only $O(1)$ packets whose rounded value is at most $10H$ in absolute value, and each of them has a size of~$O(1)$. Hence, the claim follows from \cref{lem:exchange-items}, where we may add items with utility $0$ to the instance so that exchanged packets have the same number of items.
\end{proof}

This partition replaces both $\cP^i$ and $\cQ^i$ in our proofs. (For $\cP^i$ and goods, we again replace the tokens of each part by small goods.) A part may now contain $O(1+\log k)$ unfinished packets in layer~$k$ instead of only one, but this does not affect the bounds on the weights, since $\sum_k\frac{1+\log k}k=O(1)$. The labels are different from the ones in \cref{sec:packets}, but all proofs only use that there are $O(s/\sqrt k)$ of them for each layer~$k$, before the additional refinement in \cref{app:reference-proof}.

\subsection{The Last Agents}\label{app:last-agents}

Consider an agent $i\in U$, who has not selected a part and therefore receives one of the parts that have been set aside. In \cref{app:complete,app:complete-chores}, we have used \cref{lem:many} to show that she approves at least $n/F$ reference parts. We now prove a constructive version of this statement. Recall that all requests of agent $i$ are served within the first $D_0=\lfloor n^{0.97}\rfloor$ positions of each list, and that we only need the statement for goods if the goods outside $[h]$ are worth less than $12\gamma s^2$ to her.

\begin{lemma}\label{lem:find}
Let $i\in U$, where $u_i(M\setminus[h])<12\gamma s^2$ in the case of goods. In time $F$ times a polynomial in $n$ and~$m$, we can compute a set of at least $n/F$ reference parts $W_j$ with the following property. If $A$ is obtained from $W_j$ by exchanging each position for one of the first $D_0$ positions of its list, then agent $i$ approves $A$, and we can compute a suitable redistribution for~$A$.
\end{lemma}

\begin{proof}
We start with the partition $(W'_1,\dots,W'_n)$ of $M$ from \cref{app:complete}, where the goods outside $[h]$ have been divided into at most $12\gamma s+1$ sets with utility at most $5s$ and added to different sets~$W_j$. For chores, we set $W'_j=W_j$. We proceed in several steps.

\emph{Simplifying the utilities.} We increase the utilities of agent $i$ such that only a few different utilities remain. In each list with more than $D_0$ positions, the first $D_0$ positions receive the utility of the first position, and the other positions receive the utility of the $D_0$th position. In all other lists, all positions receive the utility of the first position. For goods, each good outside $[h]$ whose utility is at least $1$ receives the utility~$4s$. Next, we combine the items of each part $W'_j$ whose utility is less than $1$ in absolute value to \emph{chunks}: we add items to a chunk until its utility is at least $1$ in absolute value. If the last chunk of a part does not reach this value, then its utility is changed to $1$ for goods and to $0$ for chores. From now on, each chunk is regarded as a single item, and items with utility $0$ are ignored. Finally, each utility is rounded up to a multiple of $\frac1k$, where $k\in\{1,2,4,\dots,s\}$ is chosen such that its absolute value belongs to $[\frac sk,\frac{2s}k)$, or $k=1$ if it is at least~$2s$. Let $\tilde u$ be the resulting utility function. As there are $O(s)$ lists and each chunk has a utility of at most $2$ in absolute value, only $O(s)$ different utilities occur. We can therefore treat all items like atoms, where $\tilde u$ takes the role of the rounded utility.

For a position $p$, let $v_p$ be the utility of agent $i$ for the $D_0$th position of the list of~$p$. If $W_j$ does not contain any of the first $D_0$ positions of a list and has not received additional goods, then
\begin{equation}\label{eq:delivered}
\tilde u(W_j)\le\sum_{p\in W_j}v_p+O\left(1+\tfrac{|\tilde u(W_j)|}s\right),
\end{equation}
and every bundle $A$ as in the lemma satisfies $u_i(A)\ge\sum_{p\in W_j}v_p$.

\emph{Parts of high utility.} Let $a=\frac s2$ and $b=3s$ in the case of goods, and $a=-10s$ and $b=-\frac s3$ in the case of chores. If a part $W_j$ as above satisfies $\tilde u(W_j)\ge b$, then \eqref{eq:delivered} implies $u_i(A)\ge2s$ or $u_i(A)\ge-\frac s2$, respectively. Hence, agent $i$ approves~$A$, and a suitable redistribution can be found in the proofs of \cref{lem:valuable,lem:normalize-chores}. Moreover, in the case of goods, each part $W'_j$ has a utility of $s^{O(1)}$. Hence, if $\tilde u(M)>6sn$, then at least $n/s^{O(1)}$ parts have a utility of at least~$3s$, and we are done. From now on, we assume that the total size of all items is at most~$6sn$. For chores, this is always the case.

\emph{Marking parts.} Let $a\le t<b$, and consider the parts $W'_j$ with $\tilde u(W'_j)\in[t,t+2H)$. We call them \emph{undecided} as long as we have not found a redistribution for them. We claim that there is a constant $C_4$ such that if there are more than
\begin{equation}\label{eq:undecided}
C_4\Bigl(s^2+\frac1H\sum_{j=1}^n\max\left\{\tilde u(W'_j)-(t+4H),\,0\right\}\Bigr)
\end{equation}
undecided parts, then we can find a redistribution for at least one of them that shows that it is $5H$-acceptable with respect to~$\tilde u$.

As in the proof of \cref{lem:count}, we use rewards. We \emph{mark} half of the undecided parts, rounded down. The reward of a part $P$ is $\min\{\tilde u(P),t+4H\}$ if $P$ is not marked, and $H$ more than that if $P$ is marked. Before we look for improvements, we simplify the partition such that it only consists of a few types of parts. First, as long as there is an unmarked part of size more than~$17s$, we move an item from this part to the smallest unmarked part. The latter has a size of at most $12s$, because at least $\frac n2$ parts are unmarked. Hence, it has a size of at most $16s$ after the exchange, and the former part still has a size of at least~$13s$. This does not decrease the total reward: for goods, the former part keeps the largest possible reward, and for chores, its reward increases by the size of the item, while the reward of the other part decreases by at most the same amount. Second, we do not distinguish between items with the same utility, so there are at most $F$ types of parts of size at most~$17s$, as we have seen in \cref{app:selection}. We regard the number of parts of each type as a real variable, and fix the total number of parts, the total number of items with each utility, and the total reward. A vertex of the resulting polytope has only $O(s)$ positive entries. We round these entries down, and distribute the remaining items evenly among the remaining $O(s)$ parts, which are not marked. Then the size of each of these parts is at most~$21s$, so the total reward decreases by at most~$O(s^2)$. Now there are only $O(s)$ types of parts.

\emph{Improving marked parts.} As in \cref{app:buckets}, we look for a group of parts that contains a marked part and whose items can be divided into equally many parts with a utility of at least~$t+5H$. For goods, if there are a marked part and a part of size more than~$30s$, then we can move items from the latter to the former. Otherwise, we apply \cref{lem:selection} with $\theta=t+5H$, where each part is a single piece. Whenever we find such a group, we replace it by the new parts, which are not marked. The new parts are divided into packets, and in the following tests, we use their templates and packets as separate pieces. After each successful test, we apply \cref{lem:few-types} to all new parts that have been formed so far. Therefore, the assumptions of \cref{lem:selection} are always satisfied. Every new part has a score of at least~$t+4H$, and this is still true if packets with the same label are permuted. Hence, its reward is~$t+4H$, which is the largest possible reward of an unmarked part. On the other hand, the reward of a marked part is less than~$t+3H$. It follows that every successful test increases the total reward by at least $H$ for each marked part in the group.

Suppose that at some point, a test is not successful, although there is still a marked part. Then no group containing this part can be divided into parts with a utility of at least~$t+5H$. Hence, the part is $5H$-acceptable with respect to~$\tilde u$, and the other parts form a suitable redistribution. By construction, there is an undecided part $W'_j$ of the same type, and we obtain a redistribution for it by permuting items with the same utility. This proves the claim in this case. Otherwise, there are no marked parts in the end. Then the total reward is at most~$\tilde u(M)$. At the beginning, it was equal to $\tilde u(M)$ minus the sum in \eqref{eq:undecided} plus $H$ times the number of marked parts, and it has decreased by at most $O(s^2)$ since then. Hence, the number of undecided parts is at most \eqref{eq:undecided} if $C_4$ is sufficiently large.

\emph{Counting.} We apply the claim repeatedly with $t=t_j=a+2Hj$ for each integer $j\ge0$ with $t_j<b$. Let $T_j$ be the number of parts of utility at least~$t_j$, and let $n_0$ be the number of parts that have a utility of at least $b$ or for which we have found a redistribution. In the end, as in the proof of \cref{lem:many}, $T_j-T_{j+1}\le n_0+C_4s^2+2C_4\sum_{k\ge j+2}T_k$. For $U_j=\sum_{k\ge j}T_k$, we obtain $U_j\le n_0+C_4s^2+(1+2C_4)U_{j+1}$. After $O(s)$ steps, we arrive at an index $j$ with $t_j\ge b$, for which $U_j\le s^{O(1)}n_0$. Hence, $T_0\le U_0\le e^{O(s)}(n_0+s^2)$. On the other hand, $T_0\ge n/s^{O(1)}$, since the average utility of a part is at least $s-1$ for goods and at least $-5s$ for chores. We conclude that $n_0\ge n/F$. At most $12\gamma s+1+O(sD_0)$ of these parts contain additional goods or one of the first $D_0$ positions of a list, and we ignore them.

\emph{Redistributions.} Let $W_j$ be one of the other parts for which we have found a redistribution, and let $A$ be a bundle as in the lemma. In the redistribution, we replace each chunk by its items, and each position in $A$ by the corresponding position in~$W_j$. Suppose that a group containing agent $i$ could then divide its items into parts with a utility of at least $u_i(A)+C_5$ each, where $C_5$ is a large constant. We return to the original group by replacing some of the positions in $A$ by the corresponding positions~$p\in W_j$. If we count each of them with the utility~$v_p$, then the utility of a part decreases by at most $u_i(A)-\sum_{p\in W_j}v_p$ in this way. By \eqref{eq:cut}, we can also replace the items in the chunks of the original group by the chunks themselves, where each part loses at most~$2$ with respect to~$\tilde u$. Hence, the original group could be divided into parts with a utility of at least $\sum_{p\in W_j}v_p+C_5-2$ with respect to~$\tilde u$, which is at least $\tilde u(W_j)+5H$ by \eqref{eq:delivered} if $C_5$ is sufficiently large. This contradicts the choice of the redistribution. We conclude that $A$ is $C_5$-acceptable for agent~$i$.
\end{proof}

\subsection{\texorpdfstring{Completing the Proof of \cref{thm:algorithm}(a)}{Completing the Proof of Theorem \ref*{thm:algorithm}(a)}}\label{app:remaining-steps}

We now go through the proof of \cref{thm:arbitrary} and explain how the other steps can be carried out. Most of them are constructive, and we only mention those that require some care.

\paragraph{Preparation.}
The common ranking in \cref{lem:ranking}, the partitions in \cref{lem:normalize,lem:normalize-chores}, and the merged items can be computed by sorting and comparing. After that, the utilities only have to be compared with each other and with numbers of the form $zs^{-r}$ with integers $z,r\ge0$ that are bounded by a polynomial in~$n$ and a constant, respectively. In \cref{lem:scarce}, the linear program has polynomially many variables, and we obtain the prices from an optimal solution of the dual program. The proof of \cref{lem:rounding} only requires vertices of polytopes.

\paragraph{The donors.}
In \cref{app:reference}, we have repeatedly restricted our attention to a large set of candidates who agree on certain data. For given offsets of the blocks, these data can be computed for each candidate, and we choose the largest set. As there are only $L=s^{18}$ possible offsets, we can try all of them. Similarly, only $O(s)$ values of the numbers $\theta$ in \cref{app:serving} have to be considered. \Cref{lem:batches,lem:deferrals} are based on matchings and flows, and \cref{lem:subset} is based on systems of linear equations. In order to find two suitable donors, we go through all pairs of candidates in $\mathcal C$ and check whether their ends are aligned in the sense of \cref{lem:aligned-ends} and whether no recombined part of one of them has a rare profile in the grid of the other one. By our proof, there is such a pair. For the second condition, we have to compute all profiles of the recombined parts of each candidate, although there may be exponentially many recombined parts. We use that the profile of a union of packets is determined by the profiles of the packets, where we define the profile of an arbitrary set of packets in the same way. For each template, we go through the packets of the candidate one after another, sorted by their labels. For each combination of a profile and a number of packets with the current label, we determine whether there is a subset of the previous packets with this profile that contains the correct number of packets with each previous label. By \cref{lem:few-profiles}, there are at most $F$ combinations. In the same way, we find a recombined part with a given profile for each reserved agent.

\paragraph{The exchange.}
The solutions in \cref{lem:move,lem:move-chores} can be computed by linear programming. The rounding steps require vertices of polytopes that are given explicitly. In the proof of \cref{lem:balance}, we have used the Steinitz lemma, and the proof by \citet{GrinbergSevastyanov1980} yields a polynomial-time algorithm for ordering the vectors. For chores, it is not necessary to compute the rescaled solutions in \cref{lem:repair} explicitly. Instead, we consider each group separately, and go through all $2^{O(s)}\le F$ sets of boundaries. For each of them, we solve a linear program that maximizes the total weight of the operations that are kept, where each selected variant can be divided into variants with one further postponed position. The constraints are the balance equations, the condition that the demand is at most the supply at each boundary, and the condition that the supply is $0$ at the chosen boundaries and at least $n^{0.06}$ at all others. The proof of \cref{lem:repair} shows that for some set of boundaries, the total weight decreases by at most~$n^{0.72}$. We then continue as in this proof.

\paragraph{Redistributions.}
All agents who do not belong to $U$ receive bundles that are derived from parts of their own partitions. We have described the corresponding redistributions in the proofs of \cref{lem:exchange-items,lem:valuable,lem:tokens,lem:computed}, and for the agents in~$U$, we use \cref{lem:find}. The proofs of \cref{lem:ranking,lem:normalize,lem:normalize-chores} show how redistributions can be transferred to the original instance.

\paragraph{Running time.}
Whenever we go through all possibilities for some object, there are at most $F\le n^{0.01}$ of them. The coefficients in the linear programs are either integers that are bounded by a polynomial in $n$ and~$m$, or obtained from the solution of such a linear program, as in the case of the prices. Therefore, all linear programs can be solved in time polynomial in $n$ and~$m$, regardless of the original utilities. These utilities are only added, scaled, compared, and rounded to multiples of $s^{-O(1)}$ by means of comparisons. Hence, the algorithm is strongly polynomial. This completes the proof of \cref{thm:algorithm}(a).

\subsection{\texorpdfstring{Proof of \cref{thm:algorithm}(b)}{Proof of Theorem \ref*{thm:algorithm}(b)}}\label{app:only-comparisons}

Let $c_1>0$ be a constant for which \cref{thm:integers} holds, let $c=\frac{c_1}2$, and let $B=\lfloor c\log n\rfloor$. If $n$ is bounded by a constant, then we may assume that $B=0$, so that every bundle is acceptable, as we have seen in the proof of \cref{thm:integers}. Hence, we may assume that $n$ is sufficiently large. Consider an agent $i$ with integer utilities and $|\MMS_i|\le B$. We only have access to her utility function $u_i$ by comparing bundles. The idea is to find another integral utility function $\tilde u$ that leads to the same comparisons, at least for all bundles that matter. Then we apply part~(a) to these utility functions.

Since we can compare each item with the empty set, we know which items have utility~$0$. They are not relevant for the agent, and we give them the utility $\tilde u(g)=0$. Suppose that the agent assigns the other items to $n$ parts one after another, in the order of decreasing absolute utility, and always chooses a part that currently has the smallest absolute utility. We can compute this \emph{greedy partition} by comparing bundles.

\paragraph{Goods.}
If fewer than $n$ goods have positive utility, then agent $i$ accepts every bundle by the argument in \cref{sec:prelim}, with a redistribution in which these goods belong to different sets. If exactly $n$ goods have positive utility, then the same redistribution shows that she accepts every bundle that contains at least one of them. Indeed, if a group with $k-1$ other agents divides its items into $k$ parts, and $r$ of the goods with positive utility do not belong to agent~$i$, where $r\le k-1$, then one of the other $k-r$ parts is worth at most $\frac1{k-r}u_i(A)$, where $A$ is her bundle. Hence, we can set $\tilde u(g)=1$ for each of these goods.

Suppose that more than $n$ goods have positive utility. Then some parts of the greedy partition contain at least two goods. When the last good was added to such a part, the part had the smallest utility, which was at most $\MMS_i\le B$, and the last good is not worth more than the previous ones. Hence, the part is worth at most~$2B$. We call a good \emph{exceptional} if it is worth more than all parts with at least two goods. Each exceptional good forms a part on its own, and all other parts have a utility of at most~$2B$. In particular, the utility of every ordinary good belongs to $\{1,\dots,2B\}$. If we sort the ordinary goods by their utility, and know which of them have the same utility, then there are at most $2^{2B}\le n^{2c}$ possibilities for these utilities, one for each set of utilities that occur. We go through all of these possibilities, and look for a utility function $\tilde u$ such that every ordinary part of the greedy partition is worth at most~$2B$, and
\begin{equation}\label{eq:same-order}
\tilde u(X)\le\tilde u(Y)\iff u_i(X)\le u_i(Y)\quad\text{for all sets $X,Y$ of ordinary goods}.
\end{equation}
The true utilities have these properties. In order to check \eqref{eq:same-order} for a given function~$\tilde u$, we add the ordinary goods one after another. For each number $z$ that is equal to $\tilde u(X)$ for some set $X$ of the goods considered so far, we choose one such set $X_z$. When we add a good~$g$, the possible numbers are $z$ and $z+\tilde u(g)$ for the previous numbers~$z$, with the sets $X_z$ and $X_z\cup\{g\}$. If a number occurs twice, then we check whether agent $i$ is indifferent between the two sets. Afterwards, we check for each two consecutive numbers $z<z'$ whether she prefers $X_{z'}$ to~$X_z$. By induction, all of these checks are successful if and only if \eqref{eq:same-order} holds for the goods considered so far. This requires a polynomial number of comparisons, because all numbers are at most~$2Bm$.

We set $\tilde u(g)=4B+1$ for each exceptional good~$g$. In every partition into $n$ parts, the parts without an exceptional good contain only ordinary goods. As the ordinary parts of the greedy partition are worth at most $2B$ and there are at least as many parts without an exceptional good as ordinary parts, the maximin share with respect to $\tilde u$ is at most $2B\le c_1\log n$. Hence, we can apply part~(a) and the proof of \cref{thm:integers} to~$\tilde u$, where \cref{lem:valuable} is applied to the greedy partition instead of a leximin partition. In this way, we obtain a bundle $A$ that is acceptable with respect to~$\tilde u$, together with a redistribution. We show that $A$ is acceptable with respect to $u_i$ as well.

First, suppose that $\tilde u(A)\le4B$. Then $A$ contains no exceptional good. We use the same redistribution. If a group could divide its items into parts $P$ with $u_i(P)>u_i(A)$, then $\tilde u(P)>\tilde u(A)$ would hold for each of these parts, either by \eqref{eq:same-order} or because $P$ contains an exceptional good, a contradiction. Second, suppose that $\tilde u(A)\ge4B+1$. In this case, we remove the goods in $A$ from the greedy partition. If this leaves an empty part, as is the case if $A$ contains an exceptional good, then we discard this part. Otherwise, $A$ consists of ordinary goods and intersects at least two parts, and we merge the remaining goods of two of them. We claim that in the resulting redistribution, every set is worth at most $u_i(A)$ or consists of a single good. Indeed, if $A$ contains an exceptional good, then $A$ is worth more than every ordinary part. Otherwise, every set that is not an exceptional good consists of ordinary goods and is worth at most $4B<\tilde u(A)$ with respect to~$\tilde u$, so the claim follows from~\eqref{eq:same-order}. As in the proof of \cref{lem:valuable}, this implies that $A$ is acceptable.

\paragraph{Chores.}
For chores, there are no exceptional items. Indeed, $|\MMS_i|$ is at least the average cost of a part and at least the cost of each chore. Hence, every part of the greedy partition costs at most $2|\MMS_i|\le2B$. We find a function $\tilde u$ that satisfies the analogue of \eqref{eq:same-order} for \emph{all} chores in the same way. The greedy partition shows that the absolute value of the maximin share with respect to $\tilde u$ is at most $2B\le c_1\log n$. As both utility functions lead to the same comparisons, a bundle that is acceptable with respect to $\tilde u$ is also acceptable with respect to~$u_i$, with the same redistribution. This completes the proof of \cref{thm:algorithm}(b).

\subsection{\texorpdfstring{Proof of \cref{thm:algorithm}(c)}{Proof of Theorem \ref*{thm:algorithm}(c)}}\label{app:fixed-scales}

We follow the proof in \cref{sec:scale}. If the constant $C_0$ in \cref{thm:exchange} is sufficiently large, then all numbers denoted by $F$ in this proof are at most~$n^{0.01}$, so we can go through $F$ possibilities. The proof of \cref{thm:exchange} is constructive in the same sense as the steps in \cref{app:remaining-steps}: it is based on systems of linear equations, flows, linear programs, and the Steinitz lemma, and we can find two compatible agents by going through all pairs. Hence, it suffices to compute the partitions $\cP^i$, and to find sufficiently many reference parts that each agent accepts, together with suitable redistributions.

Consider an agent~$i$. The \emph{level vector} of a bundle consists of the numbers of its items with utility $v$ for each $v\in\{-B,\dots,B\}$. Let $z$ be the level vector of~$M$, and let $\mathcal V$ be a set of nonnegative integral vectors whose entries differ from those of $\frac1nz$ by at most~$B^{O(1)}$. If $n$ vectors in $\mathcal V$ sum up to~$z$, then by the Steinitz lemma, we can order them such that for each~$t$, the entries of the sum of the first $t$ vectors differ from those of $\frac tnz$ by at most~$B^{O(1)}$. Therefore, only $B^{O(B)}\le F$ sums are relevant for each~$t$, and we can compute them by dynamic programming, together with an optimal collection of $t$ vectors for each of them. This approach is due to \citet{EisenbrandWeismantel2020}. We use it twice.

\paragraph{Leximin partitions.}
By \cref{lem:balanced}, there is a leximin partition with the following property: for each part, the sum of the absolute differences between the entries of its level vector and those of $\frac1nz$ is at most~$12B^2$. Let $\mathcal V$ be the set of all vectors with this property. Among all collections of $t$ vectors with a given sum, we choose one for which the utilities are optimal with respect to the leximin order. This is consistent, because the order of two collections does not change if the same vector is added to both of them. We thus obtain a leximin partition with the property above, which is all that we need in the proof of \cref{thm:scale}.

\paragraph{Reference parts that are accepted.}
Let $t$ be an integer, and consider the reference parts $W_j$ with $u_i(W_j)=t$. As in the proof of \cref{lem:find}, we call them undecided as long as we have not found a redistribution for them. We consider all partitions of $M$ into $n$ parts, where at most $\frac n2$ parts are marked, and where the level vector of each marked part is the level vector of some undecided part. The reward of a part $P$ is $\min\{u_i(P),t+1\}$, plus $\frac12$ if $P$ is marked. Suppose that we have found a partition with the largest possible total reward. If it contains a marked part, then agent $i$ accepts this part, and the other parts form a suitable redistribution. Otherwise, as in the proof of \cref{lem:count}, we could divide the items of a group of parts more evenly, and this would increase the total reward even if none of the new parts is marked. By permuting items with the same utility, we obtain redistributions for all undecided parts with the same level vector.

We repeat this until the optimal partition does not contain a marked part. Then its total reward is at most~$u_i(M)$. Suppose that $a$ parts are still undecided. If we mark $\min\{a,\lfloor\frac n2\rfloor\}$ of them in the partition $(W_1,\dots,W_n)$, then its total reward is $u_i(M)-\sum_{j=1}^n\max\{u_i(W_j)-(t+1),0\}+\frac12\min\{a,\lfloor\frac n2\rfloor\}\le u_i(M)$. As $a\le n\le3\lfloor\frac n2\rfloor$, it follows that $a\le6\sum_j\max\{u_i(W_j)-(t+1),0\}$. This is the bound in \cref{lem:count} for $\delta=1$, apart from a factor of~$3$. By the argument in the proof of \cref{lem:many}, we therefore find redistributions for at least $8^{-4321B^5}n$ reference parts. This is sufficient if we use $s=2\cdot10^4B^5$ in the proof of \cref{thm:scale}.

It remains to compute an optimal partition. For this purpose, we show that there is one in which the level vectors of all parts are close to~$\frac1nz$. This is true for all marked parts, because $(W_1,\dots,W_n)$ is $20LH$-regular. For the other parts, we choose an optimal partition that minimizes the sum of the squares of their utilities, and subject to that, the sum of the squares of the entries of their level vectors. As the function $\min\{\cdot,t+1\}$ is concave, the utilities of any two of these parts differ by at most~$B$, since otherwise, we could move an item from one of them to the other. The rest of the proof of \cref{lem:balanced} then shows that the level vectors of any two of these parts differ by less than $12B^2$ in total. As at least half of the parts are not marked, their average is close to $\frac1nz$, and hence, the same holds for each of them. We can therefore use dynamic programming as described above, where we also keep track of the number of marked parts.

As in \cref{app:remaining-steps}, the redistributions for the bundles in the final allocation follow from \cref{lem:exchange-items}. This completes the proof of \cref{thm:algorithm}.\qed

%% file: sections/app_similar_values.tex
\section{\texorpdfstring{Omitted Proofs in \cref{sec:similar}}{Omitted Proofs in Section \ref*{sec:similar}}}\label{app:nearly-equal}

In this appendix, we prove \cref{thm:nearly-equal,thm:loss-groups}. By \cref{lem:ranking}, which is also applicable to MMS and EPMMS at the same time, we may assume that there is a common ranking. We may also assume that no agent has utility $0$ for all items, since such an agent accepts every bundle.

\subsection{\texorpdfstring{Proof of \cref{thm:nearly-equal}(a) and~(b)}{Proof of Theorem \ref*{thm:nearly-equal}(a) and (b)}}\label{app:blocks}

We consider nearly equal goods, and let $m=kn+r$ with $k\in\{1,2\}$ and $0\le r\le n$. We use partitions of a special form, where the $k(n-r)$ best goods are divided into $n-r$ \emph{short} parts of size $k$, and the other goods are divided into $r$ \emph{long} parts of size $k+1$. The next lemma states that agents who receive such a part only have to consider groups of parts with the same size.

\begin{lemma}\label{lem:same-size}
Let $A$ be a part of a partition as above, and suppose that for every set of parts that includes $A$ and only contains parts of the same size, the goods in these parts cannot be divided into equally many new parts of this size that are all better for agent $i$ than~$A$. Then $A$ is acceptable for agent~$i$.
\end{lemma}

\begin{proof}
We use the other parts as a redistribution. Suppose that the goods of a group consisting of $x$ short and $y$ long parts, including $A$, can be divided into $x+y$ new parts that are all better than~$A$.

Let $A$ be a short part. A bundle of at most $k-1$ goods is not better than~$A$, because $\frac32(k-1)\le k$. Hence, every new part contains at least $k$ goods, and since there are $kx+(k+1)y$ goods in total, at least $x$ of the new parts contain exactly $k$ goods. If we replace the goods from long parts in these $x$ new parts by the remaining goods from the $x$ short parts, then the new parts can only become better. Hence, the goods of the $x$ short parts can be divided into $x$ parts of size $k$ that are better than~$A$, a contradiction. If $A$ is a long part, then a bundle of at most $k$ goods is not better than~$A$, because $\frac32k\le k+1$. Hence, every new part contains at least $k+1$ goods, which implies $x=0$, and again contradicts the assumption.
\end{proof}

If the parts have size~$1$, then the assumption in \cref{lem:same-size} is always satisfied. For parts of size~$2$, we combine the best of the respective goods with the worst one, the second best one with the second worst one, and so on, and call the resulting parts \emph{opposite pairs}. For any set of opposite pairs, this way to combine the goods maximizes the smallest utility of a pair for every agent. Indeed, if the best and the worst good of the set are in different pairs, then we can combine them, and also combine their former partners, without decreasing the smallest utility. Hence, every agent accepts all of the opposite pairs. For parts of size~$3$, the agents may disagree. In this case, we use the following observation: if all but at most one of the agents who receive triples have the same type, then the goods for these agents can be divided such that all of them satisfy the assumption in \cref{lem:same-size}. Indeed, among all partitions into triples, we choose a leximin partition for the common type. The agent with a different type, if there is one, chooses her favorite part first, which is at least as good as the average part of every group. The other agents accept all parts by the same argument as in \cref{lem:leximin}.

\begin{proof}[Proof of \cref{thm:nearly-equal}(a) and~(b)]
\emph{EGMMS.} If $m\le2n$, then all parts have size $1$ or~$2$, and we obtain an EGMMS allocation by \cref{lem:same-size}. If $m=2n+q$ with $q\le p+1$, then we give the $q$ long parts to $q$ agents such that all but at most one of them belong to the largest type, and obtain an EGMMS allocation by \cref{lem:same-size} and the observation above. This proves the second part of~(a), and part~(b) for $q\le p+1$.

\emph{MMS.} Here, each agent only compares her part with the entire set of goods. As we have seen in the proof of \cref{lem:same-size}, this comparison can only be problematic for an agent with a long part if there are no short parts, and for an agent with a short part, it only depends on the short parts. If $m<3n$, then we can choose $r<n$, so there are short parts, and since their size is $1$ or $2$, we can choose them such that they satisfy the assumption in \cref{lem:same-size}. Hence, we obtain an MMS allocation, where the long parts can be arbitrary. This proves the first part of~(a).

\emph{MMS and EPMMS.} Next, let $m=2n+q$ with $q<n$. We show how to satisfy EPMMS at the same time in the case of two types. We only have to choose the triples, since they do not matter for MMS. We start with a leximin partition of the $3q$ worst goods into triples with respect to the second type. If $x$ agents of the first type are supposed to receive triples, then we let them choose the $x$ triples that they like most, and replace these triples by a leximin partition of their union into $x$ triples with respect to the first type. Each agent of the first type receives one of the new triples, and the agents of the second type receive the other ones, with the original partition as a redistribution. Hence, the latter agents are satisfied in all comparisons. For an agent of the first type, comparisons with the other new triples are satisfied because of leximin, and no unchanged triple is better than her own triple, so the average of these two triples is not better either.

For any number of types, suppose that $q$ is at most one plus the total size of the three largest types. We choose $q$ agents such that all but at most one of them belong to these three types. \citet{FeldmanFiatNissan2026} proved that EPMMS allocations of goods exist in this case, and we apply their result to the $3q$ worst goods. If all ratios are smaller than $\frac32$, then each agent receives exactly three goods, because an agent with at most two goods would not be satisfied in the comparison with a set of at least four goods. If some ratios are equal to $\frac32$, then we add a small constant to all utilities; as there are finitely many allocations, some allocation satisfies EPMMS for arbitrarily small constants, and therefore also for the original utilities. The other agents receive the opposite pairs as before.

\emph{Many types.} Finally, we prove part~(b) for $q\le\frac{\sqrt{8n}}3$. Let $h=3q$, so $n\ge\frac{h^2}8$, and identify the $h$ worst goods with $\{1,\dots,h\}$ in the order of the ranking. For each agent, we consider a leximin partition of these goods into triples. By \cref{lem:same-size}, she accepts each of these triples, and by \cref{lem:exchange-items}, she also accepts every triple that dominates one of them. It suffices to find an agent whose $q$ triples can be assigned to $q$ different agents who accept them, since all other agents accept opposite pairs of the best $2(n-q)$ goods.

We arrange the triples in chains such that within each chain, each triple is dominated by the previous one. Partitions of the triples into chains are well-known \citep{Lindstrom1980,Stanley1980}, but for our purpose, all triples in a chain should have a good in common. We therefore use the following construction. For $1\le i\le\lfloor\frac h2\rfloor$, consider the sequence of pairs $(i,i+1)$, $(i,i+2)$, \dots, $(i,h+1-i)$, $(i+1,h+1-i)$, \dots, $(h-i,h+1-i)$. These sequences contain each pair $(a,b)$ with $a<b$ exactly once. Together with a third good $c\in\{1,\dots,h\}$, we obtain a rectangular scheme for each~$i$, where each of the $2h+1-4i$ rows corresponds to a pair and each of the $h$ columns corresponds to a good~$c$. We define the chains as the rows or as the columns of this scheme, whichever are fewer, and omit all entries with $c\in\{a,b\}$. Then all triples in a chain have a good in common, and each triple occurs three times in the chains, once for each choice of the third good~$c$. The number of chains is $\sum_{i=1}^{\lfloor h/2\rfloor}\min\{h,2h+1-4i\}<\frac{3h^2}8$. We assign a capacity of $1$ to each agent. In each chain, we reserve a total capacity of up to $\frac13$ as follows: starting from the last triple, i.e., the worst one, we consider all agents whose leximin partition contains the current triple, and reserve as much of their remaining capacity as needed. In total, we reserve less than $\frac13\cdot\frac{3h^2}8\le n$, so there is an agent $i^*$ with some remaining capacity. Consider one of her triples, and one of its three occurrences in the chains. Since we have not used the entire capacity of $i^*$, a capacity of $\frac13$ has been reserved in this chain from agents who have the same or a worse triple in this chain. All of these agents accept the triple of~$i^*$. The three occurrences of a triple belong to different chains, and so do different triples of $i^*$, because they are disjoint. Hence, for any $k$ triples of~$i^*$, a total capacity of at least $3k\cdot\frac13=k$ has been reserved from agents who accept at least one of them, so there are at least $k$ such agents. By Hall's theorem, we can assign the triples of $i^*$ to different agents.
\end{proof}

\subsection{\texorpdfstring{Proof of \cref{thm:nearly-equal}(c)}{Proof of Theorem \ref*{thm:nearly-equal}(c)}}\label{app:several-types}

The counterexamples are described by integral \emph{scores}. The following lemma transfers a statement about these scores into a lower bound on the loss.

\begin{lemma}\label{lem:scores}
Let $q\le n$, and suppose that there are $3q$ items with integral scores of absolute value at most $V$ for each of $t$ types such that the agents of each type can divide the items into $q$ triples with nonnegative scores, but it is not possible to assign $q$ disjoint triples to $q$ different agents such that each of them has a nonnegative score for its owner. Then for every $\eps\in(0,\frac12]$, there is an instance with these agents and $2n+q$ goods in which the utilities of each agent differ by a factor of at most $1+\eps$ and the loss for EGMMS is $\Omega(\frac\eps{V+1})$.
\end{lemma}

\begin{proof}
Let $\Lambda=\lceil\frac{4(V+1)}\eps\rceil$. The utility of each of the $3q$ \emph{ordinary} goods is its score plus $\Lambda$, and there are $2(n-q)$ \emph{premium} goods with utility $\Lambda+V+1$ for everyone. The maximin share of each agent is at least $2(\Lambda+V+1)$ if $q<n$, and at least $3\Lambda$ if $q=n$. Consider an arbitrary allocation. If some agent receives less than her maximin share, which is at most $3(\Lambda+V+1)$, then her loss is at least $\frac1{3(\Lambda+V+1)}=\Omega(\frac\eps{V+1})$, because all utilities are integers. Suppose now that every agent receives at least her maximin share. Then every bundle with at most two goods consists of two premium goods, so exactly $q$ agents receive three ordinary goods. Consider one of these agents, and the $q-1$ largest sets of an arbitrary redistribution. Together with this agent, they have at least $3q$ goods: otherwise, one of these sets contains at most two goods, so each of the remaining $n-q$ sets contains at most two goods as well, which leaves at least $2n+q-2(n-q)=3q$ goods for the group. The agent can divide the $3q$ ordinary goods into $q$ triples with nonnegative scores, where missing ordinary goods are replaced by better premium goods. Hence, her maximin share for this group is at least~$3\Lambda$, and she would need a triple with a nonnegative score. Since this is not possible for all of these agents, at least one of them receives a bundle with utility at most $3\Lambda-1$, and has a loss of at least $\frac1{3\Lambda}=\Omega(\frac\eps{V+1})$.
\end{proof}

For two types, \cref{lem:two-types} provides such scores with $V=O(q)$ if $q\ge3$ and $q-1$ is larger than the size of each type: we choose $U=3q$ and $H=15q$ and subtract $\Lambda$ from all utilities. This proves \cref{thm:nearly-equal}(c) for $t=2$.

\paragraph{A common shift.}
For $t\ge3$ types, we number the types from $0$ to $R=t-1$. In \cref{lem:two-types}, the type of an agent determines whether the index of $y$ or the index of $z$ is shifted by one. We now allow $t$ different shifts. We use goods $Y_x$ and $Z_x$ with an index~$x$, and goods $X_i$ that have to be combined with $Y_{i+a}$ and $Z_{i+Q-w_a}$ if they are given to an agent of type~$a$. Here, $Q$ and $w_0<\dots<w_R$ are nonnegative integers with $w_0=0$ and $w_R=Q$. To ensure that all goods $X_i$ use the same shift, we add goods that serve as \emph{selectors} for the shift.

More precisely, let $L\ge1$, and consider goods $Y_x$ for $0\le x<L+R$ and $Z_x$ for $0\le x<L+Q$, selectors $S^Y_j$ for $0\le j\le R$ and $S^Z_j$ for $0\le j\le Q$, and the \emph{markers} listed in \cref{tab:markers}. For an agent of type~$a$, the scores of $Y_x$ and $Z_x$ are given by strictly increasing functions $f_a(x)$ and $g_a(x)$, which we specify later. We only require that
\begin{equation}\label{eq:unique-shift}
\begin{minipage}{0.85\textwidth}
for each $i\in\{0,\dots,L-1\}$, the maximum of $f_a(i+s)+g_a(i+Q-w_s)$ over all $s\in\{0,\dots,R\}$ is attained only for $s=a$.
\end{minipage}
\end{equation}
Let $b_i$ be this maximum. The scores of $S^Y_j$ and $S^Z_j$ are $-Bw_j$ and $-Bj$, respectively, where $B$ is an integer that is larger than the absolute value of all numbers $f_a(x)$, $g_a(x)$, and their differences.

\begin{table}[ht]
\centering
\begin{tabular}{lll}
\toprule
Marker&Partners&Score for type $a$\\
\midrule
$X_i$ for $0\le i<L$&$Y$ and $Z$&$-b_i$\\
$E^Y_h$ for $0\le h<R$&$Y$ and $S^Y$&$Bw_{h+1}-f_a(L+h)$\\
$E^Z_h$ for $0\le h<Q$&$Z$ and $S^Z$&$B(h+1)-g_a(L+h)$\\
$K$&$S^Y$ and $S^Z$&$BQ$\\
\bottomrule
\end{tabular}
\caption{The markers for a common shift. Each triple has to consist of one marker and two partners of the given kinds.}
\label{tab:markers}
\end{table}

We can enforce that each triple with a nonnegative score contains one marker and partners of the kinds in \cref{tab:markers}. For this purpose, we assign a vector to each item: a unit vector for each of the four kinds $Y,Z,S^Y,S^Z$, and the negative sum of the unit vectors of its partners to each marker. These vectors sum up to~$0$. We encode them as integers in a number system with a sufficiently large constant base, multiply these integers by a number that is larger than three times the absolute value of each score, and add them to the scores. If all triples of a partition have nonnegative scores, then their encoded vectors are nonnegative and sum up to $0$, so each triple has vector~$0$. The coordinates of the vector sum up to $-2$ for a marker and to $1$ for all other items, so each triple contains exactly one marker, and it contains partners of the correct kinds.

Every agent can divide the items into triples with nonnegative scores. If her type is $a$, then she combines $K$ with $S^Y_a$ and $S^Z_{Q-w_a}$, and $X_i$ with $Y_{i+a}$ and $Z_{i+Q-w_a}$ for each~$i$. The marker $E^Y_h$ is combined with $Y_h$ and $S^Y_h$ if $h<a$, and with $Y_{L+h}$ and $S^Y_{h+1}$ if $h\ge a$, and similarly, $E^Z_h$ is combined with $Z_h$ and $S^Z_h$ if $h<Q-w_a$, and with $Z_{L+h}$ and $S^Z_{h+1}$ otherwise.

\begin{lemma}\label{lem:common-shift}
Suppose that all of these items are divided into triples, and that each triple is assigned to a type for which it has a nonnegative score. If $K$ is combined with $S^Y_s$, then its other partner is $S^Z_{Q-w_s}$, and all $L$ triples that contain a marker $X_i$ are assigned to type~$s$.
\end{lemma}

\begin{proof}
Due to the score of $K$, its second partner is a selector $S^Z_j$ with $j\le Q-w_s$. The marker $E^Y_h$ can only be combined with a selector $S^Y_j$ with $j\le h+1$, by the choice of $B$, and if $j=h+1$, then its other partner is a good $Y_x$ with $x\ge L+h$. We consider the selectors $S^Y_R,S^Y_{R-1},\dots,S^Y_{s+1}$ in this order. The first one must be combined with $E^Y_{R-1}$ and $Y_{L+R-1}$, the second one with $E^Y_{R-2}$ and $Y_{L+R-2}$, and so on. Hence, the goods $Y_{L+h}$ with $h\ge s$ are not available for the markers $X_i$. In the same way, we see that the goods $Z_{L+h}$ with $h\ge j$ are not available. We now consider $X_{L-1},X_{L-2},\dots,X_0$ in this order. The indices of the partners of $X_{L-1}$ are at most $L-1+s$ and $L-1+j\le L-1+Q-w_s$. Since the total score of these partners has to be at least $b_{L-1}$, it follows from \eqref{eq:unique-shift} and the monotonicity of $f_a$ and $g_a$ that $j=Q-w_s$, that both indices are as large as possible, and that the triple is assigned to type~$s$. We repeat this argument for $X_{L-2}$, and so on.
\end{proof}

\begin{proof}[Proof of \cref{thm:nearly-equal}(c) for $t\ge3$]
Let $Q=R$ and $w_j=j$, and define $f_a(x)=Hx-(x-a)^2$ and $g_a(x)=Hx-(x-R+a)^2$, where $H=2(L+R)$. Both functions are strictly increasing on the relevant range, and \eqref{eq:unique-shift} holds because of
\[
f_a(i+s)+g_a(i+R-s)=H(2i+R)-(i+s-a)^2-(i-s+a)^2=H(2i+R)-2i^2-2(s-a)^2.
\]
We modify the scores slightly in order to assign the triple of $K$ to type~$s$ as well. All scores are multiplied by~$2$, the score of $S^Y_j$ for type $a$ is decreased by $1$ for each $j\ne a$, and the score of each marker $E^Y_h$ is increased by~$1$. The triples of type $a$ described above still have nonnegative scores, and triples that had a negative score still have a negative score. However, the score of $K$, $S^Y_s$, and $S^Z_{Q-w_s}$ is now negative for every type other than~$s$. By \cref{lem:common-shift}, at least $L+1$ triples have to be assigned to the same type.

The number of triples is equal to the number of markers, i.e., $q=L+2R+1=L+2t-1$. If $q\ge p+2t-1$, then $L\ge p$, so $L+1$ is larger than the size of every type. Hence, the claim follows from \cref{lem:scores}.
\end{proof}

\subsection{\texorpdfstring{Proof of \cref{thm:loss-groups}}{Proof of Theorem \ref*{thm:loss-groups}}}\label{app:loss}

We first show that the stated loss can be guaranteed.

\begin{proof}[Proof of the upper bounds in \cref{thm:loss-groups}]
We may assume that $n$ is sufficiently large, since the loss is always $O(\eps)$: if we use opposite pairs and arbitrary triples as in \cref{app:blocks}, then a part can only be improved by a part with the same number of goods.

\emph{A loss of $O(\eps/\log n)$.} For each agent $i$, we scale the utilities such that the least valuable good has utility~$1$, so all utilities belong to $[1,1+\eps]$. Let $\nu=\frac{c'}\eps\log n$ for a sufficiently small constant~$c'>0$. We define integral utilities by $\hat u_i(g)=\lfloor\nu\,u_i(g)\rfloor$ if $\eps\ge\frac14$, and by $\hat u_i(g)=\lfloor\nu\,(u_i(g)-1+4\eps)\rfloor$ if $\eps<\frac14$. Since every partition into $n$ parts contains a part with at most three goods, the maximin shares with respect to these utilities are $O(\nu\eps)=O(c'\log n)$. Hence, by \cref{thm:integers}, there is an EGMMS allocation with respect to $\hat u_i$ if $c'$ is sufficiently small. We show that each agent $i$ is satisfied up to a loss of $\frac1\nu=O(\frac\eps{\log n})$ with respect to~$u_i$. If $\eps\ge\frac14$, then this holds because $\hat u_i(g)$ is between $(1-\frac1\nu)\nu\,u_i(g)$ and $\nu\,u_i(g)$ for each good. Suppose that $\eps<\frac14$. Then $\hat u_i(g)$ is between $4\nu\eps-1$ and $5\nu\eps$ for each good, so with respect to both $u_i$ and~$\hat u_i$, any two goods are better than one good, any three goods are better than two goods, and any four goods are better than three goods. If agent $i$ receives at least four goods, then we choose a redistribution into sets of at most three goods. If her bundle contains $a$ goods, then every group with $r\ge2$ sets has at most $a+3(r-1)$ goods, so one part of every division contains at most $3$ goods in the case $a=4$ and at most $\frac{a+3}2$ goods in the case $a\ge5$. As the utilities of two goods differ by a factor of less than~$\frac54$, this part is worse than her bundle, so she is satisfied. Otherwise, she receives $b\in\{2,3\}$ goods, since her maximin share is at least as large as the utility of some set of two goods. Suppose that a group can divide its goods such that for agent $i$, every part is better than her bundle $A$ by at least $\frac b\nu$ with respect to~$u_i$. Then every part contains at least $b$ goods. The parts with more than $b$ goods are better than $A$ with respect to~$\hat u_i$, and the same holds for the parts with $b$ goods, because rounding decreases their utility by less than~$b$. This contradicts the choice of the allocation. Since $u_i(A)\ge b$, the loss is at most~$\frac1\nu$.

\emph{A loss of $O(\eps D/n)$.} Consider the largest and the second largest type, let $p$ and $k$ be their sizes, and let $d=q-p\le D$. If $d\le1$, then an EGMMS allocation exists by \cref{thm:nearly-equal}(b). Suppose that $d\ge2$. Then there are more than $p$ agents, and $k\ge\frac{n-p}{t-1}$. If $d\ge\frac k2$, then a loss of $O(\eps)=O(\frac{\eps d}k)$ is sufficient. Otherwise, we use opposite pairs of the best $2(n-q)$ goods and a leximin partition of the other $3q$ goods into triples with respect to the largest type. We scale the utilities of the second type such that the least valuable good has utility~$1$. We \emph{select} the $d$ triples that are most valuable for the second type. Let $\tau$ be the smallest utility of a selected triple, and let $\delta=\frac{3\eps(d-1)}{k-d}$. As long as there is a group of triples that includes a selected one and whose goods can be divided into equally many triples, each of which is better for the second type than the old selected triple by at least $\delta$, we replace these triples and select all of the new ones. This procedure ends, because the sorted list of the utilities of all triples for the second type improves lexicographically in each step.

We claim that at most $k$ triples are selected at the end. Consider the total amount by which the utilities of the selected triples exceed~$\tau$. At the beginning, it is at most $3\eps(d-1)$, and it never increases, since the triples that have not been selected before are worth at most~$\tau$. On the other hand, every triple that has been created by the procedure has a utility of at least $\tau+\delta$. Hence, at most $\frac{3\eps(d-1)}\delta=k-d$ of the selected triples have been created by the procedure, and at most $d$ of them have been selected at the beginning. We give the selected triples to agents of the second type and the other triples to agents of the largest type; this is possible, because at least $d=q-p$ triples are selected. The agents of the largest type accept the triples that have never been replaced, with the original partition as a redistribution. By the same argument as for \cref{lem:same-size}, the agents of the second type with a triple are satisfied up to an additive loss of $\delta$, which corresponds to a loss of $\frac\delta3=O(\frac{\eps d}k)$. All other agents receive opposite pairs. Finally, we have
\[
\frac dk\le(t-1)\frac{q-p}{n-p}\le(t-1)\frac D{n-\lceil n/t\rceil}=O\Bigl(\frac Dn\Bigr),
\]
where the constants depend on~$t$, since $\frac{q-p}{n-p}$ is nonincreasing in $p$ for $q\le n$ and $p\ge\lceil\frac nt\rceil$.
\end{proof}

For the lower bound, we choose $t$ types of almost equal size, so the largest type has size $p=\lceil\frac nt\rceil$ and $D=q-p$. By \cref{lem:scores}, it suffices to construct $3q$ items with scores of absolute value $O(\frac nD+\log n)$, where the constant depends on~$t$. If $t=2$ and $D<9t^2$, then we can use the scores from \cref{lem:two-types} again, which are $O(q)=O(n)$. Hence, we assume that $D\ge9t^2$.

Consider the construction of the common shift in \cref{app:several-types}, but with $Q=R^2$, $w_j=j^2$, $f_a(x)=(4a+1)x$, and $g_a(x)=2x$. The maximum of $(4a+1)(i+s)+2(i+Q-s^2)$ over all integers $s$ is attained only for $s=a$, so \eqref{eq:unique-shift} is satisfied, and all scores have absolute value~$O(L)$, where the constant depends on~$t$. We take $2^\ell$ copies of all items except for~$K$, where $2^\ell$ is the largest power of two that is at most $\frac D{9t^2}$. If we also had $2^\ell$ copies of the marker $K$ and knew that all of them were combined with $S^Y_s$ and $S^Z_{Q-w_s}$ for the \emph{same} index~$s$, or with selectors of smaller indices, then the proof of \cref{lem:common-shift} would show that all $2^\ell L$ triples with a marker $X_i$ are assigned to the same type. However, different copies of $K$ may use different values of~$s$. We therefore replace the copies of $K$ by a construction that synchronizes them. It is based on an idea of \citet{FeigeGrinberg2026lower}.

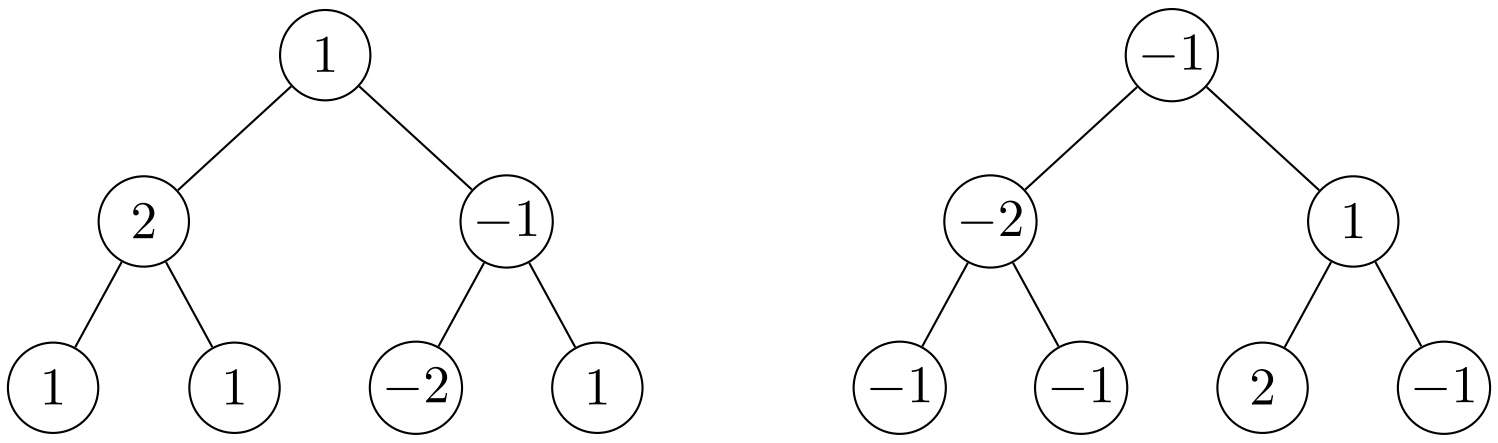
\begin{figure}[t]
\centering
\begin{tikzpicture}[x=1cm,y=1cm,every node/.style={font=\small},nd/.style={circle,draw,inner sep=1pt,minimum size=17pt}]
\node[nd] (a) at (2.2,0) {$1$};
\node[nd] (b) at (1,-1.1) {$2$};
\node[nd] (c) at (3.4,-1.1) {$-1$};
\node[nd] (d) at (0.4,-2.2) {$1$};
\node[nd] (e) at (1.6,-2.2) {$1$};
\node[nd] (f) at (2.8,-2.2) {$-2$};
\node[nd] (g) at (4.0,-2.2) {$1$};
\draw (a)--(b) (a)--(c) (b)--(d) (b)--(e) (c)--(f) (c)--(g);
\begin{scope}[xshift=5.6cm]
\node[nd] (a) at (2.2,0) {$-1$};
\node[nd] (b) at (1,-1.1) {$-2$};
\node[nd] (c) at (3.4,-1.1) {$1$};
\node[nd] (d) at (0.4,-2.2) {$-1$};
\node[nd] (e) at (1.6,-2.2) {$-1$};
\node[nd] (f) at (2.8,-2.2) {$2$};
\node[nd] (g) at (4.0,-2.2) {$-1$};
\draw (a)--(b) (a)--(c) (b)--(d) (b)--(e) (c)--(f) (c)--(g);
\end{scope}
\end{tikzpicture}
\caption{The labels of the two trees for $\ell=2$, i.e., for four copies.}
\label{fig:trees}
\end{figure}

\paragraph{Synchronizing the copies.}
Consider two complete binary trees of depth $\ell$, whose nodes are labeled as follows; see \cref{fig:trees}. The roots have the labels $1$ and~$-1$. The two children of a node with label $1$ have the labels $2$ and $-1$, the two children of a node with label $2$ have the label $1$, and for nodes with negative labels, all signs are changed. Hence, the labels of the two children of a node always add up to the label of the node. There are $2^{\ell+2}-2$ nodes in total. By symmetry, $2^\ell$ of the $2^{\ell+1}$ leaves have a positive label, and we can match each of them with a leaf that has the opposite label.

We use the following items, where $s$ ranges over $\{0,\dots,R\}$ and $e$ is the depth of a node, which is $0$ for the roots.
\begin{itemize}
\item For each node $v$ and each $s$, there are a good $I^s_v$ with score $e$ and a marker $O^s_v$ with score $-2(e+1)$. Moreover, there are $R$ \emph{fillers} with score $e+2$ for each node.
\item There is one \emph{root marker} with score~$0$.
\item For each leaf $v$ and each $s$, there is a good $H^s_v$ with score $2(\ell+1)+Bw_s$ if the label of $v$ is positive, and $2(\ell+1)+B(Q-w_s)$ if it is negative.
\item For each of the $2^\ell$ pairs of matched leaves, there are $R$ \emph{pair markers} with score $-4(\ell+1)-BQ$.
\end{itemize}
The markers have the following partners. The root marker needs one good $I^s_v$ for each of the two roots. A marker $O^s_v$ of an inner node needs one good $I^{s'}_{v'}$ for each child $v'$ of~$v$. A marker $O^s_v$ of a leaf needs one good $H^{s'}_v$ and one selector, which is of the kind $S^Y$ if the label of $v$ is positive and of the kind $S^Z$ otherwise. A pair marker needs one good $H^s_v$ for each of the two leaves. In addition, each filler of a node $v$ can replace one of the partners of a marker as follows: a marker $O^s_v$ may also be combined with a filler of $v$ and with a good~$I^{s'}_v$.

As in \cref{app:several-types}, we enforce these conditions by assigning a vector to each item that is added to the score in an encoded form. In order to keep the scores small, we do not use separate coordinates for all nodes. The kind of a good $I^s_v$ only consists of the label of $v$ and of its depth modulo~$3$, and the kind of a good $H^s_v$ only consists of the label of~$v$. The vector of a filler is the sum of the unit vectors for the two regular partners of $O^s_v$ minus the unit vector for the kind of~$I^s_v$. Finally, we add one more coordinate for each~$s$, which we call the \emph{color}~$s$: if $b$ is the label of $v$, then this coordinate is $b$ for $I^s_v$ and $H^s_v$, and $-b$ for~$O^s_v$. All other entries for the colors are~$0$.

Every agent can divide the items into triples with nonnegative scores. If her type is $s$, then for each node $v$, she combines $O^s_v$ with the goods $I^s_{v'}$ of the two children or, for a leaf, with $H^s_v$ and the selector $S^Y_s$ or $S^Z_{Q-w_s}$. For $s'\ne s$, she combines $O^{s'}_v$ with $I^{s'}_v$ and a filler of $v$, and each pair marker with the two goods $H^{s'}_v$ of the matched leaves. The root marker is combined with the goods $I^s_v$ of the two roots. All of these triples have score $0$ and vector~$0$, since the labels of the children add up to the label of the node. The remaining selectors and all other items are combined as in \cref{app:several-types}.

\begin{lemma}\label{lem:synchronize}
Suppose that all items are divided into triples with nonnegative scores. Then there is an index $s$ such that every marker $O^{s'}_v$ of a leaf that is combined with a selector is combined with one of the selectors $S^Y_0,\dots,S^Y_s$ or $S^Z_0,\dots,S^Z_{Q-w_s}$.
\end{lemma}

\begin{proof}
As before, each triple has vector $0$, and the coordinates for the kinds show that it contains exactly one marker.

\emph{Fillers.} The vector of a filler of a node $v$ has a negative entry for the kind of~$I^s_v$. This entry can only be compensated by a good of this kind, or by another filler. In the latter case, the second filler belongs to a node whose depth is smaller by $1$ modulo~$3$, so its own negative entry cannot be compensated by the first filler. Hence, each filler is combined with a good $I^{s'}_{v'}$, where $v'$ has the same label as~$v$ and the same depth modulo~$3$. As the labels of the children determine the label of a node, the marker of this triple is a marker $O^{s''}_{v''}$ for which $v''$ has the same label and the same depth modulo~$3$ as well, where $v''$ is a leaf if and only if $v$ is a leaf.

\emph{Depths.} Consider all triples that contain a good $I^s_v$. There are $2^{\ell+1}(R+1)$ goods $H^s_v$, and the pair markers need $2^{\ell+1}R$ of them, so exactly $2^{\ell+1}$ of the markers of leaves are combined with a good $H^s_v$ and a selector. All other markers of nodes and the root marker belong to the triples that we consider, together with all goods $I^s_v$ and all fillers. As all markers of leaves have the same score, the total score of these triples is the same as in the division described above, i.e., it is~$0$. Hence, each of these triples has score~$0$. If the marker belongs to a node with depth $e$, then the scores $x$ and $y$ of its two partners satisfy $x+y=2(e+1)$. This also holds for the root marker if we set $e=-1$. It follows that the sum of $(x-e-1)^2+(y-e-1)^2$ over all of these triples only depends on the items, so it is the same as in the division above, where each triple with a filler contributes $2$ and all other triples contribute~$0$. On the other hand, consider a triple that contains a filler, and let $e_1$ and $e_2$ be the depths of the nodes of its good and its filler. Then $e_1+e_2+2=2(e+1)$, and $e_1$ and $e_2$ differ from $e$ by multiples of~$3$. Hence, the contribution of this triple is $2(e_1-e-1)^2\ge2$, where equality holds only for $e_1=e_2=e$. We conclude that all depths are correct: the good and the filler in each triple with a filler have the same depth as the marker, and the goods in all other triples have a depth that is larger by~$1$.

\emph{Colors.} Due to the colors, the root marker is combined with two goods $I^s_v$ with the same index~$s$. We show by induction on $e$ that all goods $I^s_v$ of nodes with depth $e$ are combined with the root marker or with markers of nodes with depth $e-1$. This is true for $e=0$. Suppose that it is true for some~$e$. Then the fillers of the nodes with depth $e$ are combined with goods $I^{s'}_v$ with $s'\ne s$ at this depth, and as their numbers are equal, all of these goods are combined with fillers. Due to the colors, these triples contain the markers $O^{s'}_v$ with $s'\ne s$ at this depth. Hence, the markers $O^s_v$ at this depth are not combined with fillers. If $e<\ell$, then each of them is combined with goods of two nodes whose labels are not $0$ and add up to the label of $v$, so due to the colors, both of these goods have index~$s$. By counting, all goods with index $s$ at depth $e+1$ are used. This completes the induction. For $e=\ell$, each marker $O^s_v$ of a leaf is combined with a good $H^s_{v'}$ and a selector. Since the score is nonnegative, the selector is one of $S^Y_0,\dots,S^Y_s$ if the label of $v$ is positive, and one of $S^Z_0,\dots,S^Z_{Q-w_s}$ if it is negative.
\end{proof}

\begin{proof}[Proof of the lower bound in \cref{thm:loss-groups}]
Since $2^\ell$ markers of leaves need a selector of the kind $S^Y$ and $2^\ell$ of them need a selector of the kind $S^Z$, they play the role of the $2^\ell$ copies of~$K$. By \cref{lem:synchronize} and the proof of \cref{lem:common-shift}, where all items now occur in $2^\ell$ copies, all $2^\ell L$ triples with a marker $X_i$ are assigned to the same type. The number of triples is equal to the number of markers, i.e.,
\[
2^\ell(L+R+Q)+(R+1)(2^{\ell+2}-2)+1+2^\ell R=2^\ell\left(L+t^2+4t-1\right)-2t+1.
\]
We choose $L$ as large as possible such that this number is at most~$q$, and add fewer than $2^\ell$ triples of items with score $0$, whose vectors ensure that they can only be combined with each other. By the choice of $L$ and $\ell$, we have
\[
2^\ell L>q-2^\ell(t^2+4t)\ge q-\frac{t^2+4t}{9t^2}D\ge q-\frac D3>q-D=p.
\]
Hence, the $2^\ell L$ triples cannot be assigned to different agents of the same type. All scores without the encoded vectors are bounded by $O(L+\ell+1)$, where $B=O(L)$, and the encoded vectors increase them only by a constant factor that depends on~$t$. As $L\le\frac q{2^\ell}=O(\frac nD)$ and $\ell\le\log_2n$, the theorem follows from \cref{lem:scores}.
\end{proof}

%% file: sections/app_few_items.tex
\section{\texorpdfstring{Proof of \cref{thm:few-groups}}{Proof of Theorem \ref*{thm:few-groups}}}\label{app:few}

Let $k$ be a positive integer, and consider an instance with $n>k$ agents and $n+k$ items, all of which are goods or all of which are chores. (If there are fewer items, then we can add items of utility $0$ for everyone.) We write $v_i(S)=|u_i(S)|$ for the \emph{value} of a set $S$. By \cref{lem:ranking}, we may assume that all agents rank the items in the order of decreasing values. Let $M'$ be the set of the last $2k$ items, i.e., those with the smallest values.

\subsection{Reduction to the Smallest Items}\label{app:few-reduction}

We first show that we only have to take care of the items in $M'$. For MMS, it is well-known that one good can be given to one agent without decreasing the maximin shares of the other agents \citep{AmanatidisEtAl2017}. For EGMMS, we also have to make sure that there is still a suitable redistribution for all groups.

\begin{lemma}\label{lem:few-reduction}
Suppose that there are $k$ agents and a partition of $M'$ into $k$ bundles, one for each of these agents, such that each bundle is acceptable for its owner in the instance consisting of the items in $M'$ and $k$ agents. Then the entire instance has an EGMMS allocation.
\end{lemma}

\begin{proof}
We give one of the first $n-k$ items to each of the other $n-k$ agents. Let $g$ be the first item. By induction, it suffices to show for $n>k$ that every agent accepts $\{g\}$, and that every bundle $A$ that an agent $i$ accepts in the instance with $n-1$ agents and without the item $g$ is also acceptable in the instance with $n$ agents.

\emph{The bundle $\{g\}$.} For chores, every part that contains $g$ is at most as good as $\{g\}$, so every redistribution is suitable. For goods, we divide the other $n+k-1\le2(n-1)$ goods into $n-1$ sets of at most two goods. If agent $i$ joins a group of $r-1$ sets, then there are at most $2r-1$ goods, so one part of every partition into $r$ parts contains at most one good and is not better than~$\{g\}$.

\emph{The other bundles.} We add the set $\{g\}$ to the redistribution. Suppose that a group consisting of agent~$i$, the set $\{g\}$, and $r-2$ other sets can divide its items into $r$ parts that are better than~$A$. For goods, we remove the part that contains $g$ and add its other goods to another part. Then the group without the set $\{g\}$ can divide its items into $r-1$ parts that are better than~$A$, a contradiction. For chores, suppose first that some set that does not belong to the group contains at most one chore. If we replace $\{g\}$ by this set and $g$ by its chore, then we obtain a contradiction as well, since $g$ is the most expensive chore. Otherwise, the $n-r$ sets outside the group contain at least two chores each, so the group has at most $n+k-2(n-r)<2r$ chores. Hence, one of the new parts contains at most one chore. If $g$ does not belong to this part, then we replace $g$ in its part by this chore, or remove $g$ if there is no such chore. We discard the part with at most one chore, and obtain a division of the group without the set $\{g\}$ into $r-1$ parts that are better than~$A$, a contradiction.
\end{proof}

From now on, we only consider the instance with the items in $M'$ and $k$ agents, who can be chosen from the $n$ agents. In particular, acceptable bundles are always subsets of $M'$, and redistributions have $k-1$ sets. A \emph{complete assignment} consists of a partition of $M'$ into $k$ parts and an assignment of these parts to $k$ different agents who accept them. By \cref{lem:few-reduction}, it suffices to find a complete assignment.

\subsection{\texorpdfstring{Proof of \cref{thm:few-groups}(a)}{Proof of Theorem \ref*{thm:few-groups}(a)}}\label{app:golden-existence}

\begin{proof}
By adding a sufficiently small positive number to the value of every item, we may assume that all values are positive. As there are finitely many bundles and divisions, a bundle that is acceptable for arbitrarily small numbers is also acceptable for the original utilities.

\emph{Maximal families.} Suppose for contradiction that there is no complete assignment. For each agent~$i$, let $\mathcal F_i$ be a family of subsets of $M'$ that contains all bundles that she accepts. We choose these families to be maximal subject to the condition that there is still no partition of $M'$ into $k$ parts that can be assigned to $k$ different agents with the part of each agent $i$ in~$\mathcal F_i$.

For each agent $i$, consider all partitions of $M'$ into $k$ parts, where some of the parts are assigned to different agents $j\ne i$ such that the part of agent $j$ belongs to~$\mathcal F_j$. We define the \emph{score} of a part as $\infty$ if it is assigned to another agent, and as its utility for agent $i$ otherwise. We choose a partition and an assignment such that the smallest score is as large as possible and, subject to that, the second smallest score, and so on. Then agent $i$ accepts all parts that are not assigned, with the other parts as a redistribution. Indeed, if a group containing such a part $A$ could divide its items into parts that are better than~$A$, then we could cancel the assignment of its parts and use the new parts instead, which would improve the scores. Hence, at least two parts are not assigned, because otherwise, we could assign the last one to agent~$i$. Let $A_i$ and $B_i$ be two parts that are not assigned, where $|A_i|\le|B_i|$.

Moreover, every bundle $X\notin\mathcal F_i$ is worse for agent $i$ than $A_i$ and~$B_i$. To see this, recall that $\mathcal F_i$ is maximal. If we added $X$ to $\mathcal F_i$, then there would be a partition of $M'$ in which $X$ is assigned to agent $i$ and all other parts are assigned to other agents. In this partition, $X$ is the only part whose score for agent $i$ is not~$\infty$. As our partition is at least as good and has at least two finite scores, its smallest score must be larger than~$u_i(X)$.

\emph{Comparing two agents.} We say that agent $i$ \emph{uses} agent $j$ if a part is assigned to agent $j$ in the partition of agent~$i$. We claim that if neither of the agents $i$ and $j$ uses the other one, then $A_j\not\subseteq A_i\cup B_i$. Suppose for contradiction that $A_j\subseteq A_i\cup B_i$. We have $A_j\notin\mathcal F_i$, because otherwise, we could assign $A_j$ to agent $i$ in the partition of agent~$j$. Hence, $u_i(A_j)$ is smaller than $u_i(A_i)$ and~$u_i(B_i)$. On the other hand, $A_j\in\mathcal F_j$. We change the partition of agent $i$ by replacing $A_i$ and $B_i$ by $A_j$ and $(A_i\cup B_i)\setminus A_j$, and by assigning $A_j$ to agent~$j$. The utility of the second part is $u_i(A_i)+u_i(B_i)-u_i(A_j)$, which is larger than $u_i(A_i)$ and $u_i(B_i)$. Hence, the scores improve, a contradiction.

\emph{Weights.} In order to bound the number of agents with this property, we need some control over the size of the sets $A_i\cup B_i$. We claim that for each agent $i$, there are weights $1\ge w_1\ge w_2\ge\dots\ge w_{2k}\ge0$ for the items in $M'$ in the order of the ranking such that $w_1+\dots+w_{2k}=k$ and the items in $A_i\cup B_i$ have a total weight of at most~$8$. For chores, let $e=i$. For goods, let $e\ne i$ be an agent who is not used by agent~$i$. Consider a leximin partition of $M'$ into $k$ parts for agent~$e$. As the values are positive, no part is empty. Let $\mu$ be the smallest value of a part with at least two items for agent~$e$; such a part exists because of $|M'|=2k$. If we remove the item with the smallest value from a part with at least two items, then the remaining value is at most~$\mu$, since otherwise, we could move this item to a part with at least two items and value~$\mu$ and improve the partition. In particular, all of these parts have value at most~$2\mu$. By a similar argument, each part with a single item has value at least $\frac\mu2$. We define the weight of an item with value $v$ as $\min\{1,\frac{2v}\mu\}$. Then every part of the leximin partition has weight at least~$1$, so the total weight is at least~$k$. We now show that $A_i$ has weight at most~$4$; the same argument applies to~$B_i$. For goods, we have $A_i\notin\mathcal F_e$, since otherwise, we could assign $A_i$ to agent~$e$. Therefore, she does not accept $A_i$, and by \cref{lem:valuable}, the value of $A_i$ for her is less than~$2\mu$. (The lemma is applicable with $t=\mu$, since each part with at least two items has value at most $\mu$ without its smallest item.) For chores, suppose that $|A_i|\ge2$ and that $A_i$ has value more than~$2\mu$ for agent~$i$. Recall that she accepts~$A_i$. We remove from a suitable redistribution all sets that contain a chore with a value of at least $v_i(A_i)$; each of these chores forms a part on its own in the leximin partition, and it does not belong to $A_i$. The remaining group can divide its chores according to the other parts of the leximin partition, where empty parts are added if necessary. All of these parts are better than $A_i$, a contradiction. Hence, $A_i$ has weight at most $4$ in all cases. By scaling the weights down, we obtain weights with the desired properties.

The set of all vectors with $1\ge w_1\ge\dots\ge w_{2k}\ge0$ and sum $k$ is a polytope. We may choose a vertex of this polytope for which $A_i\cup B_i$ has the smallest weight. As at most one number strictly between $0$ and $1$ occurs in a vertex, there are only $O(k^2)$ vertices. We consider a set of at least $\Omega(n/k^2)$ agents with the same weights.

\emph{A random set.} For each position $j\in\{1,\dots,2k\}$, let $d_j=1-(1-\frac1k)w_j$. We choose a random set $X\subseteq M'$ by including the $j$th item with probability $\varphi^{-2}d_j$, independently for each~$j$. By convexity, $d_j\ge k^{-w_j}$ and $1-\varphi^{-2}d_j\ge\varphi^{-d_j}$. (For $d_j=1$, the latter holds with equality because of $1-\varphi^{-2}=\varphi^{-1}$.) For a set $S$ of items, let $w(S)$ and $d(S)$ be the sums of the respective numbers. Since $d(M')=2k-(k-1)=k+1$, the probability that $A_i\subseteq X\subseteq A_i\cup B_i$ is at least
\[
\varphi^{-2|A_i|}\,k^{-w(A_i)}\,\varphi^{-(k+1)+d(A_i\cup B_i)}\ge k^{-8}\varphi^{-k-9},
\]
where we have used that $w(A_i\cup B_i)\le8$ and $d(A_i\cup B_i)\ge|A_i|+|B_i|-8\ge2|A_i|-8$. On the other hand, if this happens for two agents $i$ and $j$ at the same time, then $A_j\subseteq X\subseteq A_i\cup B_i$, so one of them uses the other one, as we have shown above. As each agent uses fewer than $k$ other agents, this can happen for at most $2k$ agents at the same time. Hence, the sum of the probabilities over all agents in our set is at most~$2k$, which implies $n=O(k^{11}\varphi^k)$. This contradicts the assumption $n\ge(k+1)^C\varphi^k$ if $C$ is sufficiently large. Therefore, a complete assignment exists.

\emph{Computation.} We describe the algorithm briefly. We maintain a list of bundles for each agent together with redistributions that show that she accepts them. At the beginning, the list of agent $i$ contains the parts of a leximin partition of $M'$, all bundles that arise from them by exchanging items of equal utility, and in the case of goods, all bundles to which \cref{lem:valuable} applies. If there is a complete assignment that only uses the lists, then we are done. Otherwise, we enlarge the lists temporarily to maximal families $\mathcal F_i$ as above, and determine the partition of each agent $i$ with the best scores. If some part that is not assigned is missing from the list of agent $i$, then we add it with the other parts as a redistribution, discard all temporary changes, and start again. If this never happens, then we obtain a contradiction as above, since we have only used that agent $i$ accepts the bundles in her list. All steps can be carried out by dynamic programming over the $4^k=n^{O(1)}$ subsets of $M'$, where the agents are considered one after another. Utilities are only used for comparing the utilities of bundles.
\end{proof}

\subsection{\texorpdfstring{Proof of \cref{thm:few-groups}(b)}{Proof of Theorem \ref*{thm:few-groups}(b)}}\label{app:golden-counterexample}

\begin{proof}
We combine the dominoes that we have described in \cref{sec:pairs} with \emph{markers}, i.e., very large items that force each bundle to contain exactly one of them, as in the work of \citet{EzraGarbuz2026}.

\emph{Dominoes.} Consider $h$ blocks of $d=\lfloor\log h\rfloor$ positions each. A \emph{pattern} is a set of disjoint dominoes, i.e., pairs of consecutive positions, within a block. The number of patterns is a Fibonacci number, i.e., $\Theta(\varphi^d)$. An \emph{arrangement} chooses a pattern for each block. For an arrangement, let $A$ be the set of the first positions of all dominoes, let $B$ be the set of the second positions, and let $U=A\cup B$. Suppose that two arrangements use each pattern equally often. We claim that $A\subseteq U'$ implies $U=U'$, and that $B\subseteq U'$ implies $U=U'$ as well, where $U'$ belongs to the second arrangement. Indeed, $A$ contains no two consecutive positions in a block, and it has as many elements as the second arrangement has dominoes. Hence, if $A\subseteq U'$, then $A$ contains exactly one position of each domino of the second arrangement. As both arrangements use the same patterns, the sum of the local positions in their blocks is the same for $A$ and for the set $A'$ of all first positions of the second arrangement. Therefore, $A=A'$. The second statement is analogous.

\emph{Weights.} Each agent has a different arrangement, and we would like to construct the items such that she can divide them into $n$ parts of the same utility, where one part contains $A$, another part contains $B$, and for each block, there is a part that contains all positions of the block that are not covered. In order to enforce that the uncovered positions in such a part belong to the same block, we number the blocks by different pairs $(x,y)$ of integers between $1$ and $\lceil\sqrt h\rceil$, and use the following fact: if integers $x_0,\dots,x_t$ satisfy $\sum_jx_j=(t+1)x$ and $\sum_jx_j^2=(t+1)x^2$ for some $x$, then all of them are equal to~$x$. We assign an integral vector to each item. Let $e_0,\dots,e_d,e'_0,\dots,e'_d,e''_0,\dots,e''_d$ be different unit vectors, and let $\beta(x)=(x,x^2)$. For the block with number $(x,y)$, if $t$ of its positions are not covered, then there are the following $d+3$ items:
\begin{itemize}
\item an item for each position $j$ with vector $(e_j,\beta(x),\beta(y))$,
\item an extra item with vector $(e_0,\beta(x),\beta(y))$,
\item two extra items with vectors $(e'_t,-(t+1)\beta(x),0)$ and $(e''_t,0,-(t+1)\beta(y))$.
\end{itemize}
Except for the last two items, these items do not depend on the arrangement. We only consider arrangements that agree on how often each pattern is used, on how many of the extra items of each kind there are, and on the sums of the vectors of the items in $A$ and in~$B$. Since there are $\Theta(\varphi^d)$ patterns and $O(d\sqrt h)$ kinds of extra items, and since all entries of the vectors are bounded by a polynomial in $h$, there are at most $\exp(O((\varphi^d+d\sqrt h)\log h))=\exp(o(h))$ possibilities for this information, because $\varphi^{\log h}<h^{0.49}$. Hence, at least $\Theta(\varphi^d)^h\,e^{-o(h)}=\varphi^{dh-O(h)}$ arrangements agree on all of it. We choose the smallest $h$ for which this is at least~$n$. Then $h(d+3)=\log_\varphi n+O(h)=\log_\varphi n+O\bigl(\frac{\log n}{\log\log n}\bigr)$. We assign a different one of these arrangements to each agent, and may now assume that all agents have the same items.

\emph{Markers.} In addition to these $h(d+3)$ items, there are $n$ markers, and each marker has a \emph{requirement}, which is a vector. The markers $P$ and $Q$ require the sums of the vectors in $A$ and in~$B$, respectively. For each occurrence of a pattern with $t$ uncovered positions $j_1,\dots,j_t$ in the arrangements, there is a pattern marker that requires the vector $(e_{j_1}+\dots+e_{j_t}+e_0+e'_t+e''_t,0,0)$. The requirement of all other markers is~$0$. The vectors are encoded as integers in a number system with a sufficiently large base, where the coordinates for the unit vectors are the most significant ones, and the resulting positive integer is the \emph{weight} of an item. The weight of a marker is a large number $T$ minus the encoded requirement.

It remains to make sure that $P$ and $Q$ can only be used by an agent if her own arrangement is chosen. For this purpose, we define a \emph{correction} for each agent~$i$ and each item. Let $r=|A|$, which is the same for all agents. The correction is $0$ for the items in $A$, $-1$ for the items in $B$, and $-(r+1)$ for all other items that are not markers, including the extra items. It is $r$ for $Q$, $(t+3)(r+1)$ for each pattern marker with $t$ uncovered positions, and $0$ for all other markers. In the case of goods, the utility of an item is its weight, multiplied by a large number, plus its correction, and in the case of chores, the cost of an item is its weight, multiplied by a large number, minus its correction. Every agent can divide the items according to her arrangement into $n$ parts with weight $T$ and correction~$0$. Hence, these parts determine her maximin share.

\emph{No MMS allocation.} Suppose that there is an MMS allocation. If $T$ is sufficiently large, then every bundle contains exactly one marker. All bundles have weight exactly $T$ and a correction that is nonnegative for their owner. By the first coordinates of the vectors, each pattern marker is combined with $t$ items for the respective positions and three extra items, and by the fact above, applied to $x$ and to $y$, the first $t$ of these items and the extra item with the entry $e_0$ belong to the same block. As there are $h$ pattern markers and $h$ extra items with the entry $e_0$, the pattern markers belong to different blocks. Hence, the remaining positions form an arrangement that uses each pattern as often as before, and let $U$ be the set of its covered positions. The owner $i$ of $P$ receives $r$ items with corrections of at most~$0$. All of them must have correction~$0$, so they are the items in $A$ for her own arrangement. By the claim about dominoes above, $U$ is equal to the set of covered positions of agent~$i$, and the owner $j$ of $Q$ receives the items in $B$ for this arrangement. Each item outside the covered positions of agent $j$ has correction $-(r+1)$, so all of these items are covered positions of agent~$j$. By the same claim, agents $i$ and $j$ have the same arrangement, which implies $i=j$, a contradiction.
\end{proof}